\pdfoutput=1
\documentclass[
  aps,prl,superscriptaddress,longbibliography,floatfix,
  reprint,
]{revtex4-2}

\usepackage{amsmath,amssymb,mathtools}
\usepackage{bm}
\usepackage{bbm}
\usepackage{graphicx}
\usepackage{microtype}
\graphicspath{{figures/}}
\usepackage{overpic}

\usepackage{xcolor}
\usepackage[colorlinks=true,linkcolor=blue!60!black,
  citecolor=blue!60!black,urlcolor=blue!60!black]{hyperref}

\usepackage{siunitx}

\newcommand{\bk}{\mathbf{k}}
\newcommand{\bb}{\mathbf{b}}
\newcommand{\br}{\mathbf{r}}
\newcommand{\bR}{\mathbf{R}}
\newcommand{\bv}{\mathbf{v}}
\newcommand{\ki}{\bk_i}
\newcommand{\kf}{\bk_f}
\newcommand{\kb}{\bk_b}
\newcommand{\hh}{\hat h}
\newcommand{\ghz}{\hat g_0}
\newcommand{\Dt}{\widetilde D}
\newcommand{\Mt}{\widetilde M}
\newcommand{\LL}{\mathcal L}
\newcommand{\RR}{\mathcal R}

\newcommand{\kflag}[1]{\mathsf K_{#1}}
\newcommand{\ident}{\mathbbm 1}

\DeclareMathOperator{\diag}{diag}

\usepackage{relsize}

\newcommand{\psich}{%
PSI Center for Scientific Computing, Theory and Data, Paul Scherrer Institute, %
5232 Villigen PSI, Switzerland%
}
\newcommand{\cam}{%
Theory of Condensed Matter, Cavendish Laboratory, University of Cambridge, %
Cambridge CB3 0US, United Kingdom%
}
\newcommand{\ism}{%
Istituto di Struttura della Materia (ISM - CNR), Piazza Leonardo da Vinci 32, %
20133 Milan, Italy
}

\newcommand{\BiSeFeasible}{no ($\Gamma$)}  %
\newcommand{\BiSeMultOne}{(3,4,3)}  %
\newcommand{\BiSeMultTwo}{(3,2,3)}  %
\newcommand{\BiSeNbands}{18}  %
\newcommand{\BiSeNwannNbands}{18}  %
\newcommand{\BiSeOmegaMLWFMeshEight}{92.45}  %
\newcommand{\CsAuSDPConstraintCost}{0.11}  %
\newcommand{\CsAuSDPFeasible}{yes}  %
\newcommand{\CsAuSCompFeasible}{yes}  %
\newcommand{\CsAuSDPNbands}{42}  %
\newcommand{\CsAuSDPNwannNbands}{42}  %
\newcommand{\CsAuSDPOmegaMeshEight}{72.38}  %
\newcommand{\CsAuSQuartetFeasible}{no ($\Gamma$, A, M, L)}  %
\newcommand{\CsAuSQuartetNwannNbands}{4}  %
\newcommand{\FeCovResidualSAWF}{4.2\times10^{-12}}  %
\newcommand{\FeResidualMLWFSameInputShort}{1.1\times10^{0}}  %
\newcommand{\FeResidualSAWFShort}{1.3\times10^{-9}}  %
\newcommand{\FeResidualSAWFOSShort}{2.4\times10^{-13}}  %
\newcommand{\FeReconstructMesh}{40}  %
\newcommand{\FeReconstructReduction}{14.1}  %
\newcommand{\FeReconstructSpeedupSAWFOS}{13.2}  %
\newcommand{\FeNkBerry}{32}  %
\newcommand{\FeNsymops}{16}  %
\newcommand{\FeNwann}{18}  %
\newcommand{\FeSliceOperation}{\{\bar1|0\}}  %
\newcommand{\GeRuNvarReduction}{4.1}  %
\newcommand{\GeRuSpeedupSchur}{6.8}  %
\newcommand{\KMFeasibleCenter}{no ($\Gamma$)}  %
\newcommand{\KMFeasibleTrivialCthreev}{yes}  %
\newcommand{\KMFeasibleTrivialTheta}{yes}  %
\newcommand{\KMFeasibleZtwoCthreev}{no (K)}  %
\newcommand{\KMFeasibleZtwoTheta}{yes}  %
\newcommand{\KMOmegaMLWFNthirtysix}{0.68}  %
\newcommand{\KMOmegaTrivialCthreev}{0.38}  %
\newcommand{\KMOmegaTrivialTheta}{0.38}  %
\newcommand{\KMOmegaZtwoThetaNsix}{0.83}  %
\newcommand{\KMOmegaZtwoThetaNthirtysix}{1.37}  %
\newcommand{\SiFeasibleEightA}{no ($\Gamma$)}  %
\newcommand{\SiFeasibleSixteenC}{yes}  %
\newcommand{\SiFeasibleSixteenD}{no (L)}  %
\newcommand{\SiFeasibleSixteenDOdd}{yes (L unsampled)}  %
\newcommand{\SiOmegaSixteenCMeshFour}{6.43}  %
\newcommand{\SiOmegaSixteenCMeshTen}{8.49}  %
\newcommand{\SiSixteenDStops}{stops}  %
\newcommand{\SiTqcNwannNbands}{4}  %
\newcommand{\ZrSiSMaxWidthMLWFFiveFiveThree}{232.9}  %
\newcommand{\ZrSiSMaxWidthMLWFSevenSevenFive}{26.7}  %
\newcommand{\ZrSiSMaxWidthSAWFSevenSevenFive}{4\times10^{-7}}  %
\newcommand{\ZrSiSMaxWidthSAWFOSBound}{4\times10^{-11}}  %
\newcommand{\ZrSiSNquartets}{12}  %
\newcommand{\ZrSiSRmsMLWFSevenSevenFive}{11.5}  %
\newcommand{\ZrSiSRmsSAWFSevenSevenFive}{10.3}  %
\newcommand{\KMFitSlopeZtwoTheta}{0.30}  %
\newcommand{\KMKramersMLWFNthirtysix}{0.505}  %
\newcommand{\QHZFeasibleTrivialOh}{yes}  %
\newcommand{\QHZOmegaTrivialOh}{0.064}  %
\newcommand{\QHZFeasibleZtwoOh}{no ($\Gamma$)}  %
\newcommand{\QHZFeasibleZtwoCi}{no ($\Gamma$; X, M, R)}  %
\newcommand{\QHZFeasibleZtwoTheta}{yes}  %
\newcommand{\QHZOmegaMLWFNsixteen}{0.477}  %
\newcommand{\QHZOmegaZtwoThetaNsixteen}{0.519}  %
\newcommand{\QHZQuarticSlope}{0.217}  %
\newcommand{\BiSeQuarticDeltaNeight}{47}  %
\newcommand{\BiSeOmegaThetaFromQuarticNeight}{92.47}  %
\newcommand{\CsAuSCompOmegaMeshEight}{123.43}  %

\begin{document}

\title{Symmetry-Exact Wannier Functions and Band Topology}

\author{Junfeng Qiao}
\email{junfeng.qiao@psi.ch}
\affiliation{\psich}
\author{Giovanni Cistaro}
\affiliation{\ism}
\author{Nicola Marzari}
\affiliation{\cam}

\date{December 23, 2026}

\begin{abstract}
Maximally localized Wannier functions provide an exact mapping of the extended
  Bloch states of a crystal into localized orbitals, with broad applications to chemical analysis,
  topological properties, model Hamiltonians, and high-accuracy
  interpolations.
However, they are not bound to respect crystal symmetries; this is a major
  shortcoming for electronic and topological analysis.
Here, we show how to derive symmetry-exact Wannier functions over the gauges
  that realize a target band representation.
In addition, we introduce the quartic spread as a new localization
  functional that reveals obstructions invisible to symmetry eigenvalues, such as the $\mathbb Z_2$ phases of the Kane--Mele model
  or Bi$_2$Se$_3$ under time reversal alone.
The approach also identifies fragile topology, as in
  CsAu$_3$S$_2$, where adding trivial bands removes the obstruction.
Finally, Wannier functions are obtained and operators are
  interpolated within the irreducible Brillouin zone alone, while protected
  degeneracies and Berry-curvature symmetry stay exact.
\end{abstract}

\maketitle

Wannier functions (WFs), in particular maximally localized Wannier functions
(MLWFs)~\cite{Marzari1997}, are widely used in electronic-structure
  theory and applications~\cite{Marzari2012,Marrazzo2024}.
They describe chemical bonding and
  polarization~\cite{Marzari1997,Souza2001,Marzari2012}, provide
  the basis for model/tight-binding Hamiltonians, and enable high-accuracy interpolation of operators on ultra-fine meshes for
  electronic, transport, topological, and response
  properties~\cite{Lee2005,Yates2007,Pizzi2014,Giustino2017,Qiao2018,Pizzi2020}.
MLWFs minimize the spread of the resulting orbitals~\cite{Marzari1997}, and
  disentanglement extracts a smooth subspace from entangled bands~\cite{Souza2001}.
However, localization does not necessarily respect crystal symmetry;
equivalent orbitals can acquire different centers and spreads, and
  orbital characters can mix.
As a result, interpolated Hamiltonians can break degeneracies that
   should be protected by symmetry.
Symmetry-adapted WFs (SAWFs)~\cite{Sakuma2013,Koretsune2023} address this
  problem by prescribing the site symmetry of each orbital.
However, these methods optimize on the full $k$-point mesh and never test
  whether the bands can host the chosen orbitals.
An incompatible choice therefore surfaces only as a failed localization,
  indistinguishable from a poor initial guess.

\begin{figure}[t]
  \centering
  \includegraphics[width=\linewidth]{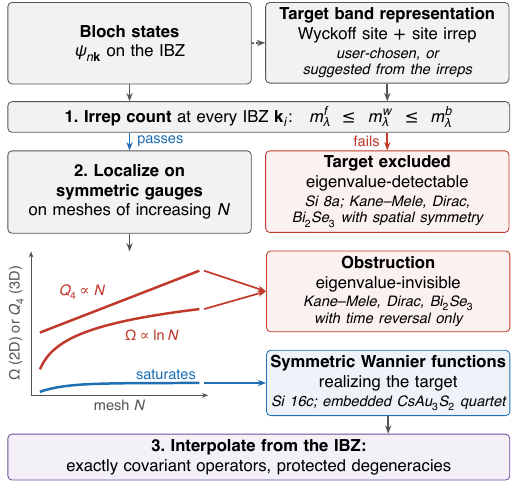}
  \caption{Symmetry-exact Wannier workflow.
    Step~1 checks whether the target is symmetry-compatible with the Bloch states
        [Eq.~\eqref{eq:feasibility}].
    Step~2 localizes over the symmetric gauges [Eq.~\eqref{eq:problem}].
    A saturating functional yields symmetric WFs, and a growing one signals an
      eigenvalue-invisible obstruction.
    Step~3 symmetrizes the operators once [Eq.~\eqref{eq:os}].
    }
  \label{fig:schematic}
\end{figure}

Whether a set of bands admits exponentially localized, symmetric WFs is the
  defining question of band topology~\cite{Bradlyn2017,Po2017}.
An atomic insulator satisfies this condition because its bands are adiabatically connected
  to isolated orbitals at Wyckoff positions (i.e., the atomic
  limit)~\cite{Bradlyn2017,Cano2021}.
In contrast, a topological insulator admits no such WFs.
Topological quantum chemistry (TQC)~\cite{Bradlyn2017,Elcoro2021} and symmetry
  indicators~\cite{Po2017} attempt to answer this question using the symmetry eigenvalues of
  the Bloch states.
For each operation $g$ that maps a $k$ point to itself, these are the
  eigenvalues of the matrix $\langle\psi_{m\bk}|\hat g|\psi_{n\bk}\rangle$,
  which can be used to identify the
  little-group irreducible representation (irrep).
TQC decomposes these irreps into elementary band representations (EBRs)~\cite{Bradlyn2017}.
Symmetry indicators are coarser and record only whether the irreps differ
  from those of every integer combination of atomic insulators~\cite{Po2017}.
Since both criteria use only symmetry eigenvalues at a few $k$ points, they provide necessary
  conditions, and do not construct the actual WFs.
Importantly, both approaches miss obstructions in bands whose symmetry eigenvalues
  match those of an atomic insulator~\cite{Cano2022}, such as the $\mathbb Z_2$
  phase of the Kane--Mele model when time reversal is the only symmetry.
Wilson loops~\cite{Yu2011,Soluyanov2011} can distinguish such cases, but again do
  not construct the WFs.

Here, we instead propose to determine whether a target atomic limit exists by constructing its WFs
  directly, exposing obstructions that symmetry eigenvalues miss
  (Fig.~\ref{fig:schematic}).
We prescribe a target band representation (BR)~\cite{Zak1981} and minimize the spread only
  over the gauges that realize it.
A BR specifies orbitals at Wyckoff positions and their site-symmetry
  irreps~\cite{Bradlyn2017}.
Since symmetry-related $k$ points are not independent, these gauges need only
  one matrix per $k$ point in the irreducible Brillouin zone (IBZ);
  all costly linear algebra therefore stays in the IBZ.
Before optimization, a count of irreps at each $k$ point identifies whether
  the symmetry constraint can be met at that point.
We call an obstruction eigenvalue-detectable if this count rejects the target
  at some $k$ point, and eigenvalue-invisible if the count passes everywhere
  but no symmetric, exponentially localized WFs realize the target.
If the count passes, we localize the WFs on increasingly fine meshes:
when the localization functional saturates, the resulting WFs realize the
  atomic limit explicitly;
when it keeps growing, the bands carry an eigenvalue-invisible obstruction.
The choice of localization functional depends on dimension. In 2D it is the usual quadratic spread, which grows for Chern and
  $\mathbb Z_2$
  bands~\cite{Brouder2007,Panati2007,Soluyanov2011,Monaco2018,Cornean2017};
in 3D the quadratic spread can stay finite, so we introduce a quartic spread
  that grows instead.

The formulation can also improve routine Wannier calculations.
Besides user-specified target orbitals, we can derive candidates from the
  irreps of the Bloch states alone, so the projection orbitals need not be guessed.
The irrep count flags an impossible target before any optimization,
and the optimization then runs on a smaller manifold that satisfies symmetry
  by construction, making it faster and more robust.
The resulting WFs transform exactly as the target, with symmetry-related
  centers and spreads.
Finally, a one-time symmetrization of the operators~\cite{Gresch2018} makes
  every interpolated quantity exactly covariant between mesh points,
so that protected degeneracies and Berry-curvature symmetry then hold exactly, while
  $k$-space integrals reduce to the IBZ.

\emph{Symmetric gauges}---
We work on a uniform $k$-point mesh that is closed under the symmetry group.
At each $k$ point $\bk$, a gauge matrix $U(\bk)$ transforms Bloch states $\psi_{n\bk}$ of a chosen band space into $N_W$ states in the Wannier gauge.
The band space and an optional frozen subspace can be selected with
  energy windows~\cite{Souza2001} or by projectability~\cite{Qiao2023a}.
Following Ref.~\cite{Damle2019}, we treat orthonormality and the inclusion
  of the frozen states as constraints on the single matrix $U$.
Symmetry adds one more constraint, which links two actions of the little
  group $G_{\ki}$ of an IBZ $k$ point $\ki$.
An element $g\in G_{\ki}$ acts on the Bloch states through the matrix
  $d_{mn}(g,\ki)=\langle\psi_{m\ki}|\hat g|\psi_{n\ki}\rangle$.
The same element maps the Bloch sums $\phi_{n\ki}$ of the target orbitals
  into one another, $\hat g\phi_{n\ki}=\sum_m\phi_{m\ki}\Dt_{mn}(g,\ki)$,
  with $\Dt$ the rotation matrix of the orbitals (whereas $D$ is the same action in real space, Eq.~\eqref{eq:orbital_representation}).
A symmetric gauge must carry the Bloch-state action $d$ into the target
  action $\Dt$.
We therefore minimize the Marzari--Vanderbilt spread
  $\Omega$~\cite{Marzari1997} over one gauge matrix per IBZ $k$ point,
\begin{equation}
  \begin{split}
    \min_{\{U(\ki)\}}\; \Omega[U],\qquad
    U^\dagger U=\ident_{N_W},\quad U_fU_f^\dagger=\ident_{N_f}, \\
    d(g,\ki)\kflag{g}[U(\ki)]=U(\ki)\Dt(g,\ki),
    \quad g\in G_{\ki}.
  \end{split}
  \label{eq:problem}
\end{equation}
The first two conditions state that the WFs are orthonormal and that the
  frozen rows $U_f$ of $U$ lie inside the Wannier space.
The third condition is the symmetry constraint, in which $\kflag{g}[X]=X^*$ for antiunitary
  $g$ (such as time reversal) and $\kflag{g}[X]=X$ otherwise.
The gauges at all other $k$ points then follow from $U(\ki)$ by symmetry
  [End Matter, Eq.~\eqref{eq:Lmap}].

\emph{Feasibility}---
Equation~\eqref{eq:problem} has a solution at $\ki$ only if the band space
  contains every symmetry type that the target requires.
To make this precise, let the multiplicities $m^b_\lambda$, $m^f_\lambda$, and $m^w_\lambda$ count how often a
  little-group irrep $\lambda$ occurs in the band space, the frozen subspace,
  and the target.
A matrix $U(\ki)$ obeying the constraints of Eq.~\eqref{eq:problem} then
  exists exactly when
\begin{equation}
  m^f_\lambda\le m^w_\lambda\le m^b_\lambda
  \quad\text{for every $\lambda$ and $\ki$}.
  \label{eq:feasibility}
\end{equation}
For isolated bands with $N_W=N_b$, Eq.~\eqref{eq:feasibility} reduces
  to $m^w_\lambda=m^b_\lambda$, so the bands and the target must have the
  same irreps at every $k$ point.
This equality is the TQC criterion for a single target, because the target
  orbitals induce a BR whose irreps at each $k$ point are
  those of $\Dt$.
TQC applies it to all EBR sums at once by decomposing the band irreps at the
  maximal $k$ points (those of locally highest symmetry)~\cite{Bradlyn2017}.
Both Eq.~\eqref{eq:feasibility} and the TQC criterion are stricter than a symmetry indicator, which assigns the same trivial
  class to every atomic limit.
For example, both distinguish the targets of $s$ orbitals at Wyckoff positions $16c$ or $16d$ for silicon, as discussed
  below.
For entangled bands ($N_b>N_W$) or a frozen subspace, the equality generalizes
  to the inequalities of Eq.~\eqref{eq:feasibility}, a case outside TQC, which
  only treats isolated bands.
Therefore, Eq.~\eqref{eq:feasibility} generalizes the TQC criterion to these cases. A violation signals an eigenvalue-detectable obstruction to the
  chosen target.
Since the count treats each $k$ point separately, it is a necessary condition and
cannot tell whether the
  matrices $U(\ki)$ join into localized WFs,
  which is the global question that localization answers.

\emph{Schur parametrization}---
Existing SAWF approaches~\cite{Sakuma2013,Koretsune2023} enforce symmetry by
  averaging the gauge over the little group;
  the average enforces symmetry but breaks orthonormalization, so it must be
  re-orthonormalized after every update.
We avoid this step by parametrizing the symmetric gauges directly:
Schur's lemma~\cite{BradleyCracknell} states that a matrix carrying one symmetry action into another
  connects only copies of the same irrep and acts as the identity within each
  copy.
In symmetry-adapted bases of the band space and of the target, a symmetric
  gauge is therefore block diagonal,
\begin{equation}
  B_b^\dagger U(\ki)B_w =\bigoplus_\lambda\ident_{d_\lambda}\otimes C_\lambda .
  \label{eq:schur}
\end{equation}
Here $B_b$ and $B_w$ are the unitary changes of basis that sort the states by irrep, and $d_\lambda$ is the
  dimension of irrep $\lambda$.
Symmetry thus fixes the irrep factor $\ident_{d_\lambda}$, and all remaining
  freedom lies in the $m^b_\lambda\times m^w_\lambda$ matrices $C_\lambda$,
  which mix the copies of $\lambda$.
Orthonormality and the frozen subspace become independent constraints on
  each $C_\lambda$.
For example, if $\lambda$ occurs three times in the band space and twice
  in the target, $C_\lambda$ is a $3\times2$ matrix with orthonormal columns,
  which selects two combinations of the three copies.
The optimization varies only the $C_\lambda$ and therefore stays on the
  symmetric gauges at every step, so the gauge is \emph{symmetry-exact} by
  construction.
Antiunitary symmetries such as time reversal further halve the number of real
  parameters in each $C_\lambda$, in one of the three ways given by
  corepresentation theory~\cite{BradleyCracknell} [End Matter].

\emph{Evaluation on the IBZ}---
The spread is calculated from the overlaps between Bloch states at neighboring
  $k$ points~\cite{Marzari1997}.
In the Wannier gauge, the overlaps at any $k$ point follow exactly from those on
  the IBZ.
Earlier IBZ workflows unfold the inputs to the full mesh and localize
  there~\cite{Koretsune2023}.
In contrast, here spread and gradient multiply the $N_b\times N_b$
  overlaps by the gauge matrices only on the IBZ, and every other $k$ point
  follows by $N_W\times N_W$ rotations
  [End Matter, Eq.~\eqref{eq:overlap_reconstruction}].
We have implemented this approach in the open-source package
  \textsc{Wannier.jl}~\cite{WannierJL}.
For Ge$_4$Ru$_4$, the Schur parametrization reduces the number of variables by $\GeRuNvarReduction\times$,
and each iteration runs $\GeRuSpeedupSchur\times$ faster than a full-mesh MLWF
  calculation
  [End Matter].

\emph{Quartic spread}---
Passing the irrep count does not guarantee symmetric WFs,
since an eigenvalue-invisible obstruction~\cite{Cano2022} passes
  Eq.~\eqref{eq:feasibility} at every $\ki$ and instead manifests itself only under mesh
  refinement:
while in 2D the constrained spread grows without
  bound~\cite{Brouder2007,Panati2007,Thonhauser2006,Soluyanov2011,Monaco2018,Cornean2017,Fiorenza2016},
in 3D the spread can stay finite even for an obstructed target.
To see why, we write $\Omega$ as the Brillouin-zone average $\langle\rho_{\bk}\rangle$ of
  the spread density
  $\rho_{\bk}=\sum_n\lVert(\nabla_{\bk}+i\bar\br_n) u_{n\bk}\rVert^2$.
Here $u_{n\bk}$ are the cell-periodic states already in the Wannier gauge and
  $\bar\br_n$ are the Wannier centers.
An obstruction forces the gauge to be singular at some point, near which
  $\rho_{\bk}\sim|\bk|^{-2}$.
This singularity is integrable in 3D, so $\Omega$ stays finite even though
  no continuous symmetric gauge exists.
Its square instead is not integrable, and we therefore introduce the quartic spread
\begin{equation}
  Q_4=\langle\rho_{\bk}^2\rangle=\Omega^2+\operatorname{Var}(\rho),
  \label{eq:quartic}
\end{equation}
where $Q_4$ is the $p=4$ member of the $p$-spreads $Q_p=\langle\rho_{\bk}^{p/2}\rangle$, whose $p=2$ member is the usual Marzari--Vanderbilt spread $\Omega$.
By Morrey's inequality~\cite[Sec.~5.6]{Evans2010}, a finite $Q_p$ forces the gauge to be continuous when
  $p$ exceeds the dimension.
Thus $Q_4$ is the lowest even member that certifies continuity in 3D.
Notably, it reuses the overlaps and the optimizer of $\Omega$ at around the same
  cost per iteration.
For isolated bands the converse also holds, so a finite constrained $Q_4$
  exists exactly when the symmetric atomic
  limit of the target does [SM Sec.~S9].

On a finite mesh $Q_4$ is always finite, so the obstruction diagnostic is given by
 its trend with the mesh size.
Without a continuous symmetric gauge, on meshes fine enough to resolve the
  band projector, the constrained minimum of $Q_4$ grows at least linearly
  in $N$ on an $N^3$ mesh [SM Sec.~S9.5].
In 2D an obstruction instead makes $\Omega$ grow as $\ln N$ and $Q_4$ as
  $N^2$.
Growth is strong evidence rather than a proof, because the optimizer bounds
  the best localization only from above [SM Sec.~S9.5 and
  Remark~14].

\emph{Atomic limits and obstructions}---
We now use the target BR as a probe rather than as a fixed input.
For each system we choose targets by hand and compare them with the irreps
  of the Bloch states~\cite{Aroyo2016}, as in a TQC
  diagnosis~\cite{Gao2021,Iraola2022,Vergniory2019}.
Table~\ref{tab:tqc} in the End Matter summarizes all targets
  [SM Sec.~S10].

Silicon is an obstructed atomic insulator~\cite{Bradlyn2017,Xu2024}, with
  the charge centers of its four valence bands at the bond midpoints (Wyckoff
  position $16c$) rather than on the atoms ($8a$)~\cite{Gao2022}.
Accordingly, a target of $A_{1g}$ orbitals at $16c$ satisfies
  Eq.~\eqref{eq:feasibility} at every $\ki$.
Its localization converges with the centers at the bond midpoints to machine
  precision and with four equal spreads.
In contrast, every four-dimensional target induced from the atoms ($8a$) fails the
  count at $\Gamma$.
The empty hexagonal interstitial sites ($16d$) are more subtle, since their target differs from that of $16c$ only at the L point.
Even meshes contain L and reject $16d$ there.
Odd meshes miss L, so the same target passes the count but its constrained
  localization stalls.
The irrep count is therefore conclusive only on meshes that contain the
  maximal $k$ points [End Matter].

\begin{figure}[t]
  \centering
  \includegraphics[width=\linewidth]{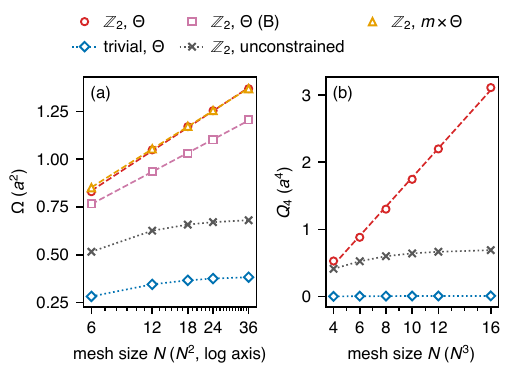}
  \caption{Eigenvalue-invisible obstruction.
    (a)~Spread $\Omega$ of the Kane--Mele model.
    In the $\mathbb Z_2$ phase ($\lambda_v=0.1$), constrained SAWFs for
    Kramers-pair targets grow as $c_1\ln N+c_0$ under $\Theta$ alone and
    under mirror$\times\Theta$ ($m\times\Theta$).
    The pair sits on sublattice A unless marked B, and on B in the trivial
    phase ($\lambda_v=0.5$).
    The trivial phase and the unconstrained MLWFs of the $\mathbb Z_2$ phase
    stay bounded.
    (b)~Quartic spread $Q_4$ of the lattice Dirac
    model~\cite{Qi2008} under $\Theta$ alone.
    The constrained $Q_4$ of the strong $\mathbb Z_2$ phase grows linearly,
    whereas the unconstrained $Q_4$ of that phase and the constrained $Q_4$
    of the trivial phase converge.
    Dashed lines are fits, dotted lines are guides, and $a$ is the lattice
    constant.}
  \label{fig:divergence}
\end{figure}

The Kane--Mele model isolates the role of time reversal $\Theta$
  [SM Sec.~S13.2.2].
An on-site energy $\pm\lambda_v$ of opposite sign on the two sublattices
  drives it from the $\mathbb Z_2$ phase ($\lambda_v=0.1$) to the trivial
  phase ($\lambda_v=0.5$).
With the full $C_{3v}\times\Theta$ group, the count rejects a Kramers pair on
  either sublattice at K in the $\mathbb Z_2$ phase, whereas a pair at the
  empty hexagon center passes.
The eigenvalues thus exclude specific targets but cannot detect the
  $\mathbb Z_2$ phase itself.
Under $\Theta$ alone, every target passes the count in both phases.
The constrained spread then converges in the trivial phase.
In the $\mathbb Z_2$ phase it grows as $\Omega\simeq c_1\ln N+c_0$ with
  $c_1=\KMFitSlopeZtwoTheta$ [Fig.~\ref{fig:divergence}(a)].
The unconstrained MLWFs converge instead, but their Kramers overlap
  $|\langle w_1|\Theta\,w_2\rangle|=\KMKramersMLWFNthirtysix$ shows that the
  two partners are not time-reversal images of each other.
The growing spread thus exhibits the Wannier obstruction of
  Ref.~\cite{Soluyanov2011} with explicit WFs, while no eigenvalue
  criterion can see it [Table~\ref{tab:tqc}].

In 3D the spread $\Omega$ can stay finite, and the quartic spread then takes over.
For the lattice Dirac model~\cite{Qi2008} under $\Theta$ alone, the
  constrained $Q_4$ grows as $\QHZQuarticSlope\,N$ on $N^3$ meshes in the
  strong $\mathbb Z_2$ phase, whereas it converges in the trivial phase
  [Fig.~\ref{fig:divergence}(b)].
The same picture holds for the $\mathbb Z_2$ topological insulator
  Bi$_2$Se$_3$ with spin--orbit coupling.
The natural target for its \BiSeNbands{} occupied $p$ bands is Kramers-paired
  $p$ orbitals on the three Se atoms.
With the full symmetry, this target fails the count at $\Gamma$ alone, where
  one Kramers pair has the wrong parity.
This is the band inversion of the Fu--Kane criterion~\cite{Fu2007}, which
  excludes every target while inversion is enforced.
Under $\Theta$ alone the target passes, and the Kramers-paired spread
  converges.
As in the Kane--Mele model, the unconstrained MLWFs from the same IBZ data
  converge but break time reversal~\cite{Soluyanov2011}.
The obstruction therefore appears in $Q_4$, whose constrained minimum
  exceeds the unconstrained one by a gap that grows with the mesh.
This gap reaches $\BiSeQuarticDeltaNeight$~\AA$^4$ on an $8^3$ mesh
  [End Matter].

Finally, the construction exposes directly fragile topology.
The four highest valence bands of CsAu$_3$S$_2$ are
  fragile~\cite{Song2020}, and the count rejects the natural four-dimensional
  targets at $\Gamma$, A, M, and L.
The quartet becomes Wannierizable once it is embedded in the bands it is
  chemically bound to.
The isolated \CsAuSDPNbands-band set of Au $5d$ and S $3p$ states that ends
  with the quartet converges with its own atomic character as target.
The remaining 38 bands of this set also form an atomic limit.
The quartet is therefore the difference of two atomic limits, which is the
  definition of fragile topology~\cite{Po2018} [Table~\ref{tab:tqc}].

\emph{Target suggestion}---
Symmetry eigenvalues can also suggest a target.
We decompose the irreps of the Bloch states into non-negative sums of
  BRs.
Each term becomes a set of real $s$, $p$, or $d$ orbitals at Wyckoff
  positions, which can be passed directly to Wannier90~\cite{Pizzi2020} as
  projections.
For silicon the decomposition is unique and returns the bond-centered $16c$
  target found above.
If the decomposition is not unique, the constrained spread ranks the
  candidates
  [SM Sec.~S10.4].

\begin{figure*}[t]
  \centering
  \includegraphics[width=\textwidth]{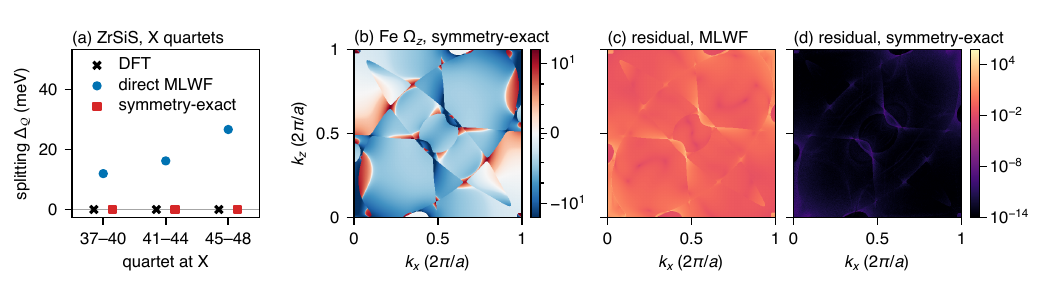}
  \caption{Symmetry-exact interpolation (SAWFs followed by operator
    symmetrization).
    (a)~Splittings $\Delta_{\mathcal Q}=\max E_n-\min E_n$ of the three
    X-point quartets of fully relativistic ZrSiS, which symmetry requires to
    vanish.
    The $7\times7\times5$ mesh excludes X.
    Direct MLWFs split every quartet, whereas the symmetry-exact interpolation keeps it
    degenerate.
    (b)--(d)~Berry curvature of ferromagnetic bcc Fe with spin--orbit
    coupling on the $k_y=0$ plane (\FeNwann{} spinor $s+p+d$ WFs, $8^3$
    mesh).
    (b)~$\Omega_z$, clipped at its 98th percentile
    [SM Sec.~S13.3.3].
    (c),(d)~Covariance residual $\Delta_g$
    [SM Eq.~(S216)] of the reconstructed
    MLWFs and of the symmetry-exact interpolation under $\FeSliceOperation$, the operation with the
    largest MLWF residual.
    Residuals are in \AA$^2$.
  }
  \label{fig:interpolation}
\end{figure*}

\emph{Wannier interpolation from the IBZ}---
A symmetric gauge also makes Wannier interpolation respect the crystal
  symmetry.
Interpolation transforms the Wannier-gauge matrix of an operator, such as the Hamiltonian
  $\widetilde H(\bk)=U(\bk)^\dagger\diag[\varepsilon(\bk)]U(\bk)$, to
  real-space hoppings and back to an arbitrary momentum
  $\mathbf q$~\cite{Marzari2012,Pizzi2020}.
With the gauge expansion of Eq.~\eqref{eq:Lmap}, the matrices on the full
  mesh follow from those on the IBZ.
Hence $U^\dagger HU$ is formed only on the IBZ
  [End Matter, Eq.~\eqref{eq:operatorinterpolation}].
The interpolant is covariant at every $\mathbf q$ only if two conditions hold.
First, the hoppings must sit on a symmetric set of lattice vectors.
The minimum-distance scheme~\cite{Pizzi2020}, with one center per symmetry
  multiplet, satisfies this condition, whereas the Wigner--Seitz scheme in
  general does not.
Second, the sampled matrices themselves must be covariant.
The gauge itself satisfies the symmetry constraint to round-off
  ($\FeCovResidualSAWF$ for Fe).
However, a finite-difference position matrix is covariant only to the
  accuracy of its stencil, even for an exact gauge.
We remove this residual with a one-time operator symmetrization (OS) of the
  IBZ inputs.
For the Hamiltonian, OS is the little-group average
\begin{equation}
  \widetilde H(\ki)\to\frac{1}{|G_{\ki}|}\sum_{g\in G_{\ki}}
    \kflag{g}\!\left[\LL_g(\ki)^\dagger\,\widetilde H(\ki)\,
    \LL_g(\ki)\right],
  \label{eq:os}
\end{equation}
with the target representation $\LL_g(\ki)=\Dt(g^{-1},\ki)$.
The average is the identity for an exactly symmetric gauge, and it costs only
  $|G_{\ki}|$ conjugations by $N_W\times N_W$ matrices per IBZ $k$ point.
Every momentum $\mathbf q$ then needs only an ordinary Fourier sum, and
  symmetry-required degeneracies hold exactly.
Spin, position, Berry curvature, and orbital magnetization follow the same
  average with their own tensor representations [End Matter;
  SM Secs.~S11.6--S11.9].

We test protected degeneracies on fully relativistic ZrSiS, whose
  nonsymmorphic $P4/nmm$ symmetry enforces them at X, M, R, and A.
We deliberately use a $7\times7\times5$ localization mesh that excludes all
  four points.
Across \ZrSiSNquartets{} selected density-functional theory (DFT) quartets at these points, MLWFs
  split the
  degeneracies by up to $\ZrSiSMaxWidthMLWFSevenSevenFive$~meV
  ($\ZrSiSMaxWidthMLWFFiveFiveThree$~meV on a $5\times5\times3$ mesh).
The symmetric gauge alone reduces the splitting to at most
  $\ZrSiSMaxWidthSAWFSevenSevenFive$~meV, and the symmetry-exact interpolation
  (SAWFs followed by OS) to less than
  $\ZrSiSMaxWidthSAWFOSBound$~meV [Fig.~\ref{fig:interpolation}(a)].
The root-mean-square band errors stay comparable
  ($\ZrSiSRmsMLWFSevenSevenFive$ and $\ZrSiSRmsSAWFSevenSevenFive$~meV).
Thus the mesh density sets the accuracy of the interpolation, while the gauge
  alone sets its symmetry [SM Sec.~S13.3].
Berry curvature is a more sensitive test, since it involves derivatives of
  the Wannier-gauge states.
For ferromagnetic bcc Fe with spin--orbit coupling, we test its covariance at
  \FeNkBerry{} generic momenta under \FeNsymops{} magnetic operations.
The global relative residual is $\FeResidualMLWFSameInputShort$ for MLWFs, $\FeResidualSAWFShort$ for SAWFs, and
  $\FeResidualSAWFOSShort$ for the symmetry-exact interpolation
  [Fig.~\ref{fig:interpolation}(b)--(d)].
Exact covariance also reduces a dense-mesh Brillouin-zone sum to the IBZ, from which
  symmetry restores the full mesh.
For a $\FeReconstructMesh^3$ mesh of bcc Fe, this reduces the evaluated
  momenta by a factor of \FeReconstructReduction{} and the measured time by
  \FeReconstructSpeedupSAWFOS{} [SM
  Secs.~S11.5 and~S13.3.3].

In summary, we elucidated the matrix manifold structure of Wannier gauges that
  satisfy symmetry constraints on both the Bloch states and the target orbitals.
We further introduced a quartic spread that can detect obstructions invisible to symmetry eigenvalues.
These theoretical advances lead to several practical benefits:
(1) the Wannier functions satisfy the symmetry exactly, keeping
  degeneracies and Berry-curvature symmetry;
(2) the irrep count checks the feasibility of a target before any localization,
  even for entangled bands with a frozen subspace;
(3) Wannierization and Wannier interpolation can be performed on the IBZ only,
  substantially reducing the computational cost.
Such symmetry-exact Wannier functions are
  essential for future studies of topological materials and Wannier-function ecosystem.

\begin{acknowledgments}
  \textit{Acknowledgments}---We acknowledge financial support from the NCCR
  MARVEL (a National Centre of
  Competence in Research, funded by the Swiss National Science Foundation, grant
  No.~205602).
  J.~Q.
  acknowledges support from the HORIZON-RIA 2D-PRINTABLE (proposal number:
  101135196), and this work has received funding from the Swiss State
  Secretariat for Education, Research and Innovation (SERI).
  This work was supported in part by a grant of access to OpenAI models through
    the ChatGPT for Academic Researchers program.

  \textit{Use of AI tools}---Large language models were used as research assistants under
  the direction of the authors: Claude Code (Opus 5.5 and
  Fable 5.1) and OpenAI Codex (GPT-6).
  For the derivations in the Supplemental Material, the authors specified the
    mathematical framework, the starting point and target of each derivation, and
    the corrections when a step went wrong; the models worked out the intermediate
    steps, which the authors then verified step by step.
  The models also helped implement the functionalities in \textsc{Wannier.jl} following the
    manuscript and Supplemental Material, ran the calculations specified by the
    authors, and polished drafts of the tables, figures, and text.
  All calculations were checked and all data, tables, and figures were verified
    against the underlying results by the authors, who take full responsibility for
    the content of this work.
\end{acknowledgments}

\textit{Data availability}---The data that support the findings of
this study are available on Materials Cloud Archive at \url{https://doi.org/10.24435/materialscloud:rb-xw}.

\bibliography{references}

\clearpage
\section*{End Matter}

\begin{table*}[t]
  \caption{Atomic limits and obstructions of the band representations.
  Every target spans an isolated set of $N_W$ bands.
  Feasibility refers to Eq.~\eqref{eq:feasibility} at all $\ki$ of every mesh
  in the series.
  Each series includes a mesh that contains all maximal $k$ points ($6^3$ for
  CsAu$_3$S$_2$, $8^3$ for Bi$_2$Se$_3$ and Si, $N=36$ for the Kane--Mele
  (KM) model, and $8^3$ for the lattice Dirac model).
  Failing $k$ points of two targets are separated by a semicolon.
  $\Omega$ is the spread on the largest mesh ($10^3$ for Si, $16^3$ for
  Dirac, $36\times36$ for KM, $8^3$ otherwise).
  It is in lattice units for KM and Dirac, and given as a range when it does
  not saturate.
  $\Delta Q_4$ is the constrained minus the unconstrained $Q_4$.
  $s_{1/2}$ and $p_{1/2}$ are the even and odd Kramers doublets of the
  Dirac-model site [SM Eq.~(S120)].}
  \label{tab:tqc}
  \small
  \setlength{\tabcolsep}{4pt}
  \begin{ruledtabular}
    \begin{tabular}{llclcl}
      System                      & Target and constraint group                  & $N_W$ & Feasible               & $\Omega$ (\AA$^2$)          & Outcome                            \\
      \hline
      Si                          & $16c$, $A_{1g}$                              & \SiTqcNwannNbands{} & \SiFeasibleSixteenC{}                    & \SiOmegaSixteenCMeshTen{}               & atomic limit (bond-centered)       \\
      Si                          & $8a$, $E$                                    & 4 & \SiFeasibleEightA{}          & ---                & incompatible target                \\
      Si                          & $16d$, $A_{1g}$                              & 4 & \SiFeasibleSixteenD{}                 & ---                & incompatible target                \\
      Si, odd meshes              & $16d$, $A_{1g}$                              & 4 & \SiFeasibleSixteenDOdd{}      & ---                & false pass; localization fails     \\
      \hline
      KM, $\lambda_v{>}\lambda_c$ & pair on sublattice B, $C_{3v}\times\Theta$              & 2 & \KMFeasibleTrivialCthreev{}                    & \KMOmegaTrivialCthreev{}               & atomic limit                       \\
      KM, $\lambda_v{>}\lambda_c$ & pair on sublattice B, $\Theta$ only                     & 2 & \KMFeasibleTrivialTheta{}                    & \KMOmegaTrivialTheta{}               & atomic limit                       \\
      KM, $\lambda_v{<}\lambda_c$ & pair on sublattice A or B, $C_{3v}\times\Theta$         & 2 & \KMFeasibleZtwoCthreev{}                 & ---                & $\mathbb Z_2$; target excluded at K \\
      KM, $\lambda_v{<}\lambda_c$ & pair on sublattice A or B, $\Theta$ only                & 2 & \KMFeasibleZtwoTheta{}                    & \KMOmegaZtwoThetaNsix--\KMOmegaZtwoThetaNthirtysix{}         & $\mathbb Z_2$; $\Omega$ grows      \\
      KM, $\lambda_v{<}\lambda_c$ & unconstrained (parallel transport)           & 2 & ---                    & \KMOmegaMLWFNthirtysix{}               & $\mathbb Z_2$; $\Theta$-broken MLWF             \\
      KM, $\lambda_v{=}0$         & pair at hexagon center, $C_{6v}\times\Theta$ & 2 & \KMFeasibleCenter{}          & ---                & $\mathbb Z_2$; target excluded at $\Gamma$        \\
      \hline
      Dirac, $m_0{=}{-4}$         & $s_{1/2}$ pair, $O_h\times\Theta$            & 2 & \QHZFeasibleTrivialOh{}      & \QHZOmegaTrivialOh{}         & atomic limit                       \\
      Dirac, $m_0{=}{-2}$         & $s_{1/2}$ pair, $O_h\times\Theta$            & 2 & \QHZFeasibleZtwoOh{}         & ---                & $\mathbb Z_2$; target excluded at $\Gamma$ \\
      Dirac, $m_0{=}{-2}$         & $s_{1/2}$ or $p_{1/2}$ pair, $C_i\times\Theta$ & 2 & \QHZFeasibleZtwoCi{}       & ---                & $\mathbb Z_2$; both targets excluded \\
      Dirac, $m_0{=}{-2}$         & $s_{1/2}$ pair, $\Theta$ only                & 2 & \QHZFeasibleZtwoTheta{}      & \QHZOmegaZtwoThetaNsixteen{} & $\mathbb Z_2$; $\Omega$ converges, $\Delta Q_4$ grows \\
      Dirac, $m_0{=}{-2}$         & unconstrained (parallel transport)           & 2 & ---                    & \QHZOmegaMLWFNsixteen{}      & $\mathbb Z_2$; $\Theta$-broken MLWF             \\
      \hline
      Bi$_2$Se$_3$                & Se $p$, $D_{3d}\times\Theta$                 & \BiSeNwannNbands{} & \BiSeFeasible{}          & ---                & $\mathbb Z_2$; target excluded at $\Gamma$        \\
      Bi$_2$Se$_3$                & Se $p$, $\Theta$ only                        & 18 & yes                    & \BiSeOmegaThetaFromQuarticNeight{}      & $\mathbb Z_2$; $\Omega$ converges, $\Delta Q_4$ grows      \\
      Bi$_2$Se$_3$                & unconstrained (parallel transport)           & 18 & ---                    & \BiSeOmegaMLWFMeshEight{}               & $\mathbb Z_2$; $\Theta$-broken MLWF             \\
      \hline
      CsAu$_3$S$_2$               & quartet: S or Cs pairs                       & \CsAuSQuartetNwannNbands{} & \CsAuSQuartetFeasible{} & ---                & fragile                            \\
      CsAu$_3$S$_2$               & composite: Au $d$ + S $p$         & \CsAuSDPNwannNbands{} & \CsAuSDPFeasible{}                    & \CsAuSDPOmegaMeshEight{}               & atomic limit                       \\
      CsAu$_3$S$_2$               & complement: Au even, S $p$, $1b$ $s$         & 38 & \CsAuSCompFeasible{}                    & \CsAuSCompOmegaMeshEight{}               & atomic limit                       \\
    \end{tabular}
  \end{ruledtabular}
\end{table*}

\emph{Symmetric gauges}---
The band space, the frozen subspace, and the target must each be closed under the 
  symmetry group, so each operation maps a state to another state in the same space.
A target induced from a site-symmetry irrep satisfies this by construction,
  whereas hand-chosen orbitals need full $s$, $p$, or $d$ shells on all equivalent atoms.
The home-cell target orbitals $\phi_n$ are centered at
  $\boldsymbol\tau_n$.
The BR fixes how each operation $g$ rotates these orbitals and moves them
  between unit cells,
\begin{equation}
  \hat g \phi_n(\br)=\sum_m
    \phi_m\!\left(\br-\bR_m(g)\right)D_{mn}(g).
  \label{eq:orbital_representation}
\end{equation}
Here $D(g)$ is the unitary orbital action, and
  $S\boldsymbol\tau_n+\bv=\boldsymbol\tau_m+\bR_m(g)$ for the spatial
  part $\{S|\bv\}$ of $g$.
Symmetric WFs obey the same relation with $\phi_n\to w_n$, which is what
  realizing the target means.
For $g\in G_{\ki}$, the Bloch sums
  $\phi_{n\ki}(\br)=\sum_{\bR}e^{i\ki\cdot\bR}\phi_n(\br-\bR)$ then
  transform as $\hat g\phi_{n\ki}=\sum_m\phi_{m\ki}\Dt_{mn}(g,\ki)$ with
\begin{equation}
  \Dt_{mn}(g,\ki)=e^{-i\ki\cdot\bR_m(g)}D_{mn}(g).
  \label{eq:Dtilde}
\end{equation}
This $\Dt$ is the target action in
  Eq.~\eqref{eq:problem}, where it represents $\hat g$ in the
  Wannier gauge (hence the tilde).
Every mesh point is the image $\bk=\ghz(\bk)\,\ki$ of an IBZ point under a
  tabulated operation $\ghz(\bk)$,
  and $\kflag{f}$ is the conjugation $\kflag{g}$ of Eq.~\eqref{eq:problem} for
  this operation.
One orbital rotation then gives the full-mesh gauge,
  $U(\bk)=\kflag{f}[U(\ki)\LL(\bk)]$ with
\begin{equation}
  \LL(\bk)\equiv\Dt(\ghz^{-1}(\bk),\ki)
  \label{eq:Lmap}
\end{equation}
[SM Secs.~S3.1, S2.2,
  S5.1, and~S5.5].

\emph{Feasibility multiplicities}---
The multiplicities in Eq.~\eqref{eq:feasibility} need no character tables
  or irrep labels.
They are the numbers of rows and columns of $C_\lambda$ in
  Eq.~\eqref{eq:schur}, and the same decomposition of the frozen subspace
  gives $m^f_\lambda$.
They agree with tabulated characters~\cite{BradleyCracknell} where these
  exist [SM Sec.~S5.2].

\emph{Antiunitary symmetries}---
An antiunitary operation such as time reversal maps each irrep $\lambda$ of
  the unitary little group onto the complex conjugate of an irrep $\lambda'$.
If $\lambda'$ differs from $\lambda$, the two irreps occur in pairs and
  $C_\lambda$ fixes $C_{\lambda'}$.
If $\lambda'=\lambda$, the antiunitary map squares to $+1$ or $-1$ on the
  copies of $\lambda$.
Then $C_\lambda$ is real in a suitable basis or built from $2\times2$
  quaternion blocks, as for Kramers pairs.
These are Wigner's three corepresentation types~\cite{BradleyCracknell}, each halving the real parameter count of $C_\lambda$ [SM Eq.~(S65) and
  Secs.~S7.1 and~S7.2].

\emph{Evaluation on the IBZ}---
The \textit{ab initio} overlaps $M^{(\bk,\bb)}_{mn}=\langle
    u_{m\bk}|u_{n,\bk+\bb}\rangle$ live on mesh links $(\bk,\bb)$, with
  $\bb$ a vector of the finite-difference stencil~\cite{Marzari1997}.
The spread depends only on the diagonal elements of
  $\Mt^{(\bk,\bb)}=U(\bk)^\dagger M^{(\bk,\bb)}U(\bk+\bb)$.
For each full-mesh link $(\kf,\bb_f)$, a precomputed symmetry table supplies
  its IBZ link $(\ki,\bb_i)$ and the representative $\kb$ of $\ki+\bb_i$.
Let the tabulated operation have spatial part $\{S_0|\bv_0\}$ and antiunitarity
  $\theta_f\in\{0,1\}$.
In the unitary case $\theta_f=0$ shown here, $\bb_i=S_0^{-1}\bb_f$, and
  antiunitary operations add conjugations and one sign
  [SM Sec.~S4.3].
Composing the tabulated operations of $\kf$, $\kf+\bb_f$, and $\ki+\bb_i$
  leaves a little-group element $\hh\in G_{\kb}$ and a lattice translation
  $\bR$.
The phase $\varphi=\bb_f\cdot\bv_0+\kb\cdot\bR$ collects the fractional
  translation $\bv_0$ and this lattice translation.
We thus recover each full-mesh overlap by applying this phase and rotating the IBZ overlap on both sides.
Combining Bloch-state reconstruction with Eq.~\eqref{eq:problem} gives
\begin{equation}
  \Mt^{(\kf,\bb_f)}=e^{-i\varphi(\kf,\bb_f)}
    \LL(\kf)^\dagger\,\Mt^{(\ki,\bb_i)}\,\RR(\kf,\bb_f),
  \label{eq:overlap_reconstruction}
\end{equation}
with the right map
\begin{equation}
  \RR(\kf,\bb_f)=\LL(\ki{+}\bb_i)^\dagger\,\Dt(\hh,\kb)\,\LL(\kf{+}\bb_f).
  \label{eq:LR}
\end{equation}
Hence the only band-sized product,
  $U(\ki)^\dagger M^{(\ki,\bb_i)}U(\kb)$, is formed on the IBZ [SM Sec.~S6 and
  Eq.~(S71)].
As a stringent test we use Ge$_4$Ru$_4$, which combines a frozen subspace
  with all three corepresentation types
  [SM Sec.~S13.1.1 and
  Tables~SVIII and~SX].

\emph{Atomic limits and obstructions}---
Table~\ref{tab:tqc} gives each target, its constraint group, feasibility,
  spread $\Omega$, and outcome.
In silicon the $16c$ spread rises from $\SiOmegaSixteenCMeshFour$ to
  $\SiOmegaSixteenCMeshTen$~\AA$^2$ between $4^3$ and $10^3$ meshes with
  shrinking increments.
Targets induced from $8a$ fail at $\Gamma$ because their representation lacks
  the $\Gamma_5^+$ triplet.
The $A_{1g}$-induced representations of $16d$ and $16c$ coincide at $\Gamma$,
  X, and W, and they differ only at L ($L_3^+$ versus $L_3^-$).
The $5^3$, $7^3$, and $9^3$ meshes sample $\Gamma$ but neither X nor L.
On these meshes the constrained localization of $16d$ \SiSixteenDStops{} on a
  vanishing diagonal overlap near L, whereas that of $16c$ converges
  [SM Sec.~S13.2].
Such a stalled optimization is inconclusive:
  diagonal overlaps can vanish because of an obstruction, a poor initial gauge, or a coarse mesh.

For the analytic Kane--Mele model under $\Theta$ alone, the only irrep content is the Kramers degeneracy at the
  four time-reversal-invariant momenta.
The unconstrained MLWFs start from a parallel-transport
  gauge~\cite{Gontier2019,Qiao2023b}.
For comparison, SAWFs and trivial-phase MLWFs both have unit Kramers overlap.
For the Dirac model the Kramers-paired spread converges in both phases
  [SM Sec.~S13.2.2 and
  Fig.~S10(b)].

In Bi$_2$Se$_3$ the Se-$p$ target has multiplicities
  $(m^f,m^w,m^b)=\BiSeMultOne$ at $\Gamma$, against $\BiSeMultTwo$ for its
  parity partner.
Under $\Theta$ alone an unconstrained minimization returns to the
  constrained minimizer of $Q_4$ after a random symmetry-breaking kick, as
  expected for a local minimum [SM Fig.~S12].

In CsAu$_3$S$_2$ the quartet irreps are a difference of EBRs.
We rule out a Kramers $p_z$ pair on each of the two S sites, or
  Kramers $s$ and $p_z$ pairs on the Cs site.
The 38-band complement comprises four
  Kramers pairs of even site character per Au, the S $p$ shell, and an $s$
  pair at the empty inversion center $1b$.
The constrained spread of the full set lies within
  $\CsAuSDPConstraintCost$~\AA$^2$ of its MLWF value, and that of the
  complement lies within one percent on every mesh [SM Sec.~S13.2].

\emph{Symmetric operators}---
Consider a symmetry-closed family of lattice-periodic tensor operators
  $\{\hat O_\mu\}$ with Cartesian components $\mu$.
Their band matrices are
  $[O_\mu(\bk)]_{mn}=\langle\psi_{m\bk}|\hat O_\mu|\psi_{n\bk}\rangle$, and
  their Wannier-gauge matrices are
  $\widetilde O_\mu(\ki)=U(\ki)^\dagger O_\mu(\ki)U(\ki)$.
Under spatial symmetries $\hat g=\{S|\bv\}$ and time reversal they transform
  as $\hat g^{-1}\hat O_\mu\hat g=\sum_\nu D^{(O)}_{\mu\nu}(S)\hat O_\nu$ and
  $\Theta^{-1}\hat O_\mu\Theta=\eta_O\hat O_\mu$.
The tensor type fixes the real orthogonal representation $D^{(O)}$ and the
  parity $\eta_O=\pm1$.
For example, $D^{(O)}=S$ for a polar vector and $\det(S)\,S$ for an axial
  vector such as spin, which has $\eta_S=-1$
  [SM Secs.~S11.7
  and~S11.3].
Let $[O^W_\mu(\bR)]_{mn}=\langle w_{m\mathbf 0}|\hat O_\mu|w_{n\bR}\rangle$
  be the real-space matrix, where $w_{n\bR}$ is WF $n$ in cell $\bR$.
Bloch-state reconstruction and Eq.~\eqref{eq:Lmap} then give
\begin{equation}
  \begin{split}
    &O^W_\mu(\bR)=\frac{1}{N_k}\sum_{\ki}
      \sum_{\kf\in\star(\ki)}e^{-i\kf\cdot\bR}\,\eta_O^{\theta_f}\\
    &\quad\times\sum_\nu D^{(O)}_{\mu\nu}(S_0)\,\kflag{f}\bigl[\LL(\kf)^\dagger
      \widetilde O_\nu(\ki)\LL(\kf)\bigr],
  \end{split}
  \label{eq:operatorinterpolation}
\end{equation}
where $N_k$ is the number of mesh points and $\star(\ki)$ is the star of
  $\ki$.
The operator symmetrization replaces $\widetilde O$ by
\begin{equation}
  \begin{split}
    &[\mathcal P_G\widetilde O]_\mu(\ki)=\frac{1}{|G_{\ki}|}\sum_{g\in G_{\ki}}
      \eta_O^{\theta_g}\\
    &\quad\times\sum_\nu D^{(O)}_{\mu\nu}(S_g)\,\kflag{g}\bigl[\LL_g(\ki)^\dagger
      \widetilde O_\nu(\ki)\LL_g(\ki)\bigr],
  \end{split}
  \label{eq:kspace_symmetrization}
\end{equation}
where $S_g$ and $\theta_g$ are the rotation and antiunitarity of $g$.
The Hamiltonian is a time-even scalar with $D^{(H)}=1$ and
  $\eta_H=+1$, for which Eq.~\eqref{eq:kspace_symmetrization} reduces to
  Eq.~\eqref{eq:os}.
The position operator transforms affinely, $g^{-1}\hat\br g=S_g\hat\br+\bv_g$.
Measuring positions from the target centers restores the polar-vector law before averaging [SM Sec.~S11.6].

\emph{Realizations and covariance}---
On a finite mesh, a hopping $(m,n,\bR)$ and its supercell replicas are indistinguishable.
A realization selects replicas for the Fourier sum, usually the shortest,
  with equal weights for ties.
Symmetry preserves distances between covariant Wannier centers but
  not $|\bR|$. Thus only the minimum-distance scheme~\cite{Pizzi2020}, which uses these distances, is covariant. We use it throughout.
In this case, Eq.~\eqref{eq:kspace_symmetrization} is equivalent
  to a group average of the hoppings in $\bR$ space [SM Eqs.~(S176)
  and~(S172)].

\emph{Interpolation labels}---
``SAWF'' uses the optimized gauge directly.
Symmetry-exact interpolation first applies Eq.~\eqref{eq:kspace_symmetrization} to
  the IBZ Hamiltonian and, for Berry curvature, to the Berry connection.
``Direct'' and ``reconstructed'' MLWFs use full and IBZ-reconstructed DFT data, respectively.

\end{document}


\maketitle

\noindent
This Supplemental Material develops the symmetry-constrained gauge-manifold
formulation of the main text in full detail: the conventions and elementary
symmetry lemmas (\cref{sec:conventions}), the band and Wannier
representation matrices (\cref{sec:dmat}), the constrained variational
problem (\cref{sec:variational}), the symmetry-reconstruction identities
for eigenvalues, overlaps, and projection matrices
(\cref{sec:reconstruction}), the theory of
intertwining gauges---consistency, feasibility, the symmetry projector, and
band-space masking (\cref{sec:intertwining}), the Wannier-space
overlap-reconstruction identity and its use in irreducible-Brillouin-zone (IBZ)
evaluation of the spread and its gradient
(\cref{sec:overlap_reconstruction}), the Schur and
corepresentation parametrization of the constraint manifold
(\cref{sec:schur}), the Hermiticity pairing and dressed-dagger
identities, used both as reference-free consistency checks and to halve the
number of overlap evaluations (\cref{sec:reconstruction,sec:hermiticity}), the quartic spread
(\cref{sec:quartic}), the band-representation labels and the construction
of targets from them (\cref{sec:bandrep}), the
operator-reconstruction proofs behind the Wannier-interpolation section of
the main text---Cartesian-tensor reconstruction, $\bR$-space symmetrization for off-mesh
Fourier interpolation (in momentum space, the operator symmetrization of the
main text), position, spin, and neighbor-pair matrices
(\cref{sec:interp}), the assembled
algorithms, initialization strategy, and verification checklist with
measured accuracies (\cref{sec:algorithms}), and the numerical tests of the IBZ factorization and Schur parametrization,
of constructive band representations, and of off-mesh interpolation and
operator covariance (\cref{sec:benchmarks}).  A final
appendix summarizes the complex matrix calculus used in the gradient
derivations (\cref{sec:complex_calculus}).

\clearpage
\tableofcontents
\clearpage
\AddToHook{cmd/section/before}{\clearpage}

\section{Conventions, setting, and elementary lemmas}
\label{sec:conventions}

\subsection{Bloch states, normalization, and the periodic gauge}

Bloch eigenstates of the crystal Hamiltonian $\hat H$ are
$\psi_{n\bk}(\br)=e^{i\bk\cdot\br}u_{n\bk}(\br)$ with lattice-periodic
$u_{n\bk}$ and $\hat H\psi_{n\bk}=\varepsilon_{n\bk}\psi_{n\bk}$. We
use the continuum normalization
\begin{equation}
  \bracket{\psi_{m\bk}}{\psi_{n\bk'}}
  =\frac{(2\pi)^3}{V}\,\delta_{mn}\,\delta^3(\bk-\bk'),
  \label{eq:norm}
\end{equation}
with $V$ the unit-cell volume; on a uniform mesh of $N_k$ points the
equivalent discrete statement is
$\bracket{\psi_{m\bk}}{\psi_{n\bk'}}=N_k\,\delta_{mn}\delta_{\bk\bk'}$.
Because $e^{i(\bk+\bG)\cdot\br}\times(\text{periodic})$ and
$e^{i\bk\cdot\br}\times(\text{periodic})$ span the same function space
for any reciprocal-lattice vector $\bG$, the labels $\bk$ and
$\bk+\bG$ refer to the same eigenproblem. We adopt the
\emph{periodic gauge},
\begin{equation}
  \psi_{n,\bk+\bG}(\br)=\psi_{n\bk}(\br)
  \qquad\Longleftrightarrow\qquad
  u_{n,\bk+\bG}(\br)=e^{-i\bG\cdot\br}\,u_{n\bk}(\br),
  \label{eq:pergauge}
\end{equation}
which holds by construction here because all full-mesh wave functions
will be \emph{defined} from a single IBZ representative,
\cref{eq:defpsifull} below.

\subsection{Space-group operations}

Let $G$ be the space group. Every element is written in the standard
Seitz form
\begin{equation}
  \gh=\{S\,|\,\bv\},\qquad \gh\,\br=S\br+\bv,
  \label{eq:seitz}
\end{equation}
with $S$ real orthogonal in Cartesian coordinates ($S^{T}=S^{-1}$) and
$\bv$ a (possibly fractional) translation. Composition and inverse
follow from \cref{eq:seitz},
\begin{equation}
  \{S_1|\bv_1\}\{S_2|\bv_2\}=\{S_1S_2\,|\,\bv_1+S_1\bv_2\},\qquad
  \{S|\bv\}^{-1}=\{S^{-1}\,|\,-S^{-1}\bv\}.
  \label{eq:comp}
\end{equation}
Pure lattice translations are $t_\bR=\{E|\bR\}$. The induced action on
scalar functions is
\begin{equation}
  \gh\,\psi(\br)=\psi(\gh^{-1}\br)=\psi\bigl(S^{-1}(\br-\bv)\bigr),
  \label{eq:gpsi}
\end{equation}
and $\gh$ is unitary on $L^2$ (substitute
$\br'=S^{-1}(\br-\bv)$, unit Jacobian):
$\bracket{\gh\phi}{\gh\chi}=\bracket{\phi}{\chi}$.

\paragraph{Spinors.}
With spin--orbit coupling, $\psi_{n\bk}$ is a two-component spinor and
each spatial operation carries an SU(2) factor $u(S)$:
$[\gh\psi]_\sigma(\br)=\sum_{\sigma'}u(S)_{\sigma\sigma'}
\psi_{\sigma'}(S^{-1}(\br-\bv))$. Every derivation below holds
verbatim, because only (i)~unitarity of $\gh$, (ii)~the conjugation
lemmas acting on the orbital factor ($u(S)$ commutes with
$e^{-i\bb\cdot\hat\br}$), and (iii)~transformation closure of the trial
orbitals are used. The one practical caveat is the double-group sign
ambiguity $u(S)\to-u(S)$: the same sign choice must be used in the
operator applied to the wave functions (hence inside the numerically
computed little-group representation matrices $d$) and in the tabulated orbital
matrices, otherwise the two projective phase systems fail to cancel in
the symmetry projector of \cref{sec:intertwining}.

\paragraph{Antiunitary operations and conjugation flags.}
Magnetic (gray) groups contain antiunitary elements
$\ah=\gh\,\hat\theta$ with $\hat\theta$ the time-reversal operator
($\hat\theta i\hat\theta^{-1}=-i$; spinless $\hat\theta=K$, spinful
$\hat\theta=-i\sigma_yK$). As in the main text, $\Theta$ denotes time
reversal as an abstract group element (in $\Dt(\Theta)$, $\Theta^2=-1$),
and a gray group is written $G\times\Theta$, short for
$G\times\{1,\Theta\}$; $\hat\theta$ is its action on states. Two facts drive all antiunitary
modifications: (1)~$\hat\theta\psi_\bk$ is a Bloch function at $-\bk$,
so $\ah=\{S|\bv\}\hat\theta$ maps $\bk\to-S\bk$; (2)~antiunitary
conjugation flips c-number exponents,
$\bracket{\ah\phi}{\ah\chi}=\bracket{\chi}{\phi}$. To state all
identities uniformly we attach to every symmetry element $g$ a
\emph{conjugation flag} and write
\begin{equation}
  \kflag{g}[X]\equiv
  \begin{cases}
    \overline{X}, & g \text{ antiunitary},\\
    X, & g \text{ unitary},
  \end{cases}
  \label{eq:kflag}
\end{equation}
for any matrix or scalar $X$. Here $\overline X$ denotes entrywise complex
conjugation, whereas $X^\dagger\equiv(\overline X)^T$ is the Hermitian
adjoint; the two operations are not interchangeable for a matrix (for a
scalar, $z^\dagger=\overline z$). Unitary-group formulas are recovered by
dropping every $\kflag{g}$.

\subsection{Stars, little groups, and the lookup table}

The full uniform mesh $\{\kf\}$ is closed under $G$ (and, in the
magnetic case, under $\bk\to-S\bk$); the IBZ mesh is the subset
$\{\ki\}$ of symmetry-inequivalent points, one per star
$\star(\ki)$, with $\sum_i|\star(\ki)|=N_k$ and $N_I$ IBZ points in
total. For every mesh point $\bk$ one \emph{chooses once and for all}
a single operation
\begin{equation}
  \begin{gathered}
    \ghz(\bk)=\{S_0|\bv_0\}\hat\theta^{\,\theta_{\bk}}\in G,
    \qquad
    \theta_{\bk}=\begin{cases}
      0,&\ghz(\bk)\ \text{unitary},\\
      1,&\ghz(\bk)\ \text{antiunitary},
    \end{cases}\\
    (-1)^{\theta_{\bk}}S_0\,\ki=\bk\ (\mathrm{mod}\ \bG),
    \qquad \ki\in\mathrm{IBZ}.
  \end{gathered}
  \label{eq:g0def}
\end{equation}
Here $\theta_{\bk}$ is the \emph{antiunitarity indicator}; it records
whether the selected operation contains time reversal. We refer to
$\ghz(\cdot)$ as the \emph{lookup table}: single valued, one entry per
mesh point, used identically wherever that point appears. The
\emph{little group} of $\bk$ is
\begin{equation}
  G_\bk=\{\hh=\{S_h|\bv_h\}\in G:\ S_h\bk=\bk\ (\mathrm{mod}\ \bG)\},
  \label{eq:littlegroup}
\end{equation}
of order $N_h(\bk)$ counted over coset representatives modulo pure
lattice translations; in the magnetic case $G_\bk$ contains the
antiunitary elements with $-S\bk=\bk$ (mod $\bG$) as well, and its
unitary part is an index-two subgroup whenever any antiunitary element
is present. Any operation mapping $\ki\to\kf$ decomposes as
$\gh=\ghz(\kf)\,\hh$ with $\hh\in G_{\ki}$ (left cosets); $\ghz(\kf)$
itself is \emph{not} a little-group element.

\paragraph{Vocabulary of the mesh.}
A \emph{mesh link} $(\bk,\bb)$ is a $k$ point of the mesh together with one
$\bb$-vector of the finite-difference stencil, i.e.\ the directed step
from $\bk$ to its \emph{neighbor} $\bk+\bb$; it is the object an overlap
$M^{(\bk,\bb)}$ indexes.  An
\emph{IBZ link} $(\ki,\bb_i)$ is a mesh link at an irreducible $k$ point, the
representative of its star.  A link $(\bk,\bb)$ and its reverse
$(\bk+\bb,-\bb)$, whose overlaps are adjoints of each other, form a
\emph{Hermiticity pair}.  These three terms are used throughout; a
\emph{bond} is a real-space bond between atoms.

\subsection{Elementary lemmas}
\label{sec:lemmas}

All later derivations reduce to the following five lemmas.

\begin{lemma}[Rotation of a Bloch function]
\label{lem:bloch}
For $\gh=\{S|\bv\}$,
\begin{equation}
  \gh\,\psi_{\bk}(\br)
  = e^{i(S\bk)\cdot\br}\;e^{-i(S\bk)\cdot\bv}\;
    u_{\bk}\bigl(S^{-1}(\br-\bv)\bigr),
  \label{eq:blochrot}
\end{equation}
a Bloch function at $S\bk$ carrying the constant phase
$e^{-i(S\bk)\cdot\bv}$ relative to the naive rotation of the periodic
part.
\end{lemma}
\begin{proof}
Insert the Bloch form into \cref{eq:gpsi}:
$\gh\psi_\bk(\br)=e^{i\bk\cdot S^{-1}(\br-\bv)}
u_\bk(S^{-1}(\br-\bv))=e^{i(S\bk)\cdot(\br-\bv)}
u_\bk(S^{-1}(\br-\bv))$, using $\bk\cdot S^{-1}\mathbf{x}
=(S\bk)\cdot\mathbf{x}$. The function $u_\bk(S^{-1}(\br-\bv))$ is
lattice periodic because $S^{-1}\bR$ is a lattice vector.
\end{proof}

\begin{lemma}[Conjugation of the position operator]
\label{lem:pos}
$\gh^{-1}\,\hat\br\,\gh=S\hat\br+\bv$.
\end{lemma}
\begin{proof}
$(\gh^{-1}\hat\br\,\gh f)(\br)=(\hat\br\,\gh f)(S\br+\bv)
=(S\br+\bv)\,f(\br)$.
\end{proof}

\begin{lemma}[Conjugation of $e^{-i\bb\cdot\hat\br}$]
\label{lem:phase}
For $\gh=\{S|\bv\}$ and any vector $\bb_f$, with
$\bb_i\equiv S^{-1}\bb_f$,
\begin{equation}
  \gh^{-1}\,e^{-i\bb_f\cdot\hat\br}
  = e^{-i\bb_f\cdot\bv}\;e^{-i\bb_i\cdot\hat\br}\;\gh^{-1}.
  \label{eq:conjb}
\end{equation}
For an antiunitary $\ah=\gh\hat\theta$ the same computation gives
$\ah^{-1}e^{-i\bb_f\cdot\hat\br}
=e^{+i\bb_f\cdot\bv}\,e^{-i\bb_i\cdot\hat\br}\,\ah^{-1}$ with
$\bb_i\equiv-S^{-1}\bb_f$.
\end{lemma}
\begin{proof}
Conjugation by a unitary passes through operator functions, so by
\cref{lem:pos}
$\gh^{-1}e^{-i\bb_f\cdot\hat\br}\gh
=e^{-i\bb_f\cdot(S\hat\br+\bv)}
=e^{-i\bb_f\cdot\bv}e^{-i(S^{-1}\bb_f)\cdot\hat\br}$. The antiunitary
case adds one sign flip of every c-number exponent from
$\hat\theta\,i\,\hat\theta^{-1}=-i$.
\end{proof}

\begin{lemma}[Lattice translations]
\label{lem:latt}
$t_\bR\,\psi_\bk=e^{-i\bk\cdot\bR}\psi_\bk$, and for any
$\gh=\{S|\bv\}$, $\gh\,t_\bR\,\gh^{-1}=t_{S\bR}$.
\end{lemma}
\begin{proof}
First part: $\psi_\bk(\br-\bR)=e^{i\bk\cdot(\br-\bR)}u(\br-\bR)
=e^{-i\bk\cdot\bR}\psi_\bk(\br)$. Second part, from \cref{eq:comp},
\begin{equation*}
\{S|\bv\}\{E|\bR\}\{S|\bv\}^{-1}=\{E|S\bR\}. \qedhere
\end{equation*}
\end{proof}

\begin{lemma}[Reciprocal-lattice shifts]
\label{lem:Gshift}
If the chosen table entry gives $S_0\ki=\kf+\bG$ with $\kf$ on the
mesh, the full wave function needs no correction factor: one takes
$\ghz(\kf)\ket{\psi_{n\ki}}$ as a function and merely relabels its
Bloch vector from $\kf+\bG$ to $\kf$, so that
\begin{equation}
  u_{n\kf}(\br)
  = e^{i\bG\cdot\br}\;e^{-i(\kf+\bG)\cdot\bv_0}\;
    u_{n\ki}\bigl(S_0^{-1}(\br-\bv_0)\bigr).
  \label{eq:uwrap}
\end{equation}
\end{lemma}
\begin{proof}
$e^{-i\bG\cdot\br}u$ is periodic since $\bG\cdot\bR\in2\pi\mathbb Z$,
so the same $\psi$ admits both factorizations
in \cref{eq:pergauge}; eigenvalues attach to $\psi$, not to a labeling.
By \cref{lem:bloch}, $\ghz(\kf)\psi_{n\ki}$ is an eigenfunction
with Bloch vector $S_0\ki=\kf+\bG$; relabel.
\end{proof}

\begin{remark}[Plane-wave relabeling]
\label{rem:Gwrap}
In a plane-wave basis
$\psi_{n\ki}=\sum_{\bG'}c_{n\ki}(\bG')e^{i(\ki+\bG')\cdot\br}$, the
composition of the rotation and the wrap is a pure coefficient
relabeling,
\begin{equation}
  c_{n\kf}(\bG'')
  = e^{-i(\kf+\bG'')\cdot\bv_0}\;c_{n\ki}(\bG'),
  \qquad \bG''=S_0\bG'+\bG,
  \label{eq:ctransport}
\end{equation}
an exact index permutation with exact phases (the cutoff sphere
$|\bk+\bG|^2\le E_c$ maps onto itself under $S$). Because all working
formulas below are written with full wave functions and the operator
$e^{-i\bb\cdot\hat\br}$ carrying the true momentum difference, all
$\bG$-wrap factors are automatic.
\end{remark}

\begin{definition}[Full-mesh wave-function gauge]
\label{def:psifull}
For every mesh point $\bk$ with IBZ representative $\ki$,
\begin{equation}
  \ket{\psi_{n\bk}}\equiv\ghz(\bk)\ket{\psi_{n\ki}}
  \label{eq:defpsifull}
\end{equation}
(Bloch label wrapped per \cref{lem:Gshift}; the function itself
untouched). This is a legitimate gauge choice---any other differs by
phases and unitaries within degenerate multiplets, which the
Wannierization absorbs into the gauge matrices. All matrices defined
below refer to this fixed gauge; that is why they are mutually
consistent.
\end{definition}

\section{Little-group and Wannier representation matrices}
\label{sec:dmat}

\subsection{Definition and properties of $d(\hh,\bk)$}
\label{sec:ddef}

Throughout, $d(\hh,\bk)$ is the representation of the little group $G_\bk$
on the Bloch states at $\bk$.  The term \emph{band representation} is
reserved for its meaning in topological quantum chemistry~\cite{Bradlyn2017},
the representation of the full space group induced from a site-symmetry
irrep at a Wyckoff position; $\Dt(g,\bk)$ of \cref{sec:Dtilde} is the
little-group restriction of the target band representation.

For $\hh\in G_\bk$ unitary, the state $\hh\ket{\psi_{n\bk}}$ is again
a Bloch state at $\bk$ (\cref{lem:bloch,lem:Gshift})
with the same energy ($[\hat H,\hh]=0$), hence a combination of the
equal-energy eigenstates at $\bk$:
\begin{equation}
  \hh\ket{\psi_{n\bk}}=\sum_m\ket{\psi_{m\bk}}\,d_{mn}(\hh,\bk),
  \qquad
  d_{mn}(\hh,\bk)=\bracket{\psi_{m\bk}}{\hh\,\psi_{n\bk}}
  \label{eq:ddef}
\end{equation}
Here $n$, the column index of $d$, labels the input state before applying
$\hh$, whereas $m$, the row index, labels the basis state in which the
transformed state is expanded.  Thus the $n$th column of $d(\hh,\bk)$ is the
coefficient vector of $\hh\ket{\psi_{n\bk}}$ in the basis
$\{\ket{\psi_{m\bk}}\}$ (with cell normalization).
For antiunitary $\ah\in G_\bk$ the same definition applies with
$\ah\ket{\psi_{n\bk}}$ on the right; the composition rules are then
the magnetic-group ones,
$d(g_1g_2)=d(g_1)\,\kflag{g_1}[d(g_2)]$ up to the projective phases
below \cite{BradleyCracknell}.

\begin{proposition}[Properties of $d$]
\label{prop:dprops}
(i)~\emph{Energy block diagonality:} $d_{mn}(\hh,\bk)=0$ unless
$\varepsilon_{m\bk}=\varepsilon_{n\bk}$.
(ii)~\emph{Unitarity} on any band space closed under $G_\bk$.
(iii)~\emph{Projective composition:} when specific translation vectors
are stored for each element, the operator product of two stored
representatives equals the stored representative of the product only
up to a lattice translation, $\hh_1\hh_2=t_\bR\,\hh_3$ with
$\bR=\bv_1+S_1\bv_2-\bv_3$, and
\begin{equation}
  d(\hh_1,\bk)\,d(\hh_2,\bk)=e^{-i\bk\cdot\bR}\,d(\hh_3,\bk).
  \label{eq:projrep}
\end{equation}
\end{proposition}
\begin{proof}
(i)~From $[\hat H,\hh]=0$,
$\varepsilon_{m\bk}\,d_{mn}
=\mel{\psi_{m\bk}}{\hh\hat H}{\psi_{n\bk}}
=\varepsilon_{n\bk}\,d_{mn}$.
(ii)~$\hh$ is unitary and the band space is closed under $G_\bk$, so
$\delta_{mn}=\bracket{\hh\psi_{m\bk}}{\hh\psi_{n\bk}}
=\sum_l d^*_{lm}d_{ln}$.
(iii)~By \cref{lem:latt},
$t_\bR\hh_3\ket{\psi_{n\bk}}$ produces the c-number
$e^{-i\bk\cdot\bR}$ acting on $\bk$ Bloch states.
For symmorphic groups all $\bv$ may be chosen zero and the phase is
absent; in general---and generically at zone-boundary points---it must
not be dropped.
\end{proof}

At fixed $\bk$, the (co)irreducible multiplets of $G_\bk$ carried by
$d(\cdot,\bk)$ are exactly degenerate. This is a property of the input band
representation.

\subsection{Wannier representation and the combined matrices
$\Dt(\gh,\bk)$}
\label{sec:Dtilde}

The trial-orbital set $\{\phi_n\}$ is chosen closed under the space
group: for every $\gh\in G$,
\begin{equation}
  \gh\,\phi_n(\br)
  =\sum_m\phi_m\bigl(\br-\bR_m(\gh)\bigr)\,D_{mn}(\gh),
  \label{eq:Dorb}
\end{equation}
where $D(\gh)$ is unitary (a permutation of symmetry-equivalent
centers times the rotation matrix of the angular parts, times the
SU(2) spin rotation for spinors) and $\bR_m(\gh)$ follows from the
center bookkeeping: if orbital $n$ sits at $\btau_n$ and
$\gh\btau_n=S\btau_n+\bv=\btau_m+\bR_m$, the rotated orbital is
orbital $m$ translated by the lattice vector $\bR_m$. For the
intertwining constraint we need the action of the little group on the
Bloch sums
$\phi_{n\bk}(\br)\equiv\sum_\bR e^{i\bk\cdot\bR}
\phi_n(\br-\bR)$. For $\hh=\{S_h|\bv_h\}\in G_\bk$, using
\cref{lem:latt,eq:Dorb} and re-indexing
$\bR'=S_h\bR+\bR_m$,
\begin{equation}
  \hh\,\phi_{n\bk}
  =\sum_m\phi_{m\bk}\,\Dt_{mn}(\hh,\bk),
  \qquad
  \boxed{\;\Dt_{mn}(\gh,\bk)\equiv
  e^{-i\bk\cdot\bR_m(\gh)}\,D_{mn}(\gh)\;}
  \label{eq:Dtdef}
\end{equation}

\begin{proof}[Proof of \cref{eq:Dtdef}]
Writing $\phi_{n\bk}=\sum_\bR e^{i\bk\cdot\bR}t_\bR\phi_n$ and using
\cref{lem:latt} together with \cref{eq:Dorb} gives
\begin{align*}
  \hh\phi_{n\bk}
  &=\sum_{m,\bR}e^{i\bk\cdot\bR}
    \bigl(t_{S_h\bR+\bR_m}\phi_m\bigr)D_{mn}(\hh) \\
  &=\sum_m\Bigl(\sum_{\bR'}e^{i\bk\cdot\bR'}t_{\bR'}\phi_m\Bigr)
    e^{-i\bk\cdot\bR_m}D_{mn}(\hh) .
\end{align*}
In the second line $\bR'=S_h\bR+\bR_m$ and
$S_h\bk=\bk+\bG$ were used; reciprocal-lattice phases on lattice vectors
are unity. For antiunitary $\ah$, conjugation changes
$e^{i\bk\cdot\bR}$ to $e^{-i\bk\cdot\bR}$, while
$-S\bk=\bk+\bG$, yielding the same final phase.
\end{proof}

The matrix $\Dt(\cdot,\bk)$ restricted
to $G_\bk$ is a projective unitary representation whose
$e^{-i\bk\cdot\bR}$ phase system \emph{matches} that of
$d(\cdot,\bk)$, because both descend from the same operator products. For
antiunitary
$\ah$, \cref{eq:Dtdef} holds with $D(\ah)$ the corresponding
(unitary) matrix of the antiunitary orbital action and magnetic
composition rules.

$D(\gh)$ is \emph{block monomial}: when its rows and columns are grouped by
center and local multiplet, each block row and block column contains a single
nonzero dense block. Thus $D(\gh)$ permutes symmetry-equivalent centers while
rotating only within multiplets of size $s$ (e.g.\ $s=3$ for a $p$ shell,
doubled for spinors). The matrix $\Dt$ adds only diagonal phases and therefore
has the same structure, with block size $\le s_{\max}$. This structure is what
makes the IBZ-factorized Wannier-space maps of
\cref{sec:overlap_reconstruction} cheap.

\section{The symmetry-constrained variational problem}
\label{sec:variational}

\subsection{The single-matrix variational problem}
\label{sec:problem}

Following Damle, Levitt, and Lin (DLL) \cite{Damle2019}, the gauge at each
mesh point $\bk$ is a \emph{single} semi-unitary matrix
$U(\bk)\in\mathbb C^{N_b(\bk)\times N_W}$, where $N_b(\bk)$ is the
dimension of a chosen band space (constant on stars but potentially
different at inequivalent momenta) and $N_W$ is the number of Wannier
functions.  The band space may be selected by energy, band index,
projectability, or another symmetry-compatible criterion; a conventional
outer energy window is a special case.  The gauge is subject to
\begin{equation}
  U(\bk)^\dagger U(\bk)=\idm{N_W},
  \qquad
  U_f(\bk)\,U_f(\bk)^\dagger=\idm{N_f(\bk)},
  \label{eq:manifold}
\end{equation}
where, after the frozen states have been ordered first,
$U=(U_f^{\mathsf T},U_r^{\mathsf T})^{\mathsf T}$, with $U_f$ the first
$N_f(\bk)$ rows and $U_r$ the remaining rows, and
$N_f(\bk)\le N_W\le N_b(\bk)$. The second
condition is the DLL frozen-subspace constraint; their $(X,Y)$
parametrization
\begin{equation}
  U=\begin{pmatrix}\idm{N_f}&0\\0&Y\end{pmatrix}X,
  \qquad X^\dagger X=\idm{N_W},\quad
  Y^\dagger Y=\idm{N_W-N_f},
  \label{eq:XY}
\end{equation}
turns \cref{eq:manifold} into a product of Stiefel manifolds. The
conventional frozen energy window is one way to specify the frozen subspace.
The Wannier-gauge frames and Wannier functions are
\begin{equation}
  \ket{\widetilde\psi_{n\bk}}=\sum_m\ket{\psi_{m\bk}}\,U_{mn}(\bk),
  \qquad
  \ket{w_{n\bR}}=\frac1{N_k}\sum_\bk e^{-i\bk\cdot\bR}
  \ket{\widetilde\psi_{n\bk}}.
  \label{eq:frames}
\end{equation}
The inputs, all on the IBZ only and all in the fixed gauge of
\cref{def:psifull}, are collected in
\cref{tab:inputs}: eigenvalues $\varepsilon_n(\ki)$, overlaps
$M^{(\ki,\bb_i)}$, projections $A^{(\ki)}$, little-group
representation matrices $d(\hh,\ki)$ (\cref{sec:dmat}), orbital
tables $(D(\gh),\bR_m(\gh))$, and the lookup table $\ghz(\cdot)$.

\begin{table}[htb]
\centering
\caption{IBZ-only inputs of the constrained variational problem.
$\kb$ denotes the IBZ representative of $\ki+\bb_i$.}
\label{tab:inputs}
\begin{tabular}{lll}
\toprule
object & shape & definition\\
\midrule
$\varepsilon_n(\ki)$ & $N_b(\ki)$ & band energies\\
$M^{(\ki,\bb_i)}$ & $N_b(\ki)\times N_b(\kb)$ &
$\mel{\psi_{m\ki}}{e^{-i\bb_i\cdot\hat\br}}{\psi_{n,\ki+\bb_i}}$\\
$A^{(\ki)}$ & $N_b(\ki)\times N_W$ &
$\bracket{\psi_{m\ki}}{\phi_n}$\\
$d(\hh,\ki)$ & $N_b(\ki)\times N_b(\ki)$ &
$\hh\ket{\psi_{n\ki}}=\sum_m\ket{\psi_{m\ki}}\,d_{mn}(\hh,\ki)$\\
$D(\gh),\ \bR_m(\gh)$ & $N_W\times N_W$, vectors &
$\gh\,\phi_n=\sum_m\phi_m(\cdot-\bR_m)\,D_{mn}(\gh)$\\
$\ghz(\bk)$ map & one entry per mesh point &
$(S_0,\bv_0)$, IBZ index, $\bG$ wrap, conjugation flag\\
\bottomrule
\end{tabular}
\end{table}

Finite-difference vectors $\bb$ and weights $w_b$ obey
$\sum_\bb w_b\,b_\alpha b_\beta=\delta_{\alpha\beta}$
\cite{Marzari1997,Marzari2012}. The shell set is closed under the point group and under
$\bb\to-\bb$, with $w_b$ constant on shell orbits. The constrained problem
of the main text is
\begin{equation}
  \min_{\{U(\ki)\}}\ \Omega\bigl[\{U(\ki)\}\bigr]
  \quad\text{s.t.}\quad
  \eqref{eq:manifold}
  \ \text{ and }\
  d(g,\ki)\,\kflag{g}\!\left[U(\ki)\right]
  =U(\ki)\,\Dt(g,\ki)
  \ \ \forall g\in G_{\ki},\ \forall\ki,
  \label{eq:problem}
\end{equation}
where $\Omega$ is the Marzari--Vanderbilt (MV) spread \cite{Marzari1997} of the
implied full-mesh gauge and $\Dt$ is the combined Wannier
representation defined in \cref{sec:Dtilde}.

\subsection{The spread functional needs only diagonals}

Define the Wannier-gauge frame $\tilde u_{n\bk}=\sum_m u_{m\bk}U_{mn}(\bk)$ and
the Wannier-gauge overlaps
\begin{equation}
  \Mt^{(\bk,\bb)}\equiv U(\bk)^\dagger\,M^{(\bk,\bb)}\,U(\bk+\bb)
  \qquad (N_W\times N_W),
  \label{eq:Mtilde}
\end{equation}
and their diagonals $t_n^{(\bk,\bb)}\equiv\Mt^{(\bk,\bb)}_{nn}$.

\begin{lemma}[Diagonal-only form of the MV spread]
\label{lem:diagonly}
With shell completeness, the discretized MV functional is
\begin{align}
  \bar\br_n &= -\frac1{N_k}\sum_{\bk,\bb}w_b\,\bb\,
    \im\ln t_n^{(\bk,\bb)},
  \label{eq:centers}\\
  \Omega &= \frac1{N_k}\sum_{\bk,\bb}w_b\sum_{n=1}^{N_W}
    \Bigl[\,1-\bigl|t_n^{(\bk,\bb)}\bigr|^2
    +\bigl(\im\ln t_n^{(\bk,\bb)}\bigr)^2\Bigr]
    \;-\;\sum_{n=1}^{N_W}\bigl|\bar\br_n\bigr|^2 .
  \label{eq:omega}
\end{align}
Only the $N_W$ diagonal entries of each $\Mt^{(\bk,\bb)}$ enter.
\end{lemma}
\begin{proof}
Marzari and Vanderbilt \cite{Marzari1997} define
$\langle r^2\rangle_n=\frac1{N_k}\sum_{\bk\bb}w_b
[(1-|t_n|^2)+(\im\ln t_n)^2]$ and $\bar\br_n$ as above, with
$\Omega=\sum_n[\langle r^2\rangle_n-|\bar\br_n|^2]$, which is
\cref{eq:omega}. The familiar three-term decomposition
$\Omega=\Omega_I+\Omega_{OD}+\Omega_D$ reorganizes the same
expression: $\Omega_I+\Omega_{OD}
=\frac1{N_k}\sum w_b(N_W-\sum_n|t_n|^2)$ uses only diagonals once the
two are summed, and expanding
$\Omega_D=\frac1{N_k}\sum w_b\sum_n(\im\ln t_n+\bb\cdot\bar\br_n)^2$
with \cref{eq:centers} and shell completeness
($\sum_\bb w_b(\bb\cdot\bar\br_n)^2=|\bar\br_n|^2$) gives
$\Omega_D=\frac1{N_k}\sum w_b\sum_n(\im\ln t_n)^2
-\sum_n|\bar\br_n|^2$. Off-diagonal entries of $\Mt$ appear in no
term.
\end{proof}

\begin{remark}[Branch of the logarithm]
\label{rem:branch}
$\im\ln t_n$ in \crefrange{eq:centers}{eq:omega} must be taken on
a consistent branch: for large spreads or coarse meshes the principal
branch can jump by $2\pi$ between neighboring $(\bk,\bb)$ terms or
between iterations, producing a discontinuous objective. The remedy is
to evaluate every logarithm on the guided branch
in \cref{eq:guidedlog}, selected by a set of fixed \emph{guiding centers}.
How the guides must be handled inside a
quasi-Newton optimization---they are constants of the run, never
self-updating---is discussed in \cref{sec:guidedlog}.
\end{remark}

\subsection{Where symmetry enters the localization}
\label{sec:loc_symmetry_map}

From the \textit{ab initio} calculation to the returned gauge, the group can
reduce the work at each of the stages of \cref{tab:loc_symmetry}, and
it can do so at each stage independently.  The stages fall into two classes.
The first three concern the band-space data, $\varepsilon$, $M$, $A$, and $d$:
their reconstruction (\cref{sec:reconstruction}) holds for any gauge,
which is what lets an unconstrained MLWF optimization run on data computed
only on the IBZ.  The remaining stages act on the gauge, and each requires
it to be covariant (\cref{ass:sawf}).  In practice the largest
saving is usually the first one, the \textit{ab initio} calculation itself,
especially for hybrid functionals (\cref{sec:silicon_benchmark}); the
gauge-side stages make the optimization cheaper and exactly covariant.

Symmetry also enters in ways that decide rather than save.  The feasibility
counts (\cref{sec:feasibility}) reject a target before any optimization
and rank the band-representation targets (\cref{sec:bandrep}); band-space
masking requires windows that do not cut multiplets (\cref{sec:masking});
load-time cleaning repairs noisy representation matrices
(\cref{sec:repnoise}); and the dressed-dagger identity and the
reference/factorized equality are consistency checks that need no reference
calculation (\cref{sec:dressed,sec:checklist}).  The
combinations of stages that the benchmarks compare are the workflows of
\cref{tab:workflows}.

\begin{table}[htb]
  \centering
  \small
  \caption{Where the group can reduce the localization work.  Savings are
  per stage, up to the order $|\mathcal G|$ of the point group and up to
  twice that with antiunitary elements; $N_k$ and $N_I$ count full-mesh and
  IBZ points.  A check mark indicates the treatments the implementation provides.}
  \label{tab:loc_symmetry}
  \begin{tabular}{>{\raggedright\arraybackslash}p{2.4cm}>{\raggedright\arraybackslash}p{3.0cm}>{\raggedright\arraybackslash}p{3.6cm}>{\raggedright\arraybackslash}p{3.3cm}>{\raggedright\arraybackslash}p{2.5cm}}
    \toprule
    stage & full treatment & symmetry-reduced & saving & exact for \\
    \midrule
    \multicolumn{5}{l}{\emph{DFT} (\texttt{pw2wannier90}, computed once)} \\ \midrule
    \textit{ab initio} inputs $\varepsilon$, $M$, $A$, $d$
      & all $N_k$ points and their links
      & IBZ points and links only (\cref{sec:reconstruction})\impl{}
      & \textit{ab initio} calculation and overlap integrals
      & any gauge \\ \midrule
    paired stored overlaps $M$
      & integrate both members\impl{}
      & derive one by the dressed-dagger identity in \cref{eq:dressed}
      & half of the paired integrals, but \cref{eq:dressed} can then no longer test the inputs
      & exact inputs \\ \midrule
    \multicolumn{5}{l}{\emph{Localization} (\textsc{Wannier.jl})} \\ \midrule
    input storage
      & full mesh by \cref{eq:eps,eq:Mreconstruction,eq:Areconstruction}\impl{}
      & IBZ only\impl{}
      & memory
      & any gauge \\ \midrule
    gauge variables
      & full-mesh $U$\impl{}
      & IBZ $U$, expanded by \cref{eq:C2}\impl{}; Schur blocks (\cref{sec:schur})\impl{}
      & optimizer state; Schur further by \cref{eq:Schurcount}
      & covariant gauge \\ \midrule
    symmetry enforcement
      & none (MLWF)\impl{}
      & projector at every step (\cref{sec:projector,sec:xy_projection})\impl{}; by construction (Schur)\impl{}
      & Schur: no projection, constraints exact at every iterate
      & covariant gauge \\ \midrule
    value and gradient
      & reference evaluation (\cref{sec:reference_eval})\impl{}
      & IBZ-factorized evaluation (\cref{sec:overlap_reconstruction})\impl{}
      & band-dimension products (\cref{tab:complexity})
      & covariant gauge \\ \midrule
    paired Wannier-gauge overlaps $\Mt$, per iteration
      & compute every one
      & derive 2-cycle partners by \cref{eq:HP}\impl{}
      & up to half of the $\Mt$ products
      & covariant gauge; 2-cycles only (\cref{sec:partnermap}) \\ \midrule
    links at a symmetric IBZ point
      & all $\bb$\impl{}
      & $\bb$ up to the little group $G_{\ki}$
      & only at high-symmetry $\ki$
      & $M$: any gauge; $\Mt$: covariant gauge \\ \midrule
    returned gauge
      & expanded to the full mesh (\cref{alg:post})\impl{}
      & IBZ $U$ with $\Dt$\impl{}
      & memory
      & covariant gauge \\
    \bottomrule
  \end{tabular}
\end{table}

\section{Symmetry reconstruction of eigenvalues, overlaps, and projections}
\label{sec:reconstruction}

\subsection{Eigenvalue reconstruction}

For $\kf$ with table entry $\ghz(\kf)$ and the gauge
in \cref{eq:defpsifull} (which preserves band ordering),
\begin{equation}
  \varepsilon_{n\kf}=\varepsilon_{n\ki},
  \label{eq:eps}
\end{equation}
since $\hat H(\ghz\ket{\psi_{n\ki}})
=\varepsilon_{n\ki}(\ghz\ket{\psi_{n\ki}})$ and a $\bG$ wrap only
relabels the Bloch vector. This holds also for antiunitary entries
$\ah=\gh\hat\theta$, because $\ah$ is an element of the magnetic group,
$\ah^{-1}\hat H\ah=\hat H$, and the eigenvalue is real; neither $\gh$ nor
$\hat\theta$ need commute with $\hat H$ separately.

\subsection{Operator form of $M$ and the IBZ inputs}

Writing $u_{n\bk}=e^{-i\bk\cdot\br}\psi_{n\bk}$,
\begin{equation}
  M^{(\bk,\bb)}_{mn}
  =\bracket{u_{m\bk}}{u_{n\bk+\bb}}
  =\mel{\psi_{m\bk}}{e^{-i\bb\cdot\hat\br}}{\psi_{n\bk+\bb}},
  \label{eq:Mdef}
\end{equation}
a matrix element of $e^{-i\bb\cdot\hat\br}$ between full Bloch
functions---the form that transforms simply under $G$, because
\cref{lem:phase} says exactly how that operator conjugates. For
$\bk=\ki\in$ IBZ the neighbor $\ki+\bb_i$ is generally not in the IBZ;
with $\kb\in$ IBZ its representative,
\begin{equation}
  M^{(\ki,\bb_i)}_{mn}
  =\mel{\psi_{m\ki}}{e^{-i\bb_i\cdot\hat\br}\,
    \ghz(\ki+\bb_i)}{\psi_{n\kb}},
  \label{eq:MIBZ}
\end{equation}
computable from IBZ wave functions alone via the exact plane-wave
relabeling in \cref{eq:ctransport}. These, together with $d(\hh,\ki)$ for
$\hh\in G_{\ki}$, constitute the complete overlap input, of size
$\propto N_I$ instead of $N_k$ \cite{Koretsune2023}.

\subsection{Reconstruction of the band-space overlaps $M$}
\label{sec:Mreconstruction}

Let $\kf$ be any mesh point with IBZ representative $\ki$ and table
entry $\ghz(\kf)=\{S_0|\bv_0\}\hat\theta^{\,\theta_f}$, where the antiunitarity
$\theta_f\in\{0,1\}$ is $1$ for an antiunitary entry; $\kflag{f}$ below
conjugates when $\theta_f=1$. Let $\bb_f$ be any shell vector
and
\begin{equation}
  \bb_i\equiv(-1)^{\theta_f}S_0^{-1}\bb_f,
  \label{eq:bi}
\end{equation}
again a legal shell vector (shells are closed under the point group and
under inversion). Throughout, $\kflag{x}[\cdot]$ is the entrywise complex
conjugation when the flag $x$ is $1$ and the identity when it is $0$.

\emph{Step 1.} By \cref{eq:Mdef,eq:defpsifull}, moving
$\ghz(\kf)$ from the bra to the ket,
\begin{equation}
  M^{(\kf,\bb_f)}_{mn}
  =\kflag{f}\Bigl[\mel{\psi_{m\ki}}{\,\ghz^{-1}(\kf)\,e^{-i\bb_f\cdot\hat\br}\,
    \ghz(\kf+\bb_f)\,}{\psi_{n\kb}}\Bigr],
  \label{eq:step1}
\end{equation}
where $\kb\in$ IBZ is the representative of $\kf+\bb_f$ (equivalently
of $\ki+\bb_i$, which lies in the same star). For a unitary entry this is
$\bracket{\gh\phi}{\chi}=\bracket{\phi}{\gh^{-1}\chi}$; for an antiunitary
one, $\bracket{\ah\phi}{\chi}=\overline{\bracket{\phi}{\ah^{-1}\chi}}$.
Note that $\ghz(\kf)$ and $\ghz(\kf+\bb_f)$ are two \emph{different} table
entries; neither is a little-group element.

\emph{Step 2.} \Cref{lem:phase} commutes
$e^{-i\bb_f\cdot\hat\br}$ through $\ghz^{-1}(\kf)$ at the cost of the
fractional-translation phase $e^{-i(-1)^{\theta_f}\bb_f\cdot\bv_0}$ and the
replacement $\bb_f\to\bb_i$. The outer $\kflag{f}$ of \cref{eq:step1}
turns that phase into $e^{-i\bb_f\cdot\bv_0}$ for unitary and antiunitary
entries alike.

\emph{Step 3.} The composite $\ghz^{-1}(\kf)\,\ghz(\kf+\bb_f)$ maps
$\kb\to\ki+\bb_i$ (mod $\bG$)---the same role as the table entry
$\ghz(\ki+\bb_i)$; their quotient fixes $\kb$. Since each element
carries one specific stored translation, the exact operator identity
is
\begin{equation}
  \ghz^{-1}(\kf)\,\ghz(\kf+\bb_f)
  =\pm\,\ghz(\ki+\bb_i)\;\hh\;t_{\bR},
  \qquad \hh\in G_{\kb},\ \ \bR\ \text{a lattice vector},
  \label{eq:seitzdecomp}
\end{equation}
where $\pm$ is the double-group sign (absent for spinless states) and no
other phase appears: $t_\bR$ is still an operator here, collapsing to
the c-number $e^{-i\kb\cdot\bR}$ only when the string acts on $\kb$
Bloch states (\cref{lem:latt}). The lattice translation stands to the
right of $\hh$, the order in which the implementation stores the
decomposition. Moving it to the left, $\hh\,t_\bR=t_{\bR'}\hh$ with
$\bR'=S_h\bR$ (\cref{lem:latt}), replaces $\kb\cdot\bR$ by
$\kb\cdot\bR'=(S_h^{-1}\kb)\cdot\bR$, which is $\kb\cdot\bR$ (mod $2\pi$)
for unitary $\hh$ but $-\kb\cdot\bR$ for antiunitary $\hh$, since then
$S_h\kb\equiv-\kb$. The sign rule in \cref{eq:Mreconstruction} below is
therefore tied to the order of \cref{eq:seitzdecomp}.

\emph{Step 4.} Insert \cref{eq:seitzdecomp} into \cref{eq:step1} and let
the string act on $\ket{\psi_{n\kb}}$ from the right. First $t_\bR$ gives
the c-number $e^{-i\kb\cdot\bR}$ (\cref{lem:latt}); then $\hh$ gives
$d(\hh,\kb)$ by \cref{eq:ddef} and, if antiunitary, conjugates that
c-number; then $\ghz(\ki+\bb_i)$ turns the bra--ket into the IBZ overlap
in \cref{eq:MIBZ} and, if antiunitary, conjugates every c-number and matrix
produced before it; finally the outer $\kflag{f}$ acts. With the
antiunitarities $\theta_{b_i}$ and $\theta_h$ of $\ghz(\ki+\bb_i)$ and $\hh$,
and $\kflag{b_i}$ conjugating when $\theta_{b_i}=1$,
\begin{equation}
  \boxed{\;
  M^{(\kf,\bb_f)}
  = \pm\,e^{-i\varphi(\kf,\bb_f)}\;
    \kflag{f}\!\Bigl[\,M^{(\ki,\bb_i)}\;
    \kflag{b_i}\!\bigl[d(\hh,\kb)\bigr]\Bigr],
  \qquad
  \varphi(\kf,\bb_f)\equiv\bb_f\cdot\bv_0+(-1)^{\theta_f+\theta_{b_i}+\theta_h}\,\kb\cdot\bR .\;}
  \label{eq:Mreconstruction}
\end{equation}
The sign of the lattice term counts the antiunitary operations that the
c-number $e^{-i\kb\cdot\bR}$ passes through. Conjugation flags add under
composition, so $\theta_f+\theta_{b_i}+\theta_h$ equals (mod 2) the
antiunitarity of the remaining table
entry $\ghz(\kf+\bb_f)$: the sign is flipped exactly when $\ghz(\kf+\bb_f)$
is antiunitary. When all three operations are unitary,
\cref{eq:Mreconstruction} reduces to a single matrix multiplication,
\begin{equation}
  M^{(\kf,\bb_f)}
  = e^{-i\varphi(\kf,\bb_f)}\;M^{(\ki,\bb_i)}\;d(\hh,\kb),
  \qquad
  \varphi(\kf,\bb_f)=\bb_f\cdot\bv_0+\kb\cdot\bR .
  \label{eq:Mreconstructionunitary}
\end{equation}
Symbol ownership: $(S_0,\bv_0)$ belong to the single entry
$\ghz(\kf)$; the only little group in the formula is $G_{\kb}$,
hosting $\hh$ and $d(\hh,\kb)$. No $d$ appears on the bra side because
the full-mesh states were \emph{defined} through $\ghz(\kf)$ itself
(\cref{def:psifull}); the bra rotation cancels identically.

Consistency checks: for $\ghz=\{E|\mathbf 0\}$ the identity is
trivial; $d$ unitary implies that the singular values of
$M^{(\kf,\bb_f)}$ equal those of $M^{(\ki,\bb_i)}$, as required for
symmetry-equivalent geometric data. The sign rule of
\cref{eq:Mreconstruction} is checked in the test suite of the
implementation on spinless plane waves under a nonsymmorphic magnetic
group, with antiunitary $\ghz(\kf)$ and $\hh$ and
$\kb\cdot\bR\notin2\pi\mathbb Z$, against the overlap of the explicitly
transformed states.

\subsection{Reconstruction of the projections $A$}

Let $\mathcal C$ be the home cell and $\mathcal S$ the finite
Born--von Karman crystal underlying the uniform mesh.  The projection onto a
single home-cell trial orbital can be evaluated equivalently as a one-cell
overlap with its Bloch sum.  Indeed, using
$\psi_{m\bk}(\br+\bR)=e^{i\bk\cdot\bR}\psi_{m\bk}(\br)$ and then
reindexing $\bR\to-\bR$,
\begin{align}
  A^{(\bk)}_{mn}
  &\equiv \bracket{\psi_{m\bk}}{\phi_n}_{\mathcal S}
   =\sum_{\bR}\int_{\mathcal C}\!d^3r\,
     \psi_{m\bk}^{\dagger}(\br+\bR)\phi_n(\br+\bR) \notag\\
  &=\int_{\mathcal C}\!d^3r\,\psi_{m\bk}^{\dagger}(\br)
    \sum_{\bR}e^{i\bk\cdot\bR}\phi_n(\br-\bR)
   =\bracket{\psi_{m\bk}}{\phi_{n\bk}}_{\mathcal C},
  \label{eq:Acell}
\end{align}
where $\phi_{n\bk}$ is the Bloch sum defined below
\cref{eq:Dorb}.  Thus the two common conventions for storing $A$ give
the same matrix, without an additional factor of $N_k$ under the
normalization in \cref{eq:norm}.

For a unitary table entry write $\gh_0\equiv\ghz(\kf)$, so that
$\ket{\psi_{m\kf}}=\gh_0\ket{\psi_{m\ki}}$ by
\cref{def:psifull}.  Unitarity moves $\gh_0$ from the bra to the
trial orbital.  Applying its orbital action in \cref{eq:Dorb}, followed by the
Bloch shift identity, gives the intermediate chain
\begin{align}
  A^{(\kf)}_{mn}
  &=\bracket{\gh_0\psi_{m\ki}}{\phi_n}
   =\bracket{\psi_{m\ki}}{\gh_0^{-1}\phi_n} \notag\\
  &=\sum_l
    \bracket{\psi_{m\ki}}
    {\phi_l\!\left(\,\cdot-\bR_l(\gh_0^{-1})\right)}D_{ln}(\gh_0^{-1}) \notag\\
  &=\sum_l A^{(\ki)}_{ml}
    e^{-i\ki\cdot\bR_l(\gh_0^{-1})}D_{ln}(\gh_0^{-1})
   =\bigl[A^{(\ki)}\Dt(\gh_0^{-1},\ki)\bigr]_{mn}.
  \label{eq:Asteps}
\end{align}
Here the third equality uses
$\bracket{\psi_{m\bk}}{\phi(\cdot-\bR)}
=e^{-i\bk\cdot\bR}\bracket{\psi_{m\bk}}{\phi}$, while the last is precisely
the definition in \cref{eq:Dtdef}.  Since \cref{eq:Asteps} holds for every
$m,n$,
\begin{equation}
  A^{(\kf)}
  =A^{(\ki)}\;\Dt\bigl(\ghz^{-1}(\kf),\ki\bigr),
  \label{eq:Areconstruction}
\end{equation}
needing only the IBZ data $A^{(\ki)}$ plus the tabulated
$(D,\bR_m)$. \Cref{eq:Areconstruction} holds verbatim for wrapped
points (\cref{rem:Gwrap}).

For an antiunitary entry the same chain holds with one conjugation.
Moving $\ghz(\kf)$ to the trial orbital now reads
$\bracket{\ah\phi}{\chi}=\overline{\bracket{\phi}{\ah^{-1}\chi}}$, and the
orbital action of $\ah^{-1}$ is the antiunitary case of \cref{eq:Dtdef}.
With $\kflag{f}$ conjugating when $\ghz(\kf)$ is antiunitary,
\begin{equation}
  A^{(\kf)}=\kflag{f}\bigl[A^{(\ki)}\,\LL(\kf)\bigr],
  \qquad \LL(\kf)\equiv\Dt\bigl(\ghz^{-1}(\kf),\ki\bigr),
  \label{eq:Areconstructionanti}
\end{equation}
which contains \cref{eq:Areconstruction} as the case $\theta_f=0$ and is the gauge
expansion in \cref{eq:C2} applied to the projection matrix.

\subsection{Hermiticity pairing}
\label{sec:hermpair}

From \cref{eq:Mdef}, for any fixed set of states,
\begin{equation}
  M^{(\bk+\bb,-\bb)}
  =\bigl[M^{(\bk,\bb)}\bigr]^{\dagger},
  \label{eq:hermpair}
\end{equation}
using $\langle\phi|\hat A|\chi\rangle^*
=\langle\chi|\hat A^\dagger|\phi\rangle$ and
$(e^{-i\bb\cdot\hat\br})^\dagger=e^{+i\bb\cdot\hat\br}$ ($-\bb$ is in
the shell by inversion closure). Reconstructed full-mesh matrices satisfy
\cref{eq:hermpair} \emph{exactly}, because the reconstruction
in \cref{eq:Mreconstruction} is an identity chain: the two members of the pair
$(\kf,\bb_f)\leftrightarrow(\kf{+}\bb_f,-\bb_f)$ involve the same two
state vectors with roles swapped---a consequence of the lookup table
being single valued. A per-role state choice (a different coset
representative for a point reached as a neighbor than as a base
point) would break the relation by a phase or a degenerate-block
unitary: single-valuedness of $\ghz(\cdot)$ is the essential premise.

\subsection{Restriction to a subgroup}
\label{sec:subgroup}

A control calculation under part of the symmetry, such as time reversal
alone or the unitary part of a magnetic group, keeps the bands and the
target and replaces $G$ by a subgroup $H\subseteq G$ (a set of stored
elements containing the identity and closed under products and inverses,
which the implementation verifies).  The IBZ of $H$ is larger, so the
restricted problem needs little-group matrices at $k$ points where none were
computed and overlaps on links that were not stored.  Both follow from the
full-group data; no new Bloch input is needed.

\emph{States.} The irreducible $k$ points of $H$ are taken from the mesh, one
per $H$-star.  At such a point $\kf$, with $G$-representative $\ki$, the
states are those of the full-group gauge,
$\ket{\psi_{n\kf}}=\ghz(\kf)\ket{\psi_{n\ki}}$
(\cref{def:psifull}).  $H$ has its own lookup table
$\hh_0(\mathbf q)\in H$ from $\kf$ to each member $\mathbf q$ of its
$H$-star, and \cref{def:psifull} applied to $H$ gives the states
$\hh_0(\mathbf q)\,\ghz(\kf)\ket{\psi_{n\ki}}$, in general not those of the
$G$ gauge, $\ghz(\mathbf q)\ket{\psi_{n\ki}}$.

\emph{One identity.} Both missing ingredients are matrices of the form
$C_{mn}(\gh_a,\gh_b,\gh_c)\equiv
\bracket{\gh_a\psi_{m\ki}}{\gh_b\,\gh_c\,\psi_{n\ki}}$ with
$\gh_a^{-1}\gh_b\gh_c$ in the little group $G_{\ki}$.  Moving $\gh_a$ to the
ket costs the conjugation $\kflag{a}$; the composite is a stored element up
to a lattice translation, $\gh_a^{-1}\gh_b\gh_c=\pm\gh'\,t_\bR$ with
$\gh'\in G_{\ki}$ and $\pm$ the double-group sign; and
\cref{lem:latt} turns $t_\bR$ into a phase that passes through $\gh'$,
conjugated if $\gh'$ is antiunitary.  With \cref{eq:ddef},
\begin{equation}
  C(\gh_a,\gh_b,\gh_c)
  =\kflag{a}\!\Bigl[\pm\kflag{g'}\bigl[e^{-i\ki\cdot\bR}\bigr]\,
    d(\gh',\ki)\Bigr].
  \label{eq:subgroupC}
\end{equation}

\emph{Little-group matrices.} For $\hh\in H_{\kf}$,
\begin{equation}
  d_H(\hh,\kf)=C\bigl(\ghz(\kf),\,\hh,\,\ghz(\kf)\bigr),
  \label{eq:subgroupd}
\end{equation}
the full-group matrix of the conjugated element
$\ghz^{-1}(\kf)\,\hh\,\ghz(\kf)\in G_{\ki}$.  At points that are irreducible
for both groups, $\ghz(\kf)=E$ and $d_H$ is the restriction of $d$ to
$H_{\ki}$.

\emph{Overlaps.} The overlap of an $H$ IBZ link $(\kf,\bb)$ is taken from
the full-mesh reconstruction in \cref{eq:Mreconstruction}.  Its bra is in the $H$ gauge, since
$\kf$ is a representative of $H$, but its ket at $\mathbf q=\kf+\bb$ is in
the $G$ gauge.  With $\bk_f'$ the $H$-representative of $\mathbf q$, the two
kets differ by the band rotation
\begin{equation}
  \hh_0(\mathbf q)\,\ghz(\bk_f')\ket{\psi_{n\ki'}}
  =\sum_m\ghz(\mathbf q)\ket{\psi_{m\ki'}}\,V_{mn}(\mathbf q),
  \qquad
  V(\mathbf q)=C\bigl(\ghz(\mathbf q),\,\hh_0(\mathbf q),\,\ghz(\bk_f')\bigr),
  \label{eq:subgroupV}
\end{equation}
evaluated at the common $G$-representative $\ki'$ of $\mathbf q$ and
$\bk_f'$, so that $M_H^{(\kf,\bb)}=M^{(\kf,\bb)}\,V(\kf+\bb)$.
$V=\idm{}$ at the representatives of $H$.  The two members of a Hermiticity
2-cycle of $H$ (\cref{sec:halving}) are now taken from two different
$G$ reconstructions and agree only to the symmetry noise of the data; the
implementation replaces the derived member by the adjoint of its partner's
$H$ reconstruction, so \cref{eq:HP} holds exactly, as for unrestricted
data.

\emph{Everything else.} The target is unchanged, so $\Dt(\hh,\bk)$ for
$\hh\in H$ are the full-group matrices; eigenvalues and starting gauges are
taken at the representatives of $H$, where $V=\idm{}$.  Stars, Hermiticity
pairs, the feasibility counts in \cref{eq:feasibility} and the Schur basis
then follow from the ordinary construction.  A $G$-covariant gauge is also
$H$-covariant, and every gauge functional (spread, $Q_4$) takes the same
value through either constraint, so the $G$-constrained optimum is an
admissible start and the $H$-constrained minimum never lies above it.

\subsection{Relation to the translation-first Seitz convention}
\label{sec:dictionary}

The reconstruction identities in \cref{eq:eps,eq:Mreconstruction,eq:Areconstruction} are the
unfolding relations of Ref.~\cite{Koretsune2023}, rederived here in the
standard Seitz convention in \cref{eq:seitz}; the symmetry-adapted framework
itself goes back to Ref.~\cite{Sakuma2013}. Reference~\cite{Koretsune2023}
instead writes $\gh_{\rm p}=\{S|\bm T\}_{\rm p}$,
$\gh_{\rm p}\btau=S(\btau+\bm T)$, applying the translation \emph{before}
the rotation; the two describe the same operator when
\begin{equation}
  \bv=S\,\bm T,\qquad \bm T=S^{-1}\bv .
  \label{eq:convdict}
\end{equation}
Under \cref{eq:convdict} the phase dictionary is: Bloch rotation
phase $e^{-i\bk\cdot\bm T}\leftrightarrow e^{-i(S\bk)\cdot\bv}$;
$M$-unfolding phase $e^{-i\bb_i\cdot\bm T_0}\leftrightarrow
e^{-i\bb_f\cdot\bv_0}$. Two reading notes: (i)~the $d$ matrix in the
$M$-unfolding formula of Ref.~\cite{Koretsune2023} refers to the little
group of the IBZ representative of $\ki+\bb_i$, i.e.\ our $d(\hh,\kb)$;
(ii)~the index order of $d$ must be read as in \cref{eq:ddef}
(column $=$ original state), the convention its reconstruction and
symmetrization formulas require.

\paragraph{Spinor sign of $u(S)$.}
For spinors, $d$ and $D$ must share one sign choice of $u(S)$
(\cref{sec:conventions}), and that choice is fixed by the SU(2)
matrix that actually rotated the wave functions, not by the group.
When the export tabulates, for each operation $\gh$, the orbital matrix
of $\gh^{-1}$ built with $u(S)^\dagger$---as pw2wannier90 does, rotating
the wave functions with QE's choice $\cos(\theta/2)\ge0$---the orbital
matrix of $\gh$ must be obtained by inverting that
entry ($D^\dagger$, or $D^{T}$ for an antiunitary $\gh$ acting as $D\KK$),
not by reading the entry of the stored inverse element, whose SU(2)
matrix is $\pm u(S)^{-1}$.  The two choices differ by a sign
$s(\gh)=\pm1$ on some operations (the twofold rotations and mirrors).
When $s$ is a one-dimensional character of the group, as in
Bi$_2$Se$_3$ and CsAu$_3$S$_2$, the factor systems coincide and the
wrong choice silently replaces every double-valued irrep $\lambda$ by
$\lambda\otimes s$; otherwise, as in ZrSiS ($P4/nmm$), the factor systems
of $d$ and $D$ differ and the projector of \cref{sec:projector} is
not idempotent.  No character test can detect the first case, so the
sign choice must be taken from the export.

\section{Intertwining gauges: consistency, feasibility, projector, and
band-space masking}
\label{sec:intertwining}

\subsection{The total gauge as an intertwiner}
\label{sec:total_intertwiner}

Projecting the home-cell Wannier function onto an \textit{ab initio} state
using \cref{eq:norm} identifies the gauge matrix with a
wave-function overlap,
\begin{equation}
  U_{mn}(\bk)=\bracket{\psi_{m\bk}}{w_{n\mathbf 0}} .
  \label{eq:Utot}
\end{equation}
This has exactly the same structure as $A^{(\bk)}$ with the trial
orbital replaced by the actual Wannier function. The Wannier functions
are \emph{symmetry adapted} if they transform under $G$ exactly like
the trial orbitals, i.e.\ \cref{eq:Dorb} with
$\phi_n\to w_{n\mathbf 0}$ (same centers, same site-symmetry
representations) \cite{Sakuma2013,Koretsune2023}.

We now derive the matrix order in the intertwining constraint explicitly.
Collect the \textit{ab initio} Bloch states and the Wannier-gauge states into rows of
kets,
\begin{equation}
  \boldsymbol\Psi_\bk
  \equiv\bigl(\ket{\psi_{1\bk}},\ldots,
  \ket{\psi_{N_b(\bk),\bk}}\bigr),
  \qquad
  \widetilde{\boldsymbol\Psi}_\bk
  \equiv\bigl(\ket{\widetilde\psi_{1\bk}},\ldots,
                    \ket{\widetilde\psi_{N_W\bk}}\bigr)
  =\boldsymbol\Psi_\bk U(\bk).
  \label{eq:frame_rows}
\end{equation}
With the column-index convention of \cref{eq:ddef}, a unitary
$\hh\in G_\bk$ acts from the right on the band frame,
$\hh\boldsymbol\Psi_\bk=\boldsymbol\Psi_\bk d(\hh,\bk)$. Symmetry
adaptation demands the analogous target-Wannier action
\begin{equation}
  \hh\widetilde{\boldsymbol\Psi}_\bk
  =\widetilde{\boldsymbol\Psi}_\bk\Dt(\hh,\bk).
  \label{eq:target_frame_action}
\end{equation}
The two ways of acting on \cref{eq:frame_rows} are consequently
\begin{equation}
  \hh\bigl(\boldsymbol\Psi_\bk U\bigr)
  =\boldsymbol\Psi_\bk d(\hh,\bk)U,
  \qquad
  \bigl(\hh\widetilde{\boldsymbol\Psi}_\bk\bigr)
  =\boldsymbol\Psi_\bk U\Dt(\hh,\bk).
  \label{eq:two_paths}
\end{equation}
Linear independence of the \textit{ab initio} frame makes their equality precisely
$dU=U\Dt$.  The $n$th column of $U$ is simply the $N_b$-component Bloch-basis
coefficient vector of the $n$th Wannier-gauge state,
\begin{equation}
  \ket{\widetilde\psi_{n\bk}}
  =\sum_{m=1}^{N_b}\ket{\psi_{m\bk}}U_{mn}.
  \label{eq:Ucolumn}
\end{equation}
The little-group representation $d$ of the Bloch states therefore acts from the left on these
$N_b$-component columns, whereas the Wannier representation $\Dt$ acts from
the right by mixing their $N_W$ Wannier labels.  Equality of these two actions
is exactly $dU=U\Dt$.  This also explains why no inverse or adjoint appears:
$d$ and $\Dt$ describe the same active operation in the same column
convention.  In a passive convention both representation matrices would be
replaced consistently by their inverses.

For an antiunitary $\ah\in G_\bk$, scalars multiplying kets are conjugated,
so
\begin{equation}
  \ah\bigl(\boldsymbol\Psi_\bk U\bigr)
  =(\ah\boldsymbol\Psi_\bk)\overline U
  =\boldsymbol\Psi_\bk d(\ah,\bk)\overline U.
  \label{eq:antiunitary_two_paths}
\end{equation}
Matching this with
$\ah\widetilde{\boldsymbol\Psi}_\bk
=\widetilde{\boldsymbol\Psi}_\bk\Dt(\ah,\bk)$ gives
$d(\ah,\bk)\overline U=U\Dt(\ah,\bk)$. Finally, the tilde on
$\Dt$ is essential rather than cosmetic: if $\hh$ maps an orbital center to
an equivalent center in a neighboring cell, Fourier transformation of that
lattice shift supplies the factor $e^{-i\bk\cdot\bR_m}$ in
\cref{eq:Dtdef}. Thus the band and target matrices carry the same
nonsymmorphic/projective phase system.

The preceding frame argument gives the little-group \emph{intertwining
constraint}; the same transformation law away from the representative point,
or equivalently the derivation of \cref{eq:Areconstruction}, gives the
star \emph{expansion}:

\begin{assumption}[Intertwining gauge]
\label{ass:sawf}
For every IBZ point $\ki$,
\begin{equation}
  d(\hh,\ki)\,U(\ki)=U(\ki)\,\Dt(\hh,\ki)
  \qquad\forall\,\hh\in G_{\ki}\ \text{unitary},
  \label{eq:C1}
\end{equation}
together with, at magnetic little groups, the antiunitary condition
\begin{equation}
  d(\ah,\ki)\,\overline{U(\ki)}\;=\;U(\ki)\,\Dt(\ah,\ki)
  \qquad\forall\,\ah\in G_{\ki}\ \text{antiunitary};
  \label{eq:C1p}
\end{equation}
and the full-mesh gauge is \emph{defined} by the expansion
\begin{equation}
  U(\bk)\equiv \kflag{f}\bigl[\,U(\ki)\,
  \Dt\bigl(\ghz^{-1}(\bk),\ki\bigr)\bigr]
  = \kflag{f}\bigl[\,U(\ki)\,\LL(\bk)\bigr]
  \qquad\text{for all mesh } \bk .
  \label{eq:C2}
\end{equation}
Here and below, $\LL(\bk)\equiv
\Dt(\ghz^{-1}(\bk),\ki)$ is the expansion matrix from the fixed IBZ
representative $\ki$ stored for $\bk$ to that full-mesh point.
\end{assumption}

\begin{proposition}[Consistency]
\label{prop:consistency}
(a)~Under \crefrange{eq:C1}{eq:C1p}, the expansion in \cref{eq:C2}
is covariant under the choice of table entry: replacing
$\ghz(\bk)\to\ghz(\bk)\,t_\bR\hh$ with $\hh\in G_{\ki}$ changes the
full-mesh band basis of \cref{def:psifull} by the unitary
\begin{equation}
  B(\bk)\equiv\kflag{f}\bigl[e^{-i\ki\cdot\bR}\,d(\hh,\ki)\bigr],
  \qquad
  \psi'(\bk)=\psi(\bk)\,B(\bk),
  \label{eq:table_basis_change}
\end{equation}
where $\psi(\bk)=(\psi_{1\bk},\ldots,\psi_{N_b\bk})$ is the row of band
states and $\kflag{f}$ is the flag of the entry $\ghz(\bk)$; the
coefficients change by its inverse, $U'(\bk)=B(\bk)^\dagger U(\bk)$, so the
Wannier-gauge Bloch frame
$\psi(\bk)U(\bk)$, the Wannier functions, and every gauge-invariant
quantity are unchanged.  For the fixed table used throughout, $U(\bk)$ is
unique.
(b)~\cref{eq:C2} preserves the manifold in \cref{eq:manifold}: $\Dt$ is
unitary, and the frozen split is respected because $d(\hh,\bk)$ is
block diagonal in energy (the frozen subspace is symmetry invariant)
and $N_f$ is constant on stars.
\end{proposition}
\begin{proof}
(a)~Basis: by \cref{eq:ddef}, $\hh\,\psi(\ki)=\psi(\ki)\,d(\hh,\ki)$,
and by \cref{lem:latt}, $t_\bR\,\psi(\ki)=e^{-i\ki\cdot\bR}\psi(\ki)$.
Applying $\ghz$, which conjugates c-numbers when it is antiunitary, gives
\begin{equation*}
\psi'(\bk)=\ghz t_\bR\hh\,\psi(\ki)
=\bigl(\ghz\psi(\ki)\bigr)\,\kflag{f}\bigl[e^{-i\ki\cdot\bR}d(\hh,\ki)\bigr]
=\psi(\bk)B(\bk).
\end{equation*}
$B(\bk)$ is unitary because $d(\hh,\ki)$ is unitary on
the symmetry-closed band space.
Coefficients: the derivation of \cref{eq:Areconstruction}, applied to
Wannier functions obeying \crefrange{eq:C1}{eq:C1p} in place of the
trial orbitals, shows that the expansion in \cref{eq:C2} built from a table
entry equals the coefficient matrix
$U_{mn}(\bk)=\bracket{\psi_{m\bk}}{w_{n\mathbf 0}}$ in the band basis that
entry defines.  The same Wannier functions expanded in the basis $\psi'$
give $U'(\bk)=\psi'(\bk)^\dagger\,w=B(\bk)^\dagger U(\bk)$, and hence
$\psi'(\bk)U'(\bk)=\psi(\bk)U(\bk)$.
(b)~Unitarity of $\Dt$ preserves $U^\dagger U$; the energy-block
structure of $d$ (\cref{prop:dprops}) together with
\cref{eq:C1} preserves the frozen row condition.
\end{proof}

\subsection{Feasibility counts}
\label{sec:feasibility}

\Cref{eq:C1} says that $U(\ki)$ \emph{intertwines} the band
representation $d|_{G_{\ki}}$ on the $N_b$-dimensional band space with the
prescribed Wannier representation $\Dt|_{G_{\ki}}$.
In the usual construction, $\Dt$ is built from the same centers and
site-symmetry representations as the trial functions, so their symmetry
representations coincide.  Their roles nevertheless differ: the concrete
trial functions enter the projection matrix and initialize $U$, whereas $\Dt$
is the constraint imposed on the final Wannier functions.  Consequently, the
feasibility test depends only on the target symmetry content, not on the
detailed shapes of the trial functions.  The superscript $w$ used below
formally labels this Wannier representation; in the usual construction
it may equivalently be read as the trial-orbital symmetry content.

\begin{proposition}[Pointwise feasibility]
\label{prop:feasibility}
For every (projective) irrep $\lambda$ of $G_{\ki}$ define the
multiplicities
$m^w_\lambda$ (in $\Dt|_{G_{\ki}}$),
$m^b_\lambda$ (in $d|_{G_{\ki}}$, full band space), and
$m^f_\lambda$ (in the frozen block of $d$). A semi-unitary intertwiner
with $U^\dagger U=\idm{N_W}$ and the frozen condition exists at each
sampled momentum iff
\begin{equation}
  \boxed{\;m^f_\lambda\ \le\ m^w_\lambda\ \le\ m^b_\lambda
  \qquad\forall\lambda,\ \forall\ki .\;}
  \label{eq:feasibility}
\end{equation}
\end{proposition}
\begin{proof}
By Schur's lemma the intertwiner is block diagonal over isotypic
components (the isotypic component of $\lambda$ is the subspace spanned by all
copies of $\lambda$; it is unique, of dimension $m_\lambda d_\lambda$, while
its splitting into individual copies is not when $m_\lambda>1$), with a free
$m^b_\lambda\times m^w_\lambda$ multiplicity block per irrep.
Semi-unitarity of $U$ forces each block to have orthonormal columns,
possible iff $m^w_\lambda\le m^b_\lambda$; the frozen condition
requires the $m^f_\lambda$ frozen copies to be reproduced exactly
within the $m^w_\lambda$ available target-Wannier copies, possible iff
$m^f_\lambda\le m^w_\lambda$ (the frozen rows of the block must
themselves form a co-isometry). Conversely, when
\cref{eq:feasibility} holds a block satisfying both conditions is
constructed directly (identity on the frozen copies, completed to an
isometry).
\end{proof}

The counts are computable from projective characters
\cite{BradleyCracknell}, or character-free from commutant dimensions
(\cref{sec:schur}). The implementation checks
\cref{eq:feasibility} at startup and rejects incompatible inputs: a violation
means that the prescribed Wannier representation (centers and characters)
cannot be embedded into the chosen band space while containing the frozen
subspace, and no optimization can fix it.

\begin{remark}[Local feasibility and global Wannier representability]
\label{rem:local_global_wannier}
The prescribed Wannier centers and site-symmetry representations generate a
band representation whose little-group restrictions are encoded by
$\Dt(g,\bk)$, as in topological quantum chemistry~\cite{Bradlyn2017}.
\Cref{eq:feasibility} characterizes its pointwise embedding into the
available band space while containing the frozen subspace. A violation
therefore excludes the chosen Wannier representation within the chosen band
space; it does not necessarily indicate nontrivial topology. Conversely, even
matching symmetry representations at every momentum need not establish global
equivalence to the target band representation~\cite{Cano2022}.

For an isolated group of $N_W$ bands, let $P(\bk)$ denote its spectral
projector. A symmetry-compatible, exponentially localized Wannier basis
realizes the prescribed band representation within this group if its
orthonormal cell-periodic Bloch sums $\tilde u_{n\bk}$ satisfy
\begin{equation}
  P_W(\bk)
  =\sum_{n=1}^{N_W}\ket{\tilde u_{n\bk}}\bra{\tilde u_{n\bk}}
  =P(\bk)
  \qquad\text{throughout the BZ}.
  \label{eq:wannier_exact_subspace}
\end{equation}
Exponential localization is tied to the existence of a globally analytic
Bloch frame~\cite{Brouder2007,Panati2007,Monaco2018,Cornean2017}. A genuine Wannier obstruction prevents
simultaneous satisfaction of exact spanning, the prescribed symmetry, and
exponential localization. It need not manifest as an incompatible little-group
representation at an individual momentum.

A finite-mesh calculation enforces exact spanning and symmetry at the sampled
momenta but does not by itself establish the corresponding global properties.
Mesh refinement and real-space localization checks provide numerical evidence
for the continuum construction; optimizer convergence alone is insufficient.
When auxiliary bands are included, Wannier representability concerns the
entire constructed subspace, not necessarily its occupied or frozen subset.

Two consequences fix how the construction relates to TQC and to symmetry
indicators~\cite{Po2017,Elcoro2021}.  First, the little-group irreps of a band
representation are determined by their values at the maximal $k$ points of the
space group (those whose little group is contained in no other little group)
through the compatibility relations, but not conversely: a mesh
that omits a maximal $k$ point (as the ZrSiS mesh of
\cref{sec:zrsis_benchmark} omits X, M, R, and A) cannot detect an irrep
mismatch located there.  A feasibility test intended as an indicator-equivalent
diagnosis must therefore use a mesh containing all maximal $k$ points, or check
\cref{eq:feasibility} at those points separately.  Second, the construction
distinguishes two failure modes.  An \emph{eigenvalue-detectable} obstruction
violates \cref{eq:feasibility} at some maximal $k$ point and is rejected before
any optimization; this is the information carried by symmetry indicators and
compatibility relations.  An \emph{eigenvalue-invisible}
obstruction~\cite{Cano2022,Po2018} passes \cref{eq:feasibility} everywhere
and appears only as a spread that grows without saturation under mesh
refinement, or, on a single mesh, as an optimization that drives a diagonal
overlap to zero (\cref{sec:guidedlog}), as for Chern bands~\cite{Thonhauser2006} and time-reversal-symmetric
$\mathbb Z_2$ Wannier functions~\cite{Soluyanov2011}.  Successful construction
with converged spread is constructive evidence that the manifold is equivalent
to the target band representation; the two failure modes are evidence of
obstruction only in combination with the mesh-refinement test, since a single
non-converged optimization may also reflect a poor initial gauge or a local
minimum.  The numerical realizations of both modes are collected in
\cref{sec:tqc_benchmark}.

A vanishing diagonal overlap need not reflect the ab initio data.  For an
isolated group the singular values of
$\Mt^{(\bk,\bb)}=U(\bk)^\dagger M^{(\bk,\bb)}U(\bk+\bb)$ equal those of
$M^{(\bk,\bb)}$ restricted to the group and are gauge invariant; they stay
near one whenever the mesh resolves the occupied subspace, for any band
topology, because the projector $P(\bk)$ is smooth across an open gap and a
band inversion redistributes orbital character within the group without
changing the subspace.  The diagonal, by contrast, is gauge dependent: a
permutation of the Wannier-gauge columns between neighboring mesh points
zeroes every diagonal of a unitary $\Mt$ even for $M^{(\bk,\bb)}=\idm{}$.
An obstruction forbids a continuous frame and therefore forces a frame jump
of order one on some edges, but no particular value of $\Mt_{nn}$: the
costliest edge, $\Mt_{nn}=-e^{-i\bb\cdot\bar\br_n}$, has unit modulus.  What
stops an optimization at $\Mt_{nn}\to0$ is the center term $\im\ln\Mt_{nn}$
of the spread, whose gradient scales as $|\Mt_{nn}|^{-1}$ and whose value
jumps at the branch cut (\cref{sec:guidedlog}).  Four distinct causes
lead there.  (i)~A poor initial gauge, whose descent path crosses the cut;
this is cured by transferring a converged gauge from another mesh through
the constrained gauges that exist on both (\cref{sec:gauge_transfer}):
the parallel-transport start of the $6\times6$ Kane--Mele MLWF stops on an
edge whose subspaces are well aligned, $\sigma_{\min}=\KMStallSigmaPairNsix$,
while the transferred start converges (\cref{sec:kanemele}); the
CsAu$_3$S$_2$ complement is the second example (\cref{sec:fragile}).
(ii)~A mesh too coarse to resolve the occupied subspace between neighboring
$k$ points, so that the singular values of $M^{(\bk,\bb)}$ themselves are small
and every gauge has small diagonals.  (iii)~A genuine obstruction of the
target, where every symmetric frame must jump: silicon $16d$ on odd meshes,
whose incompatibility at L the even meshes prove
(\cref{sec:tqc_benchmark}); its symmetric projection start already has
a diagonal overlap of $\SiStartMinDiagSixteenDMeshFive$ on the $5^3$ mesh,
on an edge whose subspaces are aligned to
$\sigma_{\min}=\SiStartSigmaPairSixteenDMeshFive$, against
$\SiStartMinDiagSixteenCMeshFive$ for the $16c$ start on the same mesh.
(iv)~A descent of the discretized spread that ends in the branch cut
without finding an interior stationary point: the functional is undefined
at a vanishing diagonal and jumps across the cut, so its infimum over the
gauge manifold need not be attained where it is smooth, and a descent that
stops at the cut with a nonzero gradient has found no minimum at all; the
spread it reaches is an upper bound on the infimum of the mesh.  The
unconstrained MLWF of the lattice Dirac model on $N\le8$ behaves this way
(\cref{sec:quartic_results}): the largest principal angle of every
mesh is exactly $\pi/N$ ($N\theta_{\max}=\QHZNThetaMaxNeight$), the edge
on which the $N=8$ localization stops has
$\sigma_{\min}=\QHZStallSigmaPairNeight$ ($\QHZStallSigmaPairNfour$ and
$\QHZStallSigmaPairNsix$ at $N=4$ and $6$), the gradient norm at the stop
is $\QHZStallGradNeight$ with a smallest diagonal of
$\QHZStallMinDiagNeight$, a gauge transferred from the converged
$16^3$ minimum stops at the same place, the converged minimizer of the
quartic spread, which has no logarithm, has a higher spread on each of
these meshes (\cref{sec:quartic_results}), and on the $12^3$ mesh an
interior minimum exists, with its smallest diagonal at
$\QHZMinDiagNtwelve$.  Two starts and one smooth competitor are evidence
that the infimum is approached only at the cut, not a proof.  A stall alone does not distinguish the four.  The
principal angles separate (ii) from the rest before any optimization,
gauge transfer separates (i), and a stall that survives both and persists
under mesh refinement is (iii) when the constrained target fails the
eigenvalue test or its unconstrained counterpart converges, and (iv) when
the stalled spread tracks a converging sequence of finer-mesh minima.  Case~(ii) is moreover detectable before any optimization: the
smallest singular value of $M^{(\bk,\bb)}$ restricted to the group over all
mesh edges, whose deficit from one is the per-edge contribution to the
gauge-invariant spread $\Omega_I$, is small only in that case, and the same quantity
decides whether the parallel-transport construction, which takes the polar
factor of these overlaps along a path, is well defined.  These singular
values are the cosines of the principal angles $\theta_i$ between the
occupied subspaces at the two ends of an edge, the angles
$0\le\theta_1\le\dots\le\theta_{N_W}\le\pi/2$ between successive
best-aligned pairs of directions, obtained from the singular value
decomposition of the overlap of any two orthonormal bases,
\begin{equation}
  \sigma_i(\bk,\bb)=\cos\theta_i(\bk,\bb),
  \qquad
  \Omega_I=\frac1{N_k}\sum_{\bk}\sum_{\bb}w_b\sum_{i=1}^{N_W}
  \bigl[1-\sigma_i(\bk,\bb)^2\bigr],
  \label{eq:subspace_angles}
\end{equation}
dimensionless and material independent, so no threshold has to be tuned:
once the mesh resolves the subspace, $\theta_{\max}(\bk,\bb)\propto h$
on every edge, with $h\sim1/N$ the spacing of an $N^d$ mesh, so
$1-\sigma_{\min}\propto h^2$ under refinement, and an edge whose angle
does not shrink with $h$, or approaches $\pi/2$, is
unresolved.  None of the stalls of \cref{sec:tqc_benchmark} is of this
type (\texttt{subspace\_angles} of \textsc{Wannier.jl}): for the lattice
Dirac model $\theta_{\max}=\pi/N$ exactly on every mesh, and for
Kane--Mele and silicon, whose occupied subspaces turn within a momentum
range narrower than the coarse spacings, $\theta_{\max}$ shrinks more slowly
than $h$ ($N\theta_{\max}$ grows from $\KMNThetaMaxNsix$ to
$\KMNThetaMaxNthirtysix$ between $N=6$ and $36$, and from
$\SiNThetaMaxMeshFour$ to $\SiNThetaMaxMeshTen$ between $4^3$ and $10^3$)
but stays below $\pi/3$ everywhere, with
$\sigma_{\min}\ge\SiSigmaMinMeshFour$ on the coarsest silicon mesh.  A band inversion
inside an open gap sets only a resolution scale, the momentum range over
which the occupied subspace rotates, and a mesh coarser than that scale
falls into case~(ii).  For an entangled window the subspace is itself
variational, the singular values of $\Mt$ are bounded by those of $M$ on
the window rather than equal to them, and the subspace choice adds a fourth
possible cause of a stall.
\end{remark}

\subsection{The constrained nature of the problem}
\label{sec:constrained}

The MV functional is \emph{not} invariant under the symmetry action on
arbitrary gauges that do not satisfy the intertwining condition.  For the
spatial part $\{S|\bv\}$ of a symmetry, the real-space map
$\br\mapsto S\br+\bv$ is a Euclidean isometry and therefore preserves the
central variance of each Wannier function.  The action used to impose the
constraint also contains the constant intra-multiplet unitary blocks of
$D$.  To expose their effect, define the real-space position matrices
$X^\alpha_{mn}=\langle w_{m\mathbf 0}|r_\alpha|w_{n\mathbf 0}\rangle$, so
$\bar r_{n\alpha}=X^\alpha_{nn}$.  Under a same-site orbital mixing
$w'_n=\sum_m w_mD_{mn}$,
\begin{equation}
  X^{\prime\alpha}=D^\dagger X^\alpha D,\qquad
  \bar r'_{n\alpha}=(D^\dagger X^\alpha D)_{nn}
  =\sum_{mp}D^*_{mn}X^\alpha_{mp}D_{pn},
  \label{eq:center_mixing}
\end{equation}
and hence, in general,
\begin{equation}
  \sum_n|\bar\br'_n|^2
  =\sum_{\alpha n}|(D^\dagger X^\alpha D)_{nn}|^2
  \ne \sum_{\alpha n}|X^\alpha_{nn}|^2.
  \label{eq:center_mixing_norm}
\end{equation}
Thus the center term uses only the diagonal in the \emph{current} Wannier
basis, but after mixing that diagonal contains both diagonal and off-diagonal
elements of the original position matrices.  This does not contradict
\cref{lem:diagonly}, which concerns the diagonals of the neighbor-overlap
matrices $\Mt^{(\bk,\bb)}$, not those of $X^\alpha$.  Hence (i)~when
$\Dt$ mixes Wannier functions within a multiplet, the principle of symmetric
criticality does not apply---the solution of \cref{eq:problem} is a
genuinely \emph{constrained} minimizer, in general not a stationary
point of the unconstrained functional; (ii)~symmetry
projection of the gradient is then essential because it removes a
nonzero symmetry-breaking component of the descent direction, whose size
is the symmetry-breaking force of \cref{rem:force}; (iii)~when every
$\Dt(g)$ only permutes Wannier functions up to phases (for example
$s$-like orbitals on one Wyckoff orbit, or a Kramers pair under $\Theta$
alone), each transformed function $g\,w_m$ has the spread of $w_m$, so
$\Omega$ is invariant under the symmetry action on all gauges, symmetric
criticality holds, and every stationary point of the constrained problem
is also one of the free problem.  In both cases
$\Omega_{\rm SAWF}\ge\Omega_{\rm MLWF}$, possibly strictly.
None of this affects the IBZ reduction: restricted to
intertwining gauges, the functional is exactly reproduced by IBZ data
(\cref{sec:overlap_reconstruction}), so minimizing over
$\{U(\ki)\}$ solves the
same constrained problem as full-mesh minimization with symmetry
projection---with fewer variables and exact symmetry at every iteration.

\begin{remark}[Symmetry-breaking force and one-step gain]
\label{rem:force}
\emph{Why not the ambient gradient.}  The ambient gradient
$G=\partial\Omega/\partial\overline U$ depends on how $\Omega$ is written off
the orthonormal manifold: adding $c\Tr(U^\dagger U-\idm{})$ leaves $\Omega$
unchanged on the manifold but shifts $G$ by $cU$.  More generally $G$ has a
component $US$ with $S$ Hermitian, normal to the manifold, which no
admissible gauge change can follow.  A ratio such as
$\|G-\Proj[G]\|_F/\|G\|_F$ therefore depends on the implementation; for
Ge$_4$Ru$_4$ it ranges over two orders of magnitude depending on which
gradient and projector are used.

\emph{Definition.}  Lifting the constraint makes the gauges at all
full-mesh points independent: the free manifold is
\cref{eq:manifold} at every $\bk$, with the scalar product
$\langle X,Y\rangle=N_k^{-1}\sum_{\bk}\mathrm{Re}\Tr[X(\bk)^\dagger Y(\bk)]$,
under which a unit step is a gauge change of unit root-mean-square size
per $k$ point.  At the expansion $U(\bk)=\kflag{f}[U(\ki)\LL(\bk)]$ of a
covariant gauge, the Riemannian gradient $\operatorname{grad}\Omega$ is the
orthogonal projection of $2N_kG$ onto the tangent space, where $G$ is the
Wirtinger gradient of \cref{lem:overlap_gradient},
$\delta\Omega=2\sum_{\bk}\mathrm{Re}\Tr[G(\bk)^\dagger\delta U(\bk)]$,
so that $\delta\Omega=\langle\operatorname{grad}\Omega,\delta U\rangle$ for
every tangent $\delta U$ (the implementation stores the real gradient
$2G$ directly).  The tangent projection at each $\bk$ is
\begin{equation}
  \mathcal T_U[Z]=U\,\tfrac12(U^\dagger Z-Z^\dagger U)
  +(P_{\rm inc}-UU^\dagger)\,Z\,(1-FF^\dagger),
  \label{eq:free_tangent}
\end{equation}
rotations $UA$ with $A$ anti-Hermitian plus subspace motions that keep the
frozen directions $F=U_f^\dagger$ of the Wannier space fixed and stay inside
the included bands $P_{\rm inc}$.  The
variations $\mathcal E[\delta U]$ generated by covariant tangent vectors
$\delta U(\ki)$ form a subspace, and its orthogonal projector is
\begin{equation}
  \Pi_{\rm sym}=\mathcal E\,\mathcal T\,\Proj\,W^{-1}\mathcal E^*,\qquad
  W=\mathcal E^*\mathcal E=|{\rm star}(\ki)|\ \text{on each IBZ block},
  \label{eq:sym_tangent_projector}
\end{equation}
with $\mathcal E^*$ the real adjoint of the expansion in \cref{eq:C2} (the
pullback of \cref{sec:gradient}) and $\Proj$ the little-group average
in \cref{eq:projector} at the representatives.  This splits
$\operatorname{grad}\Omega$ into an allowed part
$\Pi_{\rm sym}\operatorname{grad}\Omega$, the gradient of the
constrained problem, and a symmetry-breaking part
$(1-\Pi_{\rm sym})\operatorname{grad}\Omega$, which the constraint
forbids.  The norm of the allowed part is the stationarity residual of the
constrained problem; the symmetry-breaking force
\begin{equation}
  f_{\rm sb}=\bigl\lVert(1-\Pi_{\rm sym})\operatorname{grad}\Omega\bigr\rVert
  \label{eq:force_def}
\end{equation}
is the norm of the symmetry-breaking part.  Along the unit-norm direction
$v=-(1-\Pi_{\rm sym})\operatorname{grad}\Omega/f_{\rm sb}$ the directional
derivative is $d\Omega[v]=-f_{\rm sb}$: $f_{\rm sb}$ is the initial rate at
which $\Omega$ decreases, per unit root-mean-square gauge change, when the
constraint is lifted (along the unnormalized component the rate is
$-f_{\rm sb}^2$).  Both the metric and this normalization are part of the
definition; a finite-difference check of $d\Omega[v]$ against $-f_{\rm sb}$
fixes the convention unambiguously.  Bands
whose multiplet the state selection cuts stay excluded, because the IBZ data
do not reconstruct their overlaps on the star members
(\cref{sec:masking}).

\emph{Symmetric criticality.}  When every $\Dt(g)$ only permutes Wannier
functions up to phases, the gradient of the invariant $\Omega$ at a
symmetric gauge is itself symmetric, and $f_{\rm sb}$ vanishes identically,
at every covariant gauge and not only at convergence.  For the Kane--Mele
Kramers pair under $\Theta$ alone (\cref{sec:kanemele}) it vanishes in
the $\mathbb Z_2$ phase as well, although the free minimum lies lower
($\KMOmegaZtwoThetaNtwelve$ against $\KMOmegaMLWFNtwelve$ at $N=12$): no
first-order descent leaves the symmetric gauge, and the constraint cost of
this eigenvalue-invisible obstruction is not visible to a local slope.

\emph{One-step gain.}  The spread decrease $\Delta\Omega_1$ of a line search
along the symmetry-breaking direction, retracted onto the free manifold by the
frozen-subspace repair, adds the curvature: it is a lower bound on
$\Omega_{\rm SAWF}-\min\Omega$, and $\Delta\Omega_1/(\Omega_{\rm
SAWF}-\Omega_{\rm MLWF})$ is the fraction of the constraint cost reachable in
one step.  For the converged Ge$_4$Ru$_4$ Schur gauge, whose $d$-orbital
multiplets are mixed by $\Dt$, the stationarity residual is
$\GeRuStationarityResidual$~\AA$^2$ (the constrained problem is converged),
the symmetry-breaking force is $f_{\rm sb}=\GeRuBreakingForce$~\AA$^2$, and
the line search gains $\Delta\Omega_1=\GeRuOneStepGain$~\AA$^2$ at a step
of $\GeRuOneStepLength$, i.e.\ $\GeRuOneStepGainPercent\%$ of the constraint cost
$\GeRuConstraintCost$~\AA$^2$: the slope is sizable but stiff, and most of
the cost requires the full unconstrained optimization.  Both quantities are
computed by \texttt{symmetry\_cost} of \textsc{Wannier.jl}.
\end{remark}

\subsection{The symmetry-intertwining projector}
\label{sec:projector}

The constraints in \crefrange{eq:C1}{eq:C1p} are ($\mathbb R$-)linear
in $U$; their solution space is the image of the group average
\begin{equation}
  \Proj_{\ki}[X]\equiv\frac1{N_h}\sum_{g\in G_{\ki}}
  d(g,\ki)\;\kflag{g}\bigl[X\,\Dt(g^{-1},\ki)\bigr]
  \label{eq:projector}
\end{equation}
($N_h=|G_{\ki}|$ over coset representatives); for a unitary little
group this reduces to the familiar average
\begin{equation*}
  \Proj_{\ki}[X]=\frac1{N_h}\sum_{\hh\in G_{\ki}}
  d(\hh,\ki)\,X\,\Dt(\hh^{-1},\ki).
\end{equation*}

\begin{proposition}[Coset-representative independence]
\label{prop:welldef}
Each summand of \cref{eq:projector} is invariant under
$g\to t_\bR\,g$; the average is therefore well defined.
\end{proposition}
\begin{proof}
$d(t_\bR g,\ki)=e^{-i\ki\cdot\bR}d(g,\ki)$ by \cref{lem:latt};
this factor stands outside $\kflag{g}$ and is not conjugated.  For the
right factor, $(t_\bR g)^{-1}=g^{-1}t_{-\bR}=t_{-S_g^{-1}\bR}\,g^{-1}$ by
\cref{lem:latt}, so every center-bookkeeping vector $\bR_m$ in
\cref{eq:Dtdef} shifts by $-S_g^{-1}\bR$ and
\begin{equation*}
  \Dt((t_\bR g)^{-1},\ki)
  =e^{+i\ki\cdot S_g^{-1}\bR}\,\Dt(g^{-1},\ki)
  =e^{+i(S_g\ki)\cdot\bR}\,\Dt(g^{-1},\ki)
  =e^{+i\epsilon_g\ki\cdot\bR}\,\Dt(g^{-1},\ki),
\end{equation*}
with $\epsilon_g=+1$ for unitary $g$ ($S_g\ki=\ki+\bG$) and
$\epsilon_g=-1$ for antiunitary $g$ ($S_g\ki=-\ki+\bG$); the
reciprocal-lattice vector drops out against $\bR$.  Inside
$\kflag{g}$ this phase becomes $e^{+i\ki\cdot\bR}$ in both cases
(unchanged for unitary $g$, conjugated for antiunitary $g$), and cancels
the left factor $e^{-i\ki\cdot\bR}$.  (A shift by $-\bR$ instead of
$-S_g^{-1}\bR$ would give the right phase for unitary $g$ but leave a
factor $e^{-2i\ki\cdot\bR}$ for antiunitary $g$.)  The implementation
computes $\Dt(g^{-1},\ki)$ from the translations of the stored inverse
element and its exact lattice correction, so it uses the geometric
$\bR_m(g^{-1})$ directly.
\end{proof}

\begin{proposition}[Projector property]
\label{prop:projector}
On a band space closed under $G_{\ki}$ (all $d(g,\ki)$ unitary):
(a)~$\Proj[X]$ satisfies \crefrange{eq:C1}{eq:C1p} for every $X$;
(b)~if $X$ satisfies them, $\Proj[X]=X$; hence $\Proj^2=\Proj$;
(c)~$\Proj$ is self-adjoint with respect to the real inner product
$\langle X,Y\rangle=\mathrm{Re}\Tr(X^\dagger Y)$. Thus $\Proj$ is the
orthogonal projector onto the intertwiner subspace, and---the constraints
being linear---the same $\Proj$ projects tangent vectors onto its tangent
space.
\end{proposition}
\begin{proof}
(a),(b)~For fixed $g'\in G_{\ki}$,
$d(g')\,\kflag{g'}[\Proj[X]\,\Dt(g'^{-1})]
=\frac1{N_h}\sum_g d(g'g)\,\kflag{g'g}[X\,\Dt((g'g)^{-1})]
=\Proj[X]$, by rearrangement of the sum, the magnetic composition
rules, and the phase cancellation of
\cref{prop:welldef}. If $X$ satisfies the intertwining condition,
each term equals $X$.
(c)~Substitute $g\to g^{-1}$ in the sum; unitarity of $d$ and $\Dt$
and $\mathrm{Re}\Tr(\overline{A}^\dagger\overline{B})
=\mathrm{Re}\Tr(A^\dagger B)$ give
$\langle\Proj[X],Y\rangle=\langle X,\Proj[Y]\rangle$ term by term
(for antiunitary $g$ the real part is essential: the feasible set is
a real, not complex, subspace).
\end{proof}

\paragraph{Intertwining residual.}
The distance of a gauge from the feasible set is measured by
\begin{equation}
  r_{\mathrm{int}}[U]\equiv\max_{\ki}\bigl\lVert U(\ki)-\Proj_{\ki}[U(\ki)]\bigr\rVert_F,
  \label{eq:intertwining_residual}
\end{equation}
which vanishes exactly for an intertwining gauge.  The full-mesh gauge is
reconstructed from the irreducible $k$ points through the lookup table, so
intertwining there is equivalent to covariance of the whole gauge field,
$U(g\bk)$ being fixed by $U(\bk)$ through $d$ and $\Dt$; the intertwining
residual is therefore also the covariance residual of the gauge.  We use
``intertwining residual'' for the gauge and reserve ``covariance residual''
for interpolated operators and their hoppings, whose symmetry defect it
bounds.

\subsection{Band-space masking: truncated multiplets carry no
intertwining weight}
\label{sec:masking}

In practice the state-selection criterion may cut through a degenerate multiplet
at some $\ki$: the stored $d(\hh,\ki)$, computed on the selected
band space only, is then \emph{not} unitary---the rows and columns
belonging to the truncated multiplet are contractions, because part of
the multiplet's weight was rotated outside the band space. Call these the
\emph{symmetry-broken bands}. The following proposition shows that an
intertwining gauge provably carries no weight on them, so they can (and
must) be masked.

\begin{proposition}[Masking]
\label{prop:masking}
Let the band space at $\ki$ be arbitrary and let $d(\hh,\ki)$ be the
corresponding restricted representation matrices, and suppose
$U$ satisfies \cref{eq:C1} with $\Dt$ unitary. Define
\begin{equation}
  Q\equiv\frac1{N_h}\sum_{\hh\in G_{\ki}}
  d(\hh,\ki)^\dagger\,d(\hh,\ki),
  \qquad 0\preceq Q\preceq \idm{N_b} .
  \label{eq:Qdef}
\end{equation}
Then $U^\dagger(\idm{N_b}-Q)\,U=0$; consequently the range of $U$ lies in
the eigenvalue-one eigenspace $\ker(\idm{}-Q)$, the largest
$G_{\ki}$-invariant subspace of the band space.  In particular $U$
vanishes on every energy multiplet on which $Q$ is a strict contraction
(the symmetry-broken bands).
\end{proposition}
\begin{proof}
From \cref{eq:C1}, $d(\hh)U=U\Dt(\hh)$, so
$U^\dagger d(\hh)^\dagger d(\hh)U
=\Dt(\hh)^\dagger U^\dagger U\,\Dt(\hh)=\idm{N_W}$ for every $\hh$;
averaging gives $U^\dagger QU=\idm{N_W}=U^\dagger U$, i.e.\
$U^\dagger(\idm{}-Q)U=0$ with $\idm{}-Q\succeq0$. Hence
$(\idm{}-Q)^{1/2}U=0$, so $U$ has no component in the strict-support
of $\idm{}-Q$.  Since $0\preceq Q\preceq\idm{}$, a unit vector $v$ has
$v^\dagger Qv=1$ exactly when $\|d(\hh)v\|=1$ for every $\hh$, i.e.\ when
every $d(\hh)v$ stays inside the band space; the span of such vectors is
the largest invariant subspace.  $Q$ is block diagonal over energy
multiplets (\cref{prop:dprops}) and equals $\idm{}$ on
multiplets fully inside the band space (unitary blocks).  On the retained
part of a cut multiplet that carries a single irreducible
(co)representation, $Q$ is a strict contraction: an eigenvalue-one vector
would generate a nonzero invariant subspace inside the retained part,
contradicting irreducibility.
\end{proof}

The strict contraction can fail when the cut passes through an accidental
degeneracy of inequivalent irreducible (co)representations.  For example, a
twofold subspace of the space of $d(s)=\mathrm{diag}(1,1,-1)$ spanned by
$(\mathbf e_1\pm\mathbf v)/\sqrt2$ with $\mathbf v=(\mathbf e_2+\mathbf
e_3)/\sqrt2$ has compressed representation $d(s)=\tfrac12\bigl(\begin{smallmatrix}1&1\\1&1\end{smallmatrix}\bigr)$: both rows have
norm $1/\sqrt2$, yet $Q$ has eigenvalues $1/2$ and $1$, and the eigenvalue-one
vector $\mathbf e_1$ is a valid invariant direction.  A mask built from row
norms alone would discard it.  The implementation therefore flags
bands from the row and column norms of the $d(\hh,\ki)$, as the cheap
detector.  When the IBZ eigenvalues are supplied it extends the flag to whole
energy multiplets (symmetry breaks multiplet-wise; this makes the detection
robust to representation-matrix noise near the threshold); the production
reader instead removes that noise beforehand by the load-time cleaning of
\cref{sec:repnoise}.  On each multiplet whose bands are all flagged---an
energy multiplet, or without eigenvalues a connected component of the bands
coupled by the $d(\hh,\ki)$---it then examines the spectrum of the $Q$ block
(with $\overline{d^\dagger d}$ for antiunitary $\hh$, which act on
$\overline{U}$).  Eigenvalues within $10^{-4}$ of one are kept; every
other eigenvalue belongs to a truncated direction and is dropped whatever
its value, provided it lies at least $10^{-2}$ below one, so that
representation noise $\epsilon$ moves the kept eigenvectors by only
$O(\epsilon/10^{-2})$.  The kept eigenvectors must then span a subspace that
every $d(\hh,\ki)$ maps into itself to a relative $10^{-3}$; that subspace
is retained.  (In the example above, $Q$ has eigenvalues $1$ and $1/2$ and
$\mathbf e_1$ is retained; the same holds for a retained pair with
eigenvalues $1$ and $0.95$, where a rule asking the dropped eigenvalues to
be small would lose the exact invariant direction.)  If an eigenvalue falls
inside the window $(1-10^{-2},1-10^{-4})$, or the invariance test fails,
the multiplet is masked in full and a warning is issued: the data cannot
separate a slightly truncated direction from a noisy invariant one, and
this masking is conservative, not a proof that no intertwining gauge exists
on these bands.  Multiplets
with an unflagged band are untouched, so for every band space without cut
accidental degeneracies the retained space is the coordinate mask of the
row-norm test.  The retained space has projector $\Pi_{\ki}$.  The projector
first applies $\Pi_{\ki}$ to $X$, then the group average
in \cref{eq:projector} with $d\to\Pi d\,\Pi$ ($\Pi d\,\overline\Pi$ for
antiunitary $\hh$); restricted to the retained space
the $d$ blocks are unitary, so a single group average is idempotent.
\Cref{prop:masking} guarantees that the exact spectral
restriction, keeping the eigenvalue-one eigenspace of $Q$, loses no
intertwining gauge.  The rule actually applied is more conservative: it
also drops an eigenvalue inside the ambiguity window, which on exact data
can be a valid invariant direction (an eigenvalue $0.994$ of $Q$, say,
arising from an accidental degeneracy cut at a small angle).  Masking is
therefore a safe restriction, never a certificate.  The feasibility count
in \cref{eq:feasibility} is evaluated on the retained space (an intertwiner
has no weight elsewhere), so a count that fails only after masking signals
a window that cuts a multiplet, to be enlarged or resolved, rather than an
obstruction of the full band space; the implementation says so in its
error message.

\paragraph{Fixed iteration count and exact linearity.}
With numerically noisy $d$ matrices, of noise level $\epsilon$, the masked
average $\Avg$ is idempotent only up to $O(\epsilon)$: its spectrum
clusters within $O(\epsilon)$ of $1$ on the intertwiner subspace and of
$0$ on its complement.  Its iterates do not converge to a projector as
$m\to\infty$: an eigenvalue $1-\epsilon$ decays as $(1-\epsilon)^m$, and one
above $1$ grows.  For $1\ll m\ll1/\epsilon$, however, the complement
cluster is suppressed as $O(\epsilon^m)$ while the intertwiner cluster
moves by only $O(m\epsilon)$, so $\Avg^m$ is then an $O(m\epsilon)$
approximation of the orthogonal projector onto the intertwiner subspace.
The implementation therefore applies
$\Avg$ a \emph{fixed} number of times,
$\Proj=\Avg^{m_0}\circ\Pi$, with $m_0$ probed \emph{once at
build time} by iterating on a fixed test vector until the change per
iteration stops shrinking (at most 30 iterations), which occurs at the
noise floor, well inside this window.
Fixing $m_0$ is not a detail: it keeps $\Proj$ an \emph{exactly
linear} (input-independent) map, so the composed objective
$\Omega\circ\mathrm{expand}\circ\Proj$ is an exactly differentiable
function of the raw parameters, and its gradient is obtained by
applying the adjoint of $\Proj$ to the pulled-back gradient.  The
implementation applies $\Proj$ itself, which is self-adjoint for exact
representation data (\cref{prop:projector}) and up to
$O(\epsilon)$ otherwise; the directional finite-difference checks bound the
resulting gradient error at the data noise floor.
An input-dependent iteration count (e.g.\ ``average until converged'')
would make the composition only approximately differentiable---the
effective map would change discontinuously with its argument---and
measurably degrades quasi-Newton convergence.

\subsection{Intertwining-preserving retractions}
\label{sec:retraction}

Feasible iterates (the gauge matrices $U(\ki)$ produced at successive steps
of the optimizer) must stay on the intersection of the Stiefel
manifold in \cref{eq:manifold} with the intertwiner subspace. The
retraction of choice is the polar (L\"owdin) one:

\begin{proposition}[Polar retraction preserves intertwining]
\label{prop:polar}
If $Z\in\mathbb C^{N_b\times N_W}$ has full column rank $N_W$, satisfies
the intertwining relations in \crefrange{eq:C1}{eq:C1p}, and $Z=QP$ is
its thin polar decomposition, with
$P=(Z^\dagger Z)^{1/2}\succ0$ and $Q=ZP^{-1}$, then $Q$ is semi-unitary
and satisfies the same intertwining relations.  The target-space factor
$P$ is correspondingly invariant: $\Dt P\Dt^{-1}=P$ for a unitary
symmetry and $\Dt\overline P\Dt^{-1}=P$ for an antiunitary one.
\end{proposition}
\begin{proof}
Unitary $\hh$: $d\,Z\,\Dt^{-1}=Z$ gives
$(dQ\Dt^{-1})(\Dt P\Dt^{-1})=QP$; $dQ\Dt^{-1}$ is semi-unitary and
$\Dt P\Dt^{-1}\succ0$; uniqueness of the polar decomposition forces
both factors to coincide with $Q$ and $P$. Antiunitary $\ah$:
$d\,\overline{Z}\,\Dt^{-1}=Z$ gives
$(d\,\overline{Q}\,\Dt^{-1})(\Dt\overline{P}\,\Dt^{-1})=QP$ with the
same two structural properties ($\overline{P}\succ0$), and uniqueness
applies again.
\end{proof}

Consequently a step $U\to U+\tau\,\Xi$, with $\Xi$ tangent to the
intertwiner subspace, remains in that subspace after the polar retraction.
QR-based
retractions do \emph{not} commute with the symmetry action---the
Gram--Schmidt pivot order is not equivariant---and leak symmetry;
they are avoided (or must be followed by $\Proj$ $+$ polar cleanup).
The frozen condition is restored by the DLL $(X,Y)$ frozen-subspace
repair \cite{Damle2019}. For a trial
$U=(U_f^{\mathsf T},U_r^{\mathsf T})^{\mathsf T}$, define the block
embedding
$\mathcal E(Y)=\begin{psmallmatrix}\idm{N_f}&0\\0&Y\end{psmallmatrix}$
and choose
\begin{align}
  Y_\star&\in
  \underset{Y^\dagger Y=\idm{N_W-N_f}}{\operatorname{arg\,min}}
  \left\|UU^\dagger-\mathcal E(Y)\mathcal E(Y)^\dagger\right\|_F^2,
  \nonumber\\
  X_\star&=\operatorname{polar}\!\left[\mathcal E(Y_\star)^\dagger U\right]
  \in\underset{X^\dagger X=\idm{N_W}}{\operatorname{arg\,min}}
  \left\|U-\mathcal E(Y_\star)X\right\|_F^2,
  \qquad
  U_{\rm rep}=\mathcal E(Y_\star)X_\star .
  \label{eq:DLLrepair}
\end{align}
The columns of $Y_\star$ are the $N_W-N_f$ leading eigenvectors of
$U_rU_r^\dagger$. Since $\mathcal E(Y_\star)^\dagger
\mathcal E(Y_\star)=\idm{N_W}$ and $X_\star$ is unitary,
$U_{\rm rep}^\dagger U_{\rm rep}=\idm{N_W}$ and the first $N_f$ rows
obey $(U_{\rm rep})_f(U_{\rm rep})_f^\dagger=\idm{N_f}$.
Thus this is a prescribed map to the admissible set, not necessarily a
unique metric projection; we consequently call it a \emph{repair}.
Performed blockwise, it also preserves intertwining. Indeed,
symmetry compatibility of the frozen subspace gives
$d(g)=d_f(g)\oplus d_r(g)$ on the frozen/remaining row split.  The
intertwining condition then implies
\begin{equation}
  d_r(g)\,\kflag{g}[U_r]=U_r\Dt(g),\qquad
  d_r(g)\,\kflag{g}[U_rU_r^\dagger]d_r(g)^\dagger
  =U_rU_r^\dagger .
  \label{eq:Ur_covariance}
\end{equation}
Thus the spectral projectors used to construct $Y_\star$ from the range of $U_r$ are
symmetry adapted (for unitary $g$, the second relation is ordinary
commutation). In practice:
DLL frozen-subspace repair, then $\Proj$, then polar---the composition is
idempotent on the feasible set and contracts small violations. The
same uniqueness argument makes the L\"owdin orthonormalization of the
intertwining projections an intertwining initial gauge
(\cref{sec:init}).

\paragraph{The projected $X$--$Y$ route versus the Schur route.}
\label{sec:xy_projection}
The two parametrizations of the benchmarks enforce the constraints in
different ways, and only the Schur route enforces all of them exactly for
every parameter value.  The projected $X$--$Y$ route optimizes $(X,Y)$ on
their Stiefel manifolds, decodes the semiunitary gauge $U=\mathcal E(Y)X$,
which contains the frozen subspace ($\mathcal E$ is the block embedding of
\cref{eq:DLLrepair}), and evaluates $\Omega$ at the covariant gauge
$\Proj[U]$; the gradient is projected by the same $\Proj$ before the $X$--$Y$
chain rule.  Being linear, $\Proj$ does not preserve the two nonlinear
constraints: $U^\dagger U=\idm{}$ does not imply
$\Proj[U]^\dagger\Proj[U]=\idm{}$ (for the scalar real-structure projector
$\Proj[z]=\mathrm{Re}\,z$, $|\Proj[e^{i\theta}]|^2=\cos^2\theta$), and the same
holds for frozen inclusion.  $\Proj[U]$ is exactly feasible only where
$\mathcal E(Y)X$ is already covariant.  A polar factor after $\Proj$ would
restore semiunitarity without losing covariance (\cref{prop:polar}),
but not frozen inclusion; adding the blockwise repair
in \cref{eq:DLLrepair} would make every decoded gauge feasible, at the cost of
differentiating an eigendecomposition and a polar factor at every step.  We
do not do this.  In practice the iterates stay close to the feasible set: the Ge$_4$Ru$_4$ gauges of both projected $X$--$Y$ workflows, checked
directly without any repair, have $\max_{\ki}\|U^\dagger U-\idm{}\|_F
\le\GeRuOrthoResidualXYBound$ and frozen residual
$\le\GeRuFrozenResidualXYBound$ after 100 iterations.  This is an observed
property of the trajectory, not a guarantee.  The defect is second order in
the distance $R\equiv(\idm{}-\Proj)[U]$ of the decoded gauge from the
covariant subspace: for any semiunitary $U$, writing $W=\Proj[U]$ and
using that $W$ intertwines, $W^\dagger R$ lies in the complement of the
$\Dt$-conjugation average $\Proj_W$, and applying $\Proj_W$ to
$U^\dagger U=\idm{}$ gives
\begin{equation}
  \Proj[U]^\dagger\Proj[U]=\idm{}-\Proj_W[R^\dagger R],
  \qquad
  \Proj[U]_f\Proj[U]_f^\dagger=\idm{f}-\Proj_f[R_fR_f^\dagger],
  \label{eq:xy_defect}
\end{equation}
with $\Proj_f$ the $d_f$-conjugation average on the frozen block.  The
smallest example shows both defects at once: $N_b=N_W=2$, $N_f=1$,
$d=\Dt=\mathrm{diag}(1,-1)$ for an order-two symmetry, and the unitary,
frozen-inclusive rotation
$U(\theta)=\bigl(\begin{smallmatrix}\cos\theta&-\sin\theta\\
\sin\theta&\cos\theta\end{smallmatrix}\bigr)$.  The group average kills the
off-diagonal entries,
\begin{equation}
  \Proj[U(\theta)]=\cos\theta\,\idm{2},\qquad
  \Proj[U]^\dagger\Proj[U]=\cos^2\theta\,\idm{2},\qquad
  \Proj[U]_f\Proj[U]_f^\dagger=\cos^2\theta,
\end{equation}
so the decoded gauge is neither semiunitary nor frozen inclusive for any
$\theta\ne0$ (at $\theta=0.3$ the Frobenius defects are $0.1235$ and
$0.0873$), and the spread evaluated at $\Proj[U]$ is not the constrained
functional on the manifold.  Here $R=(\idm{}-\Proj)[U]$ has
$R^\dagger R=\sin^2\theta\,\idm{2}$, as \cref{eq:xy_defect} requires.  A step of
size $s$ away from a covariant gauge therefore costs $O(s^2)$ in both
constraints, never $O(s)$, which is why the residuals above stay small; but
the decoded gauge is exactly feasible only on the covariant subspace
itself, and an iterate or line-search trial at finite distance from it is
not.  The Schur parametrization of \cref{sec:schur} has no such
defect: its decoded gauge is an intertwiner for every parameter value, so
semiunitarity and frozen inclusion are imposed on the intertwiner manifold
itself and never projected.  We therefore use the projected
$X$--$Y$ route as the reference and validation path, check the constraints of
every returned gauge, and state the exactness guarantees---semiunitarity,
frozen inclusion, and covariance at every iterate---for the Schur route
(\cref{sec:schur}), whose decoded gauge satisfies all three by
construction and whose optimization applies no symmetry projection.

\section{Wannier-space overlap reconstruction and IBZ-factorized evaluation}
\label{sec:overlap_reconstruction}

Two evaluations of the constrained functional are maintained, and they
differ in which overlaps they reconstruct.
The \emph{full-mesh reference evaluation} materializes full-mesh objects from IBZ inputs:
it expands the gauge by \cref{eq:C2}, rebuilds the band-space overlaps $M$
by \cref{eq:Mreconstruction}, which hold
for any gauge and use the $N_b$-dimensional little-group matrices
$d(\hh,\kb)$ (\cref{sec:Mreconstruction}), and runs the plain
full-mesh formulas. It shares all inputs with the factorized evaluation but none of
the small-matrix reconstruction shortcuts, which makes it the authoritative
cross-check. The \emph{IBZ-factorized evaluation} instead rebuilds the
Wannier-space overlaps $\Mt=U^\dagger MU$, the only overlaps the objective
reads, directly from their IBZ values.  This requires a covariant gauge
(\cref{ass:sawf}); in exchange, star members are reached through
cheap block-monomial $N_W$-dimensional expansion matrices, and no
band-dimension object is ever formed outside the IBZ. This section proves the
exact overlap-reconstruction identity underlying the factorized evaluation,
derives the gradient of both evaluations, and proves their equivalence.

The reference evaluation provides independent validation and the factorized
ones are the production variants (\cref{tab:workflows}).  Because
$\Proj$ is linear, the projected $X$--$Y$ gauge is semi-unitary and
frozen-inclusive only up to the square of its distance from the covariant
subspace, \cref{eq:xy_defect}, whereas
the Schur gauge is both exactly, for every parameter value
(\cref{sec:xy_projection}).  On the Ge$_4$Ru$_4$ benchmark the spread
values of the two evaluations differ by $\GeRuEvaluationSpreadDiff$~\AA$^2$
and their relative gradients by $\GeRuEvaluationGradDiff$; these identities
are stringent tests of the treatment of nonsymmorphic phases, reciprocal-cell
wraps, antiunitary conjugations, and representation conventions.

\subsection{Full-mesh reference evaluation and overlap-space gradients}
\label{sec:reference_eval}

For every mesh point $\bk$ and shell vector $\bb$, the reference evaluation assembles
$U(\bk)$ by \cref{eq:C2}, $M^{(\bk,\bb)}$ by
\cref{eq:Mreconstruction} (cacheable), forms
$\Mt^{(\bk,\bb)}=U(\bk)^\dagger M^{(\bk,\bb)}U(\bk+\bb)$, and
evaluates \crefrange{eq:centers}{eq:omega} over the full mesh.

For real $\Omega$ define the Wirtinger gradient
$G\equiv\partial\Omega/\partial\overline{U}$ entrywise, so that
$\delta\Omega=2\,\mathrm{Re}\Tr(G^\dagger\delta U)$. On each mesh link,
the corresponding local overlap-space gradient is
$K\equiv\partial\Omega/\partial\overline{\Mt}$.  The convention and the
general matrix pullback rule are collected in
\cref{sec:complex_calculus}. Because $\Omega$ reads only
the diagonals of the $\Mt$'s, these gradients are diagonal:

\begin{lemma}[Local overlap-space gradient]
\label{lem:overlap_gradient}
For each mesh link $(\kf,\bb_f)$,
\begin{equation}
  K^{(\kf,\bb_f)}
  \equiv\frac{\partial\Omega}{\partial\overline{\Mt^{(\kf,\bb_f)}}}
  =\frac{w_b}{N_k}\,
  \diag_n\!\Bigl[-\,t_n^{(\kf,\bb_f)}
  +i\,\frac{q_n^{(\kf,\bb_f)}}{\overline{t_n^{(\kf,\bb_f)}}}\Bigr],
  \qquad
  q_n^{(\kf,\bb_f)}\equiv\im\ln t_n^{(\kf,\bb_f)}
  +\bb_f\cdot\bar\br_n .
  \label{eq:overlap_gradient}
\end{equation}
\end{lemma}
\begin{proof}
With $z=t_n\ne0$ and on a fixed local logarithm branch,
$\im\ln z=(\ln z-\ln\bar z)/(2i)$.  Treating $z$ and $\bar z$ as
independent Wirtinger variables therefore gives
$\partial(-|z|^2)/\partial\bar z=-z$ and
$\partial(\im\ln z)/\partial\bar z=i/(2\bar z)$; hence
$\partial(\im\ln z)^2/\partial\bar z=i\,\im\ln z/\bar z$; the center
term $-\sum_n|\bar\br_n|^2$ contributes, via \cref{eq:centers},
$-2\bar\br_n\cdot(-\frac{w_b}{N_k}\bb_f)\,\frac{i}{2\bar z}
=\frac{w_b}{N_k}(\bb_f\cdot\bar\br_n)\,\frac{i}{\bar z}$. Summing the
three pieces yields \cref{eq:overlap_gradient}; off-diagonal derivatives vanish.
\end{proof}

Each $\Omega$ term $(\bk,\bb)$ touches the two gauges $U(\bk)$ and
$U(\bk+\bb)$, so the full-mesh gradient is
\begin{equation}
  G(\bk)=\sum_{\bb}\Bigl[
  M^{(\bk,\bb)}\,U(\bk{+}\bb)\,K^{(\bk,\bb)\dagger}
  +M^{(\bk-\bb,\bb)\dagger}\,U(\bk{-}\bb)\,K^{(\bk-\bb,\bb)}
  \Bigr].
  \label{eq:reference_gradient}
\end{equation}

\begin{lemma}[Merged $\pm\bb$ form]
\label{lem:merge}
Since the shell contains $-\bb$ with the same weight, the two sums in
\cref{eq:reference_gradient} are equal, and
$G(\bk)=2\sum_{\bb}M^{(\bk,\bb)}\,U(\bk{+}\bb)\,K^{(\bk,\bb)\dagger}$.
\end{lemma}
\begin{proof}
In the fixed gauge the Hermiticity pair
$M^{(\bk-\bb,\bb)\dagger}=M^{(\bk,-\bb)}$ holds exactly
(\cref{sec:hermpair}), hence
$t_n^{(\bk,-\bb)}=\overline{t_n^{(\bk-\bb,\bb)}}$ and
$q_n^{(\bk,-\bb)}=-q_n^{(\bk-\bb,\bb)}$, so
$K^{(\bk-\bb,\bb)}=K^{(\bk,-\bb)\dagger}$ (diagonal matrices). The
second sum of \cref{eq:reference_gradient} becomes
$\sum_\bb M^{(\bk,-\bb)}U(\bk{-}\bb)K^{(\bk,-\bb)\dagger}$, which
after $\bb\to-\bb$ equals the first. Implementing both forms once and
comparing is a free end-to-end test of the Hermiticity-pair identity
through the whole assembly chain.
\end{proof}

\Cref{eq:reference_gradient} defines an auxiliary gradient
$G(\kf)=\partial\Omega/\partial\overline{U(\kf)}$ at every full-mesh point,
temporarily treating the reconstructed gauges $U(\kf)$ as independent for the
purpose of differentiation.  They are not independent optimization
variables: all members $\kf\in\star(\ki)$ are generated from the single IBZ
gauge $U(\ki)$ by \cref{eq:C2}.  The gradient with respect to that actual
IBZ variable therefore follows by pulling back and summing the auxiliary
gradients over its star, and then applying the constraint projection:
\begin{equation}
  G_{\mathrm{ref}}(\ki)
  =\Proj_{\ki}\Bigl[\ \sum_{\kf\in\star(\ki)}
  \kflag{f}\bigl[G(\kf)\bigr]\;\LL(\kf)^{\dagger}\Bigr],
  \qquad \LL(\kf)=\Dt\bigl(\ghz^{-1}(\kf),\ki\bigr).
  \label{eq:reference_pullback}
\end{equation}
There is one $G_{\mathrm{ref}}(\ki)$ for each of the $N_I$ independent IBZ
gauges.  The reference evaluation computes the raw gradient contributions at all
$N_k$ points, although they may be accumulated into
$G_{\mathrm{ref}}(\ki)$ without storing every $G(\kf)$; it never optimizes the
full-mesh gauges independently.  It runs the heavy $N_b$-dimensional matrix
products on all $N_k$ points---a factor $N_k/N_I$ more than the factorized
evaluation---and stores the reconstructed full-mesh gauges.

\subsection{The exact overlap-reconstruction identity}
\label{sec:overlap_reconstruction_identity}

Fix a mesh link $(\kf,\bb_f)$; let $\ki$ be the IBZ representative of
$\kf$ with entry $\ghz(\kf)$, $\bb_i$ as in \cref{eq:bi} (with the
sign flip for antiunitary entries), $\kb$ the IBZ representative of
$\ki+\bb_i$, and $(\hh,\bR)$ from the Seitz decomposition
in \cref{eq:seitzdecomp}. Using the expansion matrix $\LL$ defined in
\cref{eq:C2}, the two neighbor-endpoint factors are
\begin{equation}
  \LL(\ki{+}\bb_i)
  \equiv\Dt\bigl(\ghz^{-1}(\ki{+}\bb_i),\kb\bigr),\qquad
  \LL(\kf{+}\bb_f)
  \equiv\Dt\bigl(\ghz^{-1}(\kf{+}\bb_f),\kb\bigr),
  \label{eq:LRfactors}
\end{equation}
whose arguments identify the endpoints of the IBZ and full-mesh
links, respectively. Define the composite expansion matrix
\begin{equation}
  \RR(\kf,\bb_f)\equiv
  \kflag{b_i}\!\Bigl[\,\LL(\ki{+}\bb_i)^{\dagger}\;
  \kflag{h}\!\bigl[\Dt(\hh^{-1},\kb)^{\dagger}\;
  \LL(\kf{+}\bb_f)\bigr]\Bigr],
  \label{eq:Rdef}
\end{equation}
which reduces, when $\ghz(\kf)$, $\ghz(\ki{+}\bb_i)$, and $\hh$ are all
unitary, to
$\RR(\kf,\bb_f)=\LL(\ki{+}\bb_i)^{\dagger}\Dt(\hh,\kb)
\LL(\kf{+}\bb_f)$, using
$\Dt(\hh^{-1})^{\dagger}=\Dt(\hh)$ up to the matched projective phase
(folded into $\varphi$). All $\LL$ factors and $\RR(\kf,\bb_f)$ are
block monomial with
block size $\le s_{\max}$ (\cref{sec:Dtilde}).

\begin{theorem}[Exact overlap reconstruction]
\label{thm:overlap_reconstruction}
Under \cref{ass:sawf},
\begin{equation}
  \boxed{\;
  \Mt^{(\kf,\bb_f)}
  = e^{-i\varphi(\kf,\bb_f)}\;
    \kflag{f}\!\Bigl[\LL(\kf)^{\dagger}\;\Mt^{(\ki,\bb_i)}\;
    \RR(\kf,\bb_f)\Bigr],
  \qquad
  \varphi=\bb_f\cdot\bv_0+(-1)^{\theta_f+\theta_{b_i}+\theta_h}\,\kb\cdot\bR ,\;}
  \label{eq:overlap_reconstruction}
\end{equation}
with the antiunitarities $\theta_f$, $\theta_{b_i}$, $\theta_h$ of
\cref{eq:Mreconstruction} and the
double-group sign of \cref{eq:seitzdecomp} folded into $\varphi$. When
$\ghz(\kf)$, $\ghz(\ki{+}\bb_i)$, and $\hh$ are all unitary,
$\Mt^{(\kf,\bb_f)}
=e^{-i\varphi}\LL(\kf)^{\dagger}\,\Mt^{(\ki,\bb_i)}\,
\RR(\kf,\bb_f)$.
\end{theorem}
\begin{proof}
We give the unitary chain in full; each antiunitary factor adds one
entrywise conjugation of everything computed to its right, which is
exactly the flag placement in
\crefrange{eq:Rdef}{eq:overlap_reconstruction}.
Expand both endpoint gauges with \cref{eq:C2} and insert
\cref{eq:Mreconstruction}; then use \cref{eq:C1} at $\kb$ and
$U(\kb)=U(\ki{+}\bb_i)\LL(\ki{+}\bb_i)^\dagger$ from
\cref{eq:C2}:
\begin{align*}
  \Mt^{(\kf,\bb_f)}
  &=U(\kf)^\dagger\,M^{(\kf,\bb_f)}\,U(\kf{+}\bb_f)
  \\
  &=\bigl[U(\ki)\LL(\kf)\bigr]^\dagger\;
    e^{-i\varphi}\,M^{(\ki,\bb_i)}\,d(\hh,\kb)
  \\
  &\qquad{}\times
    U(\kb)\,\LL(\kf{+}\bb_f)
  \\
  &=e^{-i\varphi}\,\LL(\kf)^\dagger\,U(\ki)^\dagger M^{(\ki,\bb_i)}\,
    U(\kb)\,\Dt(\hh,\kb)\,\LL(\kf{+}\bb_f)
  \\
  &=e^{-i\varphi}\,\LL(\kf)^\dagger\,
    \bigl[U(\ki)^\dagger M^{(\ki,\bb_i)}U(\ki{+}\bb_i)\bigr]
  \\
  &\qquad{}\times
    \LL(\ki{+}\bb_i)^\dagger\,\Dt(\hh,\kb)\,\LL(\kf{+}\bb_f)
  \\
  &=e^{-i\varphi}\,\LL(\kf)^\dagger\,\Mt^{(\ki,\bb_i)}\,
    \RR(\kf,\bb_f) .
\end{align*}
Sanity check: for $\kf=\ki$ (identity entry), $\LL(\kf)=\idm{}$,
$\bb_f=\bb_i$, $\hh=\hat e$, $\bR=0$,
$\LL(\kf{+}\bb_f)=\LL(\ki{+}\bb_i)$, so
$\RR(\kf,\bb_f)=\idm{}$ and $\varphi=0$.
\end{proof}

\begin{remark}[Block-monomial structure and cost]
\label{rem:monomial}
With $e_n\in\mathbb C^{N_W}$ denoting the $n$th canonical basis vector
of the Wannier space, a reconstructed diagonal entry,
\begin{equation}
  t_n^{(\kf,\bb_f)}
  =e^{-i\varphi}\,\kflag{f}\!\Bigl[
   \bigl(\LL(\kf)e_n\bigr)^{\dagger}\,\Mt^{(\ki,\bb_i)}\,
   \bigl(\RR(\kf,\bb_f)e_n\bigr)\Bigr],
  \label{eq:tdiag}
\end{equation}
touches only an $s\times s$ block of $\Mt^{(\ki,\bb_i)}$ because the
columns $\LL(\kf)e_n$ and $\RR(\kf,\bb_f)e_n$ have at most $s$
nonzeros: cost
$O(s^2)$ per $n$, i.e.\ $O(N_Ws^2)$ per link $(\kf,\bb_f)$---versus
$O(N_b^2N_W+N_bN_W^2)$ to build $\Mt^{(\kf,\bb_f)}$ from scratch. This
is the IBZ-factorization saving: the band dimension $N_b$ never appears outside
the IBZ.  The $O(N_Ws^2)$ count holds for diagonal reconstructions, and
for products block monomial $\times$ diagonal $\times$ block monomial such
as \cref{eq:Kcal}, which have $O(N_Ws^2)$ nonzeros.  Reconstructing
\emph{all} entries of $\LL^\dagger\widetilde O\LL$ for a dense
$N_W\times N_W$ operator $\widetilde O$ (\cref{sec:operator_reconstruction,sec:twolegSM}) writes $N_W^2$ entries and costs $O(N_W^2s)$ by two
blockwise multiplies; it is still free of $N_b$, but not linear in $N_W$.
Storage per $(\kf,\bb\text{-index})$: integer pointers
$(\ki,\bb_i,\kb,\hh,\bR)$, the phase $\varphi$, the conjugation flags,
and the sparse block-monomial $\LL(\kf),\RR(\kf,\bb_f)$.
\end{remark}

\subsection{IBZ-factorized value-and-gradient evaluation}
\label{sec:factorized_eval}

Given $\{U(\ki)\}$, one value-and-gradient evaluation proceeds through the
following stages.

\emph{IBZ overlap construction (heavy).} For each $\ki$ and each shell vector
$\bb_i$, with $\kb$ the IBZ representative of $\ki+\bb_i$,
\begin{equation}
  \Mt^{(\ki,\bb_i)}
  = U(\ki)^\dagger\;M^{(\ki,\bb_i)}\;
    U(\ki{+}\bb_i),
  \qquad
    U(\ki{+}\bb_i)=\kflag{b_i}\bigl[U(\kb)\,\LL(\ki{+}\bb_i)\bigr]
  \ \ \text{by \eqref{eq:C2}}.
  \label{eq:ibz_overlap}
\end{equation}
Cost $O(N_b^2N_W+N_bN_W^2)$ each; this is the only place
$N_b$-dimensional matrix products occur. (Half of these products can
be avoided using the Hermiticity-pair 2-cycles,
\cref{sec:halving}.)

\emph{Center accumulation (light).} For each $\ki$, each
$\kf\in\star(\ki)$, and each $\bb_i$ (with $\bb_f$ the corresponding
rotated shell vector), compute and cache the $N_W$ diagonals
in \cref{eq:tdiag} and accumulate the centers in \cref{eq:centers}. The cache
contains $N_kN_{\mathrm{st}}N_W$ complex numbers, where $N_{\mathrm{st}}$
is the number of finite-difference $\bb$ vectors in the stencil at each
mesh point.

\emph{Spread and overlap-gradient accumulation (light).} With the centers known, reuse the
cached $t_n$ to accumulate $\Omega$ from \cref{eq:omega} and the diagonal
overlap-space gradients from \cref{eq:overlap_gradient}. Their pullback and the subsequent gradient
assembly are derived in the next subsection.

\Cref{eq:ibz_overlap,eq:tdiag} evaluate the full-mesh MV
functional \emph{exactly} for a gauge satisfying the intertwining condition:
\cref{thm:overlap_reconstruction} is an identity, not an approximation.

\subsection{Gradient: overlap-gradient pullback and IBZ assembly}
\label{sec:gradient}

\begin{proposition}[Pullback of the overlap-space gradients]
\label{prop:pullback}
Define, for each IBZ link $(\ki,\bb_i)$, the accumulated IBZ overlap-space
gradient
\begin{equation}
  \boxed{\;
  \KK^{(\ki,\bb_i)}
  \equiv\frac{\partial\Omega}{\partial\overline{\Mt^{(\ki,\bb_i)}}}
  =\sum_{\kf\in\star(\ki)}
   \kflag{f}\!\Bigl[e^{+i\varphi(\kf,\bb_f)}\Bigr]\;
   \LL(\kf)\;\kflag{f}\!\bigl[K^{(\kf,\bb_f)}\bigr]\;
   \RR(\kf,\bb_f)^{\dagger} ,\;}
  \label{eq:Kcal}
\end{equation}
where, for each star member $\kf$, $\bb_f$ is the image of $\bb_i$
under its lookup-table entry.
\end{proposition}
\begin{proof}
Write $X=\Mt^{(\ki,\bb_i)}$, $Y=\Mt^{(\kf,\bb_f)}$,
$L=\LL(\kf)$, $R=\RR(\kf,\bb_f)$, and $c=e^{-i\varphi}$.  This proof
specializes the general complex-matrix pullback
in \cref{eq:matrix_gradient_pullback}, with the gradient convention
in \cref{eq:real_wirtinger_gradient}, both derived in
\cref{sec:complex_calculus}.  For a unitary member,
$Y=cL^\dagger XR$.  With $K=\partial F/\partial\overline{Y}$,
$\delta F=2\,\mathrm{Re}\Tr(K^\dagger\delta Y)$ gives
\begin{align*}
  \delta F
  &=2\,\mathrm{Re}\Tr\!\left(K^\dagger cL^\dagger\delta X R\right)\\
  &=2\,\mathrm{Re}\Tr\!\left[
    \left(\bar c\,LKR^\dagger\right)^\dagger\delta X\right].
\end{align*}
Therefore
$\partial F/\partial\overline{X}=\bar c\,LKR^\dagger$.  Equivalently,
the entrywise chain rule reads
\begin{equation*}
  \frac{\partial F}{\partial\overline{X}_{\mu\nu}}
  =\bar c\sum_{mn}
   \overline{(L^\dagger)_{m\mu}}\,K_{mn}\,\overline{R_{\nu n}}
  =\bar c\,[LKR^\dagger]_{\mu\nu},
\end{equation*}
which also fixes the order of the three matrix factors.

For an antiunitary member, $Y=c\,\overline{L^\dagger XR}$.  Using the
reality of $F$ to conjugate the scalar inside the real part gives
\begin{equation*}
  \delta F
  =2\,\mathrm{Re}\Tr\!\left[
    \left(c\,L\overline{K}R^\dagger\right)^\dagger\delta X\right],
  \qquad
  \frac{\partial F}{\partial\overline{X}}
  =c\,L\overline{K}R^\dagger.
\end{equation*}
The unitary and antiunitary results are exactly the two cases encoded by
the conjugation flags in \cref{eq:Kcal}.  Summing over the star members
that reference this IBZ link---exactly one per $\kf$---yields
\cref{eq:Kcal}.
\end{proof}

\begin{remark}[Why the full-mesh link labels remain]
Each summand of \cref{eq:Kcal} is block monomial $\times$ diagonal
$\times$ block monomial and costs $O(N_Ws^2)$. Although
$\KK^{(\ki,\bb_i)}$ is indexed only by the IBZ link, the star sum cannot
generally be replaced by a multiplicity: distinct members carry different
expansion matrices, wrap phases, rotated $\bb_f$, and nonlinear diagonal-overlap
gradients. Thus only this light star accumulation retains $(\kf,\bb_f)$;
all $N_b$-dimensional products are already restricted to $(\ki,\bb_i)$.
\end{remark}

\begin{proposition}[Gradient assembly on the two IBZ gauges]
\label{prop:assembly}
With $\Mt^{(\ki,\bb_i)}$ formed as in \cref{eq:ibz_overlap}, each IBZ link
contributes to exactly two IBZ gradients:
\begin{equation}
  \boxed{
  \begin{aligned}
  G(\ki)\ &{+}{=}\
  M^{(\ki,\bb_i)}\;U(\ki{+}\bb_i)\;\KK^{(\ki,\bb_i)\,\dagger},\\
  G(\kb)\ &{+}{=}\
  \kflag{b_i}\!\Bigl[\,
  M^{(\ki,\bb_i)\,\dagger}\;U(\ki)\;\KK^{(\ki,\bb_i)}\Bigr]\;
  \LL(\ki{+}\bb_i)^{\dagger} .
  \end{aligned}}
  \label{eq:Gassembly}
\end{equation}
\end{proposition}
\begin{proof}
Consider first a unitary boundary entry and abbreviate
$U_i=U(\ki)$, $U_b=U(\kb)$, and
$L=\LL(\ki{+}\bb_i)$.  Set $C=MU_bL$, so that
$Y\equiv\Mt=U_i^\dagger C$.  The bra-side differential is
\begin{equation}
  \delta Y=(\delta\overline{U_i})^T C
  \equiv\mathcal B_i[\delta\overline{U_i}],
  \qquad
  \mathcal A_i=0,
  \quad
  \mathcal B_i[Z]=Z^T C,
  \label{eq:bra_AB}
\end{equation}
where $\mathcal A_i$ and $\mathcal B_i$ are the linear operators of
\cref{eq:real_linear_matrix_derivative}.
With the Frobenius inner product, the adjoint of this operator satisfies
\begin{equation}
  \langle\KK,\mathcal B_i[Z]\rangle_F
  =\Tr(\KK^\dagger Z^T C)
  =\Tr\!\left[(\overline C\,\KK^T)^\dagger Z\right],
  \qquad
  \mathcal B_i^*[\KK]=\overline C\,\KK^T.
  \label{eq:bra_B_adjoint}
\end{equation}
The general matrix pullback in \cref{eq:matrix_gradient_pullback} therefore
gives
\begin{equation}
  \frac{\partial\Omega}{\partial\overline{U_i}}
  =\overline{\mathcal B_i^*[\KK]}
  =C\KK^\dagger
  =M\,U_bL\,\KK^\dagger.
  \label{eq:bra_gradient_pullback}
\end{equation}
This also explains the order: $C$ is $N_b\times N_W$ and $\KK^\dagger$
is $N_W\times N_W$, so the output-space index is contracted by right
multiplication to produce an $N_b\times N_W$ gradient.

For the ket-side variable, write $Y=PU_bL$ with $P=U_i^\dagger M$.
Here the dependence is complex linear:
$\mathcal A_b[Z]=PZL$ and $\mathcal B_b=0$.  The left--right adjoint rule
in \cref{eq:left_right_adjoint} gives directly
\begin{equation}
  \frac{\partial\Omega}{\partial\overline{U_b}}
  =\mathcal A_b^*[\KK]
  =P^\dagger\KK L^\dagger
  =M^\dagger U_i\,\KK L^\dagger.
  \label{eq:ket_gradient_pullback}
\end{equation}
Thus the bra-side adjoint produces $\KK^\dagger$ on the right, whereas the
ket-side linear map produces $\KK$ between the two adjointed factors.  When
the IBZ overlap construction carries the conjugation flag,
$Y=P\,\overline{U_b}\,\overline{L}$ is antilinear in $U_b$:
\begin{equation*}
  \delta\Omega
  =2\,\mathrm{Re}\Tr\!\left(\KK^\dagger P\,\overline{\delta U_b}\,
    \overline{L}\right)
  =2\,\mathrm{Re}\Tr\!\left[\left(\overline{P^\dagger\KK}\,
    L^\dagger\right)^\dagger\delta U_b\right],
  \qquad
  \frac{\partial\Omega}{\partial\overline{U_b}}
  =\overline{M^\dagger U_i\,\KK}\;L^\dagger .
\end{equation*}
The flag conjugates the pulled-back overlap-space factor only; the
expansion-matrix factor $L^\dagger$ stays outside it, as in \cref{eq:Gassembly}.
\end{proof}

\begin{remark}[Implemented assembly and its verification]
\label{rem:assembly_implementation}
The implementation does not evaluate the ket-side line of
\cref{eq:Gassembly}.  The shell is closed under $\bb\to-\bb$, and
$M^{(\bk+\bb,-\bb)}=M^{(\bk,\bb)\dagger}$, so the ket-side contribution of
the link $(\bk,\bb)$ equals the bra-side contribution of the link
$(\bk{+}\bb,-\bb)$.  Summed over the full mesh, the two lines of
\cref{eq:Gassembly} therefore merge into the bra-side line alone with
doubled weight, $G(\ki)=2\sum_{\bb_i}M^{(\ki,\bb_i)}U(\ki{+}\bb_i)\,
\KK^{(\ki,\bb_i)\dagger}$.  The merged form carries no conjugation flag on the gradient side.  The test
suite of \textsc{Wannier.jl} checks it against directional finite
differences and against the full-mesh reference evaluation of
\cref{prop:evaluation_equivalence} on silicon and Ge$_4$Ru$_4$.  Only
the latter exercises antiunitary star members: silicon contains inversion,
so its lookup table reaches every mesh point with a unitary operation.
\end{remark}

The Riemannian step is: assemble $G(\ki)$ by \cref{eq:Gassembly};
apply the required symmetry projection $G\to\Proj_{\ki}[G]$
(\cref{sec:constrained}); then project to the manifold tangent
space of the chosen parametrization and update, retracting by the
polar decomposition, which preserves the intertwining condition exactly
(\cref{prop:polar} of \cref{sec:retraction}).

\subsection{Reference/factorized equivalence}

\begin{proposition}[Equivalence]
\label{prop:evaluation_equivalence}
For any gauge satisfying the intertwining condition, the full-mesh reference
and IBZ-factorized evaluations produce identical $\Omega$, identical centers, and
identical projected gradients $\Proj[G(\ki)]$, to machine precision.
\end{proposition}
\begin{proof}
Both evaluate the same function of the same variables:
\cref{thm:overlap_reconstruction} is an identity, so the factorized
diagonals equal the reference diagonals termwise; the gradients are Wirtinger
derivatives of the same composite function computed by two groupings
of the same chain rule---star-accumulated overlap-space gradients
in \crefrange{eq:Kcal}{eq:Gassembly} versus full-mesh assembly and
pullback in \cref{eq:reference_pullback}. Discrepancies beyond roundoff
implicate a bookkeeping error: in practice almost always a phase
($\varphi$ or its antiunitary sign), a transposed $d$ or $\Dt$, or a
wrap label.
\end{proof}

On the Ge$_4$Ru$_4$ benchmark of the main text the two evaluations agree to
$|\Delta\Omega|=\GeRuEvaluationSpreadDiff$ with a relative gradient difference
of $\GeRuEvaluationGradDiff$ (\cref{sec:checklist}).

\subsection{Branch-stable guided logarithm}
\label{sec:guidedlog}

The spread in \cref{eq:omega} contains $\im\ln t_n$, defined only up to
$2\pi$.  For a nonzero complex number $t=|t|e^{i\phi}$, all values of its
logarithm are
\begin{equation}
  \ln t\in
  \left\{\ln|t|+i(\phi+2\pi\ell):\ell\in\mathbb Z\right\}.
  \label{eq:multivalued_log}
\end{equation}
We denote the principal complex logarithm by
\begin{equation}
  \ln_{\mathrm{pr}}t
  \equiv\ln|t|+i\operatorname{Arg}t,
  \qquad -\pi<\operatorname{Arg}t\le\pi.
  \label{eq:principal_log}
\end{equation}
Its imaginary part jumps across the negative-real-axis branch cut.  For each
overlap $t$ and guide phase $\chi_n$, the implementation instead chooses the
nearest $2\pi$ representative,
\begin{equation}
  \ell^\star(t;\chi_n)
  \equiv\operatorname*{arg\,min}_{\ell\in\mathbb Z}
  \left|\im\ln_{\mathrm{pr}}t+2\pi\ell+\chi_n\right|.
  \label{eq:guided_branch_integer}
\end{equation}
The guided imaginary logarithm is therefore
\begin{equation}
  \im\ln_{\mathrm{guide}}(t;\chi_n)
  \equiv\im\ln_{\mathrm{pr}}t+2\pi\ell^\star(t;\chi_n)
  =\im\ln_{\mathrm{pr}}\!\bigl(t\,e^{i\chi_n}\bigr)-\chi_n,
  \qquad
  \chi_n=\bb\cdot\br_n^{\rm guide},
  \label{eq:guidedlog}
\end{equation}
with the tie at a branch cut resolved by the convention used for
$\ln_{\mathrm{pr}}$.  \Cref{eq:guided_branch_integer} is only a
discrete branch selection performed while evaluating the objective; it is not
an additional variable in the spread minimization.  The last expression in
\cref{eq:guidedlog} is its direct implementation.

The sign of $\chi_n$ follows from the Wannier-center formula
in \cref{eq:centers}.  An orbital centered near $\br_n^{\rm guide}$ has
$t_n^{(\bk,\bb)}\sim |t_n|e^{-i\bb\cdot\br_n^{\rm guide}}$, and hence the
desired phase is $-\chi_n$.  Indeed, inserting this phase into
\cref{eq:centers} gives
\begin{equation}
  -\frac1{N_k}\sum_{\bk,\bb}w_b\,\bb
    \bigl(-\bb\cdot\br_n^{\rm guide}\bigr)
  =\left(\sum_{\bb}w_b\,\bb\bb^T\right)\br_n^{\rm guide}
  =\br_n^{\rm guide},
  \label{eq:guided_center_sign}
\end{equation}
where the last equality is shell completeness.  Thus multiplying $t_n$ by
$e^{i\chi_n}$ moves its expected phase near zero and away from the principal
branch cut.  The guiding centers $\br_n^{\rm guide}$ are \emph{fixed} (the
trial-orbital centers; zeros recover the principal branch).  Accordingly, the
unqualified $\im\ln t_n$ in \cref{eq:centers,eq:omega}
denotes $\im\ln_{\mathrm{guide}}(t_n;\chi_n)$ when guides are active, and
$\im\ln_{\mathrm{pr}}t_n$ when they are zero.  The construction adapts the
guiding-center idea of Wannier90 \cite{Pizzi2020}, where the guides are
periodically refreshed from the current iterate; in our implementation they
are instead \emph{constants of the run}, never updated during an optimization.
A self-updating guide (e.g.\ updating $\br_n^{\rm guide}$ from the
centers of the previous evaluation) makes the objective
\emph{history-dependent}---the function value at a given $U$ depends
on the path by which $U$ was reached---which silently violates the
assumptions of quasi-Newton methods: L-BFGS builds its inverse-Hessian
model from differences of gradients of what it assumes is a single
smooth function. If a guide update is ever needed (Wannier functions
migrating far from their initial centers), it must be performed
\emph{between} optimization runs, together with a reset of the
optimizer state (discarding the accumulated curvature pairs), never
within one quasi-Newton history.

\paragraph{Trust region of a guide.}
A fixed guide is right as long as, on every link, the guided phase stays
away from the cut,
$|\mathrm{Arg}(t_n^{(\bk,\bb)}e^{i\bb\cdot\br_n^{\rm guide}})|<\pi-\delta$
with $|t_n|$ bounded below; this is the local condition.  For an
atomic-like function the link phases are $\im\ln t_n\approx-\bb\cdot\br_n$
up to small link-to-link variation, and the condition becomes the center
estimate, for every stencil vector,
\begin{equation}
  \bigl|\bb\cdot(\br_n-\br_n^{\rm guide})\bigr|<\pi
  \quad\Longleftrightarrow\quad
  \bigl|\hat\bb\cdot(\br_n-\br_n^{\rm guide})\bigr|<\frac{\pi}{|\bb|}=\frac{N_{\bb}a_{\bb}}{2},
  \label{eq:guide_trust_region}
\end{equation}
half the Born--von K\'arm\'an supercell along each stencil direction, since
$|\bb|=2\pi/(N_{\bb}a_{\bb})$ for a mesh of $N_{\bb}$ divisions and
period $a_{\bb}$ along $\bb$.  The margin is set by the mesh, not by the unit
cell: on an $8^3$ mesh a Wannier function may drift four cells from its
guide before any branch changes.  The estimate is not a guarantee: a
function whose link phases vary strongly from link to link (a gauge far
from atomic-like, $u_\bk=e^{iA\sin k}u_0$ in one dimension with large $A$)
can cross the cut on single links while its center stays inside the
region.  A branch change by one on a single directed link moves the
center estimate in \cref{eq:centers} by $2\pi w_b\bb/N_k$, doubled by its
Hermitian partner, $a_\bb/N_\bb^{2}$ on a cubic six-neighbor mesh, and the
term $(\im\ln t_n+\bb\cdot\bar\br_n)^2$ of $\Omega_{\rm D}$ acquires a
mismatch on that link, so the discretized spread and its gradient are
discontinuous there.  When the true center crosses the boundary of the
atomic-like estimate, all links of that $\bb$ change branch together and
the estimate jumps by a supercell vector.  This is the same discontinuity the principal branch has at
$\pm N_{\bb}a_{\bb}/2$ from the origin; a guide does not remove it, it
places it half a supercell away from where the Wannier function is expected,
which is why the projection centers are always an adequate guide.

\paragraph{Vanishing diagonal overlaps.}
The branch selection resolves the $2\pi$ ambiguity of $\im\ln t_n$ only for
$t_n\neq0$.  Where a diagonal overlap $t_n^{(\bk,\bb)}$ vanishes its phase is
undefined: the term $(\im\ln t_n+\bb\cdot\br_n)^2$ of \cref{eq:omega}
jumps when $t_n$ passes near zero, and its gradient grows like $1/|t_n|$.  The
discretized spread is then discontinuous, not only non-differentiable, and no
descent converges at such a gauge.  Dropping the phase term of small overlaps
from the gradient alone makes the gradient that of a different function than
the value and lets the optimizer settle at a gauge whose reported spread
contains a roundoff phase.  The implementation therefore keeps value and
gradient exact and stops the optimization, reported as not converged, once an
accepted iterate has $\min|t_n|<10^{-3}$ (and below its value at the start).
A smooth gauge keeps these overlaps of order one: a Gaussian Wannier function
of spread $\omega$ has $|t_n|=e^{-b^2\omega/6}$, which reaches $10^{-3}$ only
at $\omega\approx41/b^2$.  On a fixed mesh this stop is the practical form of
the eigenvalue-invisible failure mode of \cref{rem:local_global_wannier}:
the runs that trigger it pass the feasibility test and approach the vanishing
overlap gradually (the empty-$4d$ $sp^3$ target of GaAs on $4^3$ stops after \GaAsFourDIterations{}
iterations, the lowest-$l$ Ge$_4$Ru$_4$ target of
\cref{sec:bandrep_targets} after \GeRuBRLowestLIterations), where they previously ran to the
iteration limit with gradient norms of order $10^{7}$.  The reference
localizations start from a seeded random perturbation of size $10^{-8}$ of
the starting parameters: an exactly symmetric start, such as a covariant
projection, leaves the directions that break the symmetry to roundoff, and an
unconstrained minimization from it can then reach different minima on
different builds, whereas every seeded start reaches the same minimum.
The unconstrained MLWF of entangled bands has several nearby minima instead,
which differ mainly in the disentangled subspace; the ZrSiS MLWFs of
\cref{sec:zrsis_benchmark} are therefore the lowest of restarts from
perturbations of size $\ZrSiSMLWFPerturbation$.

\section{Schur parametrization and corepresentation blocks}
\label{sec:schur}

The projector route of \cref{sec:projector} enforces the
constraint by averaging. The Schur route \emph{solves} it: it
parametrizes the intertwining manifold exactly, with no projector calls
in the inner loop and---in the presence of antiunitary
elements---strictly fewer real parameters. This section derives the
unitary block structure and then the corepresentation (antiunitary)
classification implemented in the code.

\subsection{Unitary case: adapted bases and block form}
\label{sec:schurunitary}

At fixed $\ki$, let $G^u_{\ki}$ be the unitary part of the little
group. Choose unitary basis changes $B_b$ ($N_b\times N_b$, band
side) and $B_w$ ($N_W\times N_W$, target-Wannier side) such that
\begin{equation}
  B_b^\dagger\,d(\hh)\,B_b
  =\bigoplus_\lambda\ \rho_\lambda(\hh)\otimes\idm{m^b_\lambda},
  \qquad
  B_w^\dagger\,\Dt(\hh)\,B_w
  =\bigoplus_\lambda\ \rho_\lambda(\hh)\otimes\idm{m^w_\lambda},
  \label{eq:adapted}
\end{equation}
with the \emph{same} (projective) irrep matrices $\rho_\lambda$ on
both sides (dimension $d_\lambda$, multiplicities
$m^b_\lambda,m^w_\lambda$). Recall Schur's lemma in the
intertwiner form used here: if $\rho_\lambda$ and $\rho_\mu$ are
irreducible representations with the same projective factor system and
a map $X$ satisfies
$\rho_\lambda(\hh)X=X\rho_\mu(\hh)$ for every
$\hh\in G^u_{\ki}$, then $X=0$ for inequivalent $\lambda$ and $\mu$;
when the two representations are identical, $X$ is a scalar multiple
of $\idm{d_\lambda}$. With repeated copies, that scalar becomes an
arbitrary map between the corresponding multiplicity spaces. Hence
\cref{eq:C1} holds iff
\begin{equation}
  B_b^\dagger\,U(\ki)\,B_w
  =\bigoplus_\lambda\ \idm{d_\lambda}\otimes C_\lambda,
  \qquad
  C_\lambda\in\mathbb C^{m^b_\lambda\times m^w_\lambda}\ \text{free},
  \label{eq:blockU}
\end{equation}
and the manifold constraints in \cref{eq:manifold} become per-block
constraints
\begin{equation}
  C_\lambda^\dagger C_\lambda=\idm{m^w_\lambda},
  \qquad
  (C_\lambda)_f\,(C_\lambda)_f^\dagger=\idm{m^f_\lambda},
  \label{eq:blockconstraints}
\end{equation}
where $(C_\lambda)_f$ are the rows belonging to the frozen
multiplicity space---possible because the frozen subspace is
$d$-invariant, so $B_b$ can be ordered \emph{frozen copies first}
within every class. \Cref{eq:blockconstraints} is exactly
the DLL manifold in dimensions
$(m^b_\lambda,m^w_\lambda,m^f_\lambda)$. Explicitly, introduce the
per-class factors
\begin{equation}
  C_\lambda=
  \begin{pmatrix}
    \idm{m^f_\lambda}&0\\
    0&Y_\lambda
  \end{pmatrix}X_\lambda,
  \qquad
  \begin{aligned}
    &X_\lambda\in\mathbb C^{m^w_\lambda\times m^w_\lambda},
    &&X_\lambda^\dagger X_\lambda=\idm{m^w_\lambda},\\
    &Y_\lambda\in
      \mathbb C^{(m^b_\lambda-m^f_\lambda)\times
                    (m^w_\lambda-m^f_\lambda)},
    &&Y_\lambda^\dagger Y_\lambda
      =\idm{m^w_\lambda-m^f_\lambda}.
  \end{aligned}
  \label{eq:blockXY}
\end{equation}
This is \cref{eq:XY} applied to a single Schur block:
$X_\lambda$ is a unitary rotation within the target-Wannier multiplicity
space, while the columns of $Y_\lambda$ select the
$(m^w_\lambda-m^f_\lambda)$-dimensional Wannier subspace inside the
nonfrozen band multiplicity space of dimension
$m^b_\lambda-m^f_\lambda$. The reduced optimization therefore lives on
\begin{equation}
  \prod_{\ki}\ \prod_{\lambda}
  \Bigl[\,\mathrm{St}(m^w_\lambda,m^w_\lambda)\times
  \mathrm{St}\bigl(m^b_\lambda-m^f_\lambda,\
  m^w_\lambda-m^f_\lambda\bigr)\Bigr],
  \label{eq:productmanifold}
\end{equation}
with unitary-subgroup intertwining exact by construction. For each
$\lambda$, let $j=1,\ldots,d_\lambda$ label the basis components of the
$d_\lambda$-dimensional irrep space on which $\rho_\lambda$ acts,
distinct from the multiplicity index that labels its equivalent copies.
Let $B^{\lambda j}_b$ ($N_b\times m^b_\lambda$) and
$B^{\lambda j}_w$ ($N_W\times m^w_\lambda$) collect the $j$th component
from every copy on the band and target-Wannier sides, respectively.
The gauge and gradient chains are then
\begin{equation}
  U(\ki)=\sum_\lambda\sum_{j=1}^{d_\lambda}
  B^{\lambda j}_b\,C_\lambda\,\bigl(B^{\lambda j}_w\bigr)^{\dagger},
  \qquad
  G_{C_\lambda}
  =\sum_{j=1}^{d_\lambda}
  \bigl(B^{\lambda j}_b\bigr)^{\dagger}\;G(\ki)\;B^{\lambda j}_w .
  \label{eq:blockgrad}
\end{equation}
The sum over $j$ is the transformation back from the adapted basis:
indeed,
\[
  \idm{d_\lambda}\otimes C_\lambda
  =\sum_{j=1}^{d_\lambda}
  \lvert j\rangle\!\langle j\rvert\otimes C_\lambda .
\]
Thus each irrep component contains the same multiplicity-space map
$C_\lambda$. There are no terms with distinct component indices
$j\ne j'$ because Schur's lemma fixes the irrep-space factor to the
identity, or equivalently to $\delta_{jj'}$. Conversely, since every
diagonal occurrence depends on the same $C_\lambda$, pulling back the
gradient adds its contribution from all $d_\lambda$ components, giving
the second formula in \cref{eq:blockgrad}. Omitting this sum would
retain only one component of a multidimensional irrep and would not, in
general, satisfy the intertwining constraint.

No symmetry projection of the gradient is needed either.  Write the decoding
of \cref{eq:blockgrad} as $U=\Phi(C)$.  Every variation it generates,
$\delta U=D\Phi(C)[\delta C]$, is itself an intertwiner, so
$\Proj\,D\Phi(C)=D\Phi(C)$; since $\Proj$ is self-adjoint
(\cref{prop:projector}), taking adjoints gives
\begin{equation}
  D\Phi(C)^*\,\Proj=D\Phi(C)^* ,
  \qquad
  G_C=D\Phi(C)^*[G]=D\Phi(C)^*\bigl[\Proj[G]\bigr].
  \label{eq:schur_no_projection}
\end{equation}
The pullback already discards the gradient components that no admissible
variation can couple to, so projecting $G$ first would change nothing.  The
same holds for the real, paired, and quaternionic antiunitary blocks, whose
structure conditions are real-linear.  The Schur route thus enforces
covariance through its variables, not through explicit symmetry averaging of
the gauge or of its gradient; with numerical representation data both
identities hold to the accuracy of the adapted bases.

\paragraph{Constructing the adapted bases.}
The implementation requires no tabulated projective irreps, which matters
at zone-boundary points of nonsymmorphic groups and for double groups.
It uses \emph{commutant diagonalization} to extract copies, followed by
a character test and deterministic \emph{Schur-intertwiner alignment};
the characters are computed directly from the extracted matrices.
(i)~Let $N_\rho$ be the dimension of the representation currently being
decomposed. Sample a random Hermitian
$H\in\mathbb C^{N_\rho\times N_\rho}$ and form the group average
$\bar H=\frac1{N_h}\sum_{\hh}\rho(\hh)\,H\,\rho(\hh)^{-1}$, an element
of the commutant of the representation $\rho$ ($=\Dt$ on the target-Wannier
side, $=d$ restricted to the unmasked bands on the band side, the
frozen subspace handled first so that frozen copies come first);
generically, the eigenspaces of $\bar H$ are exactly the individual
irrep copies (eigenvalues repeat $d_\lambda$-fold within an isotypic
component). For one such candidate copy, let
$Q\in\mathbb C^{N_\rho\times d_\lambda}$ be the matrix whose columns
form its orthonormal basis. Thus $Q$ is generally a rectangular
column isometry,
$Q^\dagger Q=\idm{d_\lambda}$, whereas $QQ^\dagger$ is the projector
onto that copy; its restricted representation is
$\rho_Q(\hh)=Q^\dagger\rho(\hh)Q\in
\mathbb C^{d_\lambda\times d_\lambda}$.
The character norm
$N_h^{-1}\sum_{\hh}|\operatorname{tr}\rho_Q(\hh)|^2$ equals one for an
irreducible copy. This check detects accidentally merged copies from
near-coincident commutant eigenvalues, in which case the random Hermitian
matrix is redrawn.
(ii)~Classify the copies into equivalence classes. In each class, choose
one target-Wannier copy $Q_{\rm ref}$ as the reference (the
implementation uses the first one found) and define
$\rho_{\rm ref}(\hh)=Q_{\rm ref}^\dagger\Dt(\hh)Q_{\rm ref}$.
This arbitrary choice only fixes a common basis convention for that
class. For two irreducible copies with the same projective factor system,
character orthogonality gives
\begin{equation}
  c_{Q,{\rm ref}}=\frac1{N_h}\sum_{\hh}
    \overline{\chi_Q(\hh)}\,\chi_{\rm ref}(\hh)
  =\begin{cases}1,&\rho_Q\simeq\rho_{\rm ref},\\
                 0,&\rho_Q\not\simeq\rho_{\rm ref},\end{cases}
  \qquad \chi_Q=\operatorname{tr}\rho_Q .
  \label{eq:schurcharacters}
\end{equation}
The common projective phases cancel in the character inner product.
After identifying an equivalent pair of dimension $d_\lambda$, construct
its intertwiner by solving
\begin{equation}
  \rho_Q(\hh)S-S\rho_{\rm ref}(\hh)=0
  \quad\text{for every }\hh\in G^u_{\ki},
  \qquad S\in\mathbb C^{d_\lambda\times d_\lambda}.
  \label{eq:schurintertwiner}
\end{equation}
Writing $\operatorname{vec}S$ for column-wise vectorization, define the
vertically stacked matrix
\begin{equation}
  L=\frac1{\sqrt{2N_h}}
    \begin{bmatrix}
      \vdots\\
      I_{d_\lambda}\otimes\rho_Q(\hh)
      -\rho_{\rm ref}(\hh)^T\otimes I_{d_\lambda}\\
      \vdots
    \end{bmatrix},
  \qquad L\operatorname{vec}S=0 .
  \label{eq:schurnullspace}
\end{equation}
For an equivalent irreducible pair, Schur's lemma makes this nullspace
one-dimensional. The normalization gives nonzero singular values equal
to one for exact unitary representations: $L^\dagger L=I-P$, where
$P=N_h^{-1}\sum_{\hh}\overline{\rho_{\rm ref}(\hh)}\otimes\rho_Q(\hh)$
is the orthogonal group projector onto the vectorized intertwiner space
(the common projective phases cancel). The last
right singular vector of $L$, reshaped into $S$, therefore supplies the
least-squares intertwiner for numerical input. Its unitary polar factor
$u=S(S^\dagger S)^{-1/2}$ aligns the copy, since
$u^\dagger\rho_Q(\hh)u=\rho_{\rm ref}(\hh)$.

Character values, the isolated small singular value, and the normalized
intertwining residual are checked against the representation accuracy.
Inconsistent data cause an error rather than being interpreted as an absent
irrep. No random test matrix is used for matching: a group average of a
single random test matrix can be arbitrarily small even for equivalent
irreps, making its magnitude an unreliable equivalence criterion.
Randomness remains only in extracting copies and in numerical verification
probes. The target-Wannier side defines the references, so
identical $\rho_\lambda$ streams on both sides are guaranteed; band
copies carrying irreps absent from the target-Wannier side are dropped---an
intertwining gauge has no weight there (same argument as
\cref{prop:masking}). The feasibility counts
in \cref{eq:feasibility} are verified per class during assembly.

\subsection{Antiunitary case: corepresentation blocks}
\label{sec:corep}

Let the little cogroup at $\ki$ be magnetic and choose one antiunitary
coset representative $\ah_0$ (the magnetic little group is
$G^u_{\ki}\cup\ah_0G^u_{\ki}$). Acting on gauges by
\begin{equation}
  \rho(\ah_0)[U]\equiv d(\ah_0,\ki)\;
  \overline{U\,\Dt(\ah_0^{-1},\ki)}\; ,
  \label{eq:aaction}
\end{equation}
the antiunitary constraint in \cref{eq:C1p} is the fixed-point condition
$U=\rho(\ah_0)[U]$---an \emph{antilinear} condition, so the intertwining
set is a real (not complex) submanifold, and the Schur blocks acquire
corepresentation structure \cite{BradleyCracknell}.

\paragraph{Induced action on classes.}
$\ah_0$ maps the isotypic component of a unitary-subgroup class
$\lambda$ antilinearly onto that of a partner class $\lambda'$
(conjugation composes irreps, $\rho_\lambda\mapsto
\overline{\rho_\lambda(\ah_0^{-1}\hh\,\ah_0)}$, which is again an
irrep of $G^u_{\ki}$). On the stacked (partner-concatenated) adapted
bases the statement is
\begin{equation}
  d(\ah_0)\,
  \overline{\bigl[B^{\lambda1}_b\cdots B^{\lambda d_\lambda}_b\bigr]}
  =\bigl[B^{\lambda'1}_b\cdots B^{\lambda'd_\lambda}_b\bigr]\;
  \bigl(R_b\otimes S_b\bigr),
  \label{eq:stacked}
\end{equation}
and likewise on the target-Wannier side with $(R_w\otimes S_w)$, where
$R_{b/w}$ ($d_\lambda\times d_\lambda$) act on the partner index and
the \emph{unitary intertwiners} $S_b$ ($m^b\times m^b$) and $S_w$
($m^w\times m^w$) act on the copy (multiplicity) spaces. The Kronecker
factorization is exact by Schur's lemma, because every copy carries
the same reference irrep; consistency of the two sides forces
$R_bR_w^\dagger=\phi\,\idm{}$ with $|\phi|=1$, and the scalar $\phi$
is absorbed into $S_b$. Substituting \cref{eq:stacked} into the
fixed-point condition $U=\rho(\ah_0)[U]$ and matching blocks of
\cref{eq:blockU} yields the \emph{block-wise antilinear relation}
\begin{equation}
  \boxed{\;C_{\lambda'}
  = S_b\;\overline{C_\lambda}\;S_w^{\dagger}.\;}
  \label{eq:corepblock}
\end{equation}
Because $\ah_0$ preserves the band space, $S_b$ is exactly
block diagonal with respect to the frozen/non-frozen split of the copy
space; the implementation enforces this split and unitarizes each
diagonal block (L\"owdin polar factor) before use.

The Wigner classification of corepresentations may be summarized as
follows \cite{BradleyCracknell}. Starting from an irrep $\lambda$ of the unitary
subgroup $G^u_{\ki}$, the antiunitary representative $\ah_0$ produces
the conjugate-twisted irrep
\[
  \rho_{\lambda'}(\hh)\simeq
  \overline{\rho_\lambda(\ah_0^{-1}\hh\ah_0)}.
\]
If $\lambda'$ is inequivalent to $\lambda$, the two classes must occur
as an antiunitarily related pair. If they are equivalent, the class is
self-paired and the induced antilinear map on its multiplicity space
squares to $\omega\idm{}$, with $\omega=+1$ or $-1$. The former is the
\emph{real type} and admits a basis in which the map is ordinary complex
conjugation; the latter is the \emph{quaternionic type} and requires
Kramers-paired, even-dimensional multiplicity spaces. These three
possibilities---paired, real, and quaternionic---exhaust the
classification by Schur's lemma. We now treat them in turn.

\paragraph{(a) Pairing type ($\lambda'\neq\lambda$).}
The two classes have equal $(d_\lambda,m^b,m^w,m^f)$; the relation
in \cref{eq:corepblock} determines $C_{\lambda'}$ completely from
$C_\lambda$. The lower-indexed class of the pair keeps its free
parameters; the partner block is \emph{derived}: the intertwiners
$S_b,S_w$ are absorbed into the partner's stacked bases
($B^{\lambda'j}_{b}\!\to B^{\lambda'j}_{b}S_b$ and
$B^{\lambda'j}_{w}\!\to B^{\lambda'j}_{w}S_w$), after
which the partner block is reconstructed simply as
\begin{equation}
  C_{\lambda'}=\overline{C_\lambda}.
  \label{eq:pairingdecode}
\end{equation}
The derived partner carries no parameters and requires no runtime
intertwiner products. Consistency of the two
directions is not automatic from one-sided numerics: since
$\rho(\ah_0)^2$ acts trivially on intertwining gauges, the forward and
backward intertwiner pairs must invert each other up to one common
phase $\mu$ on both sides (each $(S_b,S_w)$ pair is itself defined
only up to a common phase); the implementation verifies
$S_b^{\rm bw}\overline{S_b^{\rm fw}}=\mu\idm{}$,
$S_w^{\rm bw}\overline{S_w^{\rm fw}}=\mu\idm{}$, $|\mu|=1$
numerically.

\paragraph{(b) Self-paired classes and the Wigner test.}
For $\lambda'=\lambda$, the map
$\mathcal C[C]\equiv S_b\overline{C}S_w^\dagger$ is an antilinear
involution up to phase: applying \cref{eq:stacked} twice shows
\begin{equation}
  S_b\,\overline{S_b}=\omega_b\,\idm{m^b},\qquad
  S_w\,\overline{S_w}=\omega_w\,\idm{m^w},\qquad
  \omega_b=\omega_w\equiv\omega=\pm1
  \label{eq:wigner}
\end{equation}
(the common value follows from $R_bR_w^\dagger\propto\idm{}$ and
$\rho(\ah_0)^2$ acting trivially; $\omega$ is the Wigner
Frobenius--Schur indicator of the class). Both signs occur and are
handled exactly:

\emph{Real type ($\omega=+1$).} Because $S$ is unitary,
$S\overline{S}=\idm{}$ implies $\overline{S}=S^\dagger$ and hence
$S=S^T$: $S$ is a complex symmetric unitary matrix. Recall that the
Takagi factorization is the symmetric analogue of the singular-value
decomposition: every complex symmetric matrix $A=A^T$ can be written
$A=W\Sigma W^T$, where $W$ is unitary and $\Sigma$ is the nonnegative
diagonal matrix of singular values. All singular values of the present
unitary $S$ equal one, so $\Sigma=\idm{}$ and
\begin{equation}
  S=W\,W^{T}.
  \label{eq:takagi}
\end{equation}
This factorization identifies a basis in which the corresponding
antilinear action is ordinary complex conjugation: if
$x=W\widetilde x$, then
$S\overline{x}=WW^T\overline{W}\,\overline{\widetilde x}
=W\overline{\widetilde x}$ because $W^T\overline W=\idm{}$.
Absorb $W$ into the bases ($B\to BW$ on each side, per frozen block on
the band side so that the frozen split survives); in the new bases the
constraint in \cref{eq:corepblock} reads
\begin{equation}
  \overline{\widetilde C_\lambda}=\widetilde C_\lambda.
  \label{eq:realconstraint}
\end{equation}
The block is therefore \emph{literally real}, and its
$(X_\lambda,Y_\lambda)$ DLL factors are
real orthogonal-Stiefel variables. The implementation computes the
Takagi factor of the unitary symmetric $S$ as a principal square root
with the branch cut placed in the largest spectral gap of $S$ (any
branch works; the gap choice is numerically stable).

\emph{Quaternionic type ($\omega=-1$).} Because $S$ is unitary,
$S\overline{S}=-\idm{}$ implies $\overline S=-S^\dagger$ and hence
$S=-S^T$: $S$ is a complex antisymmetric unitary matrix. The Youla
factorization is the antisymmetric counterpart of the Takagi
factorization: every complex antisymmetric matrix $A=-A^T$ is unitarily
congruent to a direct sum of blocks $\sigma_i J_2$ (and a zero block if
$A$ is singular), where $\sigma_i\geq0$ are its singular values and
$J_2=\begin{psmallmatrix}0&1\\-1&0\end{psmallmatrix}$. A nonsingular
antisymmetric matrix has even dimension; here unitarity makes every
$\sigma_i=1$. Consequently all of $m^b,m^w,m^f$ are even (Kramers
pairing of the copies), and there is a unitary $W$ such that
\begin{equation}
  S=W\,J\,W^{T},
  \qquad
  J=\bigoplus\begin{pmatrix}0&1\\-1&0\end{pmatrix}
  \label{eq:youla}
\end{equation}
($J$ the standard symplectic form in the interleaved convention).
As in the Takagi case, the factorization exposes the canonical form of
the antilinear action: for $x=W\widetilde x$,
$S\overline x=WJ\overline{\widetilde x}$. Denote the remaining
antilinear operation by $\Theta_J=J\mathcal K$, where $\mathcal K$ is
entrywise complex conjugation. Since $J$ is real and every
$J_2$ block obeys $J_2^2=-\idm{2}$,
\[
  \Theta_J^2\widetilde x
  =J\overline{J\overline{\widetilde x}}
  =J\overline J\,\widetilde x
  =-\widetilde x .
\]
On an adjacent pair it acts as
\[
  \Theta_J
  \begin{pmatrix}z_1\\z_2\end{pmatrix}
  =\begin{pmatrix}\overline{z_2}\\-\overline{z_1}\end{pmatrix},
  \qquad
  \Theta_J e_{2r-1}=-e_{2r},\quad
  \Theta_J e_{2r}=e_{2r-1}.
\]
No nonzero one-dimensional subspace can therefore carry this action:
if $\Theta_Jx=cx$, applying $\Theta_J$ again would give
$\Theta_J^2x=|c|^2x$, contradicting $\Theta_J^2x=-x$. Components must
occur in adjacent pairs, which is the standard quaternionic or Kramers
structure.
Absorbing $W$ (again per frozen block on the band side) turns
\cref{eq:corepblock} into
\begin{equation}
  \overline{\widetilde C_\lambda}
  = J_b\,\widetilde C_\lambda\,J_w^{\dagger},
  \label{eq:quatconstraint}
\end{equation}
i.e.\ $\widetilde C_\lambda$ is \emph{quaternion structured}: in
$2\times2$ blocks it consists of quaternions
$q=\begin{pmatrix}a&b\\-\bar b&\bar a\end{pmatrix}$, and it is stored
by the independent complex components $(a,b)$ of each
quaternion---four real parameters per quaternion, i.e.\ exactly one
real parameter per complex entry, half the unconstrained count.

\paragraph{Kramers pairs.}
Three points documented in the implementation deserve record.
(i)~The Youla factor is built two columns at a time: given a unit
column $w_1$, its partner is $w_2=-S\overline{w_1}$ (automatically
orthonormal to $w_1$ by the antisymmetry and unitarity of $S$), then
both are orthogonalized against the columns found so far; the pair
ordering defines the interleaved $J$.
(ii)~Every downstream linear-algebra operation on a
quaternion-structured block must \emph{preserve the pairing}: the
column-space basis used to initialize the nonfrozen Stiefel factor
$Y_\lambda$ of \cref{eq:blockXY} is built in Kramers
pairs $(v,\,-J\overline{v})$ matching the storage convention---a
generic orthonormalization (e.g.\ an eigenvector or QR routine
applied to the raw complex block) would break the quaternion structure
and silently leave the constraint manifold. The initial block content
is first projected onto the structure,
$C\to\frac12(C+J_b\overline{C}J_w^\dagger)$.
(iii)~Retraction: the L\"owdin polar factor of a quaternion-structured
(or real) matrix is again quaternion structured (real), by the
uniqueness argument of \cref{prop:polar} applied to the
antilinear involution---so the per-block Stiefel retraction
automatically respects each block's corepresentation type.

\paragraph{Verification and constraint preservation.}
Every derived identity---the Kronecker factorization residuals of
\cref{eq:stacked}, unitarity of $S_{b/w}$, the frozen split of $S_b$,
the Wigner sign test in \cref{eq:wigner}, the Takagi/Youla residuals of
\cref{eq:takagi}/\cref{eq:youla}, the mutual-inverse phase $\mu$,
and finally an end-to-end test that a random structured block decodes
to an exactly $\ah_0$-invariant contribution---is checked numerically
at build time with tolerances loose enough for noisy representation
data. The constructor also verifies that no frozen states were omitted.
If a magnetic class cannot be classified, construction stops and identifies
the IBZ point and affected classes. The Schur route never substitutes a
linear antiunitary average for the missing parametrization: although
$U\mapsto\frac12\bigl(U+\rho(\ah_0)[U]\bigr)$ enforces the linear
fixed-point condition when $\rho(\ah_0)^2=1$, it need not preserve
$U^\dagger U=I$ or $U_fU_f^\dagger=I$. Such an average would invalidate
both the exact-manifold formulation and frozen-eigenvalue reproduction.
Successful construction therefore uses only the verified real,
quaternionic, and paired block parametrizations at magnetic little groups.

\paragraph{Parameter counts and measured statistics.}
The counts quoted here and in the main text are the numbers of real scalars
stored in the optimizer state (the ambient parameter count), not the
intrinsic dimensions after imposing the Stiefel constraints.  At each
momentum $\bk$, the compact $X$--$Y$ parametrization stores the full complex matrix
$X(\bk)\in\mathbb C^{N_W\times N_W}$ and only the active complex block
$Y_a(\bk)\in\mathbb C^{(N_b-N_f(\bk))\times(N_W-N_f(\bk))}$ appearing in
\cref{eq:XY}; entries fixed by the frozen subspace are absent from the
optimizer state.  Thus, for a stored momentum set $\mathcal K$,
\begin{equation}
  N_{\rm var}^{XY}(\mathcal K)
  =2\sum_{\bk\in\mathcal K}
    \left[N_W^2+
      \bigl(N_b-N_f(\bk)\bigr)\bigl(N_W-N_f(\bk)\bigr)\right],
  \label{eq:XYcount}
\end{equation}
where $N_f(\bk)$ is the frozen-subspace dimension and the factor two stores
real and imaginary parts.  For Ge$_4$Ru$_4$, $N_b=\GeRuNbands$ and $N_W=\GeRuNwann$.
A point with $N_f=\GeRuNfrozenLow$ carries $\GeRuNvarPerKLow$ real variables, whereas one with
$N_f=\GeRuNfrozenHigh$ carries $\GeRuNvarPerKHigh$.  The \GeRuNkFBZ-point full mesh contains \GeRuNkFBZLow{} and \GeRuNkFBZHigh{} points
of these two types, respectively, giving $\GeRuNvarMLWF$ variables; the \GeRuNkIBZ-point
IBZ contains \GeRuNkIBZLow, giving $\GeRuNvarXY$.

The Schur parametrization replaces the band and Wannier dimensions by their irrep
multiplicities. Its stored-variable count is
\begin{equation}
  N_{\rm var}^{\rm Schur}
  =\sum_{\ki,\lambda} f_{\ki\lambda}
   \left[(m^w_{\ki\lambda})^2
   +(m^b_{\ki\lambda}-m^f_{\ki\lambda})
    (m^w_{\ki\lambda}-m^f_{\ki\lambda})\right],
  \label{eq:Schurcount}
\end{equation}
where $f=2$ for a complex unconstrained or pairing-source block, $f=1$
for Wigner-real and quaternionic blocks, and $f=0$ for a pairing-derived
block.  On Ge$_4$Ru$_4$ the sum contains $\GeRuNvarSchurRotation$ rotation-block variables
and $\GeRuNvarSchurDisentangle$ disentanglement-block variables, giving $\GeRuNvarSchur$ in total.
Across the \GeRuNkIBZ{} IBZ points the classification finds \GeRuNpairedClasses{} paired classes (six
parameter-bearing sources and six derived partners), \GeRuNrealClasses{} Wigner-real classes,
\GeRuNquaternionicClasses{} quaternionic classes, and \GeRuNunitaryBlocks{} blocks at purely unitary little groups; all
magnetic classes are successfully classified. Thus the Schur parametrization gives a $\GeRuSavingSchur$-fold saving
beyond the IBZ reduction, or a $\GeRuSavingTotal$-fold saving relative to the stored
full-mesh state.

\section{Hermiticity pairing of the IBZ overlaps: consistency tests and work halving}
\label{sec:hermiticity}

\subsection{The dressed-dagger identity between stored band-space overlaps}
\label{sec:dressed}

The full-mesh Hermiticity pair consists of the two oppositely directed
mesh links
\begin{equation}
  (\kf,\bb_f):\ \kf\longrightarrow\kf+\bb_f,
  \qquad
  (\kf+\bb_f,-\bb_f):\ \kf+\bb_f\longrightarrow\kf,
  \label{eq:fullhermpairlinks}
\end{equation}
where momenta are understood modulo reciprocal-lattice vectors and
$M^{(\kf+\bb_f,-\bb_f)}=[M^{(\kf,\bb_f)}]^\dagger$ by
\cref{eq:hermpair}. Let $\ki$ and $\kb$ be the IBZ representatives
of the first and second endpoints, respectively, and write
$\ghz(\kf)=\{S_0|\bv_0\}$ and
$\ghz(\kf+\bb_f)=\{S_0'|\bv_0'\}$. The two full-mesh links are
reconstructed from the stored IBZ links
\begin{equation}
  (\ki,\bb_i):\ \ki\longrightarrow\ki+\bb_i,
  \qquad
  (\kb,\bb_i'):\ \kb\longrightarrow\kb+\bb_i',
  \quad
  \bb_i=S_0^{-1}\bb_f,\quad
  \bb_i'=-S_0'^{-1}\bb_f .
  \label{eq:storedhermpairlinks}
\end{equation}
Although the full-mesh links are reverses of one another, their stored
source links are generally not: $\bb_i'\ne-\bb_i$ because the two
endpoints use different lookup-table rotations $S_0$ and $S_0'$.
Nor is $\kb+\bb_i'$ generally equal to $\ki$; rather, $\ki$ is its IBZ
representative. Indeed, because $S_0'\kb=\kf+\bb_f$ modulo a reciprocal
lattice vector and $S_0'\bb_i'=-\bb_f$,
\begin{equation}
  S_0'(\kb+\bb_i')=\kf\pmod{\bG},
  \qquad
  \kb+\bb_i'\in\star(\ki).
  \label{eq:reverseendpointstar}
\end{equation}
The reverse-link counterpart of \cref{eq:seitzdecomp} is therefore
\begin{equation}
  \ghz^{-1}(\kf+\bb_f)\,\ghz(\kf)
  =\ghz(\kb+\bb_i')\;t_{\bR'}\,\hh',
  \qquad \hh'\in G_{\ki}.
  \label{eq:reverseseitzdecomp}
\end{equation}
Here $\ghz(\kb+\bb_i')$ maps $\ki$ to $\kb+\bb_i'$; after this map is
removed, the remaining factor fixes $\ki$, which is why the
little-group element belongs to $G_{\ki}$ rather than requiring
$\kb+\bb_i'=\ki$.
Accordingly, the first member draws on $M^{(\ki,\bb_i)}$ and a
little-group element $\hh\in G_{\kb}$, whereas its partner draws on
$M^{(\kb,\bb_i')}$ and $\hh'\in G_{\ki}$, with separate Seitz
translations and phases.
Applying the overlap reconstruction identity in \cref{eq:Mreconstruction}
to both links in \cref{eq:fullhermpairlinks}, using the forward and
reverse Seitz decompositions in \cref{eq:seitzdecomp,eq:reverseseitzdecomp}, and then imposing the full-mesh
Hermiticity identity in \cref{eq:hermpair} gives
\begin{equation}
  e^{+i\bb_f\cdot\bv_0'}\,e^{-i\ki\cdot\bR'}\,
  M^{(\kb,\bb_i')}\,d(\hh',\ki)
  \;=\;
  e^{+i\bb_f\cdot\bv_0}\,e^{+i\kb\cdot\bR}\;
  d(\hh,\kb)^{\dagger}\,\bigl[M^{(\ki,\bb_i)}\bigr]^{\dagger} .
  \label{eq:dressed}
\end{equation}
This \emph{dressed-dagger} relation connects two independently
integrated inputs through representation matrices and both phase
types. It is a theorem of three consistency premises---(P0)~the stored
inputs are the matrix elements in \cref{eq:MIBZ} in the single-valued
gauge in \cref{eq:defpsifull}; (P1)~the $d$ matrices are computed from
those same states; (P2)~the tabulated $(\hh,\bR)$ satisfy
\cref{eq:seitzdecomp} for the same table entries---so numerical
violations implicate one of P0--P2 (typically a coset representative
used in the wave-function rotation differing from the one recorded in
the tables, or $d$ computed in a different band gauge). It can also be
derived purely at input level, without reference to the full mesh, by
daggering one stored input and running the same
conjugation/coset-decomposition steps on the operator string of
\cref{eq:MIBZ}: the dagger of one stored input equals another stored
input times a $d$ matrix and phases. In a norm-conserving plane-wave
basis the identity holds to machine precision (the rotation is the
exact coefficient relabeling in \cref{eq:ctransport}); with
ultrasoft/PAW pseudopotentials it holds to the accuracy of
consistently rotated augmentation terms. Either way it is a sharp,
\emph{reference-free} consistency check on the DFT export alone: dropping
$e^{-i\bb_f\cdot\bv_0}$ breaks it for nonsymmorphic groups; dropping
$e^{-i\kb\cdot\bR}$ breaks it generically at zone-boundary points.

\subsection{The induced partner map is not an involution}
\label{sec:partnermap}

On IBZ data the pairing induces a \emph{partner map} on stored links,
\begin{equation}
  P:\ (\ki,\bb_i)\ \longmapsto\ (\kb,\bb_i'),
  \label{eq:Pmap}
\end{equation}
$\kb$ the IBZ representative of $\ki+\bb_i$ and $\bb_i'$ the stored
shell index that the star tables assign to $-\bb$ at the mesh point
$\ki+\bb_i$. One might expect $P$ to be an involution ($P^2=\mathrm{id}$),
mirroring $(\bk,\bb)\leftrightarrow(\bk{+}\bb,-\bb)$ on the full mesh.
It is \emph{not}, in general: the return trip passes through the
lookup-table entries, and $P^2$ can land on a \emph{little-group
related} shell vector at $\ki$ rather than on $\bb_i$ itself (the
composite of the four table entries involved fixes $\ki$ but need not
be a pure translation). More explicitly, write $q=(\ki,\bb_i)$,
$p=P(q)$, and $q'=P(p)$. If $q'\ne q$, composing the two
dressed-dagger relations does not return to the same stored leg but
instead gives
\begin{equation}
  M^{(q)}=\mathcal S_{q\leftarrow q'}\!\left[M^{(q')}\right],
  \label{eq:Pchainclosure}
\end{equation}
where $\mathcal S_{q\leftarrow q'}$ is the additional dressed
little-group transformation generated by the four lookup-table
entries. It contains the appropriate endpoint representation matrices
$d$ and the associated nonsymmorphic and lattice-translation phases.
For exactly symmetry-consistent inputs, \cref{eq:Pchainclosure}
holds exactly. In numerical data, however, $M^{(q)}$ and $M^{(q')}$ are
integrated independently, so this symmetry relation generally holds
only to the symmetry-noise floor. On a \emph{true 2-cycle},
$P^2(q)=q$, closure requires no such additional relation between two
independent stored legs; the direct Hermiticity reversal is therefore
typically satisfied to machine precision.

\subsection{Work halving in the IBZ overlap construction}
\label{sec:halving}

The same structure halves the heavy work. In the fixed gauge the
Wannier-gauge overlaps inherit the pairing, and combining
\cref{eq:hermpair} with the overlap-reconstruction identity
in \cref{eq:overlap_reconstruction} applied at the partner's star tables---at the
mesh point $\bk_{+}=\ki+\bb_i$ with shell vector $-\bb$, whose IBZ
source is the partner link $p=P(q)$ of $q=(\ki,\bb_i)$---gives
\begin{equation}
  \bigl[\Mt^{(q)}\bigr]^{\dagger}
  = e^{-i\varphi_2}\;
  \kflag{2}\!\Bigl[\LL_2^{\dagger}\,\Mt^{(p)}\,\RR_2\Bigr]
  \qquad\Longrightarrow\qquad
  \Mt^{(q)}
  = \overline{e^{-i\varphi_2}}\;
  \kflag{2}\!\Bigl[\RR_2^{\dagger}\,\Mt^{(p)\,\dagger}\,\LL_2\Bigr],
  \label{eq:HP}
\end{equation}
where $(\varphi_2,\LL_2,\RR_2)$ and the flag are the cached phase,
expansion matrices, and conjugation flag of the star member $(\bk_+,-\bb)$ and the second form solves the
first using unitarity of $\LL_2,\RR_2$. \Cref{eq:HP}
already contains the dressing needed for the single step $q\mapsto p$:
the Seitz phase is $e^{-i\varphi_2}$, while the band-side $d$ matrix has
been converted by the gauge intertwining relation into the
target-Wannier expansion contained in $\RR_2$ [\cref{eq:Rdef}]. It
replaces one $O(N_b^2N_W)$ IBZ-overlap product by an $N_W$-dimensional
conjugation. For exactly symmetry-consistent input, \cref{eq:HP}
is exact for every $q$. On a non-2-cycle chain, however, using it to
eliminate one stored overlap also enforces the additional dressed
little-group relation in \cref{eq:Pchainclosure} between $q$ and $P^2(q)$.
Independently integrated numerical inputs satisfy that relation only to
their symmetry-noise floor, so such elimination would spoil the exact
numerical reference/factorized equivalence of
\cref{prop:evaluation_equivalence}. The implementation therefore
derives only the true 2-cycle links (the member with the larger
linear key of each 2-cycle; everything else, including self-paired
links, is computed directly), verifying at build time that each
derived link's partner star-maps to the stored IBZ point. On the
Ge$_4$Ru$_4$ benchmark, \GeRuNderivedPairs{} of the \GeRuNibzPairs{} stored IBZ links $(\bk,\bb)$ are
derived this way.

\section{The quartic spread}
\label{sec:quartic}

The constructive test of the main text asks whether a prescribed symmetric
atomic limit exists.  The spread answers this in two dimensions but not in
three; this section introduces the functional that does, on the same
overlaps, stencil and symmetry machinery as the spread, and derives its
gradient and its IBZ evaluation.  The calculations that use it are in
\cref{sec:quartic_results,sec:bi2se3}.

\subsection{Regularity: what the spread controls and what it does not}
\label{sec:quartic_regularity}

\emph{Notation.}  Let $d$ be the spatial dimension ($d=2$ or $3$ below;
not to be confused with the little-group matrices $d(\hh,\bk)$, which in
this section appear only in \cref{ass:quartic_analytic}) and
$\mathbb T^d$ the Brillouin torus: the Brillouin
zone with opposite faces glued, so that $\bk$ and $\bk+\bG$ are the same
point.  Let $\langle\cdot\rangle=|\mathrm{BZ}|^{-1}\int_{\mathbb T^d}d^dk$ be
the BZ average.  $W^{s,p}(\mathbb T^d)$ is the Sobolev space of functions
whose derivatives up to order $s$ are $p$-integrable, and $H^s=W^{s,2}$ is its
Hilbert case.  For $s=1$,
\begin{equation}
  \lVert f\rVert_{H^1}^2=\langle|f|^2\rangle+\langle|\nabla f|^2\rangle,
  \qquad
  |f|_{H^1}^2=\langle|\nabla f|^2\rangle,
  \label{eq:H1_norm}
\end{equation}
the second being the $H^1$ seminorm, which keeps only the gradient term and
vanishes on constants.  Two embedding facts are used
below~\cite[Sec.~5.6]{Evans2010}: $H^s(\mathbb T^d)$ functions are continuous
only for $s>d/2$, and $W^{1,p}(\mathbb T^d)$ functions are continuous only
for $p>d$ (Morrey's inequality).

\emph{The spread is a gradient energy.}  For the Wannier-gauge Bloch frame
$\boldsymbol\Psi_\bk=(u_{1\bk},\ldots,u_{N_W\bk})$,
\begin{equation}
  \Omega=\langle\lVert\nabla_{\bk}\boldsymbol\Psi_\bk\rVert_F^2\rangle
  -\sum_n|\bar\br_n|^2,
  \label{eq:spread_H1}
\end{equation}
so up to the center term the spread is the squared $H^1$ seminorm of the
frame.  A finite spread therefore gives a continuous frame only for $d=1$
($s=1>d/2$); in two dimensions $H^1$ is critical, and in three it does not
control continuity at all.

\emph{Cost of a point singularity.}  Consider a frame that is smooth except
at one point, where it has no limit.  Near that point it is a non-constant
function of the angular variables alone, $\boldsymbol\Psi_\bk\approx
f(\hat{\bk})$ with $\hat{\bk}=\bk/k$ the point on the unit sphere and
$k=|\bk|$.  Since $\partial\hat{\bk}/\partial\bk=k^{-1}(\idm{}-\hat{\bk}\hat{\bk}^{\mathsf T})$,
the chain rule gives
\begin{equation}
  \lVert\nabla_\bk\boldsymbol\Psi_\bk\rVert_F^2
  =k^{-2}\lVert\nabla_{S}f\rVert_F^2\sim k^{-2},
  \label{eq:point_singularity_gradient}
\end{equation}
with $\nabla_S$ the gradient on the sphere.  With the volume element
$d^dk=k^{d-1}dk\,d\Omega$ and the mesh spacing $h$ as the smallest resolved
$k$, the spread within a radius $k_0$ of the singularity is proportional to
\begin{equation}
  \int_h^{k_0}k^{d-1}\,k^{-2}\,dk=
  \begin{cases}
    \ln(k_0/h), & d=2,\\
    k_0-h, & d=3.
  \end{cases}
  \label{eq:point_singularity_spread}
\end{equation}
In two dimensions this diverges logarithmically as $h\to0$, which is the
growth of \cref{fig:km_divergence}.  In three dimensions it stays
bounded: a point singularity costs a finite spread.

\emph{Example.}  The lattice Dirac model of Ref.~\cite{Qi2008} makes this
explicit,
\begin{equation}
  H(\bk)=\tau_x\otimes\mathbf s(\bk)\cdot\boldsymbol\sigma+M(\bk)\tau_z,
  \quad
  \mathbf s=(\sin k_x,\sin k_y,\sin k_z),
  \quad
  M=m_0+\sum_j\cos k_j,
  \label{eq:dirac_model}
\end{equation}
on the simple cubic lattice ($\bk$ in units of $1/a$, $a$ the lattice
constant), where $\tau_z=\pm1$ labels the $s_{1/2}$ and $p_{1/2}$ Kramers doublets of one
site, so that inversion acts as $\tau_z$.  For $m_0=-2$ (strong
index $(1;000)$) the occupied Kramers pair has the frame
$\boldsymbol\Psi_\bk=(2E(E-M))^{-1/2}\bigl((E-M)\idm{2};\,-\mathbf s\cdot\boldsymbol\sigma\bigr)$.
It is exactly Kramers paired, has
$\lVert\nabla_\bk\boldsymbol\Psi_\bk\rVert_F^2=4/|\bk|^2$ near $\Gamma$, and
has no limit there.  Its spread converges with the mesh
(\cref{sec:quartic_results}) and so does the Kramers-paired spread
minimum.  Yet a strong $\mathbb Z_2$ phase admits no continuous Kramers-paired
basis and hence no exponentially localized
one~\cite{Soluyanov2011,Fiorenza2016,Cornean2017}.  In three dimensions a
bounded constrained spread therefore certifies nothing.

In two dimensions $H^1$ sits at the critical exponent $s=d/2$, where the
embedding fails and a finite spread does not by itself make the frame
continuous.  The obstruction is nevertheless detected, by three results
combined.  First, since unitarity already bounds a frame in $L^2$, a frame is
$H^1$ exactly when its spread is finite [\cref{eq:spread_H1}].  This
alone does not reach the topology, because an $H^1$ map on $\mathbb T^2$ need
not be continuous: $f(\bk)=\log\log|\bk|^{-1}$ near $\bk=0$ is unbounded, yet
square integrable, growing slower than any power of $|\bk|^{-1}$, and its
gradient is too, $|\nabla f|^2=|\bk|^{-2}\log^{-2}|\bk|^{-1}$ and
$\int_{|\bk|<k_0}|\nabla f|^2\,d^2k=2\pi\int_0^{k_0}\frac{dk}{k\log^2 k^{-1}}
=2\pi/\log k_0^{-1}<\infty$, so
$f\in H^1$.  Hence an obstruction to continuous frames does not directly
forbid an $H^1$ one.
Second, and this is the bridge,
at the critical exponent smooth maps are still dense: every $W^{1,p}$ map
into a compact manifold, here the unitary frames, is a $W^{1,p}$ limit of
smooth maps of the same topological class when $p\ge d$~\cite{Schoen1983}
(this fails for $p<d$, as the three-dimensional hedgehog shows).  For frames
the smoothing is explicit, mollification by a real even kernel followed by
polar projection back to orthonormal frames (Appendix~B of
Ref.~\cite{Monaco2018}), and because the kernel commutes with complex
conjugation and with $\bk\to-\bk$ it preserves a constant Kramers
intertwining $\Theta\boldsymbol\Psi_\bk=\boldsymbol\Psi_{-\bk}\Dt(\Theta)$,
which is the form time reversal takes since it carries no lattice phases.
Third, a nontrivial $\mathbb Z_2$ index forbids a continuous Kramers-paired
frame~\cite{Fiorenza2016}.  Hence a Kramers-constrained frame of a
$\mathbb Z_2$-nontrivial pair of bands cannot be $H^1$, for it would smooth
to a continuous one: its spread is
infinite, which is the Kane--Mele divergence of \cref{sec:kanemele}, and
the time-reversal counterpart of the statement of Ref.~\cite{Monaco2018} that
a nonzero Chern number forces an infinite spread.  In three dimensions a
finite spread does not even give a continuous frame, and a different
functional is needed.

\subsection{The spread density}
\label{sec:spread_density}

The spread is a second moment about the centers,
\begin{equation}
  \Omega=\sum_{n=1}^{N_W}\bigl[\langle r^2\rangle_n-|\bar\br_n|^2\bigr]
  =\sum_{n=1}^{N_W}\langle w_n|(\br-\bar\br_n)^2|w_n\rangle,
  \label{eq:spread_about_centers}
\end{equation}
and Blount's identity~\cite{Blount1962,Marzari1997}
$\br\,w_n\leftrightarrow i\nabla_{\bk}\tilde u_{n\bk}$ turns the operator
$\br-\bar\br_n$ on the Wannier function $w_n$ into $i(\nabla_{\bk}+i\bar\br_n)$
on its Bloch periodic part, so with $\langle\cdot\rangle$ the Brillouin-zone
average
\begin{equation}
  \Omega=\langle\rho\rangle,
  \qquad
  \rho_{\bk}\equiv\sum_{n=1}^{N_W}\lVert(\nabla_{\bk}+i\bar\br_n)\tilde u_{n\bk}\rVert^2 .
  \label{eq:spread_density_continuum}
\end{equation}
$\rho_{\bk}$ is the integrand of the spread, a nonnegative density on the
zone whose mean is $\Omega$; it is written about the centers because
$\lVert\nabla_{\bk}\tilde u_{n\bk}\rVert^2$ alone averages to the second moment
$\langle r^2\rangle_n$ about the origin, and the shift by $\bar\br_n$
removes the $|\bar\br_n|^2$ that the spread subtracts.  Equivalently, the
shifted derivative is a plain one acting on the frame translated to its
centers,
\begin{equation}
  (\nabla_{\bk}+i\bar\br_n)\tilde u_{n\bk}
  =e^{-i\bk\cdot\bar\br_n}\,\nabla_{\bk}u^{\rm II}_{n\bk},
  \qquad
  u^{\rm II}_{n\bk}\equiv e^{i\bk\cdot\bar\br_n}u_{n\bk},
  \label{eq:shifted_derivative}
\end{equation}
so that the spread density is the plain gradient energy of the centered
frame,
\begin{equation}
  \rho_\bk=\sum_{n=1}^{N_W}\lVert\nabla_\bk u^{\rm II}_{n\bk}\rVert^2 .
  \label{eq:rho_translated}
\end{equation}
$u^{\rm II}_{n\bk}$ is the cell-periodic
part of the Bloch sum in tight-binding convention~II, in which the phase
carries the orbital position, $\psi^{\rm II}_{n\bk}
=\sum_\bR e^{i\bk\cdot(\bR+\bar\br_n)}w_n(\br-\bR)=e^{i\bk\cdot\bar\br_n}\psi_{n\bk}$
\cite{Vanderbilt2018}; its quasi-periodicity
$u^{\rm II}_{n,\bk+\bG}=e^{i\bG\cdot\bar\br_n}u^{\rm II}_{n\bk}$ is the familiar
non-periodicity of a convention-II Hamiltonian.  Convention~II
presupposes the Wannier gauge, since the phase refers to the Wannier
centers $\bar\br_n$; the superscript therefore replaces, rather than
decorates, the tilde.  Since $\nabla_\bk$ is the
position operator and a phase $e^{i\bk\cdot\bar\br_n}$ shifts its origin,
convention~II measures each orbital from its own center: the constant
connection $\bar\br_n$, i.e.\ the zone average of $\mathbf A_n$, has no curvature
and is removed by the phase, and the subtraction of $|\bar\br_n|^2$ in
\cref{eq:spread_about_centers} is absorbed into the phase, which is why
$\rho_\bk$ is a plain gradient energy.  The center is not lost; it survives
as the twist $e^{i\bG\cdot\bar\br_n}$, i.e.\ modulo a lattice vector.

\subsection{The $p$-spread family \texorpdfstring{$Q_p$}{Qp} and the choice \texorpdfstring{$p=4$}{p=4}}
\label{sec:quartic_family}

The spread density of \cref{eq:spread_density_continuum} generates the
family
\begin{equation}
  Q_p=\langle\rho_{\bk}^{p/2}\rangle,
  \qquad p\ge2,
  \label{eq:quartic_family}
\end{equation}
where the power acts on the density before the BZ average, so that $Q_2=\Omega$
and $Q_4=\langle\rho_\bk^2\rangle$ is the quartic spread, whose discretized
form is \cref{eq:quartic} below.  The subscript is the Sobolev exponent in the following sense.  By
\cref{eq:rho_translated},
\begin{equation}
  Q_p^{1/p}=\bigl\langle\lVert\nabla_\bk u^{\rm II}\rVert^p\bigr\rangle^{1/p}
  \label{eq:qp_seminorm}
\end{equation}
is the $L^p$ norm over the zone of the pointwise Euclidean norm of the
derivative, i.e.\ the $W^{1,p}$ seminorm of $u^{\rm II}$ (the square in
$\rho_\bk$, \cref{eq:rho_translated}, is the Euclidean norm at fixed $\bk$, summed over orbitals and
components; the exponent $p$ acts on it when integrating over $\bk$).  The full $W^{1,p}$ norm adds
$\langle\lVert u^{\rm II}\rVert^p\rangle^{1/p}$, which equals the constant
$N_W^{1/2}$ for an orthonormal frame of $N_W$ states, so a finite $Q_p$ is
the same as $u^{\rm II}\in W^{1,p}$, which is what the embeddings below need.
One point needs care: neither $u$ nor $u^{\rm II}$ is periodic on the torus.
In the periodic gauge in \cref{eq:pergauge} the cell-periodic part obeys
$u_{n,\bk+\bG}=e^{-i\bG\cdot\br}u_{n\bk}$, and the translated frame
therefore obeys
$u^{\rm II}_{n,\bk+\bG}=e^{i\bG\cdot\bar\br_n}e^{-i\bG\cdot\br}u^{\rm II}_{n\bk}$,
a twist by the center phase and by the unitary multiplication operator
$e^{-i\bG\cdot\br}$.  This costs nothing: both factors are unitary on the
cell and independent of $\bk$, so the $W^{1,p}$ seminorm on a fundamental
domain of the zone is the same whichever representative is used, and the
Sobolev and Morrey statements below are applied on that domain with its
faces glued by these isometries (equivalently, to the frame as a section of
the Bloch bundle), where they hold verbatim.  Continuity of $u^{\rm II}$
across the glued faces is then continuity of the frame on the torus, and
since $u_{n\bk}=e^{-i\bk\cdot\bar\br_n}u^{\rm II}_{n\bk}$ with a smooth phase,
$u$ is continuous exactly when $u^{\rm II}$ is.

The members of the family are ordered.  Jensen's inequality states that a
convex function of an average is at most the average of the function,
$\varphi(\langle f\rangle)\le\langle\varphi(f)\rangle$, for any normalized
average such as $\langle\cdot\rangle$ \cite[App.~B]{Evans2010}.  Applied to
$f=\rho^{p/2}$ and $\varphi(x)=x^{q/p}$ with $q\ge p$ it gives
$Q_p^{q/p}\le Q_q$, i.e.\ $Q_p^{1/p}$ is nondecreasing in $p$.  At $p=4$
this is seen directly: with $\langle\rho\rangle=\Omega$ from
\cref{eq:spread_density_continuum},
\begin{equation}
  Q_4=\langle\rho^2\rangle
  =\langle\rho\rangle^2+\bigl\langle(\rho-\langle\rho\rangle)^2\bigr\rangle
  =\Omega^2+\operatorname{Var}(\rho)\ \ge\ \Omega^2 ,
  \label{eq:q4_variance}
\end{equation}
so $Q_4$ penalizes the mean localization cost and, through the variance,
the concentration of the spread density on the zone: two frames of equal
spread are told apart by how unevenly that spread is distributed over $\bk$.

Three facts fix the exponent.

\emph{Continuity.}  $W^{1,p}(\mathbb T^d)\subset C^{0,1-d/p}$ for $p>d$
(Morrey's inequality~\cite[Sec.~5.6]{Evans2010}), where $C^{k,\alpha}$,
$k\in\mathbb Z_{\ge0}$, $\alpha\in(0,1]$, is the H\"older space of functions
whose derivatives up to order $k$ are continuous and whose $k$-th derivatives
are H\"older continuous with exponent $\alpha$; for $k=0$ this is
$|f(\bk)-f(\bk')|\le C|\bk-\bk'|^{\alpha}$, which implies continuity, so
$C^{0,\alpha}\subset C^0$ and a $W^{1,p}$ map is in particular continuous,
with modulus $|\bk-\bk'|^{1-d/p}$ (the main text quotes only the weaker
$W^{1,p}\subset C^0$); the exponent closes to $0$ as $p$ decreases to $d$,
and at $p=d$ and below the embedding fails outright: $W^{1,d}$ contains
discontinuous functions (unbounded ones, such as $\log\log|\bk|^{-1}$ in two
dimensions), so membership no longer guarantees continuity.  A finite $Q_p$ is
therefore a continuity certificate for the frame exactly when $p>d$: $p=2$
suffices in one dimension, is critical in two, and certifies nothing in
three.  This is the dimensional pattern of
\cref{sec:quartic_regularity}: the spread detects the two-dimensional
obstruction only through the localization dichotomy, and in three dimensions
the smallest even exponent above $d$ is $p=4$.

\emph{Rate.}  A frame singular at one point has $\rho_{\bk}\sim|\bk|^{-2}$
there [\cref{eq:point_singularity_gradient}]: the obstruction is
scale-free, so the frame must change by $O(1)$ across every small sphere
$|\bk|=\epsilon$, and the derivative of such a function of angle at radius
$|\bk|$ is of order $|\bk|^{-1}$.  On a mesh of spacing $h$ the mesh point at the singularity
and its neighbors contribute
\begin{equation}
  Q_p\sim\int_h k^{\,d-1}\,k^{-p}\,dk\sim
  \begin{cases}
    h^{\,d-p}, & p>d,\\
    \log h^{-1}, & p=d,\\
    \text{const}, & p<d,
  \end{cases}
  \label{eq:quartic_family_rate}
\end{equation}
the regimes being the Kane--Mele logarithm of the spread ($p=d=2$), the
converging three-dimensional spread ($p=2<d=3$), the $h^{-1}$ law of
\cref{prop:quartic_rate} ($p=4$, $d=3$), and, for the quartic
spread of the Kane--Mele model ($p=4$, $d=2$), $h^{-2}\propto N^2$, which is
the quadrupling per doubling of $N$ observed in
\cref{fig:km_divergence}(b).  A larger $p$ sharpens
the divergence, $h^{-3}$ for $p=6$, but every $p>d$ already turns a point
singularity into unbounded growth, which is all the refinement test needs.

\emph{Cost.}  At fixed centers $\rho_\bk$ is affine in the overlaps
$t_n^{(\bk,\bb)}$ [\cref{eq:spread_density}], so $\rho_\bk^{p/2}$ is a
polynomial in them exactly when $p/2$ is an integer, i.e.\ for even $p$
(the centers, computed from the logarithms of the overlaps, add a smooth
non-polynomial dependence that the gradient handles by one extra term of the
same stencil).  Among the even exponents above $d=3$, $p=4$ is the smallest,
and the only one for which the functional is quadratic in $\rho_{\bk}$: its
gradient, \cref{eq:quartic_gradient}, is the spread gradient reweighted
by $\rho_{\bk}$ at each mesh point plus that center term, so the same
overlaps, IBZ pullback and optimizer serve both $\Omega$ and $Q_4$ at the
same leading-order cost, the band-sized overlap products; only inexpensive
stencil operations are added.  An odd $p$ would not harm the smoothness of
the objective: since $\rho_\bk$ is a weighted sum of squared edge jumps,
$\rho_\bk^{3/2}$ is the cube of a weighted norm of the frame differences,
whose Hessian is continuous and vanishes where the jumps do.  It would only
replace the polynomial by a square root of the overlaps, for no gain in what
the test detects, and an even $p\ge6$ would raise the degree of the gradient
with the same outcome.  $Q_4$ is therefore the minimal member of the family
that certifies continuity in three dimensions, and its evaluation and
gradient cost no more, to leading order, than those of the spread.

\subsection{Discretization}
\label{sec:quartic_definition}

To discretize \cref{eq:rho_translated}, take the forward difference
of the translated frame along a stencil vector $\bb$,
\begin{equation}
  u^{\rm II}_{n,\bk+\bb}-u^{\rm II}_{n\bk}
  =e^{i\bk\cdot\bar\br_n}\bigl(e^{i\bb\cdot\bar\br_n}\tilde u_{n,\bk+\bb}-\tilde u_{n\bk}\bigr).
  \label{eq:shifted_difference}
\end{equation}
With the weights $w_b>0$ of the stencil (shell completeness
$\sum_{\bb}w_b b_\alpha b_\beta=\delta_{\alpha\beta}$; \cref{rem:wb_sign})
the directional derivatives recombine into the gradient,
\begin{equation}
  \begin{split}
    \sum_{\bb}w_b\,\lVert(\bb\cdot\nabla_{\bk})u^{\rm II}\rVert^2
    &=\sum_{\bb}w_b\sum_{\alpha\beta}b_\alpha b_\beta
      \langle\partial_\alpha u^{\rm II}|\partial_\beta u^{\rm II}\rangle\\
    &=\sum_{\alpha\beta}\Bigl(\sum_{\bb}w_b b_\alpha b_\beta\Bigr)
      \mathrm{Re}\langle\partial_\alpha u^{\rm II}|\partial_\beta u^{\rm II}\rangle\\
    &=\sum_\alpha\lVert\partial_\alpha u^{\rm II}\rVert^2
    =\lVert\nabla_{\bk}u^{\rm II}\rVert^2
  \end{split}
  \label{eq:shell_recombine}
\end{equation}
for any $u^{\rm II}$: the first step expands $\bb\cdot\nabla_\bk=\sum_\alpha b_\alpha\partial_\alpha$
on both sides of the inner product, the real part appears because
$b_\alpha b_\beta$ is symmetric in $\alpha\beta$ while the imaginary part of
$\langle\partial_\alpha u^{\rm II}|\partial_\beta u^{\rm II}\rangle$ is antisymmetric
and cancels, and shell completeness reduces the double sum to
$\delta_{\alpha\beta}$.  The right-hand side, summed over $n$, is exactly the
density $\rho_\bk$ of \cref{eq:rho_translated}, so the left-hand side
expresses it through directional derivatives along the stencil alone, which
is what a mesh can supply.  Replacing $(\bb\cdot\nabla_{\bk})u^{\rm II}$ by the
forward difference in \cref{eq:shifted_difference} and expanding the squared
norm,
\begin{equation}
  \lVert e^{i\bb\cdot\bar\br_n}\tilde u_{n,\bk+\bb}-\tilde u_{n\bk}\rVert^2
  =2-2\,\mathrm{Re}\,e^{i\bb\cdot\bar\br_n}\langle \tilde u_{n\bk}|\tilde u_{n,\bk+\bb}\rangle,
  \label{eq:edge_distance}
\end{equation}
gives, in terms of the diagonal Wannier-gauge overlaps $t_n^{(\bk,\bb)}$ of
\cref{lem:diagonly}, the discretized spread density
\begin{equation}
  \rho_{\bk}=2\sum_{\bb}w_b\sum_{n=1}^{N_W}
  \bigl[1-\mathrm{Re}\,e^{i\bb\cdot\bar\br_n}\,t_n^{(\bk,\bb)}\bigr],
  \label{eq:spread_density}
\end{equation}
and the quartic spread is its mean square over the mesh,
\begin{equation}
  Q_4=\frac1{N_k}\sum_{\bk}\rho_{\bk}^2,
  \label{eq:quartic}
\end{equation}
the centers $\bar\br_n$ of \cref{eq:centers} being recomputed at every
evaluation on the fixed branch guides of \cref{sec:guidedlog}.  Each term
of \cref{eq:spread_density} is the squared frame distance across one
edge $(\bk,\bk+\bb)$ of the mesh graph, so $\rho_\bk\ge0$ for positive
weights (\cref{rem:wb_sign}),
and $\rho_{\bk}$ tends to \cref{eq:spread_density_continuum} as $b\to0$.
$Q_4$ carries units of \AA$^4$ and is not the fourth real-space moment, which is the $H^2$
seminorm $\langle\lVert\Delta_{\bk}\boldsymbol\Psi_\bk\rVert_F^2\rangle$ and
would need second-neighbor overlaps.

\begin{remark}[Chord versus arc on the mesh]
\label{rem:chord_arc}
On a mesh the $p=2$ member of the family, $Q_2=N_k^{-1}\sum_\bk\rho_\bk$,
is not the MV spread of \cref{lem:diagonly}.  Writing the phased overlap
as $e^{i\bb\cdot\bar\br_n}t_n^{(\bk,\bb)}=|t_n|e^{iq_n}$, with
$q_n=\im\ln t_n+\bb\cdot\bar\br_n$ the guided phase of
\cref{eq:overlap_gradient}, the mesh average
of $q_n^2$ expands into three terms, of which the cross term is fixed by
\cref{eq:centers} and the last by shell completeness,
\begin{align}
  \frac1{N_k}\sum_{\bk\bb}w_b\,q_n^2
  &=\frac1{N_k}\sum_{\bk\bb}w_b(\im\ln t_n)^2
  +2\bar\br_n\cdot\Bigl[\frac1{N_k}\sum_{\bk\bb}w_b\,\bb\,\im\ln t_n\Bigr]
  +\sum_{\bb}w_b(\bb\cdot\bar\br_n)^2
  \notag\\
  &=\frac1{N_k}\sum_{\bk\bb}w_b(\im\ln t_n)^2-2|\bar\br_n|^2+|\bar\br_n|^2,
  \label{eq:q_fold}
\end{align}
so \cref{eq:omega} reads exactly
$\Omega=N_k^{-1}\sum_{\bk\bb}w_b\sum_n[1-|t_n|^2+q_n^2]$, whereas
\cref{eq:spread_density} contributes $2(1-|t_n|\cos q_n)$ per edge;
the difference is
\begin{equation}
  2(1-|t_n|\cos q_n)-\bigl[1-|t_n|^2+q_n^2\bigr]
  =(1-|t_n|)^2-(1-|t_n|)\,q_n^2-\tfrac1{12}|t_n|\,q_n^4+O(q_n^6),
  \label{eq:chord_vs_arc}
\end{equation}
of fourth order in $b$ for a smooth frame ($1-|t_n|\sim b^2$,
$q_n\sim b$) while each term is of second order.  On the unit circle
the points $1$ and $e^{iq_n}$ are joined by an arc of length $q_n$
and a chord of squared length $2(1-\cos q_n)$; MV's $q_n^2$ is the
squared arc, which needs the angle and hence a logarithm with its branch,
while \cref{eq:spread_density} uses the squared chord, which needs only
the real part once the centers are given; as implemented the centers
themselves are still those of \cref{eq:centers}, so the logarithm and
its branch guides enter $\rho_\bk$ through $\bar\br_n$ alone, not per edge.
The two agree to leading order but not exactly, so
$Q_2=\Omega$ holds in the continuum but is not imposed on the discrete
quantities.
\end{remark}

Two further properties follow from \cref{eq:quartic}.  Relabeling a
Wannier function by a lattice vector, $\tilde u_{n\bk}\to e^{-i\bk\cdot\bR}\tilde u_{n\bk}$,
moves its center by $\bR$ and multiplies $t_n$ by $e^{-i\bb\cdot\bR}$, so
$\rho_\bk$ and $Q_4$ are invariant as long as the branch guides follow the
shift; and the density about the origin instead of the centers,
$\bar\br_n\to0$, defines an uncentered density in which every phase
$e^{i\bb\cdot\bar\br_n}$ becomes $1$ and \cref{eq:spread_density} reduces
to $2\sum_\bb w_b\sum_n[1-\mathrm{Re}\,t_n^{(\bk,\bb)}]
=2\sum_\bb w_b[N_W-\mathrm{Re}\,\mathrm{Tr}\,\Mt^{(\bk,\bb)}]$, since
$\sum_n t_n$ is the trace of $\Mt$; it depends on the diagonals only through
their trace, and a $\bk$-independent mixing
$U(\bk)\to U(\bk)V$ conjugates $\Mt$ by $V$ and leaves the trace unchanged, so
the uncentered density is invariant under constant unitary mixing of the
Wannier functions and therefore need not select compact individual orbitals, which
is why the centered form is used (its phases $e^{i\bb\cdot\bar\br_n}$ are per
orbital and the centers move under $V$).

\subsection{Criterion and rate of divergence}
\label{sec:quartic_criterion}

\begin{remark}[Sign of the stencil weights]
\label{rem:wb_sign}
The least-squares solution of the shell-completeness condition does not fix
the sign of $w_b$, and low-symmetry cells can return a negative shell.  Every
stencil used here has $w_b>0$, which is assumed throughout.  Everything in
\cref{sec:spread_density,sec:quartic_family,sec:quartic_definition} follows from shell completeness alone and holds
for either sign: \cref{lem:diagonly}, the continuum identities
$\langle\rho\rangle=\Omega$ and \cref{eq:q4_variance}, the
recombination in \cref{eq:shell_recombine}, the discretized
density in \cref{eq:spread_density}, \cref{rem:chord_arc}, and the
gradient of \cref{sec:quartic_gradient}.  Positivity enters only through
$\rho_\bk\ge0$: it is what makes $\rho_{\bk}$ a sum of squared edge distances,
hence nonnegative and bounded below by each single edge, on which the mesh
bounds of this subsection rest.  With a negative shell, jumps on
different edges could cancel inside $\rho_{\bk}$, and minimizing $Q_4$ would
no longer force localization.
\end{remark}

A finite $Q_4$ bounds the $W^{1,4}$ norm of the frame, and
$W^{1,4}(\mathbb T^3)\subset C^{0,1/4}$ (Morrey), so the frame is continuous.
The converse holds under the following assumption.
\begin{assumption}
\label{ass:quartic_analytic}
The band projector $P(\bk)$ is analytic on the Brillouin torus and
commutes with the symmetry action, $\hh\,P(\bk)\,\hh^{-1}=P(\hh\bk)$, and
the target matrices $\Dt(\hat g,\bk)$ acting on the Wannier functions are
analytic in $\bk$ and consistent (they satisfy the group law), with the
$\bG$-wrap factors of \cref{rem:Gwrap} included so that $P$ and $\Dt$
are well defined on the torus.
\end{assumption}
\noindent
The hypothesis is on the projector and on the target, not on the
little-group matrices $d(\hh,\bk)$: those are the symmetry action written in
the supplied eigenstate basis, which can be discontinuous at degeneracies
even when $P$ is analytic, and the construction below never uses that
basis.  The assumption holds for an isolated group of bands under a finite
magnetic point group acting isometrically, which covers every case of this
section; it excludes entangled windows and frozen subspaces selected by a
discontinuous criterion, for which only the forward statement (finite $Q_4$
gives a continuous frame) is available.  Under \cref{ass:quartic_analytic} a continuous
symmetric frame is uniformly approximated by an analytic map, which is
averaged over the group action and projected with $P$, both preserving
analyticity and uniform closeness, and then polar-orthonormalized, which
commutes with the unitary and antiunitary actions; the result is an analytic
frame that spans $P$ and satisfies the intertwining, hence an exponentially
localized symmetric Wannier basis (Ref.~\cite{Cornean2017}, Remark~2.9, for
time reversal; the finite-group case is the same construction), and its
$Q_4$ is finite on the compact torus.  For isolated bands a finite
constrained $Q_4$ in the continuum is therefore equivalent to the existence
of the symmetric atomic limit.  The equivalence concerns existence only: the
analytic frame is obtained by the construction above, not by minimization,
so a finite $Q_4$ does not make the $Q_4$ minimizer itself analytic or its
Wannier functions exponentially localized.  On a mesh the statement is quantitative.
Call a mesh frame \emph{admissible} if it satisfies the normalization,
spanning and intertwining constraints at every mesh point, and let
$\delta(\bk,\bb)\equiv\bigl(\sum_n\lVert e^{i\bb\cdot\bar\br_n}\tilde u_{n,\bk+\bb}-\tilde u_{n\bk}\rVert^2\bigr)^{1/2}$
be the jump of the translated frame across the edge $(\bk,\bk+\bb)$, so that
$\rho_\bk=\sum_\bb w_b\,\delta(\bk,\bb)^2$ by \cref{eq:edge_distance,eq:spread_density}.
The bound rests on one property of the constraint set, which we state as a
hypothesis.
\begin{assumption}[Extension property]
\label{ass:extension}
There are $h_0>0$ and $\delta_0>0$, depending only on $P$, $d$ and $\Dt$,
such that on every mesh of spacing $h\le h_0$, every admissible mesh frame
with $\delta(\bk,\bb)<\delta_0$ on all edges extends to a continuous
admissible frame on $\mathbb T^3$.
\end{assumption}
\noindent
The mesh threshold is essential: on a mesh too coarse to resolve the
variation of $P$ and of the symmetry data, a sample can satisfy every
pointwise constraint with no jumps at all (a single $k$ point of a strong
$\mathbb Z_2$ phase under time reversal is such a sample) although no
continuous admissible frame exists.  This is the discrete form of the statement that the set of admissible frames
has a tubular neighborhood of fixed width: a mesh frame with small jumps,
interpolated trilinearly on the cubic mesh (which preserves the symmetry
constraints because the mesh and the interpolation are invariant under the
point group) stays within that width, and the nearest-point projection onto
the constraint set, polar decomposition followed by projection with $P$,
both of which commute with the unitary and antiunitary actions, returns a
continuous admissible frame.  The width $\delta_0$ is controlled by the
Lipschitz constants of $P$, $d$, $\Dt$ on the torus (the smallest $L$ with
$\lVert f(\bk)-f(\bk')\rVert\le L|\bk-\bk'|$, i.e.\ how much the constraint
data can change across one edge) and by the normal injectivity radius of
the constraint set (the largest width within which the nearest-point
projection onto it is single-valued); $h_0$ must be small against the same Lipschitz constants, so that the
interpolated frame stays within the width; we do not quantify either
constant here, and the full argument, including the role of the
$\bk$-dependent target phases and of the special-momentum strata where the
pointwise constraints change, is deferred.
\begin{proposition}
\label{prop:quartic_rate}
On a uniform cubic mesh of spacing $h\le h_0$ with the six-neighbor stencil,
under \cref{ass:extension}, if no continuous admissible frame
exists then
every admissible mesh frame obeys
\begin{equation}
  Q_4\ \ge\ \frac{\delta_0^4}{4|\mathrm{BZ}|}\,h^{-1},
  \label{eq:quartic_rate_bound}
\end{equation}
with $|\mathrm{BZ}|$ the zone volume.
\end{proposition}
\begin{proof}
If every edge had $\delta(\bk,\bb)<\delta_0$, \cref{ass:extension}
would produce a continuous admissible frame, contradicting the hypothesis.
Hence some edge $(\bk_0,\bb_0)$ has $\delta(\bk_0,\bb_0)\ge\delta_0$.  For the
six-neighbor stencil $w_b=1/(2h^2)$, so
$\rho_{\bk_0}\ge w_b\,\delta(\bk_0,\bb_0)^2\ge\delta_0^2/(2h^2)$.  All terms of
$Q_4=N_k^{-1}\sum_\bk\rho_\bk^2$ are nonnegative and $N_k^{-1}=h^3/|\mathrm{BZ}|$,
so $Q_4\ge(h^3/|\mathrm{BZ}|)\,\delta_0^4/(4h^4)$.
\end{proof}
\noindent
The bound is a lower bound for every obstruction and is attained by point
obstructions: the Dirac frame of \cref{sec:quartic_regularity} is
admissible and has $Q_4\le Ch^{-1}$, so the constrained infimum of that
target grows exactly like $h^{-1}$, linearly in the mesh size $N$ of an
$N^3$ mesh.  Not every obstruction can be concentrated into points.  A line
defect costs $h^{-2}$ by \cref{eq:quartic_family_rate} with the defect
dimension in place of the point, and some topologies force one: for a
stack of Chern layers, $P(\bk)=P_C(k_x,k_y)$ with $c_1(P_C)=1$, every slice
of fixed $k_z$ carries a Chern number, so a frame continuous except at
finitely many points would be continuous on some slice, which is impossible;
the defect meets every slice, the spread grows as $\ln N$ and $Q_4$ as
$N^2$.  The main text therefore states the growth as at least linear.  An
optimizer supplies upper bounds on this infimum, and a
feasible target converges, as the trivial controls of
\cref{sec:quartic_results} show.

\subsection{Gradient, Hermiticity pairs, and IBZ pullback}
\label{sec:quartic_gradient}

In the Wirtinger convention of \cref{lem:overlap_gradient} the
overlap-space gradient of \cref{eq:quartic} is diagonal,
\begin{equation}
  K^{(\bk,\bb)}\equiv\frac{\partial Q_4}{\partial\overline{\Mt^{(\bk,\bb)}}}
  =\frac{w_b}{N_k}\,\diag_n\!\Bigl[-2\rho_{\bk}\,e^{-i\bb\cdot\bar\br_n}
  -\frac{i\,\bb\cdot\mathbf B_n}{2\,\overline{t_n^{(\bk,\bb)}}}\Bigr],
  \qquad
  \mathbf B_n=\frac4{N_k}\sum_{\bk,\bb}w_b\,\rho_{\bk}\,\bb\,
  \im\bigl(e^{i\bb\cdot\bar\br_n}t_n^{(\bk,\bb)}\bigr),
  \label{eq:quartic_gradient}
\end{equation}
the second term being the derivative through the moving centers.

To see this, write $Q_4$ as a function of the diagonals $t_n^{(\bk,\bb)}$ both
directly and through $\bar\br_n(t)$ of \cref{eq:centers}, and apply the
chain rule,
\begin{equation}
  \frac{\partial Q_4}{\partial\overline{t_n^{(\bk,\bb)}}}
  =\frac{2\rho_\bk}{N_k}\,\frac{\partial\rho_\bk}{\partial\overline{t_n^{(\bk,\bb)}}}
  +\sum_{\bk'}\frac{2\rho_{\bk'}}{N_k}\,
   \frac{\partial\rho_{\bk'}}{\partial\bar\br_n}\cdot
   \frac{\partial\bar\br_n}{\partial\overline{t_n^{(\bk,\bb)}}} .
  \label{eq:quartic_chain}
\end{equation}
The three factors are elementary: with
$\mathrm{Re}(e^{i\phi}t)=\tfrac12(e^{i\phi}t+e^{-i\phi}\bar t)$,
$\partial_{\bar\br_n}\mathrm{Re}(e^{i\bb\cdot\bar\br_n}t)=-\bb\,\im(e^{i\bb\cdot\bar\br_n}t)$
and $\im\ln t=(\ln t-\ln\bar t)/2i$,
\begin{align}
  \frac{\partial\rho_\bk}{\partial\overline{t_n^{(\bk,\bb)}}}
  &=-w_b\,e^{-i\bb\cdot\bar\br_n},
  \label{eq:quartic_chain_a}\\
  \frac{\partial\rho_{\bk'}}{\partial\bar\br_n}
  &=2\sum_{\bb'}w_{b'}\,\bb'\,\im\bigl(e^{i\bb'\cdot\bar\br_n}t_n^{(\bk',\bb')}\bigr),
  \label{eq:quartic_chain_b}\\
  \frac{\partial\bar\br_n}{\partial\overline{t_n^{(\bk,\bb)}}}
  &=-\frac{w_b}{N_k}\,\bb\,\frac{i}{2\,\overline{t_n^{(\bk,\bb)}}} .
  \label{eq:quartic_chain_c}
\end{align}
\Cref{eq:quartic_chain_a} gives the first term of
\cref{eq:quartic_gradient}; the $\rho$-weighted sum of
\cref{eq:quartic_chain_b} over $\bk'$ is $\mathbf B_n$, and its product
with \cref{eq:quartic_chain_c} gives the second term.

For the spread
written as $N_k^{-1}\sum w_b\sum_n[1-|t_n|^2+q_n^2]$ with the guided
phase $q_n$ of \cref{eq:overlap_gradient}
[\cref{eq:q_fold}] the analogous center term vanishes, because the
MV centers are the stationary point of that expression in $\bar\br_n$: it is
quadratic in $\bar\br_n$ with
$\partial_{\bar\br_n}N_k^{-1}\sum_{\bk\bb}w_bq_n^2
=2[N_k^{-1}\sum_{\bk\bb}w_b\bb\,\im\ln t_n+\bar\br_n]$ by shell
completeness, which vanishes exactly at the center of \cref{eq:centers},
so a derivative taken through $\bar\br_n$ contributes nothing.  This
is why \cref{lem:overlap_gradient} carries no separate center term (in
the form of \cref{eq:omega} the same contribution appears instead as
the $\bb\cdot\bar\br_n$ inside $q_n$ of \cref{eq:overlap_gradient}).  For $Q_4$ the derivative with respect
to the centers is weighted by $\rho_\bk$, $\sum_{\bk\bb}w_b\rho_\bk\bb\,\im(\cdots)$
rather than $\sum_{\bk\bb}w_b\bb\,\im(\cdots)$, so it is not the stationarity
condition of the centers and survives as $\mathbf B_n$.

The two-endpoint assembly of
\cref{eq:reference_gradient} applies unchanged.  The merged form of
\cref{lem:merge} does not: it needs $K^{(\bk+\bb,-\bb)}=K^{(\bk,\bb)\dagger}$,
which fails because the two members of a Hermiticity pair see different
densities $\rho_\bk\ne\rho_{\bk+\bb}$; replacing $K^{(\bk,\bb)}$ by the
Hermiticity-pair average $\tfrac12(K^{(\bk,\bb)}+K^{(\bk+\bb,-\bb)\dagger})$ leaves the
differential unchanged and restores the pairing, after which the IBZ pullback
of \cref{sec:gradient} and the constrained update are those
of the spread: the reconstruction map of \cref{thm:overlap_reconstruction}
does not depend on the objective, so the star pullback
$\mathcal K^{(\ki,\bb_i)}=\sum_{\kf\in\star(\ki)}\kflag{f}[e^{i\varphi_f}]\,
\mathcal L\,\kflag{f}[K^{(\kf,\bb_f)}]\,\mathcal R^\dagger$ applies to any
diagonal $K$, the IBZ-factorized evaluation forms $\rho_\bk$ and
$\mathbf B_n$ from the reconstructed diagonals, and the pair-averaged
$K^{(\bk,\bb)}$ enter the merged $\pm\bb$ assembly
$G(\bk)=2\sum_\bb M^{(\bk,\bb)}U(\bk+\bb)K^{(\bk,\bb)\dagger}$ of
\cref{lem:merge} unchanged.

These formulas are implemented in \textsc{Wannier.jl} as the
\texttt{Quartic} objective and verified against finite differences, including
the negative controls without the center term and without the
Hermiticity-pair average, against the full-mesh evaluation on unitary and
antiunitary stars, and against the analytic frame
$u_\bk=e^{ia(\sin k_x+\sin k_y+\sin k_z)}$, whose continuum value
$Q_4=\tfrac{21}{8}a^4$ the finite-difference evaluation of
\cref{eq:spread_density} reproduces with an error of second order in
the mesh spacing.  The quartic minimization is started, where possible, from
the spread minimizer of the same constraint manifold, where the gradient of
$\Omega^2$ vanishes and only that of $\operatorname{Var}(\rho)$ remains;
otherwise from the projection start (\cref{sec:bi2se3} for the
iteration counts).

\section{Band-representation labels and target construction}
\label{sec:bandrep}

The feasibility test in \cref{eq:feasibility} compares the matrices $d$ and $\Dt$
numerically and never needs the names of the irreps it counts.  Relating a
calculation to the tables of topological quantum chemistry~\cite{Bradlyn2017,Elcoro2021}
and choosing a target, however, require those names: the band irreps at the
maximal $k$ points in the labels of the Bilbao Crystallographic Server (BCS),
their decomposition into band representations, and trial orbitals that realize
a chosen decomposition.  This section fixes the conventions of these three
steps and their caveats.  They are implemented in \textsc{Wannier.jl} on top
of Crystalline.jl~\cite{Christensen2022}, which provides the BCS little-group
irreps and band representations, and spglib~\cite{Togo2024}, which provides
the standardization.  Crystalline.jl (v0.6) does not tabulate double-group
little-group irreps; spinful crystals are handled by numerical induction
instead (\cref{sec:bandrep_spinful}), with provisional labels in place of
the BCS names.  Magnetic groups other than gray ones are not covered.
Throughout, the \emph{input setting} is the cell of the
Wannier90 input, with fractional coordinates $x$; the orientation $(\hat z,\hat
x)$ of a trial orbital is called its \emph{local axes}; ``frame'' keeps its
meaning of a Bloch frame.

\subsection{Standard setting and its ambiguity}
\label{sec:bandrep_setting}

Wyckoff letters and irrep labels are defined in the standard setting of the
International Tables~\cite{Aroyo2016}, the conventional cell with origin
choice~2 where two origins exist.  Quantities in the standard setting carry
the subscript ``std''; unsubscripted ones refer to the input setting, with
lattice vectors $\mathbf a,\mathbf b,\mathbf c$ and fractional coordinates $x$.
The input setting is mapped to the standard one by a matrix $P$ and an origin
shift $p$,
\begin{equation}
  (\mathbf a_{\mathrm{std}},\mathbf b_{\mathrm{std}},\mathbf c_{\mathrm{std}})
  =(\mathbf a,\mathbf b,\mathbf c)\,P^{-1},
  \qquad
  x_{\mathrm{std}}=Px+p,
  \qquad
  k=P^{T}k_{\mathrm{std}} ,
  \label{eq:setting}
\end{equation}
with $k$ and $k_{\mathrm{std}}$ fractional in the respective reciprocal bases.
This is the convention of spglib~\cite{Togo2024}, whose transformation matrix
and origin shift are $P$ and $p$ as they stand, as are the fields
\texttt{transformation} and \texttt{origin\_shift} of the standard setting in
\textsc{Wannier.jl}; it differs from the convention of the International
Tables~\cite[Chap.~1.5]{Aroyo2016}, which describes the same change of setting
by the inverse pair, $(\mathbf a_{\mathrm{std}},\mathbf b_{\mathrm{std}},
\mathbf c_{\mathrm{std}})=(\mathbf a,\mathbf b,\mathbf c)\,P_{\mathrm{ITA}}$ and
$x_{\mathrm{std}}=P_{\mathrm{ITA}}^{-1}(x-p_{\mathrm{ITA}})$, so that
$P=P_{\mathrm{ITA}}^{-1}$ and $p=-P_{\mathrm{ITA}}^{-1}p_{\mathrm{ITA}}$.
For a centered lattice $P$ is not unimodular; for diamond-structure silicon the
input cell is
the primitive fcc cell and the standard one the conventional cube.  An
operation $\{W|w\}$ in fractional coordinates, $x\mapsto Wx+w$, is the same
map of points in either setting; substituting $x=P^{-1}(x_{\mathrm{std}}-p)$
gives $x_{\mathrm{std}}\mapsto P(Wx+w)+p$, i.e.
\begin{equation}
  \{W_{\mathrm{std}}|w_{\mathrm{std}}\}=\{P|p\}\{W|w\}\{P|p\}^{-1},
  \qquad
  W_{\mathrm{std}}=PWP^{-1},\quad
  w_{\mathrm{std}}=Pw+p-W_{\mathrm{std}}\,p ,
  \label{eq:setting_operation}
\end{equation}
with the composition rule in \cref{eq:comp}.  Its Cartesian rotation
$S=AWA^{-1}$ ($A$ the input lattice vectors as columns) does not depend on
the setting, so local axes are always given in the input Cartesian axes.
spglib returns origin choice~1 by default and is re-run with the Hall number of
choice~2; every operation of the standardized group is then checked to be
integral in the input lattice basis and to map every atom onto an atom of the
same species.

The standard setting is not unique.  The Euclidean normalizer of the space
group~\cite[Chap.~3.5]{Aroyo2016},
\begin{equation}
  N(G)=\{\,n \text{ an isometry of } \mathbb R^3 :\ nGn^{-1}=G\,\},
  \label{eq:normalizer}
\end{equation}
consists of the rigid motions (origin shifts, rotations, reflections) that map
the set of symmetry operations of $G$ onto itself, though not necessarily the
crystal onto itself.  It contains $G$, whose elements change nothing; an
element $\{Q|q\}\in N(G)\setminus G$ instead moves the crystal to a different
position with the same symmetry operations in the same coordinates, so the
setting $(QP,\,Qp+q)$ is standard as well.  Such an element permutes the
Wyckoff positions and, through the translation phases, relabels the irreps.  In $Fd\bar3m$ the shift
$q=(\tfrac12,\tfrac12,\tfrac12)$ maps $8a\to8b$ and $16c\to16d$, and replaces
the inversion $\{\bar1|0\}$ by $\{\bar1|2q\}$, whose character at
$L=(\tfrac12,\tfrac12,\tfrac12)$ acquires the factor $e^{-2\pi i\,k_L\cdot
2q}=-1$: the parities at L flip, exactly the $L_3^+\leftrightarrow L_3^-$
difference between the $16c$- and $16d$-induced band representations of
\cref{sec:tqc_benchmark}.  This is not hypothetical: spglib places the
silicon atoms on $8b$, where the bond midpoints are called $16d$.

We therefore fix the setting by a rule on the atoms: among all settings
related by $N(G)$, we select the one that puts the atoms on the lowest Wyckoff
letters.  Concretely, the Wyckoff letter of every atom is computed in each
candidate setting, and the setting whose sorted list of letters comes first
alphabetically is kept; ties are broken by the letters in atom order, and then
in favor of the simplest element, the identity $Q$ before other rotations.  For
silicon this selects the textbook setting, with the atoms on $8a$ and the bond
midpoints on $16c$.  The International Tables fix the setting of the group, not the
placement of the atoms among the $N(G)$-related descriptions; the rule is
therefore a convention, of the same kind as the standardization of crystal
structure data by Parth\'e and Gelato~\cite{Parthe1984}, which selects among
the same candidates by a different criterion and need not pick the same one.

The candidate settings are the elements $\{Q|q\}$ of $N(G)$, which we
enumerate in the standard setting in two steps.  First, the rotation part $Q$
must be an isometry of the conventional lattice, $Q^TMQ=M$ with $M$ its metric
tensor, and must map the point group of $G$ onto itself; we search the integer
matrices with entries $0,\pm1$, which contain all such isometries, and keep one
$Q$ per coset of the point group, since $Q$ and $WQ$ with $W$ in the point
group lead to the same settings up to an operation of $G$.  Second, for each
$Q$ the origin shift $q$ must make every conjugated operation
$\{Q|q\}\{W|w\}\{Q|q\}^{-1}$ an element of $G$, a condition that is checked
directly for every $q$ on a grid of spacing $\tfrac1{24}$ in each fractional
coordinate, fine enough for the origin shifts of the tabulated
normalizers~\cite[Chap.~3.5]{Aroyo2016}.  In polar groups such as
$P4mm$ the origin may be shifted continuously along the polar axis; the grid
then samples this continuous family, which only changes the free parameters of
the Wyckoff positions and not their letters.  When no two Wyckoff positions of
$G$ have the same multiplicity the letters cannot change, and the search is
skipped.

Because the rule depends on the atoms, labels agree with a database entry only
if that entry uses the same setting.  The transformation in \cref{eq:setting}
is therefore reported with every result.

\subsection{Irrep labels at the maximal \texorpdfstring{$k$}{k} points}
\label{sec:bandrep_labels}

For every maximal $k$ point the little-group irrep tables of the
BCS~\cite{Stokes2013,Elcoro2017} (the irrep tables below) list one
representative of its star, which we denote $k_v$ (fractional in the
standard reciprocal basis, i.e.\ a particular $k_{\mathrm{std}}$; the
subscript $v$ stands for the vector listed in these tables and is unrelated to
the translation $\bv$ of \cref{eq:seitz}), together with the irreps
$D_\alpha$ of its little group $G_{k_v}$.  The index $\alpha$ runs over these
irreps and stands for their BCS labels, for instance $\alpha=L_3^-$ at L;
$\chi_\alpha$ below is the character of $D_\alpha$ carried over to the
physical convention.  The tabulated matrices follow the convention
$D_\alpha(\{E|t\})=e^{+2\pi i\,k_v\cdot t}$ for a lattice translation $t$
(fractional), whereas the physical action in \cref{eq:gpsi} gives
$e^{-2\pi i\,k\cdot t}$ (\cref{lem:latt}), which is also the phase system
of $d$ and $\Dt$ [\cref{eq:projrep,eq:Dtdef}].  Complex conjugation reverses the translation phase and
preserves the multiplication law, so the physical irreps are $\overline{D_\alpha}$.
An IBZ point $\ki$ is matched to the star of $k_v$ through an operation
$g=\{W_g|w_g\}\in G$ (standard setting) with $\ki=P^{T}W_g^{-T}k_v$ (mod
$\bG$).  Each $\hh\in G_{\ki}$, taken to the standard setting by
\cref{eq:setting_operation}, is conjugated to
$g^{-1}\hh g=\{W|w\}\in G_{k_v}$; the irrep tables list one operation
$\{W|w_o\}$ per rotation $W$ (a coset representative modulo lattice
translations), and the two differ by the lattice translation $t=w-w_o$, so
that
\begin{equation}
  \chi_\alpha(\hh)=\overline{\Tr D_\alpha(\{W|w_o\})\,e^{2\pi i\,k_v\cdot t}} .
  \label{eq:bcs_character}
\end{equation}
A point reached only as $-\ki$, through time reversal, carries the conjugate
irreps, and the outer conjugation in \cref{eq:bcs_character} is dropped.
The multiplicity of $\alpha$ in a set $\mathcal B$ of bands is
\begin{equation}
  m_\alpha(\mathcal B)=\frac{\sum_{\hh}\overline{\chi_\alpha(\hh)}\,\Tr_{\mathcal B} d(\hh,\ki)}
                  {\sum_{\hh}|\chi_\alpha(\hh)|^2},
  \label{eq:bandrep_multiplicity}
\end{equation}
summed over the unitary coset representatives of $G_{\ki}$, with $\Tr_{\mathcal B}$ the
trace over the bands of $\mathcal B$; $\mathcal B$ is a
degenerate multiplet or the whole band window.  The denominator normalizes
by the norm of $\chi_\alpha$, which with time reversal depends on the Wigner
type of the underlying unitary irrep~\cite{BradleyCracknell} (real type:
realizable by real matrices; complex type: inequivalent to its complex
conjugate; pseudoreal type: equivalent to its complex conjugate but not
realizable by real matrices; Herring's test tells them apart): restricted to
the unitary operations, a time-reversal corepresentation is a single irrep
(real type, norm $|G_{\ki}|$), a pair of inequivalent complex-conjugate
irreps (complex type, $2|G_{\ki}|$), or one pseudoreal irrep taken twice,
whose character doubles (pseudoreal type, $4|G_{\ki}|$); in each case one copy
of the corepresentation counts once.  All three occur without spin, e.g.\ the
complex pair $R_1R_3$ and the doubled pseudoreal $R_2R_2$ at R of
$P2_13$, which the 80 bands of the Ge$_4$Ru$_4$ benchmark
(\cref{sec:ge4ru4_benchmark}) contain \GeRuMultRonethree{} and \GeRuMultRtwotwo{} times.  The same formula with $\Tr_{\mathcal B} d$ replaced by the trace of the
Wannier representation in \cref{eq:Dtdef} gives the band representation induced
by a target, which needs no mesh.  Only the orbitals whose center $\hh$ maps
onto itself up to a lattice vector contribute to that trace, since $D(\hh)$
moves every other orbital to a different center and has a vanishing diagonal
entry there:
\begin{equation}
  \Tr\Dt(\hh,\bk)=\sum_{n\in F(\hh)}e^{-i\bk\cdot\bR_n(\hh)}\,D_{nn}(\hh),
  \qquad
  F(\hh)=\{\,n:\ \hh\btau_n=\btau_n+\bR_n(\hh)\,\},
  \label{eq:target_character}
\end{equation}
with $\bR_n(\hh)$ the lattice vector of \cref{eq:Dorb}.

Each $m_\alpha$ counts how many copies of the irrep $\alpha$ the bands (or
the target) contain, so for correct inputs it must come out as a non-negative
integer, even though \cref{eq:bandrep_multiplicity} is evaluated in
floating point from numerical matrices.  This provides a built-in check: a
value that is not a non-negative integer signals a window that cuts a degenerate multiplet, noisy
representation matrices (\cref{sec:repnoise}), or a setting that does
not describe the crystal; with the unconjugated BCS characters the silicon
multiplicities are indeed non-integral.  For the four valence bands of Si on
the $8^3$ mesh, the multiplets at L are $L_2^-$, $L_1^+$ and the doublet
$L_3^-$, and the $16c$, $16d$ and $8a$ targets induce exactly the contents
quoted in \cref{sec:tqc_benchmark}.

\subsection{Decomposition into band representations}
\label{sec:bandrep_decomposition}

Collecting the multiplicities $m_\alpha(\mathcal B)$ at all maximal $k$ points
into the symmetry-data vector $n$ of a band set $\mathcal B$, typically an
isolated group of $|\mathcal B|$ bands~\cite{Po2017,Elcoro2021}, the
decompositions are the
non-negative integer solutions of
\begin{equation}
  n=\sum_j c_j\,n_j,\qquad \sum_j c_j\dim_j=|\mathcal B|,\qquad c_j\in\mathbb Z_{\ge0},
  \label{eq:bandrep_decomposition}
\end{equation}
where $n_j$ and $\dim_j$ are the symmetry-data vector and dimension of the
band representation induced from a site irrep at a maximal Wyckoff
position.  The solutions are enumerated by depth-first search with each
$c_j$ bounded by the remaining content.  The list $\{n_j\}$ contains
composite band representations, which the BCS tables of elementary band
representations omit, so a solution may appear both with a composite term and
with its elementary constituents.  Site irreps take their BCS names whenever
the content $n_j$ equals that of exactly one BCS elementary band representation
at the same position.  Crystalline.jl names some site irreps differently,
with the same irrep matrices: it labels a site group through an isomorphism
to a tabulated point group, which need not match the orientation of the
symmetry directions that the BCS labels refer to (so $B_{2g}$ and $B_{3g}$
are interchanged at the $3f$ and $3g$ sites of $P6/mmm$, whose site group
$mmm$ has three twofold axes that its group structure alone cannot tell
apart), and it calls the time-reversal pair
${}^1E{}^2E$ of the site group $3$ simply $E$.

The constraint $c_j\ge0$ distinguishes \cref{eq:bandrep_decomposition}
from the symmetry indicators of Ref.~\cite{Po2017}, which allow integer
coefficients of either sign: there the atomic insulators span a lattice
$\{\mathrm{AI}\}$ of symmetry-data vectors, and the indicator group is the
quotient of the lattice $\{\mathrm{BS}\}$ of all vectors that satisfy the
compatibility relations by $\{\mathrm{AI}\}$, computed with Smith normal
forms.  A symmetry-data vector $n$ outside $\{\mathrm{AI}\}$ has a nonzero
indicator (stable topology); a vector in $\{\mathrm{AI}\}$ with no
non-negative decomposition carries a symmetry-indicated fragile
obstruction~\cite{Po2018,Song2020}, which by itself does not exclude a
stable invariant invisible to the symmetry data; only a
non-negative solution is a band representation in the sense of
Ref.~\cite{Bradlyn2017} and supplies a target.  An empty solution set
therefore means stable or fragile topology at the level of maximal-$k$-point
data, or a band group that does not close.  The three are told apart with the
Smith normal form $B=S\Lambda T$ of the matrix $B$ whose columns are the $n_j$,
extended by the row of dimensions $\dim_j$ (and $n$ by $|\mathcal B|$).  With
$y=S^{-1}n$ and $\lambda_1,\dots,\lambda_r$ the nonzero invariant factors,
$n$ is a rational combination of the $n_j$ if and only if $y_i=0$ for $i>r$,
and an integer one if and only if in addition $y_i\equiv0 \pmod{\lambda_i}$
for $i\le r$.  This gives four outcomes: $n$ is not a rational combination,
so it violates the compatibility relations and the bands are not an isolated
group (or the window cuts one); $n$ is a rational but not an integer
combination, a stable phase whose symmetry indicators
$\nu_i=y_i\bmod\lambda_i$ for $\lambda_i>1$ are not all zero~\cite{Po2017};
$n$ is an integer combination without a non-negative one, a fragile phase; or
$n$ has the non-negative solutions of \cref{eq:bandrep_decomposition}.
The indicator group $\prod_{\lambda_i>1}\mathbb Z_{\lambda_i}$ is canonical,
but the values $\nu_i$ are coordinates in the Smith basis, not the
conventionally named indices; only whether they vanish is used.  The
silicon valence bands and the Ge$_4$Ru$_4$ bands are band representations;
the spinful examples, one stable and one fragile, follow in
\cref{sec:bandrep_spinful}.  A non-empty set is only necessary
(\cref{rem:local_global_wannier}), and it can be degenerate: in
$Fd\bar3m$ the $E$ representations induced from $8a$ and from $8b$ have
identical symmetry-data vectors.  If the mesh misses a maximal $k$ point the
system in \cref{eq:bandrep_decomposition} is under-determined; on the odd
silicon meshes, which contain only $\Gamma$, both $16c$ and $16d$ solve it,
and the decomposition is refused unless explicitly requested.  For the silicon
valence bands on the $8^3$ mesh the solution is unique, $A_{1g}\uparrow G$
from $16c$.

\subsection{Target construction and ranking}
\label{sec:bandrep_targets}

A term $(\omega,\sigma)$ of a decomposition, with site group $G_\omega$ and
site irrep $\sigma$ of dimension $d_\sigma$, is realized by placing on every
site of the orbit of $\omega$ a set of $d_\sigma$ trial orbitals that spans
one copy of $\sigma$.  For the result to be usable as Wannier90 input, every
orbital must be a single one of its real angular functions
$Y_{lm_r}$~\cite{Pizzi2020}, indexed by $l$ and $m_r=1,\dots,2l+1$ as in its
input.  These are the usual real spherical harmonics $Y_{lm}$ reordered as
$m=0,+1,-1,+2,-2,\dots$ (for $l=2$: $d_{z^2}$, $d_{xz}$, $d_{yz}$,
$d_{x^2-y^2}$, $d_{xy}$), expressed in local axes $(\hat z,\hat x)$ that may
be chosen per orbital.  We use $l\le2$.

\paragraph{Orbitals at one site.}
Whether a copy of $\sigma$ is spanned by individual functions $Y_{lm_r}$
depends on the local axes; for instance $d_{xy}$ alone carries an irrep only
when $\hat x$ and $\hat y$ lie along suitable symmetry directions of the site.
We therefore search the local axes, for one site $\btau$ of the orbit:
\begin{enumerate}
\item Candidate local axes are built from the symmetry directions of
  $G_\omega$: $\hat z$ is taken among the input Cartesian axes and the
  rotation axes of the proper parts $\det(S)\,S$ of the site operations
  (which include the mirror normals), and $\hat x\perp\hat z$ among the same
  directions and their cross products.
\item For every $l$ that contains $\sigma$, and every candidate, we form the
  matrices by which the site operations act on the $l$ shell.  Write the local
  axes as the rows of the orthogonal matrix $V=(\hat x,\hat y,\hat z)^T$ (with
  $\hat y=\hat z\times\hat x$; $V=\idm{3}$ for the Cartesian axes), so that the
  functions in these axes are $Y^V_{lm_r}(\br)=Y_{lm_r}(V\br/|\br|)$.  A site
  operation $\hat u$ with Cartesian rotation $S_{\hat u}$ (proper or improper)
  acts on them as in \cref{eq:gpsi}, and maps the shell onto itself,
  \begin{equation}
    \bigl(\hat u\,Y^V_{lm_r}\bigr)(\br)=Y^V_{lm_r}\bigl(S_{\hat u}^{-1}\br\bigr)
    =\sum_{m_r'}Y^V_{lm_r'}(\br)\,\Delta^l_{m_r'm_r}(S_{\hat u}),
    \label{eq:shell_rotation}
  \end{equation}
  where the origin is placed at the site and the orbital is centered there.
  The $(2l+1)\times(2l+1)$ matrix $\Delta^l(S_{\hat u})$ is real orthogonal; it
  is the block of $D(\hat u)$ in \cref{eq:Dorb} for one orbital shell at
  a fixed site.  For proper $S_{\hat u}$ it is the usual rotation matrix of the
  $l$ shell written in real harmonics; for improper $S_{\hat u}$ it is
  $(-1)^l$ times that of the proper rotation $-S_{\hat u}$, since
  $Y_{lm}(-\br)=(-1)^lY_{lm}(\br)$.  Changing the local axes changes
  $\Delta^l(S_{\hat u})$ only by an orthogonal similarity, so its trace, the
  character of the shell, does not depend on $V$; the entries do.  The
  projector onto all copies of $\sigma$ in this shell is
  \begin{equation}
    \Pi_\sigma=\frac{d_\sigma}{|G_\omega|\,\nu_\sigma}
    \sum_{\hat u\in G_\omega}\overline{\chi_\sigma(\hat u)}\,\Delta^{l}(S_{\hat u}),
    \qquad
    \nu_\sigma=\frac{1}{|G_\omega|}\sum_{\hat u\in G_\omega}|\chi_\sigma(\hat u)|^2,
    \label{eq:site_projector}
  \end{equation}
  where $\nu_\sigma=1$, $2$, or $4$ is the norm of the character, as in
  \cref{eq:bandrep_multiplicity}.
\item The candidate is accepted when $\Pi_\sigma$ is diagonal with entries $0$
  and $1$: then the copies of $\sigma$ are spanned by the functions $Y_{lm_r}$
  with entry $1$, and by no combination of the others.  These functions fall
  into groups that the site operations do not mix; every group of $d_\sigma$
  functions is one copy of $\sigma$, i.e.\ one \emph{orbital option}.
\end{enumerate}
Options from different $l$, or from different groups of one accepted
candidate, are linearly independent, so a term with multiplicity $c_j>1$ takes
$c_j$ of them (for instance an $s$ and a $d_{z^2}$ orbital for two copies of
$A_{1g}$ at a $\bar3m$ site).

\paragraph{Other sites of the orbit.}
The site $\btau'=g\btau$, with $g$ a coset representative of $G_\omega$ in
$G$, receives the same functions with local axes rotated by the Cartesian
rotation $S_g$, since $\gh w(\br)=w(\gh^{-1}\br)$.  For improper $g$ the rotated
axes are left handed; Wannier90 completes $(\hat z,\hat x)$ to right-handed
axes, which changes the sign of the functions odd in $y$ and leaves the
spanned space unchanged.  A Wyckoff position with free parameters, such as $4a$ $(x,x,x)$ of $P2_13$,
does not fix the sites by itself.  If atoms occupy the position, the orbitals
are placed on the atoms, and the copies of a term are distributed over the
atom orbits in turn.  If no atom occupies it, the free parameters are set to
zero and a warning is issued.

\paragraph{Verification and failure.}
The orbitals are verified by inducing their band representation with the exact
orbital matrices of \cref{eq:Dorb} and the multiplicities of
\cref{eq:bandrep_multiplicity}, independently of the induction tabulated
by Crystalline.jl, and comparing it with $\sum_jc_jn_j$ at every maximal
$k$ point.  A site irrep that no $s$, $p$ or $d$ shell carries in any candidate
local axes (for instance $A_2$ and $T_1$ of $\bar43m$, or $A_{1u}$ and
$A_{2g}$ of $\bar3m$) is rejected with an error rather than approximated;
hybrids or $f$ orbitals would be needed.

\paragraph{Crystal-field splitting.}
The construction above starts from a site irrep and looks for orbitals that
carry it.  The same projector in \cref{eq:site_projector} also answers the
opposite question: applied to every site irrep in turn, it decomposes a given
shell at a site into site irreps, i.e.\ it gives the crystal-field splitting
of that shell.  In cubic SrVO$_3$, whose standard
setting with the atoms on the lowest letters puts Sr on $1a$ and V on $1b$
($m\bar3m$), the V $d$ shell splits into $E_g$ ($d_{z^2}$, $d_{x^2-y^2}$) and
$T_{2g}$ ($d_{xz}$, $d_{yz}$, $d_{xy}$), and the isolated $t_{2g}$ manifold
decomposes as $T_{2g}\uparrow G$ from $1b$, realized by these three orbitals
(constrained spread $\SrVOOmegaTtwogMeshFour$ and $\SrVOOmegaTtwogMeshSix$~\AA$^2$ on $4^3$ and $6^3$ meshes); at a
$\bar3m$ site the $d$ shell splits into $A_{1g}\oplus2E_g$.  A copy that no
candidate local axes isolate as a set of real harmonics (such as $T_{1u}$ and
$T_{2u}$ of the V $f$ shell) is reported by its label and multiplicity only.

\paragraph{Ranking the candidates.}
Candidates are ranked with the tools of the preceding sections, before any
projection matrix is computed: the pointwise test in \cref{eq:feasibility} on
the full IBZ mesh, from the same $d$ and the analytic $\Dt$ of each
candidate, and then the constrained spread under mesh refinement
(\cref{rem:local_global_wannier}).  For the silicon valence bands the
unique solution yields $s$ orbitals on the four bond midpoints, the $16c$
target of \cref{sec:tqc_benchmark}.

A decomposition fixes only the symmetry content.  Different Wyckoff positions
or orbital sets that carry the same content are indistinguishable by any
eigenvalue test, and only the constrained spread tells them apart.  In
zincblende GaAs ($F\bar43m$, Ga on $4a$, As on $4c$) the four valence bands
decompose as $A_1\oplus T_2$ ($sp^3$) induced from any of the four maximal
positions, and all four targets are feasible at every $\ki$ of the $4^3$ and
$6^3$ meshes.  Their constrained spreads rank them As ($\GaAsOmegaFourCMeshFour$, $\GaAsOmegaFourCMeshSix$~\AA$^2$
on $4^3$, $6^3$) $<$ Ga ($\GaAsOmegaFourAMeshFour$, $\GaAsOmegaFourAMeshSix$) $<$ empty $4b$ ($\GaAsOmegaFourBMeshFour$, $\GaAsOmegaFourBMeshSix$)
$<$ empty $4d$, which \GaAsFourDStops{} on a vanishing overlap on $4^3$
(\cref{sec:guidedlog}) and reaches $\GaAsOmegaFourDMeshSix$~\AA$^2$ on $6^3$.  Unlike the
silicon bond midpoints ($16c$), the GaAs bond midpoints lie on the non-maximal
line $16e$, which no target at a maximal position reaches; the unconstrained
MLWFs started from bond-directed hybrids localize there, at $\GaAsOmegaMLWFMeshFour$ and
$\GaAsOmegaMLWFMeshSix$~\AA$^2$.  For the isolated group of the lowest \GeRuBRNbands{} bands of the
Ge$_4$Ru$_4$ window ($P2_13$, all atoms on $4a$ with a free parameter; gap
$\GeRuBRGap$~eV) the decomposition is unique, $2A_1\uparrow G\oplus
2\,{}^1E{}^2E\uparrow G$ from $4a$, but $\GeRuBRNcandidates$ distinct $s$, $p$, $d$ orbital
sets on the Ge and Ru orbits realize it.  Four chemically distinct ones, all
feasible at every $\ki$, give constrained spreads of $\GeRuBROmegaBestMeshFour$ and
$\GeRuBROmegaBestMeshSix$~\AA$^2$ on $4^3$ and $6^3$ (Ge $s,p$ with the Ru
$(d_{x^2-y^2},d_{xy})$ pair), $\GeRuBROmegaSecondMeshFour$ and $\GeRuBROmegaSecondMeshSix$~\AA$^2$ (Ge $s,p$ with
the Ru $(d_{xz},d_{yz})$ pair), and a vanishing overlap on both meshes for
the two others (Ge $s$, Ru $s$ and both Ru $d$ pairs; and the lowest-$l$
choice, Ge $s$, Ru $s$, and $p$ pairs perpendicular to the local threefold
axes on Ge and Ru).  The
unconstrained MLWF minimum of the same bands, $\GeRuBROmegaMLWFMeshFour$ and $\GeRuBROmegaMLWFMeshSix$~\AA$^2$, is
reached from every converging start; the symmetry constraint of the best
target costs $\GeRuBRConstraintCostPercent\,\%$ of spread.

\subsection{Spinful band representations}
\label{sec:bandrep_spinful}

Without tabulated double-group irreps, the irreps at a maximal $k$ point are
obtained from the band representations themselves, by numerical induction in
the conventions of $d$ and $\Dt$.  At a representative $\btau_\omega$ of each
maximal Wyckoff position, the spinor shells $Y_{lm_r}\otimes\tfrac12$ with
$l\le3$ carry the matrices $\Delta^l(S_{\hat u})\otimes u(\hat u)$, with
$\Delta^l$ of \cref{eq:shell_rotation}, of the site
operations, with $u$ the SU(2) matrices of the $d$ matrices, i.e.\ the sign
choice of note~(iii) of \cref{sec:dictionary}.  The irreducible
subspaces of this representation of the site group are found by the
commutant diagonalization of \cref{sec:schurunitary}: a random Hermitian
matrix averaged over the site group, $\bar H=|G_\omega|^{-1}\sum_{\hat u}
\rho_l(\hat u)H\rho_l(\hat u)^{-1}$ with
$\rho_l(\hat u)=\Delta^l(S_{\hat u})\otimes u(\hat u)$, commutes with every
$\rho_l(\hat u)$, i.e.\ lies in the commutant of $\rho_l$, and its
eigenspaces are generically the individual irrep copies.  These are then
closed under time reversal $\theta$.  Whether an irrep $\rho$ of the
unitary operations must be combined with its time-reversed image is decided
by Herring's test~\cite{Herring1937,BradleyCracknell}, a character criterion
that distinguishes the three Wigner types of \cref{sec:bandrep_labels}:
for an antiunitary element $a_0$, the average of the character of
$(a_0\hat u)^2$ over the unitary operations $\hat u$ is $+1$, $-1$, or $0$.
Here $a_0=\theta$ commutes with the spatial operations: a spatial operation
changes the coordinates by a real map, which commutes with complex
conjugation, and its spin factor $u\in\mathrm{SU}(2)$ satisfies
$\sigma_y\overline{u}\,\sigma_y=u$, so that
$\theta\,u\,\theta^{-1}=u$ for $\theta=-i\sigma_yK$ (for either sign
choice of $u$).  Hence $(\theta\hat u)^2=\theta^2\hat u^2$, and for a copy
$\rho$ of a site irrep
\begin{equation}
  h_\rho=\frac{\theta^2}{|G_\omega|}\sum_{\hat u\in G_\omega}\Tr\bigl[\rho(\hat u)^2\bigr],
  \qquad \theta^2=-1 \text{ for spinors},
  \label{eq:herring}
\end{equation}
i.e.\ $\theta^2$ times the Frobenius--Schur indicator of $\rho$.  For
$h_\rho=1$, $\rho$ is a corepresentation by itself (no extra degeneracy); for
$h_\rho=-1$ the corepresentation contains $\rho$ twice (for spinors this is
Kramers degeneracy of a real-type irrep); for $h_\rho=0$ it pairs $\rho$ with
its inequivalent complex conjugate.
(A character test is needed.  Testing whether $\theta$ maps a copy into its
own span does not do: when $\rho$ occurs more than once, the copy found by the
commutant is an arbitrary one inside the isotypic component of $\rho$
(\cref{sec:feasibility}), and $\theta$ may map it onto another copy in
that component even when no doubling is needed.)  Each distinct site corepresentation
is spread over the orbit by the coset representatives, which gives an
elementary band representation as an invariant subspace of the Bloch sums of
the shell, with the phases of \cref{eq:Dtdef}.  The irreducible
characters of these representations at a maximal $k$ point, in order of first
appearance, form the basis in which bands, targets and band representations
are decomposed with \cref{eq:bandrep_multiplicity}; at a
time-reversal-invariant $k$ point a pair of complex-conjugate irreps is one
corepresentation.  In every one of the twenty space groups compared
(from $P\bar1$ to $Im\bar3m$), the number and the dimensions of the elementary
band representations obtained this way agree, at every maximal Wyckoff
position, with the BCS table of spinful band
representations~\cite{Elcoro2017,Elcoro2021}.

The labels (dimension and a letter per $k$ point) are not BCS names, and they
depend on the order of the numerical decomposition.  They are made unique by
evaluating everything at one member of each star, $k_0=P^T k_v$, with one list
of operations per setting (translations in $[0,1)$, $u=u(S)$).  Band
characters are known at the IBZ member $\ki=\gh k_0$ of the mesh, for the
operations stored in the \texttt{.isym} file, and are carried to $k_0$
exactly.  An element $\hh_0\in G_{k_0}$ corresponds to
$\gh\hh_0\gh^{-1}\in G_{\ki}$, which in general is not itself stored: it
equals $\epsilon\,t_\bR\,\gh_{\mathrm{stored}}$, where
$\gh_{\mathrm{stored}}$ is the stored operation with the same rotation, $t_\bR$
the lattice translation between the two, and $\epsilon=\pm1$ the sign by
which the SU(2) factor of the product differs from the stored
$u(\gh_{\mathrm{stored}})$ (for spinors; $\epsilon=1$ otherwise).  Then, by
\cref{lem:latt},
$\chi_{k_0}(\hh_0)=\epsilon\,e^{-i\ki\cdot\bR}\,\chi_{\ki}(\gh_{\mathrm{stored}})$,
complex conjugated when only $\theta\gh$ reaches $\ki$.  A spinful target of trial
orbitals is induced at $k_0$ directly.

The decomposition in \cref{eq:bandrep_decomposition} is then solved in two
bases.  The elementary basis, all site corepresentations of the spinor
shells, is the statement of topological quantum chemistry: no solution means
stable or fragile topology.  These site coreps carry provisional labels of
the same kind as the $k$-point ones, written $2a(s\tfrac12)$: the dimension, a
letter counting the coreps of that dimension at the Wyckoff position in the
order in which they first appear when the shells $s\otimes\tfrac12$,
$p\otimes\tfrac12$, $d\otimes\tfrac12$, $f\otimes\tfrac12$ are scanned in
turn, and in parentheses the shell in which the corep first appears.  At the
Au site $3f$ of CsAu$_3$S$_2$ (site symmetry $2/m$) there are two
two-dimensional coreps, $2a(s\tfrac12)$ of even and $2b(p\tfrac12)$ of odd
parity, so every $s$ and $d$ orbital induces $2a(s\tfrac12)$ and every $p$
orbital $2b(p\tfrac12)$; at the S site $2d$ ($3m$) $2a(s\tfrac12)$ is the
Kramers pair of the $m_j=\pm\tfrac12$ type and $2b(p\tfrac12)$ the one that
appears first in the $p$ shell.  The projection basis contains only the band
representations of a spinless site irrep $\sigma$ tensored with spin
$\tfrac12$, realized by the $s$, $p$ or $d$ orbitals of $\sigma$
(\cref{sec:bandrep_targets}) as spin-up and spin-down spinors; these are
the targets that Wannier90 spinor projections can express, and each
multiplicity $c_j$ is bounded by the number of independent orbital options.
An empty solution in the projection basis only says that no such projections
exist.  For the spinful rows of main-text Table~I, the decompositions
reproduce the verdicts of \cref{sec:tqc_benchmark}: the 18 $p$ bands of
Bi$_2$Se$_3$ and the fragile quartet of CsAu$_3$S$_2$ have no decomposition,
and the Smith test of \cref{sec:bandrep_decomposition} separates them: for
Bi$_2$Se$_3$ no integer combination exists and the indicators in
$\mathbb Z_2\times\mathbb Z_4$ are nonzero (stable), for the quartet an integer
combination exists and the indicators vanish (fragile), while the composite
sets of bands of CsAu$_3$S$_2$ are band representations.  The Se-$p$ target differs from the Bi$_2$Se$_3$ bands at $\Gamma$ only,
the S-$p_z$ pairs from the quartet at $\Gamma$, A, M and L, and the Au $d$ +
S $p$ target nowhere from the 42-band set that the quartet forms with its
complement.  In the $\mathbb Z_2$ phase of the
Kane--Mele model the bands decompose into a single elementary band
representation at the empty hexagon center, for $C_{3v}\times\Theta$ as for
$C_{6v}\times\Theta$ (\cref{sec:kanemele}): the rejected sublattice and
$s$-like targets are eigenvalue-detectable, the $\mathbb Z_2$ phase is not.

\subsection{Irrep labels along a band path}
\label{sec:bandrep_path}

\begin{figure}[htb]
  \centering
  \includegraphics[width=0.62\textwidth]{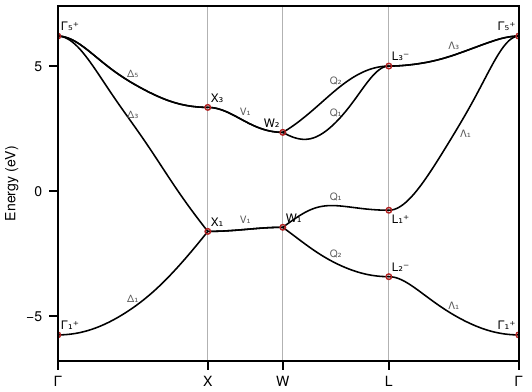}
  \caption{Irrep labels of the four silicon valence bands along
  $\Gamma$--X--W--L--$\Gamma$, from the symmetrized tight-binding model of the
  $16c$ SAWFs on the $8^3$ mesh.  Black: the multiplets at the maximal $k$ points,
  in the BCS labels of the standard setting with the atoms on $8a$; gray: the
  irreps of the lines at the middle of each segment ($\Delta$, V, Q,
  $\Lambda$).  The labels satisfy the compatibility relations along the path.
  Red circles: the DFT multiplet energies at the maximal $k$ points of the
  $8^3$ mesh, labeled from the little-group matrices $d$ of the
  \texttt{.isym} file; they carry the same labels as the model's multiplets
  and coincide with them in energy, since these $k$ points are on the
  localization mesh.}
  \label{fig:si_kpath_irreps}
\end{figure}

A symmetry-adapted gauge also labels the interpolated bands at any $\bk$.  In
the tight-binding convention $H(\bk)=\sum_\bR e^{i\bk\cdot\bR}H(\bR)$, without
orbital-position phases, the Bloch sums of the Wannier functions are those of
\cref{eq:Dtdef}, so an element $\hh$ of the little group $G_\bk$ acts on
them by $\Dt(\hh,\bk)$, and the band representation of the interpolated
eigenvectors $V(\bk)$ is
\begin{equation}
  d_W(\hh,\bk)=V(\bk)^\dagger\,\Dt(\hh,\bk)\,V(\bk),
  \label{eq:path_dmat}
\end{equation}
block diagonal over the degenerate multiplets.  For the SAWF Hamiltonian this
is exact, since
\begin{equation}
  \Dt(\hh,\bk)\,H(\bk)\,\Dt(\hh,\bk)^\dagger=H(\bk)
  \label{eq:path_covariance}
\end{equation}
holds by construction; the residual of that relation is reported per $k$ point, and a gauge
without the constraint (plain MLWF) gives non-integral multiplicities, which
are left unlabeled rather than rounded.  Each multiplet is labeled with
\cref{eq:bandrep_multiplicity} by the BCS irreps of $G_\bk$ evaluated at
its free parameters, on symmetry lines and planes as at the maximal $k$ points,
and consecutive $k$ points of the path are checked against the compatibility
relations: the irreps at a point must subduce to those on an adjacent line or
plane, multiplet window by multiplet window.  A violation flags a band crossing
that the path resolves too coarsely, or broken symmetry.  For the silicon
$16c$ SAWFs on the $8^3$ mesh (residual $\SiKpathIrrepResidual$~eV,
\cref{fig:si_kpath_irreps}) the valence bands read $\Gamma_1^+,\Gamma_5^+$; $\Delta_1,\Delta_3,\Delta_5$;
$X_1,X_3$; $W_1,W_2$; $L_2^-,L_1^+,L_3^-$; $\Lambda_1,\Lambda_1,\Lambda_3$
without compatibility violations, and the multiplets, labels and energies at
$\Gamma$, X, W and L reproduce the DFT irreps of the $d$ matrices
(\cref{sec:bandrep_labels}).  Line labels follow the CDML names of the
tables~\cite{Stokes2013}.  The same construction for spinors would need
double-group irreps on the lines, which are not available
(\cref{sec:bandrep_spinful}).

\section{Wannier interpolation of operators from the IBZ}
\label{sec:interp}

This section proves the operator-interpolation statements of the main
text: the operator-reconstruction theorem and its Fourier assembly, the
position-operator assembly, the spin case, and the neighbor-pair
reconstruction. Throughout, the gauge
satisfies \cref{ass:sawf}, and $\LL(\kf)$,
$\RR(\kf,\bb_f)$, $\varphi(\kf,\bb_f)$, and the conjugation flags
are those of \cref{eq:C2,eq:Rdef,eq:overlap_reconstruction}.
\Cref{sec:interp_symmetry_map} first maps where the group can reduce
the interpolation work and which of these routes the postprocessing
\cref{alg:post} implements; the constructions off that route, among
them the spin and neighbor-pair reconstructions, are exact formulations,
derived below without implementation claims.

\subsection{Where symmetry enters the interpolation}
\label{sec:interp_symmetry_map}

Starting from the IBZ gauge and the IBZ inputs, interpolation runs over
three index sets: the sampled momenta $\kf$ of the localization mesh, at
which the Wannier-gauge matrices are formed; the lattice vectors $\bR$ of the
Fourier coefficients, which are first computed and then stored; and the query
momenta $\mathbf q$, at which the interpolant is evaluated and diagonalized.
The group can be used on each set independently
(\cref{tab:interp_symmetry}), with three consequences.

First, the choice on the $\kf$ side changes the cost of the band-space
rotations and the memory, not the discrete Fourier transform, which costs
$O(N_kN_{\bR}N_W^2)$ per operator component and usually dominates because
$N_{\bR}\sim N_k$: every coefficient needs all $N_k$ phases
$e^{-i\kf\cdot\bR}$, whether the $\kf$ come from a star sum or from a stored
full mesh.  Second, the transform shortens only on the $\bR$ side, by
computing one representative per orbit of index triples $(m,n,\bR)$ under
the orbit map in \cref{eq:hopping_orbit_map} and expanding the orbits once
afterwards.  About $N_{\bR}N_W^2/|\mathcal G|$ coefficients are then
independent, as many as the IBZ data determine, so a single factor
$|\mathcal G|$ is all the group can save in the assembly; for a covariant
gauge the expansion also makes the separate $\bR$-space projection
unnecessary, since it symmetrizes by construction.  Storing only the
representatives, instead, slows every evaluation
(\cref{sec:ibz_mesh_reconstruction}).  Third, the reduction of the query
set is independent of both, and it is the only one that scales with the
number of evaluated momenta.  \Cref{alg:post} takes the route of
the next paragraph.

\begin{table}[htb]
  \centering
  \small
  \caption{Where the group can reduce the interpolation work, starting from
  the IBZ gauge and inputs.  Costs are per operator component, with
  $N_I\approx N_k/|\mathcal G|$ IBZ points, $N_{\bR}\sim N_k$ lattice vectors,
  $N_{\mathbf q}$ query momenta, and block size $s$ of $\Dt$.  A check mark indicates
  the treatments the implementation provides.}
  \label{tab:interp_symmetry}
  \begin{tabular}{>{\raggedright\arraybackslash}p{2.3cm}>{\raggedright\arraybackslash}p{3.0cm}>{\raggedright\arraybackslash}p{3.6cm}>{\raggedright\arraybackslash}p{3.4cm}>{\raggedright\arraybackslash}p{2.6cm}}
    \toprule
    index set & full treatment & symmetry-reduced & saving & exact for \\
    \midrule
    sampled $\kf$: rotations $U^\dagger OU$
      & all $N_k$ points after expansion by \cref{eq:C2}\impl{}
      & $N_I$ points, then star conjugations: \cref{eq:HR}\impl{}, \cref{eq:OWR,eq:posIBZ}\impl{}; \cref{sec:spinSM,sec:twolegSM}
      & rotations and memory, ${\sim}|\mathcal G|$; transform unchanged
      & covariant gauge \\ \midrule
    $\bR$: construction
      & all $N_{\bR}$ coefficients\impl{}
      & orbit representatives, expanded by \cref{eq:hopping_orbit_map}\impl{}
      & transform, ${\sim}|\mathcal G|$
      & sampled matrices averaged by \cref{eq:Osym}; covariant realization in \cref{eq:MDRS_covariance} \\ \midrule
    $\bR$: storage
      & full domain, one batched matrix product\impl{}
      & representatives, expanded by chunks of $\bR$ per batch of $\mathbf q$\impl{}; an orbit sum at every $\mathbf q$ is slower by ${\ge}s$
      & coefficient memory ${\sim}|\mathcal G|$, plus a few bytes per triple; one expansion per batch
      & as above \\ \midrule
    Hermiticity pairs $\pm\bR$
      & both members\impl{}
      & one member assembled and stored\impl{}; $O(\mathbf q)=O(\mathbf 0)+A+A^\dagger$, $A$ the product over the kept half\impl{}
      & assembly, storage, and evaluation product, up to $2$
      & Hermitian operator (\cref{sec:Rspace_hermiticity}) \\ \midrule
    query $\mathbf q$
      & all $N_{\mathbf q}$; the only choice on a path\impl{}
      & irreducible $\mathbf q$ of a uniform mesh, then \cref{eq:observable_expansion}\impl{}
      & Fourier sum and diagonalization, ${\sim}|\mathcal G|$
      & covariant interpolant (Prop.~\ref{prop:offmesh_covariance}) \\ \midrule
    Wannier index at symmetric $\mathbf q$
      & dense diagonalization\impl{}
      & little-group block diagonalization
      & only on a measure-zero set of $\mathbf q$
      & always \\
    \bottomrule
  \end{tabular}
\end{table}

\paragraph{The fastest route.}
The rows combine.  All band-space work stays on the IBZ when the rotations
$\widetilde O(\ki)=U(\ki)^\dagger O(\ki)U(\ki)$ are formed at the $N_I$
irreducible points only, and their star conjugates
$\kflag{f}[\LL(\kf)^\dagger\widetilde O(\ki)\LL(\kf)]$, Wannier-space
matrices of cost $O(N_W^2s)$ each, are streamed in batches of $\kf$ into a
transform that targets only one representative per orbit of index triples
$(m,n,\bR)$.  The transform then costs $O(N_kN_{\bR}N_W^2/|\mathcal G|)$, no
band-space object is formed outside the IBZ, and no full-mesh object need be
stored.  A representative with a nontrivial stabilizer under the orbit map
must be invariant under it, which an average over the stabilizer alone
enforces at negligible cost.  Expanding the representatives by
\cref{eq:hopping_orbit_map} then gives full-domain coefficients that are
symmetric by construction, and that equal the full transform when the
sampled matrices are exactly covariant; keeping only the representatives of
matrices that are not would err at first order in their covariance
residual.  The sampled matrices are therefore made exactly covariant first,
by their group average on the mesh: \cref{eq:Osym} evaluated at the
input momenta, where the raw interpolant equals the sampled matrices, at
$N_k|\mathcal G|$ Wannier-space conjugations.  Because the discrete Fourier
transform commutes with the group action, transforming the averaged matrices
gives exactly the coefficients that the $\bR$-space projection
in \cref{eq:Rspace_symmetrization} produces after the transform: the average is
that symmetrization, moved before the transform, where it lets the transform
skip all but the representatives.  It moves each sampled eigenvalue by at most the norm of the residual it
removes, $|\lambda_j(\mathcal P_G\widetilde O)-\lambda_j(\widetilde O)|
\le\lVert\mathcal P_G\widetilde O-\widetilde O\rVert_2$ (Weyl); at a
protected degeneracy the shift is of first order, so the bound is the
statement, and an exactly covariant sampled operator is unchanged.
For the Hamiltonian of a covariant gauge it acts only at roundoff, and a
gauge that is not covariant to a set tolerance is rejected rather than
averaged, since averaging would hide the defect; for the finite-difference
position matrices of \cref{eq:posW} it removes the discretization error
of the stencil, which an exactly covariant gauge carries as well
(\cref{sec:positionSM}).  For a Hermitian operator the pairing
$O(-\bR)=O(\bR)^\dagger$ (\cref{sec:Rspace_hermiticity}), the
$\bR$-space counterpart of the Hermiticity pairing that halves the IBZ
overlaps (\cref{sec:hermiticity}), halves the work once more,
independently of the group: only one member of each pair
$\pm\bR$ is assembled and stored, and every evaluation becomes
$O(\mathbf q)=O(\mathbf 0)+A(\mathbf q)+A(\mathbf q)^\dagger$, with $A$ the
batched product over the kept half, which halves the dominant product at the
cost of one $N_W^2$ addition per momentum.  Where the group already maps a
triple to its Hermitian partner, for instance through inversion, the two
reductions overlap and the combined saving is smaller.  Storing the full
domain keeps every evaluation a batched matrix product, and on a uniform
query mesh only the irreducible momenta are evaluated.

\paragraph{A memory-saving variant.}
Where the full-domain coefficients do not fit in memory---they take
$16N_{\bR}N_W^2$ bytes per component in double precision, $1.6$~GB for
$N_W=100$ and $N_{\bR}=10^4$---only the representatives are stored.  Rather
than an orbit sum at every $\mathbf q$, which costs $|\mathcal G|$
Wannier-space conjugations per representative and loses the batched product,
each batch of query momenta expands one chunk of orbits to full-domain
coefficients, applies the batched product, and discards the chunk.  The
memory is that of the representatives, a few bytes per triple
$(i,j,\bR)$ of Wannier blocks to name its orbit and the element reaching it,
and one chunk; for blocks of a few orbitals the triple bookkeeping, not the
coefficients, sets it.  The work is that of the full-domain evaluation plus
an expansion of $O(N_{\bR}N_W^2s)$ per batch, which is amortized once a batch
holds more than about $s$ momenta.
The per-$\mathbf q$ orbit sum is preferable only for a few isolated momenta.
The memory-saving variant is an option of \cref{alg:post}, with the
Hermiticity pairing in its orbits.  For a minimum-distance realization whose
Wannier blocks each sit on one center, it never forms the full domain: the
tied nearest replicas $c+\mathbf T$ of each class representative $(i,j,c)$,
weighted by the inverse number of ties, seed the orbits of the realization,
which the group action grows by \cref{eq:MDRS_covariance} and which
then cover the replicas of every class triple, a count the algorithm checks.
Otherwise it compresses the coefficients once they are constructed
(\cref{alg:irreducible}).
The halving of the evaluation product by the pairing is part of the
algorithm for either storage, applied to every operator whose coefficients
obey \cref{eq:Rspace_hermiticity} on a domain closed under
$\bR\to-\bR$.

\subsection{The operator-reconstruction theorem}
\label{sec:operator_reconstruction}

Let $\{\hat O_\mu\}$ be a finite family of Cartesian tensor components.
Here ``components'' refers to the physical spatial label $\mu$, not to
the band indices $m,n$: a scalar has one component, a vector has
$(\hat O_x,\hat O_y,\hat O_z)$, and a rank-two tensor has components
$\hat O_{\alpha\beta}$.  Calling them Cartesian tensor components means
that this real component family is closed under every point-group
operation: a rotation or reflection merely mixes the components by the
usual real Cartesian transformation matrix (or its tensor products),
as made explicit in \cref{eq:Olaw}.
We impose three structural assumptions:
\begin{enumerate}
\item \emph{Lattice periodicity:} $[\hat O_\mu,t_\bR]=0$ for every
      lattice translation, so $\hat O_\mu$ preserves the crystal
      momentum and the band matrices
      $[O_\mu(\bk)]_{mn}=\mel{\psi_{m\bk}}{\hat O_\mu}{\psi_{n\bk}}$
      are well defined with the normalization in \cref{eq:norm}.
\item \emph{Point-group tensor law:}
      \begin{equation}
        \gh^{-1}\,\hat O_\mu\,\gh
        =\sum_\nu D^{(O)}_{\mu\nu}(S)\,\hat O_\nu
        \qquad\forall\,\gh=\{S|\bv\}\in G,
        \label{eq:Olaw}
      \end{equation}
      with $D^{(O)}$ a \emph{real orthogonal} matrix representation
      of the point group.  That only $S$ enters is part of the
      hypothesis: lattice periodicity removes lattice translations, not
      the fractional $\bv$, and an operator referred to the origin, such
      as $\hat\br\times\hat{\mathbf p}$, picks up $\bv$-dependent terms
      and is outside the family.  The law covers scalars,
      polar and axial vectors, and their Cartesian tensor products.
      Complex spherical components may instead be converted to real
      Cartesian combinations. A genuinely complex operator multiplet
      generally also requires a matrix-valued time-reversal action that
      mixes components and lies outside the present theorem.
\item \emph{Magnetic transformation law:} for every antiunitary element
      $\ah=\gh\hat\theta$ of the magnetic group, with $\gh=\{S|\bv\}$,
      \begin{equation}
        \ah^{-1}\,\hat O_\mu\,\ah
        =\eta_O\sum_\nu D^{(O)}_{\mu\nu}(S)\,\hat O_\nu,
        \qquad\eta_O=\pm1
        \label{eq:Olaw_anti}
      \end{equation}
      ($\eta_O=+1$: Hamiltonian; $\eta_O=-1$: spin, orbital moment).
      For kinematic operators such as position and spin this follows from
      the tensor law of $\hat O_\mu$ under every point operation together
      with the time-reversal parity
      $\hat\theta^{-1}\hat O_\mu\,\hat\theta=\eta_O\,\hat O_\mu$.  For the
      Hamiltonian it states only that $\ah$ is a symmetry,
      $\ah^{-1}\hat H\ah=\hat H$; neither $\gh$ nor $\hat\theta$ need be a
      symmetry separately, as in ferromagnetic Fe.
\end{enumerate}

\begin{lemma}[Band-side reconstruction]
\label{lem:Oband}
For every mesh point $\kf$ with IBZ representative $\ki$, write the
lookup-table entry as
$\ghz(\kf)=\{S_0|\bv_0\}\hat\theta^{\,\theta_f}$, where
$\theta_f\equiv\theta_{\kf}$ is the antiunitarity indicator defined in
\cref{eq:g0def}.
\begin{equation}
  O_\mu(\kf)
  =\eta_O^{\,\theta_f}\sum_\nu D^{(O)}_{\mu\nu}(S_0)\,
   \kflag{f}\!\bigl[O_\nu(\ki)\bigr].
  \label{eq:Oband}
\end{equation}
\end{lemma}
\begin{proof}
Unitary entry: by \cref{def:psifull},
$[O_\mu(\kf)]_{mn}
=\mel{\ghz\psi_{m\ki}}{\hat O_\mu}{\ghz\psi_{n\ki}}
=\mel{\psi_{m\ki}}{\ghz^{-1}\hat O_\mu\,\ghz}{\psi_{n\ki}}$, and
\cref{eq:Olaw} gives \cref{eq:Oband} with $\theta_f=0$. Because
both legs carry the full Bloch functions at the same $\bk$, mod-$\bG$
wraps contribute no phases: the wrapped and unwrapped states are the
same functions (\cref{def:psifull},
\cref{rem:Gwrap}). Antiunitary entry $\ah=\gh\hat\theta$: for
any antiunitary $\ah$ and any operator $\hat X$,
$\mel{\ah\phi}{\hat X}{\ah\chi}
=\overline{\mel{\phi}{\ah^{-1}\hat X\,\ah}{\chi}}$, and
\cref{eq:Olaw_anti} gives \cref{eq:Oband} with $\theta_f=1$.
\end{proof}

\begin{theorem}[Cartesian-tensor operator reconstruction]
\label{thm:Oreconstruction}
Under \cref{ass:sawf}, for every star member,
\begin{equation}
  \boxed{\;
  \widetilde O_\mu(\kf)
  =\eta_O^{\,\theta_f}\sum_\nu D^{(O)}_{\mu\nu}(S_0)\,
   \kflag{f}\!\bigl[\LL(\kf)^{\dagger}\,
   \widetilde O_\nu(\ki)\,\LL(\kf)\bigr],
  \qquad
  \widetilde O_\mu(\bk)\equiv U(\bk)^\dagger O_\mu(\bk)\,U(\bk),\;}
  \label{eq:OreconstructionSM}
\end{equation}
which is the star-member reconstruction underlying
main-text Eq.~(11).
\end{theorem}
\begin{proof}
By \cref{eq:C2}, $U(\kf)=\kflag{f}[U(\ki)\,\LL(\kf)]$, hence
$U(\kf)^\dagger=\kflag{f}[\LL(\kf)^\dagger\,U(\ki)^\dagger]$. Insert
\cref{lem:Oband} and use
$\kflag{f}[A]\,\kflag{f}[B]=\kflag{f}[AB]$ together with the reality
of $\eta_O$ and $D^{(O)}$:
\begin{align*}
  \widetilde O_\mu(\kf)
  &=\kflag{f}\bigl[\LL(\kf)^\dagger U(\ki)^\dagger\bigr]\,
   \eta_O^{\,\theta_f}\sum_\nu D^{(O)}_{\mu\nu}(S_0)\,
   \kflag{f}\bigl[O_\nu(\ki)\bigr]
   \\
  &\qquad{}\times
   \kflag{f}\bigl[U(\ki)\,\LL(\kf)\bigr]
   \\
  &=\eta_O^{\,\theta_f}\sum_\nu D^{(O)}_{\mu\nu}(S_0)\,
   \kflag{f}\bigl[\LL(\kf)^\dagger\,\widetilde O_\nu(\ki)\,
   \LL(\kf)\bigr].
  \qedhere
\end{align*}
\end{proof}

\begin{remark}[Role of the two constraints]
Only the expansion in \cref{eq:C2} enters the proof; the intertwining
conditions in \crefrange{eq:C1}{eq:C1p} enter through
\cref{prop:consistency}, which makes the right-hand side
of \cref{eq:OreconstructionSM} independent of the choice of lookup-table
entry. Without the intertwining condition, the reconstructed matrix would
depend on the table, and the star assembly would be convention dependent.
\end{remark}

\begin{remark}[Hamiltonian and sampled-mesh Fourier assembly]
\label{rem:Ofourier}
For $\hat O=\hat H$, $D^{(O)}=1$ and $\eta_O=+1$, and the statement
strengthens: $O(\ki)=\diag[\varepsilon(\ki)]$ by construction, so
$\widetilde H(\kf)=\kflag{f}[\LL(\kf)^\dagger
\widetilde H(\ki)\LL(\kf)]$ holds
exactly. At a sampled little-group-invariant momentum, covariance of the band
Hamiltonian under $d$, together with the intertwining conditions
in \crefrange{eq:C1}{eq:C1p}, makes $\widetilde H$ obey the prescribed Wannier
(co)representation. Its symmetry-enforced multiplets are
therefore algebraically degenerate; only numerical diagonalization error
remains, rather than a splitting set by the localization convergence
tolerance. The star-summed inverse discrete Fourier transform is
\begin{equation}
  H^W(\bR)=\frac1{N_k}\sum_{\ki}\sum_{\kf\in\star(\ki)}
  e^{-i\kf\cdot\bR}\;
  \kflag{f}\!\Bigl[\LL(\kf)^{\dagger}\,\widetilde H(\ki)\,
  \LL(\kf)\Bigr],
  \qquad
  \widetilde H(\ki)\equiv
  U(\ki)^\dagger\diag\bigl(\varepsilon(\ki)\bigr)\,U(\ki),
  \label{eq:HR}
\end{equation}
whose forward discrete Fourier transform reproduces the Hamiltonian exactly
on the full input mesh; \cref{alg:post} evaluates it from the
rotations at the IBZ points and their star conjugations. In
general the $\bR$-space quotient coefficients assemble as
\begin{equation}
  \overline O^W_\mu([\bR])
  =\frac1{N_k}\sum_{\ki}\sum_{\kf\in\star(\ki)}
   e^{-i\kf\cdot\bR}\;
   \eta_O^{\,\theta_f}\sum_\nu D^{(O)}_{\mu\nu}(S_0)\,
   \kflag{f}\!\bigl[\LL(\kf)^{\dagger}\,
   \widetilde O_\nu(\ki)\,\LL(\kf)\bigr],
  \label{eq:OWR}
\end{equation}
the direct generalization of \cref{eq:HR}: heavy rotations
$\widetilde O_\nu(\ki)=U(\ki)^\dagger O_\nu(\ki)U(\ki)$ once per IBZ
point, then $O(N_W^2s)$ block-monomial conjugations of the full
$N_W\times N_W$ matrix per star member
(\cref{rem:monomial}).  The forward discrete Fourier transform of
\cref{eq:OWR} reproduces the reconstructed matrices exactly at every
input-mesh point.  The equation fixes only quotient coefficients modulo
supercell translations, however; off-mesh covariance additionally requires
the $\bR$-space symmetrization derived below.
\end{remark}

\begin{remark}[Position operator excluded]
$\hat\br$ is not lattice periodic, so \cref{thm:Oreconstruction}
does not apply to it directly. The finite-difference construction of
the next subsection replaces $\hat\br$ by the momentum-shifting
exponentials $e^{-i\bb\cdot\hat\br}$, which are not lattice periodic
either ($t_\bR^{-1}e^{-i\bb\cdot\hat\br}t_\bR=e^{-i\bb\cdot\bR}e^{-i\bb\cdot\hat\br}$)
but shift the crystal momentum by $\bb$, and whose reconstruction is governed by
\cref{thm:overlap_reconstruction}; the vector index is carried by the
shell
vectors themselves.
\end{remark}

\subsection{\texorpdfstring{$\bR$}{R}-space symmetrization for off-mesh Fourier interpolation}
\label{sec:symmetry_closed_fourier}

There is a distinction between exact reconstruction on the sampled mesh and
exact covariance of a Fourier interpolant between its points.  Throughout
this subsection the input mesh is a $\Gamma$-centered uniform mesh, i.e.\ a
finite subgroup of the reciprocal torus; all meshes of this work are of
this type.  (For a shifted mesh the definition below can give more quotient
classes than mesh points; in one dimension with $a=1$ the two-point mesh
$k=\pm\pi/2$ gives $\Lambda_N=4\mathbb Z$.  The shifted case needs the
correspondingly twisted transform and is not used here.)
Let $\Lambda$
be the direct lattice and define the Born--von K\'arm\'an superlattice of the
input mesh by
\begin{equation}
  \Lambda_N\equiv
  \bigl\{\mathbf T\in\Lambda:e^{i\bk\cdot\mathbf T}=1
  \text{ for every sampled }\bk\bigr\}.
  \label{eq:mesh_superlattice}
\end{equation}
Two lattice vectors are equivalent on this mesh when
$\bR'=\bR+\mathbf T$ for some $\mathbf T\in\Lambda_N$; their equivalence
class is
$[\bR]\equiv\{\bR+\mathbf T:\mathbf T\in\Lambda_N\}$, an element of the
quotient $\Lambda/\Lambda_N$.  Indeed, every sampled momentum gives
\begin{equation*}
  e^{-i\bk\cdot(\bR+\mathbf T)}
  =e^{-i\bk\cdot\bR}e^{-i\bk\cdot\mathbf T}
  =e^{-i\bk\cdot\bR},
\end{equation*}
so the mesh cannot distinguish hoppings whose lattice vectors belong to the
same equivalence class.  The inverse discrete Fourier coefficient associated
with that class is therefore well defined by
\begin{equation}
  \overline O^W_\mu([\bR])
  \equiv\frac{1}{N_k}\sum_{\bk\,\in\,\text{input mesh}}
  e^{-i\bk\cdot\bR}\,\widetilde O_\mu(\bk),
  \label{eq:quotient_coefficient}
\end{equation}
independently of which representative $\bR\in[\bR]$ is used.  A
\emph{finite-support $\bR$-space realization} distributes this quotient
coefficient among individual lattice-resolved hopping matrices.  We denote the
chosen realization by $O^{W,\mathrm{rlz}}_\mu(\bR)$ (``rlz'' for
realization); it satisfies
\begin{equation}
  \sum_{\mathbf T\in\Lambda_N}
  O^{W,\mathrm{rlz}}_\mu(\bR+\mathbf T)
  =\overline O^W_\mu([\bR]).
  \label{eq:realization_condition}
\end{equation}
Finite support is a practical interpolation choice, not a consequence of the
discrete Fourier transform.  We call the rule that selects the representatives
of each class and their weights an \emph{$\bR$-space scheme}, and its output,
the lattice vectors together with the hopping matrices
$O^{W,\mathrm{rlz}}_\mu(\bR)$ placed on them, the \emph{realization}; one
scheme applied to two gauges gives two realizations.  Two schemes are used
here.  The \emph{Wigner--Seitz scheme} takes the representatives of $[\bR]$
in the Wigner--Seitz cell of $\Lambda_N$, the supercell spanned by
$N_1\mathbf a_1$, $N_2\mathbf a_2$, $N_3\mathbf a_3$ for an
$N_1\times N_2\times N_3$ mesh ($\mathbf a_i$ the primitive vectors), with equal weights over representatives tied
on the cell boundary; its lattice vectors are the same for every pair of
Wannier functions.  The \emph{minimum-distance scheme}~\cite{Pizzi2020}
chooses, for each pair $(m,n)$, the representatives that minimize the
distance $|\bar\br_n+\bR-\bar\br_m|$ between the two Wannier centers,
again with equal weights over ties, so its realization depends on the
centers of the gauge.  An infinite but
absolutely summable realization would be equally valid.  Every realization
obeying \cref{eq:realization_condition} gives the same values on the
input mesh, but its raw Fourier interpolant
\begin{equation}
  O^F_\mu(\mathbf q)=
  \sum_{\bR\in\Lambda}e^{i\mathbf q\cdot\bR}
  O^{W,\mathrm{rlz}}_\mu(\bR)
  \label{eq:raw_fourier}
\end{equation}
can differ away from that mesh.

Let $\mathcal G=G/T$ be the finite magnetic space group modulo lattice
translations, with one coset representative
$g=\{S_g|\bv_g\}\hat\theta^{\,\theta_g}$ and
$\theta_g\in\{0,1\}$.  Its momentum action is
$g\mathbf q=(-1)^{\theta_g}S_g\mathbf q$ modulo a reciprocal vector.  For a
target momentum $\mathbf q$, define its source
$\mathbf q_g=g^{-1}\mathbf q$ and the target-orbital expansion matrix
\begin{equation}
  \LL_g(\mathbf q_g)\equiv\Dt(g^{-1},\mathbf q_g),
  \qquad
  U(\mathbf q)=\kflag{g}
  \bigl[U(\mathbf q_g)\LL_g(\mathbf q_g)\bigr]
  \label{eq:momentum_transport}
\end{equation}
whenever the two gauges are related by symmetry.  Reciprocal-lattice wraps
and the center translations of \cref{eq:Dtdef} are included in
$\LL_g$.  The symmetrized operator multiplet is the group average of the operator
matrices (not of the gauge),
\begin{equation}
  \boxed{\;
  [\mathcal P_G O^F]_\mu(\mathbf q)
  =\frac{1}{|\mathcal G|}\sum_{g\in\mathcal G}
  \eta_O^{\theta_g}\sum_\nu D^{(O)}_{\mu\nu}(S_g)\,
  \kflag{g}\!\left[
    \LL_g(\mathbf q_g)^\dagger O^F_\nu(\mathbf q_g)
    \LL_g(\mathbf q_g)\right].\;}
  \label{eq:Osym}
\end{equation}
For a scalar, time-even Hamiltonian one simply sets
$D^{(H)}=1$ and $\eta_H=+1$.

\begin{proposition}[Exact off-mesh covariance]
\label{prop:offmesh_covariance}
The map $\mathcal P_G$ in \cref{eq:Osym} is an idempotent projector.
Its image obeys, for every $h\in\mathcal G$ and arbitrary $\mathbf q$,
\begin{equation}
  [\mathcal P_G O^F]_\mu(h\mathbf q)
  =\eta_O^{\theta_h}\sum_\nu D^{(O)}_{\mu\nu}(S_h)\,
  \kflag{h}\!\left[
  \LL_h(\mathbf q)^\dagger [\mathcal P_G O^F]_\nu(\mathbf q)
  \LL_h(\mathbf q)\right].
  \label{eq:Oscov}
\end{equation}
Moreover, if the quotient coefficients are assembled by \cref{eq:OWR}
and the realization satisfies \cref{eq:realization_condition}, then, at
every input-mesh point,
$O^F_\mu(\bk)=[\mathcal P_G O^F]_\mu(\bk)=\widetilde O_\mu(\bk)$.
\end{proposition}
\begin{proof}
Let $\mathcal T_g$ denote the summand action in \cref{eq:Osym}, including
its pullback from $\mathbf q_g$, tensor rotation, target-space expansion, and
antiunitary conjugation.  The composition laws of $D^{(O)}$ and $\Dt$ imply
$\mathcal T_g\mathcal T_h=\mathcal T_{gh}$.  Although $\Dt$ can be
projective, the resulting scalar projective composition phase---the cocycle,
so named because associativity imposes the cocycle consistency condition---is
the target-space analog of the phase in \cref{eq:projrep}.  If a composed
expansion matrix differs from the stored one by $\LL\mapsto\omega\LL$, with
$|\omega|=1$, then
$(\omega\LL)^\dagger O(\omega\LL)=\LL^\dagger O\LL$; hence the phase cancels
from the operator action.  The reality of $D^{(O)}$ makes the same statement
valid for antiunitary products.  Hence
\begin{equation*}
  \mathcal T_h\mathcal P_G O
  =\frac{1}{|\mathcal G|}\sum_{g\in\mathcal G}\mathcal T_{hg}O
  =\mathcal P_G O.
\end{equation*}
This is \cref{eq:Oscov}; applying the average again proves
$\mathcal P_G^2=\mathcal P_G$.  For an input-mesh point $\bk$, reorganizing
the raw Fourier sum in \cref{eq:raw_fourier} into equivalence classes and using
the realization condition in \cref{eq:realization_condition} gives
\begin{align}
  O^F_\mu(\bk)
  &=\sum_{[\bR]\in\Lambda/\Lambda_N}
    \sum_{\mathbf T\in\Lambda_N}
    e^{i\bk\cdot(\bR+\mathbf T)}
    O^{W,\mathrm{rlz}}_\mu(\bR+\mathbf T) \notag\\
  &=\sum_{[\bR]\in\Lambda/\Lambda_N}
    e^{i\bk\cdot\bR}\overline O^W_\mu([\bR])
   =\widetilde O_\mu(\bk),
  \label{eq:mesh_reproduction}
\end{align}
where the last equality is discrete Fourier inversion of
\cref{eq:quotient_coefficient}.  Every
$\mathbf q_g=g^{-1}\bk$ is also on the input mesh, so
\cref{eq:mesh_reproduction} returns its sampled matrix.
\Cref{thm:Oreconstruction} then makes every summand in
\cref{eq:Osym} equal to $\widetilde O_\mu(\bk)$, and their average leaves
it unchanged.
\end{proof}

At an off-mesh momentum fixed by a little group, \cref{eq:Oscov} makes
$\mathcal P_G H^F$ an exact intertwiner of the target corepresentation.  Schur's
lemma and its corepresentation counterpart then enforce the required
multiplet degeneracies algebraically.  This conclusion follows from
\cref{eq:Osym}, rather than from choosing a symmetric gauge on the finite
mesh alone.

The same projection can be performed once in $\bR$-space instead of at every
interpolation momentum.  \Cref{eq:Dorb} gives the action on a
home-cell orbital.
For a translated orbital
$\ket{w_{n\bR}}=t_{\bR}\ket{w_{n\mathbf0}}$, \cref{lem:latt} gives
$g t_{\bR}g^{-1}=t_{S_g\bR}$, and hence
\begin{equation}
  g\ket{w_{n\bR}}=
  \sum_a D_{an}(g)\,
  \ket{w_{a,S_g\bR+\bR_a(g)}}.
  \label{eq:wannier_Rspace_action}
\end{equation}
Consequently, a symmetrized realization obeys
\begin{equation}
  \begin{aligned}
    \langle g w_{m\mathbf 0}\rvert\hat O_\mu\lvert g w_{n\bR}\rangle
    &=\sum_{ab}D_{am}(g)^*D_{bn}(g)
      \bigl[O^{W,\mathrm{rlz}}_\mu
      (S_g\bR+\bR_b(g)-\bR_a(g))\bigr]_{ab} \\
    &=\eta_O^{\theta_g}\sum_\nu D^{(O)}_{\mu\nu}(S_g)
      \kflag{g}\!\bigl[[O^{W,\mathrm{rlz}}_\nu(\bR)]_{mn}\bigr].
  \end{aligned}
  \label{eq:Rspace_operator_orbit}
\end{equation}
The first equality expands both transformed orbitals with
\cref{eq:wannier_Rspace_action}.  Their cells are $\bR_a(g)$ for the
bra and $S_g\bR+\bR_b(g)$ for the ket; translating both by $-\bR_a(g)$ gives
their relative cell vector $S_g\bR+\bR_b(g)-\bR_a(g)$.  The second equality
evaluates the same matrix element using
$\mel{g\phi}{\hat X}{g\chi}
=\kflag{g}[\mel{\phi}{g^{-1}\hat Xg}{\chi}]$
together with the tensor law in \cref{eq:Olaw} and the time-reversal parity
$\eta_O$.  For a unitary $g$, this identity follows immediately from
$g^\dagger=g^{-1}$.  An antiunitary $g$ is, by definition, conjugate linear
and norm preserving: for $c_1,c_2\in\mathbb C$,
\begin{equation*}
  g\bigl(c_1\ket{\phi}+c_2\ket{\chi}\bigr)
  =\overline{c_1}\,g\ket{\phi}+\overline{c_2}\,g\ket{\chi},
  \qquad \lVert g\phi\rVert=\lVert\phi\rVert.
\end{equation*}
In any fixed basis it can be written $g=UK$, with $U$ unitary and $K$
entrywise complex conjugation.  Hence
\begin{equation*}
  \langle g\phi\vert g\chi\rangle
  =\langle U\phi^*\vert U\chi^*\rangle
  =\langle\phi^*\vert\chi^*\rangle
  =\overline{\langle\phi\vert\chi\rangle}
  =\langle\chi\vert\phi\rangle.
\end{equation*}
Finally, set $\ket{\zeta}=g^{-1}\hat Xg\ket{\chi}$, so that
$\hat Xg\ket{\chi}=g\ket{\zeta}$.  Applying the preceding identity gives
\begin{equation*}
  \langle g\phi\rvert\hat X\lvert g\chi\rangle
  =\langle g\phi\vert g\zeta\rangle
  =\overline{\langle\phi\vert\zeta\rangle}
  =\overline{\langle\phi\rvert g^{-1}\hat Xg\lvert\chi\rangle}.
\end{equation*}
Thus $\kflag{g}$ is the identity for a unitary $g$ and complex conjugation
for an antiunitary $g$; no Hermiticity assumption on $\hat X$ is required.
Thus one closes the triples $(m,n,\bR)$ under
\begin{equation}
  (m,n,\bR)\longmapsto
  \bigl(a,b,S_g\bR+\bR_b(g)-\bR_a(g)\bigr)
  \quad\text{whenever }D_{am}(g)\ne0\ \text{and}\ D_{bn}(g)\ne0,
  \label{eq:hopping_orbit_map}
\end{equation}
For a constructive formula, unitarity of $D(g)$ allows
\cref{eq:Rspace_operator_orbit} to be written as the forward
$\bR$-space action
\begin{equation}
  \begin{split}
  &\bigl[(\mathcal T_g^{R}O)_\mu
    (S_g\bR+\bR_b(g)-\bR_a(g))\bigr]_{ab} \\
  &\quad=\eta_O^{\theta_g}\sum_{\nu mn}
    D^{(O)}_{\mu\nu}(S_g)D_{am}(g)
    \kflag{g}\!\bigl[[O_\nu(\bR)]_{mn}\bigr]D_{bn}(g)^*.
  \end{split}
  \label{eq:Rspace_group_action}
\end{equation}
The one-shot $\bR$-space symmetry projection is therefore
\begin{equation}
  \boxed{\;
  \mathcal P_G^{R}O^{W,\mathrm{rlz}}
  \equiv\frac{1}{|\mathcal G|}\sum_{g\in\mathcal G}
  \mathcal T_g^{R}O^{W,\mathrm{rlz}}.\;}
  \label{eq:Rspace_symmetrization}
\end{equation}
Its Fourier transform is the momentum-space Reynolds projector already
derived:
\begin{equation}
  \mathcal F[\mathcal P_G^RO^{W,\mathrm{rlz}}]_\mu(\mathbf q)
  =[\mathcal P_G O^F]_\mu(\mathbf q).
  \label{eq:Rspace_fourier_equivalence}
\end{equation}
Thus the pre-interpolation procedure is: choose a realization satisfying
\cref{eq:realization_condition}; for Hermitian components, impose
$O_\mu(-\bR)=O_\mu(\bR)^\dagger$ and include both partner triples
$(m,n,\bR)\leftrightarrow(n,m,-\bR)$; form the finite union of its orbits
under \cref{eq:hopping_orbit_map}, treating coefficients outside the
original support as zero; and apply
\cref{eq:Rspace_symmetrization} once.  Its ordinary Fourier sum then
obeys the exact covariance in \cref{eq:Oscov} at every momentum, without a
further pointwise symmetry average.  Because \cref{eq:Osym} is the identity on
the input mesh, this operation preserves the quotient coefficients
in \cref{eq:quotient_coefficient}.

The same coefficients can be computed before the transform.  Write the
construction as $O^{W,\mathrm{rlz}}=\rho\,\mathcal F^{-1}\widetilde O$:
$\mathcal F^{-1}$ maps the sampled matrices to the quotient coefficients
in \cref{eq:quotient_coefficient}, and $\rho$ distributes each class
coefficient to the replicas of its triple with the weights of the realization.
Call the realization \emph{covariant} if $\rho$ commutes with the group,
$\mathcal T_g^R\rho=\rho\,\mathcal T_g^Q$, where $\mathcal T_g^Q$ is the
action in \cref{eq:Rspace_group_action} on the classes $[\bR]$; the
minimum-distance scheme with covariant centers is covariant by
\cref{eq:MDRS_covariance}, the Wigner--Seitz scheme in general is not.
\begin{corollary}[Mesh average before the transform]
\label{cor:mesh_average}
For a covariant realization,
\begin{equation}
  \mathcal P_G^RO^{W,\mathrm{rlz}}
  =\rho\,\mathcal F^{-1}\bigl[\mathcal P_G\widetilde O\bigr],
  \label{eq:mesh_average_equivalence}
\end{equation}
where $\mathcal P_G\widetilde O$ is \cref{eq:Osym} evaluated at the input
momenta, the group average of the sampled matrices on the mesh.
\end{corollary}
\begin{proof}
The mesh is closed under the group, so the discrete transform intertwines the
two actions, $\mathcal T_g^Q\mathcal F^{-1}=\mathcal F^{-1}\mathcal T_g$ on
sampled matrices; averaging over $g$ gives
$\mathcal P_G^Q\mathcal F^{-1}=\mathcal F^{-1}\mathcal P_G$.  With
$\mathcal P_G^R\rho=\rho\,\mathcal P_G^Q$ for a covariant realization,
$\mathcal P_G^R\rho\,\mathcal F^{-1}\widetilde O
=\rho\,\mathcal P_G^Q\mathcal F^{-1}\widetilde O
=\rho\,\mathcal F^{-1}\mathcal P_G\widetilde O$.
\end{proof}
\noindent
The numerical implementation uses the right-hand side of
\cref{eq:mesh_average_equivalence}: the sampled matrices are averaged on
the mesh, one star at a time from the irreducible momenta, before the
transform, which then targets only the orbit representatives of the
coefficients (\cref{sec:interp_symmetry_map}).  When the star members
are themselves reconstructed from $\ki$ by \cref{lem:Oband}, the
average collapses to a little-group average at the irreducible momentum:
the summand of $g$ acting on the member $\kf=g_0^{-1}\ki$ equals the summand
of $gg_0\in G_{\ki}$ acting on $\widetilde O(\ki)$, because the expansion
matrices compose, $\LL_{g_0}(\ki)\LL_g(\kf)=\LL_{gg_0}(\ki)$ by the
composition law of $\Dt$ (projective signs cancel in the conjugation), and
each $h\in G_{\ki}$ arises exactly once per member.  Hence
\begin{equation}
  [\mathcal P_G\widetilde O]_\mu(\ki)
  =\frac{1}{|G_{\ki}|}\sum_{h\in G_{\ki}}
  \eta_O^{\theta_h}\sum_\nu D^{(O)}_{\mu\nu}(S_h)\,
  \kflag{h}\!\bigl[\LL_h(\ki)^\dagger\,\widetilde O_\nu(\ki)\,\LL_h(\ki)\bigr],
  \qquad \LL_h(\ki)=\Dt(h^{-1},\ki),
  \label{eq:little_group_average}
\end{equation}
which is the operator symmetrization (OS),
main-text Eq.~(12):
$|G_{\ki}|$ block-monomial conjugations per irreducible momentum, the
identity for an exactly intertwining gauge, and the only symmetrization
step the covariant minimum-distance route performs.  For a realization that is
not covariant, such as the Wigner--Seitz one, $\rho$ does not preserve the
symmetry of the averaged classes, and the support is completed by
\cref{eq:hopping_orbit_map} and \cref{eq:Rspace_symmetrization}
applied once more.  Either way the result is
\cref{eq:Rspace_symmetrization}, and band-path evaluation uses only its
ordinary Fourier sums.

This construction is compatible with the minimum-distance scheme
used in Wannier interpolation, but the orbital-dependent shifts in
\cref{eq:hopping_orbit_map} must be retained.  Indeed, the physical
displacement of a matrix element is
\begin{equation}
  \boldsymbol\delta_{mn}(\bR)=\bR+\btau_n-\btau_m,
  \qquad
  \boldsymbol\delta_{ab}
  \bigl(S_g\bR+\bR_b-\bR_a\bigr)
  =S_g\boldsymbol\delta_{mn}(\bR),
  \label{eq:MDRS_covariance}
\end{equation}
so symmetry preserves its length.  A symmetrized minimum-distance realization
therefore retains all equal-distance replicas with their weights, completes
the full orbit in \cref{eq:hopping_orbit_map}, and truncates only whole orbits.
Selecting a single tied representative independently for each $(m,n)$, or
truncating individual triples, can reproduce every mesh value yet break
off-mesh covariance. Conversely, the standard minimum-distance selection that
keeps all tied replicas with equal weights, evaluated with a covariant set of
Wannier centers, is itself covariant.  Covariant here means block compatible:
the center assigned to a Wannier function is mapped by every operation onto
the center of its image, which the prescribed target coordinates
$\btau_n$ satisfy by construction, and which the computed centers of a
covariant gauge satisfy only for functions that symmetry permutes.  The
members of a multiplet that some operation mixes, such as the $e_g$ pair of
a threefold site, have individual centers that are not a covariant point
set (\cref{sec:ge4ru4_benchmark}); the implementation assigns them one
common center, the minimizer of their summed spread, and otherwise uses the
computed center of each function, recomputing the lattice shifts
$\bR_n(g)$ from these centers and rejecting a set that is not covariant to
tolerance (the prescribed $\btau_n$ remain available as an option).  For a
gauge satisfying
\cref{ass:sawf} up to an intertwining residual, its raw Fourier
interpolant in \cref{eq:raw_fourier} already obeys \cref{eq:Oscov} to that
residual, and the projection in \cref{eq:Rspace_symmetrization} removes the
residual.  The projection enforces covariance for every orbit-closed
realization; it does not make different realizations coincide off the
mesh, because a difference between two realizations that is itself
covariant and vanishes on the mesh, a symmetric supercell alias, is
invariant under the group average (\cref{sec:graphene_benchmark} gives the
one-dimensional example $\Delta H(q)=t[1-\cos(Naq)]$).  The
Wigner--Seitz scheme without replica selection has no such property.
\Cref{sec:numerical} quantifies both cases.

Neither the one-shot $\bR$-space projection
in \cref{eq:Rspace_symmetrization} nor its momentum-space form
in \cref{eq:Osym} is Hamiltonian specific.  It should be applied
jointly to every independently Fourier-interpolated, lattice-periodic operator
multiplet whose off-mesh covariance is required.  Quantities constructed
algebraically from already symmetrized primitive operators inherit covariance and
need no second projection.  Position and neighbor-pair objects are exceptions
to the point-local theorem: their dedicated laws below first reconstruct the
sampled mesh, after which centered real-space moments provide homogeneous
Cartesian tensors to which the same group average can be applied.

\paragraph{Relation to prior $\bR$-space symmetrization.}
\label{sec:prior_Rspace_symmetrization}
TBmodels~\cite{Gresch2018} and WannierBerri~\cite{Tsirkin2021} already offer a
  group averaging of $H^W(\bR)$ that relies on atomic-orbital or user-supplied
  representations and acts on the hoppings of a completed full-mesh
  Wannierization.
Our construction differs from theirs in four points: (i) the representations
  are those of the band representation that defines the constraint, so derived
  and hybrid orbitals and magnetic corepresentations need no separate input, and
  the intertwining residual of the converged gauge validates them; (ii) the
  average acts on an already covariant gauge, where it is the identity on the
  sampling mesh and only removes the off-mesh residual, whereas averaging the
  MLWF gauge of ZrSiS with the same representations shifts on-mesh eigenvalues by
  up to $\ZrSiSMLWFOSShift$~eV (\cref{sec:zrsis_benchmark}); (iii) every
  lattice-periodic Cartesian tensor is treated by one law, including the
  inhomogeneous position operator, with proven equivalence to the momentum-space
  projector; (iv) the projection needs no full-mesh data: it is applied as the
  group average of the sampled matrices, streamed from the irreducible momenta,
  where it is equivalent to the $\bR$-space projection, so the Fourier transform
  targets only one representative per orbit of coefficients, $|\mathcal G|$
  times fewer, and the representatives alone can be stored
  (\cref{sec:interp_symmetry_map}).

\subsection{Hermiticity pairing in \texorpdfstring{$\bR$}{R} space}
\label{sec:Rspace_hermiticity}

For a Hermitian operator component $\hat O_\mu$, lattice translation gives
\begin{equation}
  O^W_\mu(-\bR)=O^W_\mu(\bR)^\dagger,
  \qquad
  \bracket{w_{n\mathbf 0}}{\hat O_\mu\,w_{m,-\bR}}
  =\overline{\bracket{w_{m\mathbf 0}}{\hat O_\mu\,w_{n\bR}}} .
  \label{eq:Rspace_hermiticity}
\end{equation}
It holds for the Hamiltonian and the spin components and also for the
Cartesian components of $\hat\br$, where the translation adds
$-\bR\,\delta_{mn}\delta_{\bR\mathbf 0}$, which vanishes.  The map
$(m,n,\bR)\mapsto(n,m,-\bR)$ is an involution of index triples whose only
fixed points are the diagonal triples at $\bR=\mathbf 0$; on $O^W_\mu(\mathbf 0)$ it
requires a Hermitian matrix.  A minimum-distance realization is closed under
it: by the displacement of \cref{eq:MDRS_covariance},
$\boldsymbol\delta_{nm}(-\bR)=-\boldsymbol\delta_{mn}(\bR)$, so the replicas
of a partner are the negatives of the replicas of the original, with the
same weights, and \cref{eq:Rspace_hermiticity} holds for the realized
coefficients themselves.

\emph{Value and gradient from half the lattice.}
Let $\Lambda_+$ contain one member of each pair $\pm\bR$ of the domain with
$\bR\ne\mathbf 0$.  Inserting \cref{eq:Rspace_hermiticity} into the
Fourier sum in \cref{eq:raw_fourier} and into its momentum gradient gives
\begin{equation}
  O^F_\mu(\mathbf q)=O^W_\mu(\mathbf 0)+A_\mu(\mathbf q)+A_\mu(\mathbf q)^\dagger,
  \qquad
  \nabla_{\mathbf q}O^F_\mu(\mathbf q)=C_\mu(\mathbf q)+C_\mu(\mathbf q)^\dagger,
  \label{eq:half_lattice_fourier}
\end{equation}
with $A_\mu=\sum_{\bR\in\Lambda_+}e^{i\mathbf q\cdot\bR}O^W_\mu(\bR)$ and
$C_\mu=\sum_{\bR\in\Lambda_+}i\bR\,e^{i\mathbf q\cdot\bR}O^W_\mu(\bR)$, since
the term of $-\bR$ is the adjoint of that of $\bR$ in both sums and
$\bR=\mathbf 0$ does not contribute to the gradient.  The batched product
then runs over half the lattice vectors, at the cost of one $N_W^2$ addition
per momentum, and only $\Lambda_+\cup\{\mathbf 0\}$ need be assembled and
stored.  Symmetrization keeps the pairing, since the projection
in \cref{eq:Rspace_symmetrization} maps Hermitian operators to Hermitian
operators.

\emph{Combination with the group.}
Hermitian conjugation commutes with the orbit map
in \cref{eq:hopping_orbit_map}: the image of the partner $(n,m,-\bR)$ under $g$
is $\bigl(b,a,-(S_g\bR+\bR_b-\bR_a)\bigr)$, the partner of the image of
$(m,n,\bR)$.  The group and the pairing therefore act jointly as
$\mathcal G\times\{1,\dagger\}$, whose orbits contain up to $2|\mathcal G|$
triples, and the orbit representatives of
\cref{sec:interp_symmetry_map} are taken under this enlarged group.  An
element of a stabilizer that combines $g$ with the adjoint requires the
representative to equal the adjoint of its own image, enforced by the same
stabilizer average.  Unlike the IBZ pairing of \cref{sec:partnermap},
whose stored links are tied to fixed lookup-table entries, the partner map
here is an involution on orbits, and only the element relating a partner to
its representative needs to be recorded.  Where $\mathcal G$ already maps a
triple into the orbit of its partner, the two coincide and that orbit gains
nothing from the pairing, so the factor is at most two.

\emph{Scope.}
Products of noncommuting Hermitian operators, such as the
$\hat H\hat\br$ coefficients entering the orbital magnetization, pair with a
different operator, here $\hat\br\hat H$, rather than with themselves; they
are kept on the full domain.

\subsection{Mesh observables from the irreducible momenta}
\label{sec:ibz_mesh_reconstruction}

\begin{figure}[htb]
  \centering
  \begin{tikzpicture}[
      box/.style={draw, rounded corners=2pt, align=center, inner sep=6pt,
        text width=0.27\textwidth, font=\small},
      link/.style={-{Latex[length=2.5mm]}, thick},
      lab/.style={align=center, font=\footnotesize, text width=0.26\textwidth},
      node distance=0.9cm and 0.55cm,
    ]
    \node[box] (gauge) {%
      \textbf{Gauge}\\[2pt]
      $U(g\bk)=\kflag{g}[U(\bk)\LL_g(\bk)]$ on the localization mesh\\[2pt]
      \emph{constrained parametrization,}\\ \emph{\cref{sec:variational,sec:constrained}}};
    \node[box, right=of gauge] (interp) {%
      \textbf{Interpolant}\\[2pt]
      $\mathcal P_G O^F(g\mathbf q)$ covariant at every $\mathbf q$, \cref{eq:Oscov}\\[2pt]
      \emph{one-shot $\bR$-space projection,}\\ \emph{\cref{eq:Rspace_symmetrization}}};
    \node[box, right=of interp] (mesh) {%
      \textbf{Observables}\\[2pt]
      reconstructed from the irreducible momenta of any mesh, \cref{eq:observable_expansion}\\[2pt]
      \emph{\cref{sec:ibz_mesh_reconstruction}}};
    \draw[link] (gauge) -- (interp) coordinate[midway] (a1);
    \draw[link] (interp) -- (mesh) coordinate[midway] (a2);
    \node[lab, anchor=north, yshift=-0.3cm] at (a1 |- interp.south) {%
      \textbf{exact only if the gauge is covariant:}\\
      then the projection is the identity on the mesh and a
      $\ZrSiSMaxWidthSAWFSevenSevenFive\to\ZrSiSMaxWidthSAWFOSBound$~meV
      correction off it; for an unconstrained gauge it still symmetrizes
      but shifts mesh eigenvalues by up to $\ZrSiSMLWFOSShift$~eV (ZrSiS)};
    \node[lab, anchor=north, yshift=-0.3cm] at (a2 |- interp.south) {%
      \textbf{exact only if the interpolant is covariant:}\\
      reconstructed and direct meshes agree to
      $\FeReconstructOmegaMismatchSAWFOS$; a raw symmetry-adapted
      interpolant differs by $\FeReconstructOmegaMismatchSAWF$, an
      unconstrained one by $\FeReconstructOmegaMismatchMLWF$ (bcc Fe,
      relative Berry-curvature norm)};
  \end{tikzpicture}
  \caption{The three covariance statements and what each inherits from the
  previous one.  Each step can be applied on its own: the $\bR$-space
  projection symmetrizes any interpolant, and the irreducible-momentum
  reconstruction can be run on any model.  What the arrows carry is
  faithfulness: without a covariant gauge the projection changes the
  sampled mesh values, and without a covariant interpolant the
  reconstruction silently symmetrizes the observable instead of
  reproducing its direct interpolation.  Numbers from
  \cref{sec:zrsis_benchmark,sec:fe_berry}.}
  \label{fig:symmetry_chain}
\end{figure}
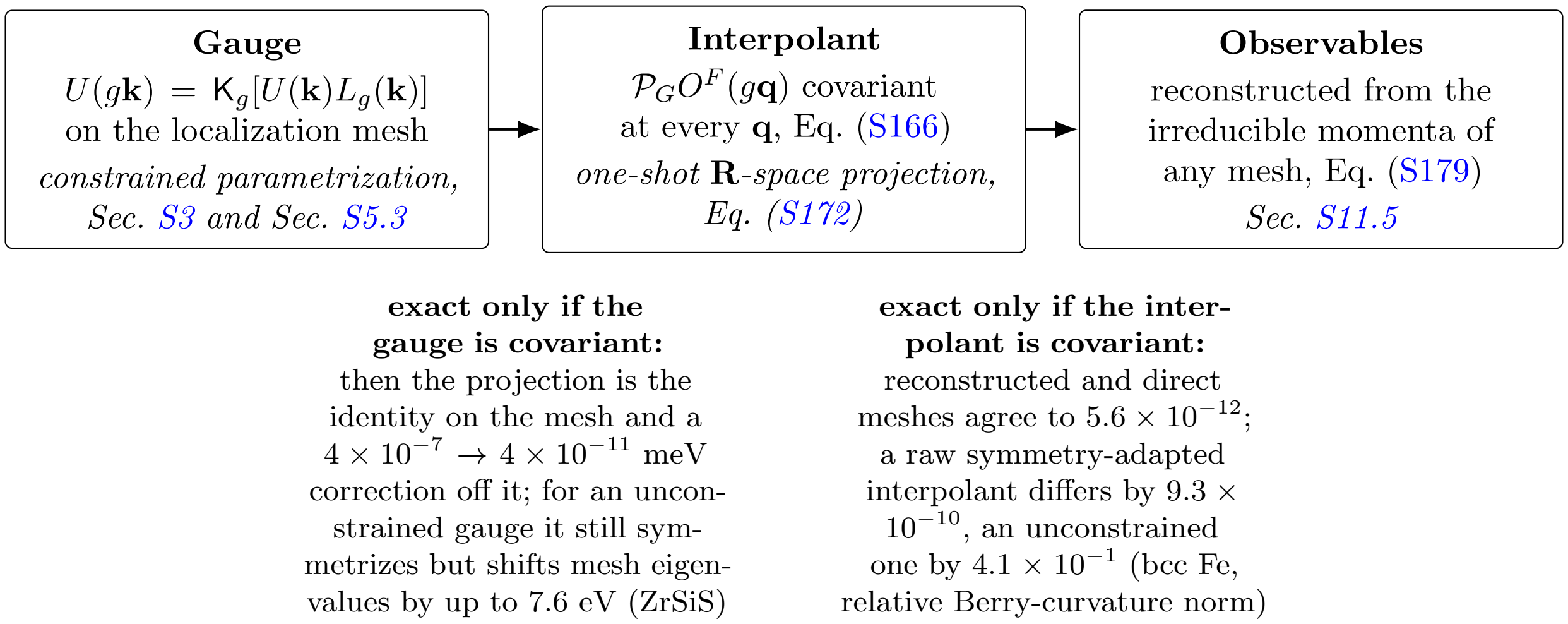

Off-mesh covariance has a use beyond exact degeneracies.  Brillouin-zone
integrals of interpolated observables, such as a density of states, a Fermi
level, or an anomalous Hall conductivity, sample dense uniform meshes, and
a covariant interpolant needs to be interpolated only at the irreducible
momenta of such a mesh.  This is the momentum-space counterpart of the
symmetry reconstruction of \cref{sec:reconstruction,sec:variational}: there the group acts on the localization
mesh and reconstructs eigenvalues, overlaps, and gauges from their
irreducible representatives; here it acts on the sampling mesh of the
interpolant and reconstructs its observables.
\Cref{fig:symmetry_chain} places the three covariance statements of
this work in the order in which each makes the next one exact.

\emph{Expansion of observables.}
Let $f$ be an observable obtained from the symmetrized multiplet
$\mathcal P_G O^F$ of \cref{eq:Osym} at one momentum by a gauge-invariant
construction: the eigenvalues of $\mathcal P_G H^F(\mathbf q)$, the band
velocities, the spin expectations, the occupied-manifold Berry curvature or
orbital magnetization of main-text Eq.~(11)
and \cref{eq:Oscov}.  The expansion matrix $\LL_h(\mathbf q)$ of
\cref{eq:Oscov} is a unitary change of the Wannier basis, so it drops
out of every such $f$ and only the tensor rotation and the time-reversal
parity of the operator law survive,
\begin{equation}
  f_\mu(h\mathbf q)=\eta_f^{\theta_h}\sum_\nu D^{(f)}_{\mu\nu}(S_h)\,f_\nu(\mathbf q),
  \qquad h\in\mathcal G,
  \label{eq:observable_expansion}
\end{equation}
with the band index preserved because the eigenvalues are: scalars such as
$\varepsilon_n$ are copied, a polar vector such as the band velocity is
rotated by the Cartesian matrix $R_h$ of $S_h$ and negated by time reversal,
an axial vector such as a spin expectation gains the determinant of $R_h$, and
the antisymmetric rank-two tensors of the Berry curvature and the orbital
magnetization obey $\Omega(h\mathbf q)=(-1)^{\theta_h}R_h\Omega(\mathbf q)R_h^{\mathsf T}$,
which is the identity tested in \cref{sec:fe_berry}.  Band-resolved
quantities are determined only up to the mixing within a degenerate
multiplet, as they are for a direct interpolation.  A quantity that is not
covariant, such as the projection of a spin expectation on a fixed axis,
is reconstructed from its covariant parent and projected afterwards.

\emph{Mesh reduction.}
A $\Gamma$-centered mesh $M$ with divisions compatible with the point group
is invariant under $\mathcal G$ and splits into orbits.  Keeping one
representative $\bk_i$ per orbit, with weight $w_i=|\mathcal G\bk_i|/|M|$,
every mesh sum becomes
\begin{equation}
  \frac{1}{|M|}\sum_{\bk\in M}f(\bk)
  =\sum_i w_i\,\frac{1}{|\mathcal G\bk_i|}
  \sum_{h\in\mathcal G/\mathcal G_{\bk_i}}\eta_f^{\theta_h}D^{(f)}(S_h)\,f(\bk_i),
  \label{eq:ibz_mesh_sum}
\end{equation}
where $\mathcal G_{\bk_i}$ is the stabilizer; for an invariant scalar the
inner sum is $f(\bk_i)$ and only the weights enter.  The interpolant is
interpolated at $|M_{\rm irr}|$ momenta instead of $|M|$, and the reconstruction
costs one tensor rotation per mesh point, which is negligible against the
Fourier sum and the diagonalization behind each interpolated momentum.  The gain is
therefore the reduction $|M|/|M_{\rm irr}|$, up to $|\mathcal G|$ for a
dense mesh, and it multiplies the gain of the IBZ localization rather than
replacing it.  A band path gains nothing, since the orbit of a generic path
point does not lie on the path.

\emph{Exactness.}
\Cref{eq:observable_expansion} holds exactly for the symmetrized
interpolant, by \cref{prop:offmesh_covariance}, and for it the
reconstructed mesh equals the direct full-mesh interpolation to roundoff.  For
the raw Fourier interpolant in \cref{eq:raw_fourier} of a symmetry-adapted
gauge it holds to the intertwining residual of the gauge, and for an unconstrained gauge
it fails at order one: there the reconstructed and the directly
interpolated results differ by the covariance residual of the observable, and the irreducible-momentum shortcut
silently symmetrizes the observable instead of reproducing it.
\Cref{sec:fe_berry} quantifies the three cases on bcc Fe.

\emph{Why an irreducible $\bR$-space domain brings no comparable gain.}
The same group action relates the stored coefficients: by
\cref{eq:hopping_orbit_map}, the symmetrized
$O^{W}_{ab}(S_g\bR+\bR_b-\bR_a)$ is determined by $O^{W}_{mn}(\bR)$, so one
representative per orbit of index triples $(m,n,\bR)$ would suffice to
store the operator, a saving of up to $|\mathcal G|$ in memory.  It does
not reduce the work of interpolating.  The Fourier sum in \cref{eq:raw_fourier} over $N_{\bR}$ lattice
vectors costs, per momentum, $N_{\bR}$ phase factors and one product of the
$N_W^2\times N_{\bR}$ coefficient matrix with the vector of phases, and for
a batch of momenta the latter is a single matrix--matrix product.  With an
irreducible domain each representative must be expanded over its orbit at
every momentum, $\sum_{g}e^{i\mathbf q\cdot(S_g\bR+\bR_b-\bR_a)}
\eta^{\theta_g}D^{(O)}(S_g)\,\Dt(g)\,O^W(\bR)\,\Dt(g)^\dagger$, which
costs a Wannier-space conjugation per representative and operation,
$|\mathcal G|N_{\bR}^{\rm irr}N_W^3\gtrsim N_{\bR}N_W^2\cdot N_W$: at least
the full-domain cost, and $N_W$ times more unless $\Dt$ is monomial, with
the batched matrix product lost.  Expanding the orbits once before interpolating rebuilds the full
domain; computing only the representatives and expanding them is then a
saving in the assembly, not in the interpolation
(\cref{sec:interp_symmetry_map}).  Nor does symmetrization
enlarge that domain: for a covariant gauge the minimum-distance support is
already closed under the orbit map (\cref{sec:numerical}).  The
reduction that pays is on the momentum side, where the group acts on the
$|M|$ sampled momenta, not on the fixed set of stored coefficients.

\subsection{Position matrix elements and their IBZ assembly}
\label{sec:positionSM}

The Wannier-basis position matrix elements in the Marzari--Vanderbilt
finite-difference discretization are \cite{Marzari1997,Wang2006}
\begin{equation}
  \mel{w_{m\mathbf 0}}{\hat\br}{w_{n\bR}}
  =\frac{i}{N_k}\sum_{\bk}e^{-i\bk\cdot\bR}
   \sum_{\bb}w_b\,\bb\,
   \bigl(\Mt^{(\bk,\bb)}_{mn}-\delta_{mn}\bigr),
  \label{eq:posW}
\end{equation}
whose $\bR=\mathbf 0$ diagonal is the linearized form of the centers
in \cref{eq:centers}.  As in Wannier90, the implementation can replace the
$k$-space diagonal $i(\Mt_{nn}^{(\bk,\bb)}-1)$ by
$-\im\ln\Mt_{nn}^{(\bk,\bb)}$ [Ref.~\cite{Marzari1997}, Eq.~(31)] (its
default); the Fe calculation of \cref{sec:numerical} uses the linear
form of \cref{eq:posW} for all elements.
Its Fourier interpolant is the Wannier-gauge
Berry connection consumed by polarization and anomalous-Hall
conductivity \cite{Wang2006}. Partitioning the mesh sum into stars and
inserting \cref{thm:overlap_reconstruction} for every member gives the
IBZ
assembly described in the main text,
\begin{equation}
  \mel{w_{m\mathbf 0}}{\hat\br}{w_{n\bR}}
  =\frac{i}{N_k}\sum_{\ki}\sum_{\kf\in\star(\ki)}
   e^{-i\kf\cdot\bR}\sum_{\bb_f}w_b\,\bb_f\,
   \Bigl(e^{-i\varphi(\kf,\bb_f)}\,
   \kflag{f}\!\bigl[\LL(\kf)^{\dagger}\,\Mt^{(\ki,\bb_i)}\,
   \RR(\kf,\bb_f)\bigr]_{mn}-\delta_{mn}\Bigr).
  \label{eq:posIBZ}
\end{equation}
Three bookkeeping points. (i)~\emph{Phases:} the only phase is the
$\bb$-leg phase $\varphi$ of \cref{eq:overlap_reconstruction},
antiunitary sign included; no new phases arise, because \cref{eq:posW}
consumes $\Mt$ verbatim. (ii)~\emph{Tensor index:} the polar-vector
index of $\hat\br$ is carried by the shell vectors
$\bb_f=\pm S_0\bb_i$, which rotate with the star member; the weights
$w_b$ depend only on the shell radius and the shells are closed under
the point group (\cref{sec:Mreconstruction}), so the weighted shell sum
is star covariant. No explicit $D^{(O)}$ matrix appears.
(iii)~\emph{Inputs:} the heavy matrices $\Mt^{(\ki,\bb_i)}$ are
exactly the IBZ overlap matrices in \cref{eq:ibz_overlap} of the spread
evaluation; this construction requires no \textit{ab initio} data beyond the IBZ
overlaps already consumed by the optimization. The $\bR=\mathbf 0$ diagonal
delivers centers and electric polarization; analytic $k$ derivatives
of the interpolated position and Hamiltonian matrices deliver the
Berry curvature and the anomalous Hall conductivity by the formulas
of Ref.~\cite{Wang2006}.

The discrete transform in \cref{eq:posIBZ} determines only the quotient
coefficient associated with $[\bR]\in\Lambda/\Lambda_N$, not its distribution
among the lattice-resolved representatives $\bR+\mathbf T$ with
$\mathbf T\in\Lambda_N$.  Thus a finite-support realization can break
off-mesh covariance unless it is symmetrized, just as for the periodic
operators in \cref{eq:OWR}.  The raw position operator cannot
be inserted into \cref{eq:Rspace_group_action}, because its
transformation law is affine:
\begin{equation*}
  g^{-1}\hat\br g=S_g\hat\br+\bv_g.
\end{equation*}
The inhomogeneous term is removed by referring every matrix element to its
prescribed home-cell Wannier center.  Write
\begin{equation}
  [r^W_\alpha(\bR)]_{mn}
  \equiv\mel{w_{m\mathbf0}}{\hat r_\alpha}{w_{n\bR}},
  \qquad
  [\mathfrak r^W_\alpha(\bR)]_{mn}
  \equiv[r^W_\alpha(\bR)]_{mn}
  -\tau_{m\alpha}\delta_{mn}\delta_{\bR,\mathbf0}.
  \label{eq:centered_position}
\end{equation}
To see the cancellation explicitly, set
$\bR'_{ab}=S_g\bR+\bR_b(g)-\bR_a(g)$.  The transformed bra in
\cref{eq:wannier_Rspace_action} lies in cell $\bR_a(g)$.
Returning it to the home cell translates both states by $-\bR_a(g)$ and
therefore gives
\begin{equation}
  \begin{split}
  &\mel{w_{a,\bR_a(g)}}{\hat r_\alpha}
    {w_{b,S_g\bR+\bR_b(g)}}\\
  &\quad=[r^W_\alpha(\bR'_{ab})]_{ab}
    +R_{a\alpha}(g)\delta_{ab}\delta_{\bR'_{ab},\mathbf0},
  \end{split}
  \label{eq:position_bra_translation}
\end{equation}
because
$t_{-\bR_a(g)}\hat r_\alpha t_{\bR_a(g)}
=\hat r_\alpha+R_{a\alpha}(g)$.
Now evaluate
$\mel{g w_{m\mathbf0}}{\hat r_\alpha}{g w_{n\bR}}$ in two ways.
Expanding both transformed orbitals and using
\cref{eq:position_bra_translation} gives the left-hand side below;
using the antiunitary matrix-element identity together with
$g^{-1}\hat\br g=S_g\hat\br+\bv_g$ gives the right-hand side:
\begin{equation}
  \begin{split}
  &\sum_{ab}D_{am}(g)^*D_{bn}(g)
    \bigl\{[r^W_\alpha(\bR'_{ab})]_{ab}
    +R_{a\alpha}(g)\delta_{ab}
      \delta_{\bR'_{ab},\mathbf0}\bigr\}\\
  &\quad=\sum_\beta(S_g)_{\alpha\beta}
    \kflag{g}\!\bigl[[r^W_\beta(\bR)]_{mn}\bigr]
    +v_{g\alpha}\delta_{mn}\delta_{\bR,\mathbf0}.
  \end{split}
  \label{eq:raw_position_covariance}
\end{equation}
Substitute \cref{eq:centered_position} on both sides.  For every
nonzero $D_{am}(g)$, the defining center relation is
$S_g\btau_m+\bv_g=\btau_a+\bR_a(g)$.  Together with unitarity of $D(g)$,
it implies, componentwise,
\begin{equation}
  \sum_aD_{am}(g)^*
    [\tau_{a\alpha}+R_{a\alpha}(g)]D_{an}(g)
  =(S_g\btau_m+\bv_g)_\alpha\delta_{mn}.
  \label{eq:center_constant_identity}
\end{equation}
Moreover, the factor $\delta_{ab}$ in the constant part of the left-hand
side sets $\bR'_{aa}=S_g\bR$, so
$\delta_{\bR'_{aa},\mathbf0}=\delta_{\bR,\mathbf0}$.  Hence
\cref{eq:center_constant_identity} cancels every constant term in
\cref{eq:raw_position_covariance}, leaving
\begin{equation}
  \sum_{ab}D_{am}(g)^*D_{bn}(g)
  [\mathfrak r^W_\alpha(\bR'_{ab})]_{ab}
  =\sum_\beta(S_g)_{\alpha\beta}
  \kflag{g}\!\bigl[[\mathfrak r^W_\beta(\bR)]_{mn}\bigr].
  \label{eq:centered_position_covariance}
\end{equation}
This is the polar-vector covariance relation itself.  Multiplying it by
$D_{am}(g)D_{bn}(g)^*$, summing over $m,n$, and using
$D(g)D(g)^\dagger=\idm{N_W}$ gives the equivalent forward action
\begin{equation}
  \begin{split}
  &\bigl[(\mathcal T_g^R\mathfrak r^W)_\alpha
    (S_g\bR+\bR_b(g)-\bR_a(g))\bigr]_{ab} \\
  &\quad=\sum_{\beta mn}(S_g)_{\alpha\beta}D_{am}(g)
    \kflag{g}\!\bigl[[\mathfrak r^W_\beta(\bR)]_{mn}\bigr]
    D_{bn}(g)^*.
  \end{split}
  \label{eq:centered_position_action}
\end{equation}
Thus one chooses a finite-support realization of $\mathfrak r^W$, applies
\cref{eq:Rspace_symmetrization} with
$D^{(\mathfrak r)}(S)=S$ and $\eta_{\mathfrak r}=+1$, and finally restores
the center term in \cref{eq:centered_position}.  The derivation
above uses the exact affine law of $\hat\br$.  The finite-difference
estimator of \cref{eq:posW} obeys that law only up to its $O(b^2)$
discretization error: for an atomic orbital at $\tau=a/2$ in one dimension,
with exact overlaps $e^{-ib\tau}$ and the two-point stencil, the linear
diagonal gives $\sin(b\tau)/b$ in place of $\tau$ ($0.450\,a$ on a four-point
mesh), whereas inversion fixes the center at $a/2$.  The symmetrization
therefore produces an off-mesh Berry connection that obeys its affine
symmetry law exactly, and it may change the sampled matrices by an amount of the order of
the discretization error of the estimator; it preserves them when the sampled
matrices already obey the law.  Two distinct errors must therefore be
kept apart: the centering of \cref{eq:centered_position} is exact
and introduces none, while the stencil error is present before and after
symmetrization and decreases only with mesh refinement.  Covariance of
the symmetrized connection is a symmetry statement, not a proof of its
continuum accuracy, and the on-mesh identity of
\cref{prop:offmesh_covariance} for sampled
lattice-periodic operators does not extend without this qualification to
the finite-difference position estimate.  The logarithmic diagonal removes this error
for the centers of the atomic limit; the off-diagonal elements retain
it.  This error belongs to the stencil, not to the gauge: the sampled
position matrices of an exactly covariant gauge, built from exactly
covariant overlaps, carry it all the same, and it is the covariance residual
that the symmetrization removes.  In the Fe comparison, which uses the linear form, every Wannier
function is centered on the single atom at the origin, where the
atomic-limit error of the example vanishes and the Wannier representation
is momentum independent, so this comparison probes the finite-stencil
covariance in the simplest setting and is not a test of nonzero affine
shifts; the SAWF Berry curvature with
and without operator symmetrization (OS) differs there by $\FeSliceDiff$ in relative
$L^2$ norm on the dense slice of \cref{sec:numerical}.
If only the sampled centers or polarization are
required, no off-mesh realization is made and this additional symmetrization is
unnecessary.

\subsection{Determining \texorpdfstring{$D^{(O)}$ and $\eta_O$}{D(O) and eta\_O} for a given operator}
\label{sec:Olaw_construction}

\Cref{thm:Oreconstruction} consumes the tensor representation
$D^{(O)}$ and the time-reversal parity $\eta_O$ as input, and nothing in
the IBZ construction fits them: they are fixed by what the operator is,
before any band structure is computed.  This subsection records how they
are read off, in the order in which the question arises in practice.

\paragraph{Cartesian tensors.}
For an operator family that is a rank-$r$ Cartesian tensor built from
polar and axial vectors, $D^{(O)}$ is the tensor product of the
Cartesian point operation with itself, up to the parity sign,
\begin{equation}
  D^{(O)}(S)=\det(S)^{\,p}\;S^{\otimes r},\qquad
  \bigl[S^{\otimes r}\bigr]_{\mu_1\cdots\mu_r,\;\nu_1\cdots\nu_r}
  =S_{\mu_1\nu_1}\cdots S_{\mu_r\nu_r},
  \label{eq:DO_cartesian}
\end{equation}
with $p=0$ for a true tensor and $p=1$ for a pseudotensor, and $S$ the
real orthogonal matrix of \cref{eq:seitz} in Cartesian coordinates
(not the integer matrix $W$ in lattice coordinates; the two are related by
$S=AWA^{-1}$ as in \cref{sec:bandrep_setting}, and $W$ is not
orthogonal, so inserting it would violate the orthogonality on which
\cref{lem:Oband} relies).
The time-reversal parity is multiplicative in the factors from which the
operator is assembled: $\hat\br$ and $\hat H$ are even, $\hat{\mathbf p}$,
$\hat{\mathbf S}$, $\hat{\mathbf L}$ and the imaginary unit are odd, and a
product of factors has the product parity.
\Cref{tab:DO_examples} lists the cases consumed in this work and the
common extensions.
\begin{table}[tb]
  \centering
  \caption{Tensor representation and time-reversal parity for the operator
    families consumed by \cref{thm:Oreconstruction}.  $S$ is the
    Cartesian point operation of $\gh=\{S|\bv\}$.  The Berry curvature and
    orbital magnetization are antisymmetric rank-two tensors, equivalently
    axial vectors by duality, and inherit $\det(S)\,S$ in the dual
    vector form used in \cref{eq:observable_expansion}; they are
    observables derived from $H$ and $\hat\br$ rather than operators fed to
    the theorem, and are listed to fix the convention.  The position
    operator itself is excluded (Remark after
    \cref{thm:Oreconstruction}).}
  \label{tab:DO_examples}
  \begin{tabular}{llcc}
    \toprule
    operator & type & $D^{(O)}(S)$ & $\eta_O$ \\
    \midrule
    $\hat H$, overlap, density & scalar & $1$ & $+1$ \\
    $\hat{\mathbf p}$, velocity $\hat{\mathbf v}=i[\hat H,\hat\br]/\hbar$
      & polar vector & $S$ & $-1$ \\
    $\hat{\mathbf S}$, site-centered orbital moment, magnetic moment$^{\rm a}$
      & axial vector & $\det(S)\,S$ & $-1$ \\
    spin current $\tfrac12\{\hat S_\alpha,\hat v_\beta\}$
      & rank-two pseudotensor & $\det(S)\,S\otimes S$ & $+1$ \\
    $\hat v_\alpha\hat v_\beta$ (symmetrized), inverse mass
      & rank-two tensor & $S\otimes S$ & $+1$ \\
    Berry curvature, orbital magnetization
      & antisymmetric rank two & $\det(S)\,S$ (dual) & $-1$ \\
    \bottomrule
    \multicolumn{4}{l}{\footnotesize $^{\rm a}$The bare $\hat{\mathbf L}=\hat\br\times\hat{\mathbf p}$ is
      not lattice periodic ($t_\bR^{-1}\hat{\mathbf L}t_\bR=\hat{\mathbf L}+\bR\times\hat{\mathbf p}$);}\\
    \multicolumn{4}{l}{\footnotesize only a site-centered, lattice-periodic orbital moment belongs to the family.}
  \end{tabular}
\end{table}
Two remarks on the spinor factor.  First, the SU(2) matrix $u(S)$ enters
$D^{(O)}$ only by conjugation, $u(S)^\dagger\sigma_\alpha u(S)$, so the
double-group sign ambiguity $u\to-u$ of \cref{sec:conventions} cancels
in $D^{(O)}$; it survives only in $d$ and $D$, where it must be shared.
Second, the spin law in \cref{eq:spinlaw} of the next subsection is the
$r=1$, $p=1$ instance of \cref{eq:DO_cartesian}: the SU(2) image
of a rotation is its SO(3) matrix, and inversion commutes with spin.

\paragraph{Spherical and other complex multiplets.}
Spherical components, such as $\hat L_{\pm}$ or the multipole operators
$\hat Q_{\ell m}$, transform by complex Wigner matrices and are not
covered as they stand by the real-orthogonal hypothesis of
\cref{eq:Olaw}.  They are converted beforehand to the real
combinations $\hat O^{\rm re}_{\ell m}\propto\hat Q_{\ell m}\pm\hat Q_{\ell,-m}$
(the real spherical harmonics, i.e.\ the $s,p,d,f$ cubic-harmonic
convention of the projection tables), after which the representation is
real orthogonal,
$D^{(O)}(S)=\pi_O^{(1-\det S)/2}\,\Delta^{(\ell)}\bigl(\det(S)\,S\bigr)$,
with $\Delta^{(\ell)}$ the real rotation matrix of the degree-$\ell$ real
harmonics on proper rotations and $\pi_O=\pm1$ the intrinsic inversion
parity of the multiplet, an independent input: $(-1)^{\ell}$ for an
electric multipole, $+1$ for an axial vector.  The time-reversal parity is
the common parity of the multiplet.  The condition that cannot be relaxed is that time reversal act
as a sign on the whole real multiplet: a family for which $\hat\theta$
mixes components with a matrix is outside the theorem, as stated below
\cref{eq:Olaw}.

\paragraph{Operators given only numerically.}
When the family is specified by its matrix elements rather than by a
closed form, for instance a projector onto a set of atomic orbitals or a
model term read from a file, $D^{(O)}(S)$ is obtained from any faithful
finite realization of the conjugation.  Every point operation belongs to
the little group of $\Gamma$, where the law in \cref{eq:Olaw} reads, with
the little-group matrices of \cref{sec:dmat},
\begin{equation}
  d(\hh,\Gamma)^\dagger\,O_\mu(\Gamma)\,d(\hh,\Gamma)
  =\sum_\nu D^{(O)}_{\mu\nu}(S_h)\,O_\nu(\Gamma),
  \qquad \hh=\{S_h|\bv_h\}\in G_\Gamma=G,
  \label{eq:DO_numerical}
\end{equation}
so a least-squares solve of the real coefficients $D^{(O)}_{\mu\nu}(S_h)$
from the $\Gamma$-point matrices (or from any other little group large
enough to generate the point group) determines the representation,
one point operation at a time, and the solved matrices must then pass
three checks: orthogonality $D^{\mathsf T}D=1$, the composition law
$D(S_1S_2)=D(S_1)D(S_2)$, and a residual of \cref{eq:DO_numerical}
at the level of the representation noise of \cref{sec:repnoise}.  A
residual that does not vanish for any real orthogonal $D$ means the
family is not closed under the point group and must be enlarged, exactly
the situation of a single Cartesian component taken alone.  The
parity $\eta_O$ is read the same way from one antiunitary element of
$G_\Gamma$ using \cref{eq:Olaw_anti}.
This numerical route is also the recommended verification of a hand-assigned
$D^{(O)}$: the theorem applied with a wrong representation reconstructs
matrices that fail \cref{lem:Oband} at the first star member
whose $S_0$ is not the identity, which the checklist of
\cref{sec:checklist} detects before any interpolation is performed.

\subsection{Spin and time-reversal parity}
\label{sec:spinSM}

In the spinor setting of \cref{sec:conventions}, the spin
operators $\hat S_\alpha=\tfrac{\hbar}{2}\sigma_\alpha$ satisfy the
three assumptions of \cref{sec:operator_reconstruction}: they commute with
all lattice translations; under $\gh=\{S|\bv\}$ with SU(2) factor
$u(S)$,
\begin{equation}
  u(S)^\dagger\,\sigma_\alpha\,u(S)
  =\sum_\beta\bigl[\det(S)\,S\bigr]_{\alpha\beta}\,\sigma_\beta,
  \label{eq:spinlaw}
\end{equation}
i.e.\ $D^{(S)}(S)=\det(S)\,S$ is the axial-vector representation
(inversion acts trivially on spin, so only the proper part of $S$
rotates it); and $\hat\theta=-i\sigma_yK$ gives
$\hat\theta^{-1}\hat S_\alpha\,\hat\theta=-\hat S_\alpha$, i.e.\
$\eta_S=-1$. \Cref{thm:Oreconstruction} then reads
\begin{equation}
  \widetilde S_\alpha(\kf)
  =(-1)^{\theta_f}\,\det(S_0)\sum_\beta(S_0)_{\alpha\beta}\,
   \kflag{f}\!\bigl[\LL(\kf)^{\dagger}\,
   \widetilde S_\beta(\ki)\,\LL(\kf)\bigr],
  \label{eq:spinIBZ}
\end{equation}
the spin case described in the main text, with IBZ inputs
$[S_\alpha(\ki)]_{mn}
=\mel{\psi_{m\ki}}{\hat S_\alpha}{\psi_{n\ki}}$, which the theorem
requires at the irreducible momenta only.  No DFT interface writes them
there at present: an irreducible-wedge run of \texttt{pw2wannier90.x} writes
\texttt{iamn}, \texttt{immn}, \texttt{ieig}, and \texttt{isym} but no spin
file, and a full-mesh \texttt{spn} file of a separate run carries that run's
phases and degenerate-subspace rotations, which differ from those of the
irreducible-wedge wave functions even at the irreducible momenta, so neither
the file nor its irreducible slice is in the gauge of the reconstructed states
$\ghz\psi_{\ki}$.  The IBZ construction therefore checks that every star
member of a supplied band-space operator equals the tensor-rotated value at
its irreducible momentum, which holds identically in the reconstructed gauge
and fails for an independent run, and rejects the operator otherwise.
An interface writing the spin matrices at the irreducible momenta would make
\cref{eq:spinIBZ} the complete input path, as it already is for the
Hamiltonian and the position operator.
The double-group sign caveat of \cref{sec:conventions} applies
unchanged: one sign convention for $u(S)$ must be shared by $d$, $D$,
and \cref{eq:spinlaw}. The quotient coefficients
$\overline S^W_\alpha([\bR])$ assemble by \cref{eq:OWR}; chosen $\bR$-space
realizations of $H$ and the spin-vector multiplet are then symmetrized by
\cref{eq:Rspace_symmetrization}. At an arbitrary interpolation point,
diagonalizing the interpolated $H^W(\bk)$ and reading the diagonal of
the correspondingly rotated $S^W(\bk)$ yields spin textures, and the
same matrices are the spin ingredient of Kubo formulas for spin Hall
conductivities~\cite{Qiao2018}.

\subsection{Neighbor-pair matrices}
\label{sec:twolegSM}

Orbital magnetization \cite{Lopez2012} and the Kubo (interband) terms of
the complete Berry-curvature formula \cite{Wang2006} consume the
neighbor-pair matrices
\begin{equation}
  \mathcal H^{(\bk,\bb_1,\bb_2)}_{mn}
  =\mel{u_{m,\bk+\bb_1}}{\hat H_\bk}{u_{n,\bk+\bb_2}},
  \qquad
  \hat H_\bk=e^{-i\bk\cdot\hat\br}\,\hat H\,e^{i\bk\cdot\hat\br},
  \label{eq:uHudef}
\end{equation}
and their overlap analogs
$\mathcal I^{(\bk,\bb_1,\bb_2)}_{mn}
=\bracket{u_{m,\bk+\bb_1}}{u_{n,\bk+\bb_2}}$ (the \texttt{uHu} and
\texttt{uIu} data). Substituting
$u_{n\bk}=e^{-i\bk\cdot\br}\psi_{n\bk}$ turns \cref{eq:uHudef} into
a matrix element of a $G$-invariant operator dressed by one
plane-wave leg on each side,
\begin{equation}
  \mathcal H^{(\bk,\bb_1,\bb_2)}_{mn}
  =\mel{\psi_{m,\bk+\bb_1}}{e^{\,i\bb_1\cdot\hat\br}\,\hat H\,
   e^{-i\bb_2\cdot\hat\br}}{\psi_{n,\bk+\bb_2}}
  \label{eq:uHuop}
\end{equation}
($\mathcal I$: replace $\hat H\to\hat 1$)---the exact analog of
\cref{eq:Mdef} with two $\bb$ legs. The IBZ inputs are
\cref{eq:uHuop} at $\bk=\ki$, computable from IBZ wave functions
alone as in \cref{eq:MIBZ}, and the Wannier-gauge matrices use the
expanded neighbor gauges of the IBZ overlap construction
[cf.\ \cref{eq:ibz_overlap}],
\begin{equation}
  \widetilde{\mathcal H}^{(\bk,\bb_1,\bb_2)}
  =U(\bk+\bb_1)^\dagger\,\mathcal H^{(\bk,\bb_1,\bb_2)}\,
   U(\bk+\bb_2).
  \label{eq:uHuW}
\end{equation}

\paragraph{Pair table.}
For each mesh point $\kf$ and ordered pair $(\bb_{1f},\bb_{2f})$ of
shell vectors, set $\bb_{ji}=\pm S_0^{-1}\bb_{jf}$ (sign as in
\cref{eq:bi}) and read, for each leg $j=1,2$
\emph{separately}, the stored single-leg objects of the
$(\kf,\bb_{jf})$ table: the IBZ representative $\bk_{b_j}$ of
$\ki+\bb_{ji}$, the residual little-group element
$\hh_j\in G_{\bk_{b_j}}$ and lattice vector $\bR_j$ from
\cref{eq:seitzdecomp}, the phase
$\varphi_j\equiv\varphi(\kf,\bb_{jf})$, the composite expansion matrix
$\RR_j\equiv\RR(\kf,\bb_{jf})$ of \cref{eq:Rdef}, and the
conjugation flags. The $(\bk,\bb_1,\bb_2)$ table is therefore a pair
of pointers into the existing $(\bk,\bb)$ table; no new Seitz
decompositions are performed.

\begin{theorem}[Neighbor-pair reconstruction]
\label{thm:twoleg}
Under \cref{ass:sawf}, for every unitary star member,
\begin{equation}
  \boxed{\;
  \widetilde{\mathcal H}^{(\kf,\bb_{1f},\bb_{2f})}
  =e^{\,i[\varphi(\kf,\bb_{1f})-\varphi(\kf,\bb_{2f})]}\;
   \RR(\kf,\bb_{1f})^{\dagger}\;
   \widetilde{\mathcal H}^{(\ki,\bb_{1i},\bb_{2i})}\;
   \RR(\kf,\bb_{2f}),\;}
  \label{eq:twoleg}
\end{equation}
the neighbor-pair reconstruction described in the main text, and identically
for $\widetilde{\mathcal I}$. Antiunitary star members follow by the
conjugation-flag placement of
\crefrange{eq:Rdef}{eq:overlap_reconstruction}
applied to each leg---each antiunitary factor conjugates everything
computed to its right, producing an overall $\kflag{f}[\cdots]$ and
the phase sign of \cref{eq:Mreconstruction}---with no new
structure.
\end{theorem}
\begin{proof}
Two steps, each reusing the single-leg machinery.

\emph{(a) \textit{ab initio} reconstruction.} Move the bra-side exponential of
\cref{eq:uHuop} onto the bra vector, insert
\cref{def:psifull} on both legs, and factor
$\ghz(\kf)$ out of each side using
\begin{equation*}
  e^{-i\bb_{jf}\cdot\hat\br}\,\ghz(\kf{+}\bb_{jf})
  =\ghz(\kf)\bigl[\ghz^{-1}(\kf)\,e^{-i\bb_{jf}\cdot\hat\br}\,
  \ghz(\kf{+}\bb_{jf})\bigr];
\end{equation*}
the outer $\ghz(\kf)$ factors cancel
between bra and ket by unitarity and $[\hat H,\ghz(\kf)]=0$. Each
bracketed string is exactly the string of \cref{eq:step1}, so Steps
2--3 of \cref{sec:Mreconstruction} [\cref{lem:phase,eq:seitzdecomp}, \cref{lem:latt,eq:ddef}] give,
leg by leg,
\begin{equation}
  \bigl[\ghz^{-1}(\kf)\,e^{-i\bb_{jf}\cdot\hat\br}\,
  \ghz(\kf{+}\bb_{jf})\bigr]\,\ket{\psi_{n\bk_{b_j}}}
  =e^{-i\varphi_j}\sum_m
   e^{-i\bb_{ji}\cdot\hat\br}\,\ghz(\ki{+}\bb_{ji})\,
   \ket{\psi_{m\bk_{b_j}}}\,d(\hh_j,\bk_{b_j})_{mn},
  \label{eq:legstring}
\end{equation}
whence, with the bra leg contributing the conjugated phase and the
daggered $d$,
\begin{equation}
  \mathcal H^{(\kf,\bb_{1f},\bb_{2f})}
  =e^{\,i(\varphi_1-\varphi_2)}\;
   d(\hh_1,\bk_{b_1})^{\dagger}\,
   \mathcal H^{(\ki,\bb_{1i},\bb_{2i})}\,
   d(\hh_2,\bk_{b_2}),
  \label{eq:uHureconstruction}
\end{equation}
the neighbor-pair analog of \cref{eq:Mreconstruction}.

\emph{(b) Gauge chain.} As in
\cref{thm:overlap_reconstruction}, apply the reconstruction once
per side. First expand
\begin{equation*}
  U(\kf{+}\bb_{jf})=U(\bk_{b_j})\,\LL(\kf{+}\bb_{jf}),
\end{equation*}
with
$\LL(\kf{+}\bb_{jf})
=\Dt(\ghz^{-1}(\kf{+}\bb_{jf}),\bk_{b_j})$ [\cref{eq:C2}]; use
the intertwining condition in \cref{eq:C1} at $\bk_{b_j}$ to convert each
$d(\hh_j,\bk_{b_j})$
into $\Dt(\hh_j,\bk_{b_j})$; rewrite
$U(\bk_{b_j})=U(\ki{+}\bb_{ji})\,\LL(\ki{+}\bb_{ji})^{\dagger}$
[\cref{eq:C2}];
and collect the factors on each side into
$\RR_j=\LL(\ki{+}\bb_{ji})^{\dagger}\,\Dt(\hh_j,\bk_{b_j})\,
\LL(\kf{+}\bb_{jf})$, which is
\cref{eq:twoleg}.
\end{proof}

\begin{remark}[Consistency checks and cost]
\label{rem:twolegcheck}
For $\bb_1=\mathbf 0$ the leg-1 table entry degenerates to
$\bk_{b_1}=\ki$, $\hh_1=\hat e$, $\bR_1=\mathbf 0$, $\varphi_1=0$, and
$\RR_1=\LL(\kf)$, so \cref{eq:twoleg} reduces to the single-leg
reconstruction with $\hat H$ inserted; for $\hat H\to\hat 1$ and
$\bb_1=\mathbf 0$ it \emph{is}
\cref{thm:overlap_reconstruction}. The cost
profile matches the spread evaluation: the heavy rotations
in \cref{eq:uHuW} are performed once per IBZ triple
$(\ki,\bb_{1i},\bb_{2i})$, and every star member is an
$N_W$-dimensional two-sided block-monomial conjugation of a full
matrix, $O(N_W^2s)$ (\cref{rem:monomial}); only the diagonal
reconstructions of the spread are $O(N_Ws^2)$. Orbital magnetization and the Kubo
Berry-curvature terms then follow from the assembled
$\widetilde{\mathcal H}$, $\widetilde{\mathcal I}$ by the formulas of
Refs.~\cite{Lopez2012,Wang2006}.
\end{remark}

\paragraph{Off-mesh symmetrization.}
\Cref{thm:twoleg} reconstructs the neighbor-pair tables exactly on
the sampled mesh; by itself it does not select a symmetry-covariant
finite-support realization for subsequent Fourier interpolation.  In the
standard construction the pair tables are first contracted over the closed
neighbor shells into real-space Cartesian moments.  The moments generated
by the \texttt{uHu} and \texttt{uIu} tables include $\mathfrak C$ and
$\mathfrak F$ below; the accompanying energy-weighted first moment is
$\mathfrak B$:
\begin{equation}
  \begin{aligned}
  [\mathfrak B^W_\alpha(\bR)]_{mn}
    &\equiv
    \mel{w_{m\mathbf0}}{\hat H
      (\hat r_\alpha-R_\alpha-\tau_{n\alpha})}{w_{n\bR}}, \\
  [\mathfrak C^W_{\alpha\beta}(\bR)]_{mn}
    &\equiv
    \mel{w_{m\mathbf0}}{(\hat r_\alpha-\tau_{m\alpha})\,\hat H\,
      (\hat r_\beta-R_\beta-\tau_{n\beta})}{w_{n\bR}}, \\
  [\mathfrak F^W_{\alpha\beta}(\bR)]_{mn}
    &\equiv
    \mel{w_{m\mathbf0}}{(\hat r_\alpha-\tau_{m\alpha})
      (\hat r_\beta-R_\beta-\tau_{n\beta})}{w_{n\bR}}.
  \end{aligned}
  \label{eq:centered_higher_moments}
\end{equation}
Here each coordinate is measured from the center of the Wannier function on
the adjacent leg.  These coordinate factors therefore rotate homogeneously.
The time-even first moment carries the polar-vector representation, while
the second moments carry the rank-two Cartesian representation:
\begin{equation}
  D^{(\mathfrak B)}(S_g)=S_g,\qquad
  D^{(2)}_{\alpha\beta,\gamma\delta}(S_g)
  =(S_g)_{\alpha\gamma}(S_g)_{\beta\delta},\qquad
  \eta_{\mathfrak B}=\eta_{\mathfrak C}=\eta_{\mathfrak F}=+1.
  \label{eq:centered_pair_representation}
\end{equation}
Their finite-support realizations are consequently symmetrized by
\cref{eq:Rspace_symmetrization}, now with the component index
$\mu=\alpha$ or $(\alpha,\beta)$.  The usual uncentered moment arrays are
recovered by expanding \cref{eq:centered_higher_moments}; all required
lower moments---$H$, $\mathfrak r$, and $\mathfrak B$ and their Hermitian
partners---must be symmetrized consistently.  Equivalently, one may average the
uncontracted pair table, but then the group action must act on both neighbor labels
and both endpoint gauges, which is precisely the extra bookkeeping encoded
by \cref{thm:twoleg}.  No symmetrization is needed when the pair data are
used only on the sampled mesh, or when the desired quantity is assembled at
an interpolation momentum entirely from already symmetrized primitive
moments.

\section{Algorithms, initialization, and verification checklist}
\label{sec:algorithms}

\subsection{Workflows}
\label{sec:workflows}

The benchmarks compare the four workflows of \cref{tab:workflows}, each
a combination of the stages of \cref{tab:loc_symmetry}.  The two
projected workflows share their variables and starting gauge and differ only
in the evaluation, so their agreement tests the IBZ factorization
(\cref{prop:evaluation_equivalence}); the two IBZ workflows share
the evaluation and differ only in the variables.  The reference evaluation
serves as validation, and the factorized workflows are the production
variants.

\begin{table}[htb]
  \centering
  \small
  \caption{The four workflows of the benchmarks
  (\cref{tab:benchmarkSM}), by the stages of
  \cref{tab:loc_symmetry} in which they differ.}
  \label{tab:workflows}
  \begin{tabular}{lllll}
    \toprule
    workflow & inputs & variables & symmetry enforcement & value and gradient \\
    \midrule
    MLWF, full mesh        & full mesh & full-mesh $U$ & none & full mesh \\
    SAWF, recon./$X$--$Y$  & IBZ, expanded & IBZ $X$--$Y$ & projector & reference \\
    SAWF, IBZ/$X$--$Y$     & IBZ & IBZ $X$--$Y$ & projector & IBZ-factorized \\
    SAWF, IBZ/Schur        & IBZ & Schur blocks & by construction & IBZ-factorized \\
    \bottomrule
  \end{tabular}
\end{table}

\subsection{Algorithm boxes}

Each parametrization implements three interface operations.
\texttt{initial\_variables} constructs the initial variables $x_0$
from the model's input gauge. At each iteration,
\texttt{assemble\_gauge!} evaluates the canonical intertwining gauge
$U=\Phi(x)$ from the current variational parameters and caches the
intermediate factors needed by differentiation. After the objective has
produced the canonical gradient
$G_U=2\,\partial\Omega/\partial\overline U$ (the real gradient,
$\delta\Omega=\mathrm{Re}\Tr[G_U^\dagger\delta U]$; twice the Wirtinger
gradient of \cref{lem:overlap_gradient}),
\texttt{pullback\_gradient!} evaluates
$g_x=(D\Phi(x))^*G_U$ and writes it in the corresponding parameter storage. The last
operation is the adjoint derivative of gauge assembly, not its inverse.

\begin{algorithm}[Precompute, once per system]
\label{alg:precompute}
\emph{Symmetry stage.}
(1)~Lookup table $\ghz(\bk)$, star lists, little groups; for every
$(\kf,\bb_f)$ the Seitz decomposition in \cref{eq:seitzdecomp} giving
$(\hh,\bR)$, the phase $\varphi$, and the conjugation flags; the $\Dt$
evaluator from $(D(\gh),\bR_m(\gh))$; the sparse block-monomial
expansion matrix $\LL(\kf)$ of \cref{eq:C2} and the composite expansion
matrix $\RR(\kf,\bb_f)$ of \cref{eq:Rdef}; the IBZ-neighbor tables
$(\kb,\LL(\ki{+}\bb_i))$ per $(\ki,\bb_i)$; the Hermiticity-pair partner map
and its 2-cycle list (\cref{sec:halving}).
\emph{DFT stage (IBZ only).} $\varepsilon(\ki)$, $M^{(\ki,\bb_i)}$,
$A^{(\ki)}$, $d(\hh,\ki)$.
\emph{Conditioning.} Optional representation cleaning
(\cref{sec:repnoise}); symmetry-broken-band masks
(\cref{sec:masking}); the fixed projector iteration count $m_0$
probed on a test vector.
\emph{Checks.} Feasibility counts in \cref{eq:feasibility} (fail
loudly); unitarity and energy-block structure of $d$; dressed-dagger
identity in \cref{eq:dressed} on the stored inputs; intertwining property of
$A^{(\ki)}$; shell closure under the point group.
\emph{Parametrization.} Adapted bases $B_b,B_w$ and corepresentation
classification (\cref{sec:schur}) when the Schur route is used;
initialization (\cref{sec:init}).
\end{algorithm}

\begin{algorithm}[Per iteration: IBZ-factorized value and gradient]
\label{alg:periter}
Input: current parameters (either $(X,Y)$ blocks at the IBZ points, or
the flat real Schur vector).
(1)~\emph{Gauge assembly}: apply the group-average
projector $\Proj$ of \cref{eq:projector} (projector route), or the Schur
assembly given by the first relation of \cref{eq:blockgrad}
(Schur route). In the latter, ``corepresentation blocks'' are the
multiplicity-space matrices $C_\lambda$ after the antiunitary
constraint is imposed: pairing-derived partners are generated from
\cref{eq:pairingdecode}, while self-paired blocks use the Wigner-real or
quaternionic normal forms of \cref{eq:realconstraint,eq:quatconstraint}, respectively.
(2)~\emph{IBZ overlap construction} (heavy): $U(\ki{+}\bb_i)$ and
$\Mt^{(\ki,\bb_i)}$ by \cref{eq:ibz_overlap} for the canonical links;
derived 2-cycle links by the Hermiticity-pair identity in \cref{eq:HP}. When
a gradient is requested, also cache
$M^{(\ki,\bb_i)}U(\ki{+}\bb_i)$ for every link (the assembly needs it;
the halving then applies to the $\Mt$ products only).
(3)~\emph{Center accumulation} (light): reconstructed diagonals
in \cref{eq:tdiag} with guided logarithms in \cref{eq:guidedlog}; centers
in \cref{eq:centers}.
(4)~\emph{Spread and overlap-gradient accumulation} (light): spread
in \cref{eq:omega}; local overlap-space gradients in \cref{eq:overlap_gradient};
accumulated IBZ overlap-space gradients $\KK^{(\ki,\bb_i)}$ by
\cref{eq:Kcal} as $O(N_Ws^2)$ sparse outer products.
(5)~\emph{Gradient assembly} (heavy, IBZ only): $G(\ki)$ by
\cref{eq:Gassembly}.
(6)~\emph{Gradient pullback}: projector route---apply the self-adjoint $\Proj$,
then the $(X,Y)$ pullback; Schur route---block gradients
from the second relation of \cref{eq:blockgrad}, followed by the adjoint
of the pairing relation
in \cref{eq:pairingdecode}, with real projection or quaternion extraction
for the two self-paired normal forms.
(7)~Riemannian L-BFGS step on the product manifold; polar (L\"owdin)
retraction per block (\cref{prop:polar}); monitor
$\Omega$, gradient norm, and intertwining residual; after convergence,
evaluate the symmetry-breaking force of \cref{rem:force}.
\end{algorithm}

\begin{algorithm}[Postprocessing: Hamiltonian, off-mesh interpolation, export]
\label{alg:post}
\emph{Gauge check.} Require the IBZ gauge to be covariant: a covariance
residual above a set tolerance is reported as an error, not symmetrized away.
\emph{Sampled-mesh operators from IBZ data.} Form the rotations
$\widetilde H(\ki)=U^\dagger\diag(\varepsilon)\,U$ at the IBZ points only and
reach every $\kf$ by the star conjugations of \cref{eq:HR};
form the position matrices of \cref{eq:posW}, with linear or logarithmic
diagonal, from the IBZ overlaps $\Mt^{(\ki,\bb_i)}$ through
\cref{thm:overlap_reconstruction}; rotate any further Bloch operator,
supplied on the full mesh in the gauge of the reconstructed states, by the
expanded gauge.
\emph{Symmetric coefficients.} Average the sampled matrices over the group on
the mesh, \cref{eq:Osym} at the input momenta, one star at a time into
their values at the IBZ points, the position matrices centered by the Wannier
centers; stream their star conjugations into the Fourier transform, which
targets the orbit representatives of the coefficients only; average each
representative over its stabilizer, expand the orbits
by \cref{eq:hopping_orbit_map}, and distribute the coefficients to the
minimum-distance replicas, a realization that the orbits keep closed
(\cref{sec:interp_symmetry_map}).  The result equals the one-shot
$\bR$-space projection in \cref{eq:Rspace_symmetrization} of the full transform,
so exact off-mesh degeneracies are automatic, and subsequent interpolation is
an ordinary Fourier sum.  For a realization that does not keep the orbits
closed, such as the Wigner--Seitz one, complete the hopping support by
\cref{eq:hopping_orbit_map} and apply the projection once more.
Optionally keep only the orbit representatives and expand them by chunks of
$\bR$ during interpolation, the memory-saving variant of
\cref{sec:interp_symmetry_map}.
\emph{Full-mesh reference and export.} Expanding the gauge by \cref{eq:C2},
reconstructing $\varepsilon$ and $M$ on the full mesh by \cref{eq:eps,eq:Mreconstruction}, transforming every
coefficient and applying the projection in \cref{eq:Rspace_symmetrization} gives
the same coefficients; with $A$ from \cref{eq:Areconstruction} the same
expansion writes the files for standard Wannier90-format consumers
\cite{Pizzi2020}.
\emph{Dense-mesh observables.} On a $\Gamma$-centered mesh compatible with the
point group, interpolate band energies, velocities, Berry curvature, orbital
magnetization, or spin expectations at the irreducible momenta only, and
reconstruct the rest by \cref{eq:observable_expansion}; mesh sums follow
from \cref{eq:ibz_mesh_sum} (\cref{sec:ibz_mesh_reconstruction}).
\end{algorithm}

\begin{algorithm}[Irreducible $\bR$ storage]
\label{alg:irreducible}
\emph{Class orbits.} Group the triples $(i,j,c)$ of Wannier blocks and
supercell classes into orbits under \cref{eq:hopping_orbit_map}, with
the adjoint of \cref{sec:Rspace_hermiticity} for a Hermitian operator,
and obtain one stabilizer-averaged block per orbit from the transform of
\cref{alg:post}; the position matrices stay centered by the Wannier
centers.
\emph{Realization orbits.} If every Wannier block sits on one center and the
realization is the minimum-distance one, seed the realization with the tied
nearest replicas $c+\mathbf T$ of each class representative, weighted by the
inverse number of ties, and grow their orbits by
\cref{eq:hopping_orbit_map} on explicit lattice vectors; check that the
triples reached equal the replicas of all class triples
[\cref{eq:MDRS_covariance}], and drop the orbits whose representative
vanishes to roundoff.  Otherwise construct the full coefficients, seed the
orbits with the blocks above roundoff, and check that the expanded
representatives reproduce every coefficient.
\emph{Storage.} Keep the representative blocks and, for every triple
$(i,j,\bR)$ of the realization, its orbit and the signed index of the element
that reaches it from the representative, zero for a vanishing block.
\emph{Evaluation.} For each batch of query momenta, expand chunks of
$\bR$-vectors by the block conjugations $D_i\,\kflag{g}[X]\,D_j^\dagger$ of
\cref{eq:Rspace_symmetrization}, restore the centers on the $\bR=\mathbf 0$
diagonal of the position matrices, and apply the batched product of the full
domain to each chunk.  For a Hermitian operator expand only $\bR=\mathbf 0$
and the half $\Lambda_+$, and assemble \cref{eq:half_lattice_fourier}.
\end{algorithm}

\subsection{Initialization}
\label{sec:init}

The target itself, centers and site irreps, can be chosen from the band
irreps at the maximal $k$ points (\cref{sec:bandrep}).  The projections satisfy the intertwining relation by construction (symmetric
trial orbitals):
\begin{equation}
  d(\hh,\ki)\,A^{(\ki)}=A^{(\ki)}\,\Dt(\hh,\ki)
  \quad\forall\hh\in G_{\ki},
  \qquad
  d(\ah,\ki)\,\overline{A^{(\ki)}}=A^{(\ki)}\,\Dt(\ah,\ki),
  \label{eq:Acov}
\end{equation}
by the same insertion argument that gives the intertwining condition for the
gauge in \cref{sec:intertwining}. Therefore:
(1)~\emph{L\"owdin}: $U_0(\ki)
=A^{(\ki)}(A^{(\ki)\dagger}A^{(\ki)})^{-1/2}$, intertwining by the
uniqueness argument of \cref{prop:polar} \cite{Souza2001}.
(2)~\emph{Frozen repair}: apply the DLL $(X,Y)$ construction
in \cref{eq:DLLrepair} to enforce $U_fU_f^\dagger=\idm{}$; blockwise (or followed
by $\Proj$ $+$ polar) it preserves the intertwining relation.
(3)~For the Schur parametrization, transform by \cref{eq:blockU} and
initialize each $(X_\lambda,Y_\lambda)$ from the corresponding block
of $B_b^\dagger U_0B_w$, projecting constrained blocks onto their
corepresentation structure first and building $Y_\lambda$
structure-preservingly (real, or Kramers-paired columns;
\cref{sec:corep}).
In practice the implementation projects the model's existing
full-mesh initial gauge onto the intertwiner subspace at the IBZ points
($\Proj$ of \cref{sec:projector}) and then repairs; this accepts
any upstream initial guess.
\emph{Caveat:} a generic SCDM-$k$ gauge \cite{Damle2017} is not directly
admissible for the symmetry-constrained run: its selected real-space
columns need not form a symmetry-complete orbit and therefore need not
satisfy the prescribed intertwining relation. It may be used after
symmetrization ($\Proj$ $+$ polar $+$ frozen repair).

\emph{Gauge transfer between meshes.}
\label{sec:gauge_transfer}
A converged gauge on a source mesh $\mathcal M_s$ provides an initial gauge
for the same problem on a destination mesh $\mathcal M_d$, coarser or finer,
whenever a reference constrained gauge $U_{\rm ref}(\bk)$ exists on both:
the constrained gauge of a larger set of bands that contains the target bands, or
the constrained gauge of the target itself when the unconstrained problem is
to be started from it.  The two Wannier-gauge frames share the Bloch basis,
so their overlap
\begin{equation}
  W(\bk)=U_{\rm ref}(\bk)^\dagger U(\bk),\qquad\bk\in\mathcal M_s,
  \label{eq:transfer_W}
\end{equation}
is free of the arbitrary Bloch phases of the band basis.  By
\cref{eq:frames} it is the Bloch sum of the real-space overlaps of two
localized Wannier sets,
\begin{equation}
  W(\bR)=\frac1{N_s}\sum_{\bk\in\mathcal M_s}e^{-i\bk\cdot\bR}\,W(\bk)
  =\bigl[\langle w^{\rm ref}_m(\mathbf 0)|w_n(\bR)\rangle\bigr]_{mn},
  \qquad
  W(\bk')=\sum_{\bR}e^{i\bk'\cdot\bR}\,W(\bR),
  \label{eq:transfer_WR}
\end{equation}
hence short ranged, and the second relation evaluates it at any
$\bk'\in\mathcal M_d$ with the $\bR$-space realization used for Wannier
interpolation; when $\mathcal M_d\subset\mathcal M_s$ it reproduces the
source values exactly.  The initial gauge on the destination mesh is
\begin{equation}
  U_0(\bk')=U_{\rm ref}(\bk')\,W(\bk'),\qquad\bk'\in\mathcal M_d,
  \label{eq:transfer_U0}
\end{equation}
with $U_{\rm ref}(\bk')$ the destination mesh's own reference gauge,
followed by the covariant projection, polar factor, and frozen repair
above, which also restore the unitarity that interpolation of $W$ loses.
The transferred gauge is only an initial gauge: the converged gauge is
validated on the destination mesh alone by its gradient, intertwining
residual, and spread, so its provenance never enters the evidence
(\texttt{transfer\_gauges} of \textsc{Wannier.jl}).

\subsection{Representation noise and load-time cleaning}
\label{sec:repnoise}

The little-group representation matrices $d(\hh,\ki)$ are exported by
the DFT stage with finite accuracy, and this \emph{noise floor
dominates every downstream symmetry tolerance}.  Much of it is a
convergence setting rather than an intrinsic precision limit: Quantum
ESPRESSO converges unoccupied bands to a looser threshold unless
\texttt{diago\_full\_acc} is set, and the highest computed bands are the
least accurate, so a calculation whose band count equals the selected band
space puts its worst states at the top of the window.  An inaccurate state
is not an exact eigenstate, so its symmetry images and its overlaps no longer
fit together.  For the silicon benchmark below
(\cref{sec:silicon_benchmark}), converging the empty bands lowers the
unitarity residual of the $d$ blocks from $\SiHSEDUnitResidualDefault$ to
$\SiHSEDUnitResidualFullAcc$ and the Hermiticity residual
$\max\|M^{(\bk,\bb)}-M^{(\bk+\bb,-\bb)\dagger}\|$ of the reconstructed
overlaps from $\SiHSEHermResidualDefault$ to $\SiHSEHermResidualFullAcc$.  Converging the empty bands, or computing a
few bands beyond the selected space, is therefore the first remedy; the
cleaning below treats what remains.
Idempotence of
$\Proj$, the dressed-dagger residuals, the corepresentation
classification, and the reference/factorized agreement are all limited by
the remaining noise, not by the algorithm. Two exact properties are available to clean
against: for energy multiplets fully inside a symmetry-closed band space,
$d(\hh,\ki)$ is \emph{exactly} block diagonal over degenerate
multiplets and \emph{exactly} unitary within each block
(\cref{prop:dprops}). The load-time cleaning therefore
(i)~clusters the bands at each IBZ point by energy gaps, zeroes all
entries connecting distinct degeneracy blocks, and (ii)~replaces each
within-block matrix by its closest unitary (L\"owdin polar
factor)---but only when the block is already unitary to within a
loose threshold, $\lVert B^\dagger B-\idm{}\rVert_2\le10^{-2}$, so that
genuinely truncated multiplets (whose blocks
are contractions, \cref{sec:masking}) are left untouched and
remain detectable by the masking.  The threshold is a numerical model
choice, not a theorem: a direction that loses less than $10^{-2}$ of its
weight outside the band space is unitarized into an invariant one, and
such a nearly complete multiplet is treated as complete.  The row-norm
detector of \cref{sec:masking} then sees exact unit norms, so
truncations below this level are invisible by construction; the
reconstructed overlaps on the star members inherit the corresponding
$O(10^{-2})$ error, which the residual diagnostics of
\cref{tab:siliconSM} expose.

The resulting improvement of the projector, spread, and gradient residuals
is quantified for the silicon HSE benchmark in
\cref{tab:siliconSM} of \cref{sec:silicon_benchmark}.

\subsection{Verification checklist}
\label{sec:checklist}

The implementation was validated using the following reference-free tests,
ordered from input consistency checks to physical limiting cases. The
Ge$_4$Ru$_4$ values quoted below use \GeRuNsymops{} symmetry operations, including \GeRuNantiunitary{}
antiunitary operations, \GeRuNkIBZ{} IBZ points, \GeRuNbands{} bands, and \GeRuNwann{} Wannier functions;
the silicon HSE results are collected in
\cref{tab:siliconSM} of \cref{sec:silicon_benchmark}.

\begin{enumerate}
\item \emph{Input sanity.} Unitarity and energy-block structure of
  every $d(\hh,\ki)$ (blocks built from energy clustering, not strict
  equality); shell closure ($S^{-1}\bb$ in the shell for every $S$);
  intertwining property of $A^{(\ki)}$, \cref{eq:Acov}; the dressed-dagger
  identity in \cref{eq:dressed} on the stored overlaps
  (\cref{sec:dressed})---sensitive to both phase types, the lookup
  table, and the $d$ matrices.
\item \emph{Projector.} Well-definedness under coset-representative
  changes; self-adjointness; idempotence.  The raw and cleaned silicon
  residuals are reported in \cref{tab:siliconSM}.
\item \emph{Overlap-reconstruction identity.} For random intertwining gauges,
  build
  $\Mt^{(\kf,\bb_f)}$ from scratch (full-mesh reference assembly) and by
  \cref{eq:overlap_reconstruction}: verified to $\sim10^{-12}$.
\item \emph{Reference/factorized equivalence}
  (\cref{prop:evaluation_equivalence}): measured
  $|\Delta\Omega|=\GeRuEvaluationSpreadDiff$ and relative gradient difference
  $\GeRuEvaluationGradDiff$ on Ge$_4$Ru$_4$; the corresponding raw and cleaned
  silicon values are reported in \cref{tab:siliconSM}. Also compare
  the two algebraically equal gradient forms of
  \cref{lem:merge} (a free Hermiticity-pair test).
\item \emph{Gradient check.} Finite differences of $\Omega$ along
  random tangents in the intertwiner subspace against
  $2\,\mathrm{Re}\Tr(\Proj[G]^\dagger\Xi)$.
\item \emph{Intertwining retention.} Intertwining residual
  $r_{\mathrm{int}}$ [\cref{eq:intertwining_residual}] along the optimization: measured
  $\GeRuCovResidualFact$ (projector route) and $\GeRuCovResidualSchur$
  (Schur route) after 100 iterations on Ge$_4$Ru$_4$. (A QR retraction
  demonstrably leaks symmetry---useful for confirming that the monitor
  works.)
\item \emph{Hermiticity-pair halving.} Derived-versus-direct IBZ-overlap
  results identical on 2-cycles (\GeRuNderivedPairs{} of 66 IBZ links derived on
  Ge$_4$Ru$_4$); build-time consistency of the partner map
  (\cref{sec:halving}).
\item \emph{Corepresentation classification.} All build-time residual
  checks of \cref{sec:corep}; on Ge$_4$Ru$_4$: \GeRuNpairedClasses{} pairing-derived,
  6 Wigner-real, and 4 quaternionic classes; all consistency checks pass and
  every magnetic class is successfully classified; parameter count
  $\GeRuNvarXY\to\GeRuNvarSchur$ real ($\GeRuSavingSchur\times$).
\item \emph{Feasibility counts} \cref{eq:feasibility} on known cases
  (e.g.\ $s+p$ models) against hand counts; on meshes containing all
  maximal $k$ points, against the irrep content tabulated for the target band
  representation (\cref{sec:tqc_benchmark}).
\item \emph{Physics.} Interpolated bands from the coefficients in \cref{eq:HR}
  after the OS are exactly
  degenerate on high-symmetry lines; spreads of symmetry-equivalent
  orbitals equal to machine precision; Wyckoff-consistent centers.
\item \emph{Limit test.} Trivial symmetry group $\Rightarrow$ the code
  reduces exactly to plain DLL minimization (same $\Omega$
  trajectory).
\item \emph{Constrained-versus-free.} $\Omega_{\rm SAWF}\ge
  \Omega_{\rm MLWF}$, with a nonzero symmetry-breaking force when $\Dt$ mixes Wannier
  functions within multiplets and an identically vanishing one when it only
  permutes them (\cref{sec:constrained}, \cref{rem:force}). On
  Ge$_4$Ru$_4$ (gradient tolerance $10^{-7}$), the converged Schur-route
  SAWF spread is $\Omega_{\rm SAWF}=\GeRuOmegaSchurConv~\text{\AA}^2$ (\GeRuTimeSchurConv~s wall
  time) against the converged unconstrained full-mesh MLWF spread
  $\Omega_{\rm MLWF}=\GeRuOmegaMLWFConv~\text{\AA}^2$ (\GeRuTimeMLWFConv~s): exact symmetry
  costs $\GeRuConstraintCost~\text{\AA}^2$ of spread here.
\end{enumerate}

\subsection{Complexity}

\Cref{tab:complexity} summarizes the per-iteration cost, with
$N_I$ IBZ points, $N_{\mathrm{st}}$ finite-difference stencil vectors
($\bb$ vectors), and block size $s$. Relative to
unconstrained full-mesh DLL minimization, every heavy term shrinks by
$N_k/N_I$ (up to the order of the point group, and up to twice that
with antiunitary elements); memory for $M$, $d$, $U$, $G$ shrinks
likewise; the light star loop is independent of $N_b$; and with the Schur
parametrization the optimizer state shrinks further to
$\sum_\lambda m^b_\lambda m^w_\lambda$ (real-weighted by
corepresentation type) per IBZ point.

\begin{table}[htb]
\centering
\caption{Per-iteration complexity of the IBZ-factorized evaluation.}
\label{tab:complexity}
\begin{tabular}{lll}
\toprule
step & cost & scope\\
\midrule
IBZ overlaps ($\Mt^{(\ki,\bb_i)}$) & $O(N_I N_{\mathrm{st}}\,(N_b^2N_W+N_bN_W^2))$ &
IBZ only (halved on 2-cycles)\\
diagonals, $K$, and $\KK$ & $O(N_kN_{\mathrm{st}}\,N_Ws^2)$ &
full mesh, light\\
assembly $G(\ki)$ & $O(N_I N_{\mathrm{st}}\,(N_b^2N_W+N_bN_W^2))$ & IBZ only\\
projector / block transform & $O(N_I\,N_h\,N_bN_W^2)$ or block
products & IBZ only\\
\bottomrule
\end{tabular}
\end{table}

\section{Numerical tests}
\label{sec:benchmarks}

The numerical tests address three separate claims.
\Cref{sec:ibz_benchmarks} checks that the IBZ-factorized evaluation
(\cref{sec:overlap_reconstruction}) and the Schur parametrization
(\cref{sec:schur}) reproduce their full-mesh references, and measures
what they save.  \Cref{sec:tqc_benchmark} constructs, or rules
out, symmetry-adapted Wannier functions for topological, obstructed, and
fragile band sets.  \Cref{sec:numerical} tests the optimized gauge off
the localization mesh.  The \textit{ab initio} systems of the first and third
parts, with their sizes and distinct numerical roles, are summarized in
\cref{tab:systemsSM}.

\begin{table}[htb]
  \centering
  \caption{Numerical test systems.  $N_k$ and $N_{\rm IBZ}$ count the
  full-mesh and irreducible momenta; $N_b$ and $N_W$ are the dimensions of
  the outer band space and target Wannier space; $N_G$ is the number of
  symmetry operations, of which $N_G^{\rm AU}$ are antiunitary.
  SOC denotes spin--orbit coupling. The two ZrSiS rows distinguish the
  coarse-mesh comparison from the denser mesh used in the main text.}
  \label{tab:systemsSM}
  \begin{tabular}{lrrrrrrrl}
    \toprule
    system & mesh & $N_k$ & $N_{\rm IBZ}$ & $N_b$ & $N_W$ & $N_G$ & $N_G^{\rm AU}$ & primary role \\
    \midrule
    Ge$_4$Ru$_4$ & $4^3$ & \GeRuNkFBZ{} & \GeRuNkIBZ{} & \GeRuNbands{} & \GeRuNwann{} & \GeRuNsymops{} & \GeRuNantiunitary{} & localization \\
    silicon (HSE) & $8^3$ & \SiHSENkFBZ{} & \SiHSENkIBZ{} & \SiHSENbands{} & \SiHSENwann{} & \SiHSENsymops{} & \SiHSENantiunitary{} & hybrid functional \\
    graphene & $7\!\times\!7\!\times\!1$ & \GrNkFBZ{} & \GrNkIBZ{} & \GrNbands{} & \GrNwann{} & \GrNsymops{} & \GrNantiunitary{} & exact degeneracy \\
    ZrSiS (SOC) & $5\!\times\!5\!\times\!3$ & \ZrSiSNkFBZFiveFiveThree{} & \ZrSiSNkIBZFiveFiveThree{} & \ZrSiSNbands{} & \ZrSiSNwann{} & \ZrSiSNsymops{} & \ZrSiSNantiunitary{} & mesh comparison \\
    ZrSiS (SOC) & $7\!\times\!7\!\times\!5$ & \ZrSiSNkFBZSevenSevenFive{} & \ZrSiSNkIBZSevenSevenFive{} & \ZrSiSNbands{} & \ZrSiSNwann{} & \ZrSiSNsymops{} & \ZrSiSNantiunitary{} & off-mesh eigenvalues \\
    bcc Fe (SOC) & $8^3$ & \FeNkFBZ{} & \FeNkIBZ{} & \FeNbands{} & \FeNwann{} & \FeNsymops{} & \FeNantiunitary{} & Berry curvature \\
    \bottomrule
  \end{tabular}
\end{table}

\subsection{IBZ factorization and Schur parametrization: correctness and cost}
\label{sec:ibz_benchmarks}

Ge$_4$Ru$_4$ tests constrained localization with a
frozen subspace and all three antiunitary corepresentation types, and times
it against full-BZ MLWF.  Silicon extends the validation from PBE to the HSE
hybrid functional, for which restricting the required wave-function data to
the IBZ is especially valuable, and also tests robustness to
finite-precision symmetry representations.

\subsubsection{Ge$_4$Ru$_4$ localization benchmark}
\label{sec:ge4ru4_benchmark}

Ge$_4$Ru$_4$ was treated scalar relativistically in its cubic
$P2_13$ structure using PBE, a Ge ultrasoft pseudopotential, a Ru
norm-conserving pseudopotential, 40- and 320-Ry wave-function and
charge-density cutoffs, and an $8^3$ SCF mesh.  Its combination of a
large outer band space, a nonempty frozen subspace, several orbital
sectors, and all three antiunitary corepresentation types makes it a
stringent localization and parametrization benchmark.
The IBZ overlaps were generated with Quantum ESPRESSO develop commit
\href{https://gitlab.com/QEF/q-e/-/merge_requests/2921}{\texttt{c68429fd}},
which restores the missing complex conjugation of beta-projector
coefficients under nontrivial antiunitary rotations in
\texttt{pw2wannier90}.  Without this correction the ultrasoft
augmentation contribution to the reconstructed IBZ overlaps can be
corrupted, producing spurious Wannier spreads; calculations using only
norm-conserving pseudopotentials do not enter the affected augmentation
path.

\begin{figure}[htb]
  \centering
  \includegraphics[width=\linewidth]{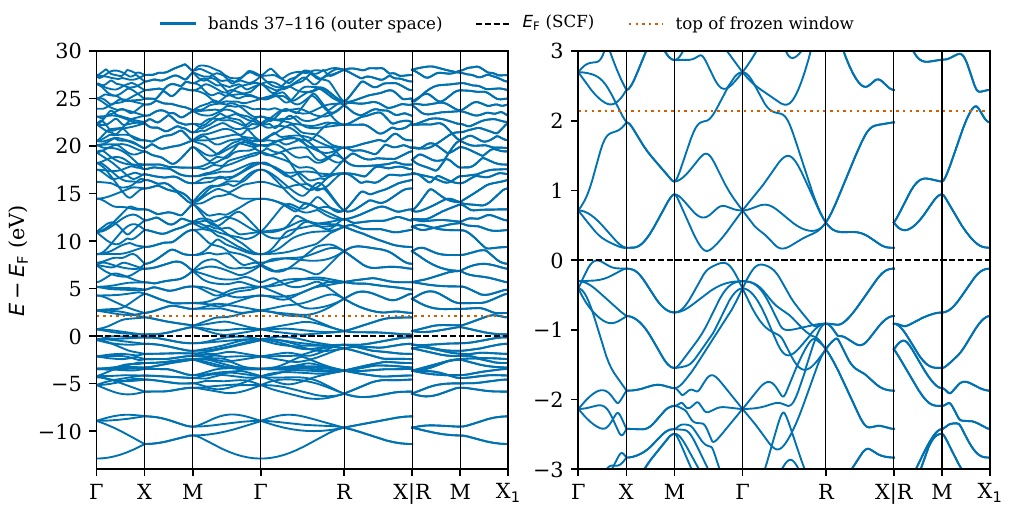}
  \caption{Ge$_4$Ru$_4$ PBE band structure along
  $\Gamma$--X--M--$\Gamma$--R--X$|$R--M--X$_1$, relative to the SCF Fermi
  level (dashed): the whole \GeRuNbands-band outer space, bands 37--116
  (left), and a zoom on the gap (right).  Dotted: the top of the frozen
  window.  The excluded semicore bands 1--36 lie below the plotted range.}
  \label{fig:ge_bandsSM}
\end{figure}

\Cref{fig:ge_bandsSM} shows the band structure.  The lowest 36 bands
(Ge $3d$, Ru $4s$ and $4p$ semicore states) are excluded, and the
\GeRuNbands-band outer space, bands 37--116, spans
$\GeRuWindowMin$ to $\GeRuWindowMax$~eV about the Fermi level.  Along the
path the PBE bands have an indirect gap of $\GeRuPathGap$~eV.  The frozen
window extends to $\GeRuFrozenTop$~eV above the Fermi level, so it contains
all occupied bands of the outer space and the lowest conduction bands,
$N_f=\GeRuNfrozenLow$ or $\GeRuNfrozenHigh$ states per $\bk$ on the $4^3$
mesh.

\begin{figure}[htb]
  \centering
  \includegraphics[width=0.82\textwidth]{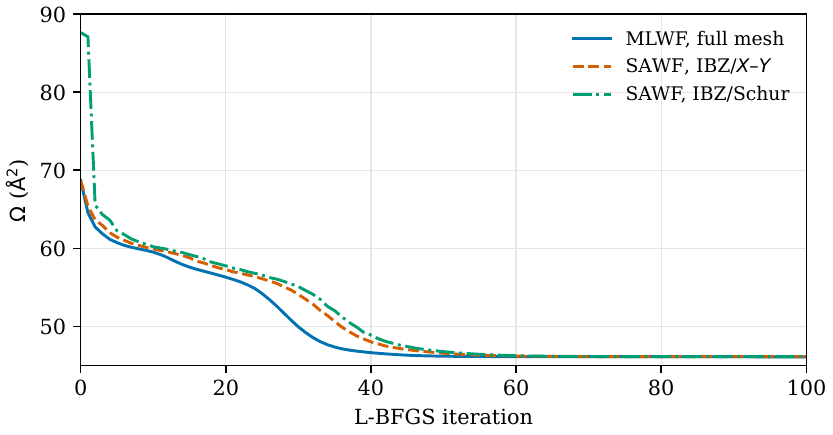}
  \caption{Spread convergence on Ge$_4$Ru$_4$. At matched convergence the
  final spreads are $\GeRuOmegaMLWFConvShort$~\AA$^2$ (MLWF) and $\GeRuOmegaSchurConvShort$~\AA$^2$ (SAWF).}
  \label{fig:ge_convergenceSM}
\end{figure}

\Cref{tab:benchmarkSM} and \cref{fig:ge_convergenceSM} give the full
timing comparison and convergence histories summarized in the main text.
All three SAWF workflows minimize the same constrained functional.  The
recon./$X$--$Y$ and IBZ/$X$--$Y$ workflows share the same starting gauge
and differ only in how the value and gradient are evaluated.  The Schur
workflow applies the frozen-subspace repair independently within symmetry
blocks and therefore has a different starting value.

\begin{table}[htb]
  \centering
  \caption{Ge$_4$Ru$_4$ benchmark: $4^3$ mesh ($N_k=\GeRuNkFBZ$,
  $N_{\rm IBZ}=\GeRuNkIBZ$), \GeRuNbands{} bands, \GeRuNwann{} Wannier functions, and \GeRuNsymops{} operations, \GeRuNantiunitary{}
  antiunitary. Times are minima of BenchmarkTools.jl~\cite{BenchmarkTools}
  trials, which run each call once untimed before sampling, so that
  just-in-time compilation and other first-call costs are excluded: at least
  \GeRuNfgSamplesMin{} objective-and-gradient calls and \GeRuNsolveSamples{} complete 100-iteration
  optimizations per workflow (Julia 1.13, one Julia thread, one BLAS
  thread).
  The medians exceed these minima by at most \GeRuMedianExcessSolve\% for the
  optimizations and \GeRuMedianExcessEval\% for single evaluations, and give the
  same speedups.
  The optimizer column is the 100-iteration time divided by the number of
  objective-and-gradient calls, minus the time of one such call: the
  optimizer's own work per call (L-BFGS update, retraction, and line-search
  bookkeeping).
  $N_{\mathrm{var}}$ counts the real and imaginary parts
  of all stored matrix entries, not the smaller number of independent
  variables left once unitarity is imposed; see \cref{eq:XYcount,eq:Schurcount}. Here recon.\ denotes the reference
  evaluation that reconstructs the full-mesh gauge and overlaps from the IBZ data,
  and IBZ denotes evaluation that stays on the IBZ.}
  \label{tab:benchmarkSM}
  \begin{tabular}{lrrrr}
    \toprule
    method & \begin{tabular}[b]{@{}r@{}}objective $+$\\gradient (ms)\end{tabular} & \begin{tabular}[b]{@{}r@{}}optimizer\\per call (ms)\end{tabular} & \begin{tabular}[b]{@{}r@{}}100 iterations\\(s)\end{tabular} & $N_{\mathrm{var}}$ \\
    \midrule
    MLWF, full mesh & \GeRuEvalTimeMLWF{} & \GeRuStepCostMLWF{} & \GeRuTimeMLWF{} & \GeRuNvarMLWF{} \\
    SAWF, recon./$X$--$Y$  & \GeRuEvalTimeRef{} & \GeRuStepCostRef{} & \GeRuTimeRef{} & \GeRuNvarXY{} \\
    SAWF, IBZ/$X$--$Y$ & \GeRuEvalTimeFact{} & \GeRuStepCostXY{} & \GeRuTimeFact{}  & \GeRuNvarXY{} \\
    SAWF, IBZ/Schur  & \GeRuEvalTimeSchur{} & \GeRuStepCostSchur{} & \GeRuTimeSchur{}  & \GeRuNvarSchur{} \\
    \bottomrule
  \end{tabular}
\end{table}

The 100-iteration times separate into the number of evaluations and the
cost of each.  All four workflows request \GeRuNgradCallsMin--\GeRuNgradCallsMax{}
objective-and-gradient evaluations in 100 iterations, so they do equal work
and differ only in the cost per evaluation.  That cost has two parts.  The
first is the evaluation itself (objective $+$ gradient column of
\cref{tab:benchmarkSM}).  The
recon./$X$--$Y$ evaluation is somewhat slower than the MLWF one: it runs the
same full-mesh kernels, and in addition expands the gauge to the full mesh,
applies the covariant projector $\Proj$ to the gauge and to its gradient, and
pulls the gradient back to the IBZ.  IBZ factorization makes this evaluation
\GeRuEvalSpeedupFactRef{} times cheaper (\GeRuEvalSpeedupFact{} times cheaper than the
MLWF one), and the Schur parametrization, which needs no projection,
\GeRuEvalSpeedupSchur{} times cheaper than the MLWF one.  The second part is the
optimizer's own work per evaluation (the L-BFGS update and the manifold
retraction; optimizer column of \cref{tab:benchmarkSM}), which grows
with the number of variables: \GeRuStepCostMLWF~ms per call for the MLWF
($N_{\mathrm{var}}=\GeRuNvarMLWF$), \GeRuStepCostXY--\GeRuStepCostRef~ms for
the two $X$--$Y$ workflows ($N_{\mathrm{var}}=\GeRuNvarXY$), and
\GeRuStepCostSchur~ms for Schur ($N_{\mathrm{var}}=\GeRuNvarSchur$).  This is why every SAWF workflow, the
reference one included, completes 100 iterations faster than the MLWF, and
why the Schur speedup over the MLWF is larger for 100 iterations
($\GeRuSpeedupSchur\times$) than for one evaluation ($\GeRuEvalSpeedupSchur\times$).
The times were measured on one BLAS thread, so that these ratios reflect the
algorithms; the absolute times depend on the machine.

The 40 target Wannier functions consist of $s$ and $p$ functions on four
symmetry-related Ge sites and $s$ and $d$ functions on four symmetry-related
Ru sites.  We group them into symmetry sectors, the connected components of
the Wannier-representation matrices: indices $m$ and $n$ are connected whenever
$D_{mn}(g)\ne0$ for some space-group operation $g$, so that every $D(g)$ is
block diagonal over the sectors.  The tetrahedral point group $23$ keeps the
$s$ and $p$ functions apart and does not mix the cubic $e_g$ and $t_{2g}$
harmonics of the Ru $d$ shell, which therefore form two- and
three-dimensional sectors, denoted $d(e_g)$ and $d(t_{2g})$.  These sectors
are not the site irreps of Ru: the site-symmetry group $3$ of $4a$ reduces
them further, $e_g\to{}^1E{}^2E$ and $t_{2g}\to A_1\oplus{}^1E{}^2E$, so that
$d=A_1\oplus2\,{}^1E{}^2E$.  A sector is thus read off the chosen basis
functions (initial projection orbitals of the Wannier representation) and need
not be irreducible; on the $d(t_{2g})$ functions every
operation acts as a signed permutation.  Consequently the five exhaustive
sectors are
\begin{equation}
  \begin{aligned}
    \mathcal W_{\mathrm{Ge}\,s}&=\{1,5,9,13\},\\
    \mathcal W_{\mathrm{Ge}\,p}&=\{2,3,4,6,7,8,10,11,12,14,15,16\},\\
    \mathcal W_{\mathrm{Ru}\,s}&=\{17,23,29,35\},\\
    \mathcal W_{\mathrm{Ru}\,d(e_g)}&=\{18,21,24,27,30,33,36,39\},\\
    \mathcal W_{\mathrm{Ru}\,d(t_{2g})}&=\{19,20,22,25,26,28,31,32,34,37,38,40\}.
  \end{aligned}
  \label{eq:GeWFsectors}
\end{equation}
They are equivalent because the constrained Wannier functions carry this same
Wannier representation.  Inspecting its blocks shows that symmetry either
permutes the chosen basis functions or irreducibly mixes the two $e_g$
components on one site.  Since space-group operations are isometries, the centered
second moments are unchanged by the permutations; within each $e_g$ block the
moment matrix commutes with the representation and is proportional to the
identity by Schur's lemma.  The individual spreads are therefore equal within
each of these five sets.  No equality is required between different sets.

\Cref{tab:uniformitySM} reports both the absolute sector-mean Schur-SAWF
spread and its maximum intra-sector mismatch after 100 iterations.  The mean
shows that the comparison is made between finite, physically distinct spreads,
while the max--min statistic is the most stringent compact test of their
required equality.

\begin{table}[htb]
  \centering
  \caption{Sector-mean Schur-SAWF spread $\bar\omega$ and maximum
  intra-sector mismatch $\Delta\omega=\max_{n\in\mathcal W}\omega_n-
  \min_{n\in\mathcal W}\omega_n$ after 100 iterations.  All spreads are in
  \AA$^2$; the projected $X$--$Y$ SAWF mismatches lie at the same numerical noise
  floor. The lower panel reports mean atom-relative distances $\bar d$,
  their ranges $\Delta d$ [\cref{eq:center_displacement_statistics}],
  and block-center symmetry residuals $\epsilon_r$
  [\cref{eq:center_block_covariance}], all in \AA, at the same
  100 iterations. A nonzero distance or distance range is not by itself
  a violation of block-center covariance.}
  \label{tab:uniformitySM}
  \begin{tabular}{lrrrr}
    \toprule
    target sector & $|\mathcal W|$ & $\bar\omega_{\rm SAWF}$
      & $\Delta\omega_{\rm SAWF}$ & $\Delta\omega_{\rm MLWF}$ \\
    \midrule
    Ge $s$    &  \GeRuSectorSizeGeS{} & \GeRuSectorMeanGeS{} & $\GeRuSectorDeltaSAWFGeS$  & $\GeRuSectorDeltaMLWFGeS$ \\
    Ge $p$    & \GeRuSectorSizeGeP{} & \GeRuSectorMeanGeP{} & $\GeRuSectorDeltaSAWFGeP$  & $\GeRuSectorDeltaMLWFGeP$ \\
    Ru $s$    &  \GeRuSectorSizeRuS{} & \GeRuSectorMeanRuS{} & $\GeRuSectorDeltaSAWFRuS$  & $\GeRuSectorDeltaMLWFRuS$ \\
    Ru $d(e_g)$ &  \GeRuSectorSizeRudEg{} & \GeRuSectorMeanRudEg{} & $\GeRuSectorDeltaSAWFRudEg$  & $\GeRuSectorDeltaMLWFRudEg$ \\
    Ru $d(t_{2g})$ & \GeRuSectorSizeRudTtwog{} & \GeRuSectorMeanRudTtwog{} & $\GeRuSectorDeltaSAWFRudTtwog$ & $\GeRuSectorDeltaMLWFRudTtwog$ \\
    \bottomrule
  \end{tabular}
  \par\medskip
\begin{tabular}{lrrrrrr}
\toprule
sector & $\bar d_{\rm SAWF}$ & $\Delta d_{\rm SAWF}$ & $\bar d_{\rm MLWF}$ & $\Delta d_{\rm MLWF}$ & $\epsilon_{r,\rm SAWF}$ & $\epsilon_{r,\rm MLWF}$ \\
\midrule
Ge $s$ & 0.704871 & $2.3\times10^{-10}$ & 0.713205 & $1.5\times10^{-8}$ & $3.8\times10^{-10}$ & $1.4\times10^{-2}$ \\
Ge $p$ & 0.912082 & $3.0\times10^{-10}$ & 0.913814 & $1.2\times10^{-2}$ & $2.5\times10^{-10}$ & $1.5\times10^{-2}$ \\
Ru $s$ & 1.532547 & $3.4\times10^{-10}$ & 1.547064 & $5.2\times10^{-8}$ & $9.0\times10^{-10}$ & $5.0\times10^{-2}$ \\
Ru $d(e_g)$ & 0.042512 & $3.5\times10^{-4}$ & 0.035260 & $4.3\times10^{-3}$ & $1.7\times10^{-10}$ & $5.5\times10^{-3}$ \\
Ru $d(t_{2g})$ & 0.096693 & $3.2\times10^{-10}$ & 0.117009 & $9.7\times10^{-3}$ & $1.8\times10^{-10}$ & $3.5\times10^{-3}$ \\
\bottomrule
\end{tabular}
 \end{table}

The same table also characterizes the centers at this optimization stage.
The fixed map $n\mapsto a(n)$ assigns WF $n$ to the atom on which its
original trial projection was placed; it is not reassigned to the nearest
atom after optimization. Let $\boldsymbol\tau_a$ be that atom's Cartesian
position and $\bar{\br}_n$ the computed WF center after 100 iterations,
evaluated with \cref{eq:centers} (the finite-mesh estimate of
$\langle w_{n\mathbf0}|\hat{\br}|w_{n\mathbf0}\rangle$).
We measure its displacement from the assigned atomic site modulo lattice
translations:
\begin{equation}
  \boldsymbol\delta_n=\bar{\br}_n-\boldsymbol\tau_{a(n)}-\bR_n^*,
  \qquad
  \bR_n^*=\underset{\bR\in\Lambda}{\operatorname{argmin}}\,
    |\bar{\br}_n-\boldsymbol\tau_{a(n)}-\bR|,
  \qquad d_n=|\boldsymbol\delta_n|.
  \label{eq:center_atomic_displacement}
\end{equation}
Here $\Lambda$ is the Bravais lattice, so $\boldsymbol\tau_{a(n)}+\bR_n^*$
is the nearest periodic image of the assigned atom. This avoids counting
a change of cell representative as a large displacement, even if the WF
lies close to that atom. The freedom is related to the lattice-translation
ambiguity of Wannier centers; this minimum-image comparison does not change
the logarithm branches used to compute the centers in
\cref{eq:centers}.

For each target sector $\mathcal W$ in \cref{eq:GeWFsectors}, we report
\begin{equation}
  \bar d=\frac{1}{|\mathcal W|}\sum_{n\in\mathcal W}d_n,
  \qquad
  \Delta d=\max_{n\in\mathcal W}d_n-\min_{n\in\mathcal W}d_n.
  \label{eq:center_displacement_statistics}
\end{equation}
Thus $\bar d$ measures displacement from the atomic sites and $\Delta d$
its variation across the sector, analogously to the spread range
$\Delta\omega$. A nonzero $d_n$ means that the computed center is not at
the assigned atomic site modulo translations; it is not, by itself, the
distance traveled during optimization. Atom-centered trial projections do
not guarantee atom-centered WFs in the initial gauge. Nor need such a
displacement violate symmetry: the WFs in the Ge $s$ and Ru $s$ target
sectors can have centers along their local threefold axes.

\begin{figure}[htb]
  \centering
  \includegraphics[width=0.9\textwidth]{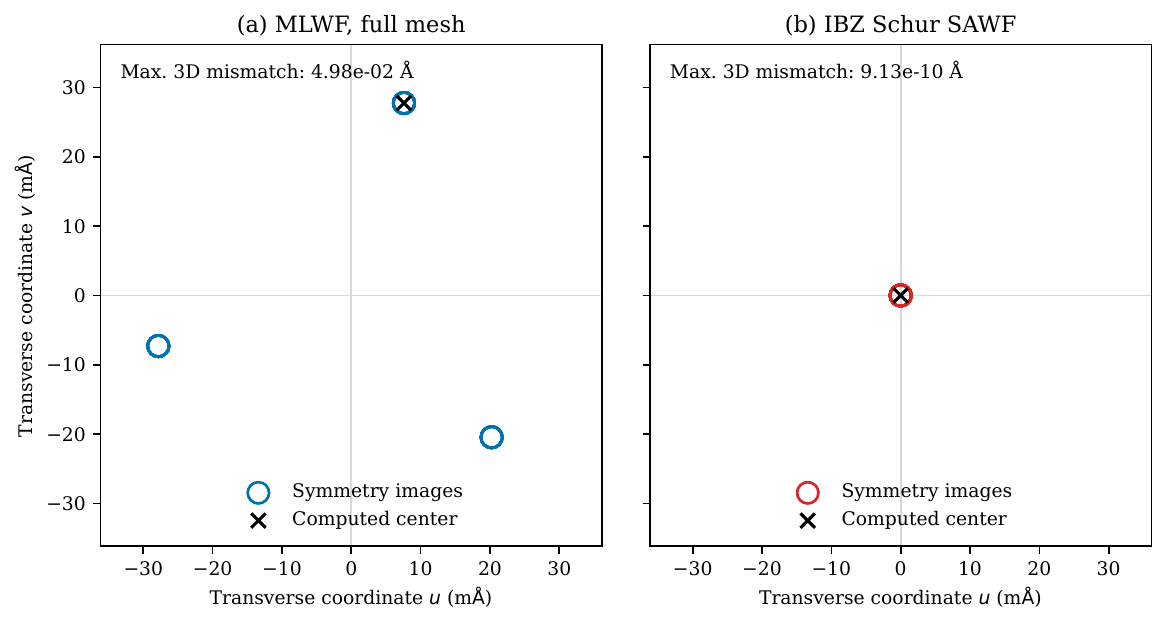}
  \caption{Direct geometric comparison of Ge$_4$Ru$_4$ Wannier centers
  after 100 iterations, illustrated for the Ru $s$ WF $n=17$.
  Blue (a) and red (b) open circles show the \GeRuNsymops{} symmetry-transformed
  centers whose prescribed target partner is always WF~17; the black
  cross marks that WF's computed center. Symmetry requires all circles
  to coincide with this single cross, not merely the identity image,
  which coincides automatically. In (a), the images form three distinct
  clusters, only one of which overlaps the cross; in (b), all images
  coincide at the plotted scale. Periodic images are chosen nearest the
  computed center. Both panels show atom-relative coordinates projected
  onto the plane perpendicular to the local Ru threefold axis, with the
  same origin and scale (m\AA$=10^{-3}$~\AA). The origin marks that axis,
  not a requirement that the center coincide with the atom: displacement
  along the axis is allowed and is not shown. The annotations give the
  largest three-dimensional distance between the displayed symmetry
  images and the computed center. The main-table statistic instead takes
  the maximum over all \GeRuNpermWF{} permutation-related WFs
  [\cref{eq:center_geometric_covariance}].}
  \label{fig:ge_center_geometrySM}
\end{figure}

Equal atom-relative distances alone do not establish symmetry: the
displacement vectors must also point in symmetry-related directions.
For the Ge $s$, Ge $p$, Ru $s$, and Ru $d(t_{2g})$ sectors, every prescribed
symmetry operation permutes individual WFs up to phases. Let $\mathcal P$
denote these 32 WFs and $p_g(n)$ the unique row with a nonzero entry in
column $n$ of $D(g)$. We directly compare the computed partner center with
the symmetry-transformed center:
\begin{equation}
  \Delta r_{\rm sym}
  =\max_{g,\,n\in\mathcal P}\min_{\bR\in\Lambda}
   \left|\bar{\br}_{p_g(n)}-S_g\bar{\br}_n
                 -\mathbf v_g-\bR\right|.
  \label{eq:center_geometric_covariance}
\end{equation}
Here $(S_g,\mathbf v_g)$ is the spatial action of $g$ in Cartesian
coordinates, and the lattice minimization removes the choice of cell
representative. All 24 unitary and antiunitary operations are included;
position is even under time reversal. This test uses the ordinary centers
of \cref{eq:centers}, not a different center estimator. The permutation
$p_g$ is fixed by the Wannier representation for both methods, so the MLWF
value measures departure from that prescribed symmetry. At 100 iterations,
$\Delta r_{\rm sym}=\GeRuCenterMismatchMLWFLong$~\AA\ for MLWF,
$\GeRuCenterMismatchSchur$~\AA\ for Schur SAWF, and
$\GeRuCenterMismatchXY$~\AA\ for each projected $X$--$Y$ SAWF route.
These are the center mismatches reported in \cref{tab:ge4ru4_symmetry}.
\Cref{fig:ge_center_geometrySM} illustrates this test by mapping
symmetry-related centers to a single target, the Ru $s$ WF $n=17$.
For each operation $g$, the source WF is chosen such that $p_g(n)=17$;
its transformed center must therefore coincide, modulo a lattice
translation, with the computed center of WF~17. The circles are thus
alternative symmetry predictions for the same center, not centers at
different symmetry-equivalent sites. Coincidence with the identity image
is automatic; the nontrivial test is whether all images coincide with
the single cross. The separated MLWF images show a violation of the
prescribed center symmetry, whereas the SAWF images coincide to the
reported numerical accuracy. This condition does not require an
atom-centered WF: displacement along the local threefold axis is allowed.

The Ru $d(e_g)$ sector is excluded from $\mathcal P$ because symmetry mixes
its two local components rather than merely permuting them. To examine
complete local sectors, including this mixed sector, we additionally use
a block-center diagnostic. It does not replace the individual centers
entering the spread functional or \cref{eq:center_geometric_covariance}.
For sector $\lambda$ and atom $a$, let
$\mathcal W_{\lambda a}=\{n\in\mathcal W_\lambda:a(n)=a\}$ contain the
complete local set of $h_{\lambda a}=|\mathcal W_{\lambda a}|$ WFs.
Let $\mathsf M_{\lambda a}^{(\bk,\bb)}$ be the corresponding square diagonal
block of the Wannier-gauge neighbor overlap in \cref{eq:Mtilde}.
On the $N_k$ full-mesh points,
define the block-center displacement per WF and its covariance residual by
\begin{equation}
  \begin{aligned}
  \boldsymbol\delta^{\rm blk}_{\lambda a}
  &
  =-\frac{1}{N_k h_{\lambda a}}\sum_{\bk,\bb}w_{\bb}\bb\,
   \im\ln_{\mathrm{pr}}
    \left[e^{i h_{\lambda a}\bb\cdot\boldsymbol\tau_a}
    \det\mathsf M_{\lambda a}^{(\bk,\bb)}\right],\\
  \epsilon_{r,\lambda}&=\max_{g,a}
   |\boldsymbol\delta^{\rm blk}_{\lambda,g(a)}
       -S_g\boldsymbol\delta^{\rm blk}_{\lambda a}|.
  \end{aligned}
  \label{eq:center_block_covariance}
\end{equation}
Here $\ln_{\mathrm{pr}}$ is the principal logarithm defined in
\cref{eq:principal_log}, $g(a)$ is the symmetry-related atom, and $S_g$
rotates Cartesian displacement vectors. The factor
$e^{i h_{\lambda a}\bb\cdot\boldsymbol\tau_a}$ removes the expected atomic
phase before the principal logarithm is taken, referring the block center
to its assigned atom. The weights $w_{\bb}$ and neighbor vectors $\bb$ are
the same as in \cref{eq:centers}.

The determinant makes this diagnostic invariant under a common,
$\bk$-independent unitary change of basis $V$ within a local sector:
\begin{equation}
  \mathsf M\mapsto V^\dagger\mathsf M V,
  \qquad \det(V^\dagger\mathsf M V)=\det\mathsf M.
  \label{eq:center_block_basis_invariance}
\end{equation}
In contrast, the individual centers use phases of diagonal overlap entries;
their sum is not generally the phase of the determinant on a finite mesh.
Consequently, the block estimator need not equal the arithmetic mean of
the computed individual centers. The two prescriptions have the same
small-neighbor limit: for $\mathsf M=I+\varepsilon A+O(\varepsilon^2)$,
$\det\mathsf M=1+\varepsilon\operatorname{tr}A+O(\varepsilon^2)$, so
the determinant phase and the sum of diagonal phases agree to first order.
This finite-mesh distinction matters for the two
Ru $d(e_g)$ components, which symmetry mixes. Both $\Delta d$ and the
individual finite-mesh centers can depend on this choice of local basis,
whereas $\epsilon_{r,\lambda}$ tests the vector covariance of the complete
block. The table's $\bar d$ and $\Delta d$ still use the individual centers
of \cref{eq:center_atomic_displacement}; only $\epsilon_r$ uses the
block estimator in \cref{eq:center_block_covariance}.
The Ru $d(e_g)$ SAWF entry illustrates the difference: its distance range
is $\GeRuDistRangeSAWFRudEg$~\AA, although its block-center covariance residual
is only $\GeRuBlockResidualSAWFRudEg$~\AA.
The residual $\epsilon_{r,\lambda}$ is below $\GeRuBlockResidualSAWFBound$~\AA\ for every SAWF sector, compared
with $\GeRuBlockResidualMLWFMin$--$\GeRuBlockResidualMLWFMax$~\AA\ for MLWFs, despite similar
absolute displacements from the atomic sites.
Independent evaluations of the reference and factorized $X$--$Y$ gauges at
the same 100 iterations give maximum sector residuals of
$\GeRuBlockResidualXY$~\AA\ for both workflows, compared with
$\GeRuBlockResidualSchur$~\AA\ for Schur SAWF. These block residuals are
distinct from the direct individual-center mismatches in
\cref{eq:center_geometric_covariance}, although their maximum values
are numerically similar here.

\FloatBarrier
\paragraph{Localization benchmark summary.}
Ge$_4$Ru$_4$ combines a frozen subspace with \GeRuNpairedClasses{} pairing-derived, \GeRuNrealClasses{} Wigner-real,
  and \GeRuNquaternionicClasses{} quaternionic classes.
The Schur workflow is the fastest of the four (\cref{tab:benchmarkSM}): its
  100 iterations take $\GeRuSpeedupSchur\times$ less time than those of full-BZ MLWF,
  for the same number of objective evaluations.
Two savings combine.
IBZ factorization keeps every band-dimension product on the IBZ, and the Schur
  parametrization builds the symmetry into its variables, so that no projection
  is needed and the \GeRuNvarXY-variable state of the projected $X$--$Y$
  workflow shrinks to \GeRuNvarSchur{} variables.
One objective-and-gradient evaluation becomes $\GeRuEvalSpeedupSchur\times$ cheaper,
  and the smaller state also makes each optimizer step cheaper
  (\cref{tab:benchmarkSM}).
The parameter counts are derived in \cref{sec:schur}.
At gradient tolerance $10^{-7}$, the SAWF spread is $\GeRuOmegaSchurConvShort$~\AA$^2$, only
  $\GeRuConstraintCostShort$~\AA$^2$ above the MLWF value.
The $d$-orbital multiplets give a symmetry-breaking force $f_{\rm sb}=\GeRuBreakingForce$~\AA$^2$, but a
  line search along the symmetry-breaking direction recovers only
  $\GeRuOneStepGainPercent\%$ of that cost.
At convergence, the largest symmetry-sector spread mismatch is
  $\GeRuSectorMismatchSchurConv$~\AA$^2$ for Schur SAWF versus $\GeRuSectorMismatchMLWFConv$~\AA$^2$ for
  MLWF, and the SAWF intertwining residual is below $\GeRuCovResidualSchurConv$.
\Cref{tab:ge4ru4_symmetry} lists the symmetry diagnostics of the four
  workflows; see also \cref{sec:init,sec:repnoise}.

\begin{table}[htb]
  \centering
  \caption{Symmetry diagnostics of the Ge$_4$Ru$_4$ workflows of
    \cref{tab:benchmarkSM} after 100 L-BFGS iterations.
    $\Delta\omega_{\rm orb}^{\max}$ is the largest spread mismatch among
    the \GeRuNsectors{} symmetry sectors of the Wannier representation;
    $\Delta r_{\rm sym}$ is the largest distance between a
    symmetry-transformed WF center and its computed partner, modulo lattice
    translations, over the \GeRuNpermWF{} permutation-related WFs (excluding
    Ru $d(e_g)$), \cref{eq:center_geometric_covariance}.}
  \label{tab:ge4ru4_symmetry}
  \begin{tabular}{lrr}
    \toprule
    workflow & $\Delta\omega_{\rm orb}^{\max}$ (\AA$^2$) & $\Delta r_{\rm sym}$ (\AA) \\
    \midrule
    MLWF, full mesh       & $\GeRuSectorMismatchMLWF$  & $\GeRuCenterMismatchMLWF$ \\
    SAWF, recon./$X$--$Y$ & $\GeRuSectorMismatchRef$   & $\GeRuCenterMismatchRefShort$ \\
    SAWF, IBZ/$X$--$Y$    & $\GeRuSectorMismatchFact$  & $\GeRuCenterMismatchFactShort$ \\
    SAWF, IBZ/Schur       & $\GeRuSectorMismatchSchur$ & $\GeRuCenterMismatchSchurShort$ \\
    \bottomrule
  \end{tabular}
\end{table}

\subsubsection{Silicon HSE benchmark}
\label{sec:silicon_benchmark}

\begin{figure}[htb]
  \centering
  \includegraphics[width=0.82\textwidth]{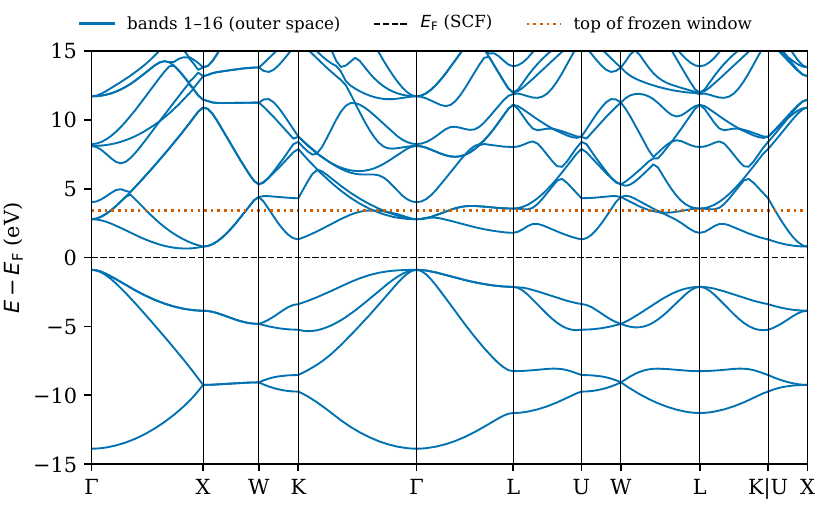}
  \caption{Silicon HSE band structure along
  $\Gamma$--X--W--K--$\Gamma$--L--U--W--L--K$|$U--X, relative to the SCF Fermi
  level (dashed).  All \SiHSENbands{} bands form the outer space, the highest
  of them extending above the plotted range; dotted: the top of the frozen
  window.  The empty bands are converged as tightly as the
  occupied ones, as in the \texttt{diago\_full\_acc} calculation of
  \cref{sec:repnoise}, with which the eigenvalues agree at the mesh
  points.}
  \label{fig:si_hse_bandsSM}
\end{figure}

The diamond-structure silicon calculation uses the HSE hybrid functional,
rather than the PBE functional used for the other benchmarks, together with
an ultrasoft pseudopotential, 30- and 240-Ry wave-function and charge-density
cutoffs, and an $8^3$ mesh.  This mesh contains \SiHSENkFBZ{} full-BZ points but only \SiHSENkIBZ{}
irreducible points.  The present formulation requires the \textit{ab initio}
matrices only at those \SiHSENkIBZ{} points and reconstructs their symmetry partners
during localization, an especially useful reduction when the underlying
hybrid-functional wave functions and matrix elements are expensive.  The
\SiHSENbands-band outer space is mapped to eight Si-centered $s$- and $p$-like Wannier
functions, and the magnetic group contains \SiHSENsymops{} operations, \SiHSENantiunitary{} of them
antiunitary.
\Cref{fig:si_hse_bandsSM} shows the HSE band structure, computed by
including the path as zero-weight points in the self-consistent
calculation.  The outer space consists of all \SiHSENbands{} computed bands;
the frozen window extends to $\SiHSEFrozenTop$~eV above the Fermi level and
thus contains the four valence bands and the lowest conduction bands.

Silicon also provides a numerical-consistency test.  Its raw little-group
matrices contain small errors, and some degenerate multiplets meet the edge of
the selected band space.  The errors come from loosely converged empty bands:
the self-consistent calculation computes only the \SiHSENbands{} bands of the
outer space with the default accuracy for unoccupied states, and the data are
kept that way deliberately, as the realistic default case
(\cref{sec:repnoise}).  It therefore tests representation
cleaning, band-space masking, antiunitary little-group constraints, and the
equality of the reference and IBZ-factorized value-and-gradient evaluations.  The
cleaning procedure and validation tests are described in
\cref{sec:repnoise,sec:checklist}; their numerical outcomes are
collected in \cref{tab:siliconSM}.  Cleaning lowers the three residuals
by five to eight orders of magnitude, leaving the independently assembled
objective and gradient evaluations consistent near machine precision.

\begin{table}[htb]
  \centering
  \caption{Effect of representation cleaning for the silicon HSE benchmark.
  The spread difference compares the reference and IBZ-factorized objective
  evaluations; the gradient difference is their relative norm difference.}
  \label{tab:siliconSM}
  \begin{tabular}{lrr}
    \toprule
    diagnostic & raw representation & after cleaning \\
    \midrule
    projector idempotence residual
      & $\SiHSEProjResidualRaw$ & $\SiHSEProjResidualClean$ \\
    spread difference $|\Delta\Omega|$ (\AA$^2$)
      & $\SiHSESpreadDiffRaw$ & $\SiHSESpreadDiffClean$ \\
    relative gradient difference
      & $\SiHSEGradDiffRaw$ & $\SiHSEGradDiffClean$ \\
    \bottomrule
  \end{tabular}
\end{table}

\FloatBarrier

\subsection{Constructive band-representation tests}
\label{sec:tqc_benchmark}

This subsection documents the calculations summarized in
main-text Table~I.  All meshes are $\Gamma$-centered.
A rejection of \cref{eq:feasibility} at any sampled momentum is
conclusive by itself, whereas a pass is conclusive only on a mesh that
contains all maximal $k$ points of the respective space group
(\cref{rem:local_global_wannier}); every pass reported in the table is
obtained on at least one such mesh, while the remaining meshes of the
spread-convergence series need not contain them.  For each target we report the
per-irrep multiplicities $(m^f_\lambda,m^w_\lambda,m^b_\lambda)$ at the
maximal $k$ points and the converged spread on successive meshes.  Localization
is judged from the spreads, not from the decay of the Hamiltonian matrix
elements $H^W(\bR)$.  That decay governs interpolation, but it does not
certify localized Wannier functions, as a simple counterexample shows.
For an isolated group of $N_W$ bands,
$H^W(\bk)=U(\bk)^\dagger E(\bk)U(\bk)$ with $E(\bk)$ the diagonal matrix of
band energies.  In the extreme case of a flat, degenerate band group,
$E(\bk)=\varepsilon\idm{N_W}$, so $H^W(\bk)=\varepsilon\idm{N_W}$ for every gauge $U(\bk)$, and
$H^W(\bR)=\varepsilon\,\delta_{\bR,\mathbf 0}\idm{N_W}$ has only an onsite
term.  This holds even for a gauge that is discontinuous in $\bk$, whose
Wannier functions have a spread that grows without bound under mesh
refinement.  More generally, $H^W(\bR)$ is insensitive to gauge rotations
within degenerate subspaces, whereas $\Omega$ is not.
Input files and scripts are
distributed as datasets of \textsc{Wannier.jl}~\cite{WannierJL}.

\subsubsection{Silicon valence bands: obstructed atomic insulator}

\begin{figure}[htb]
  \centering
  \includegraphics[width=0.62\textwidth]{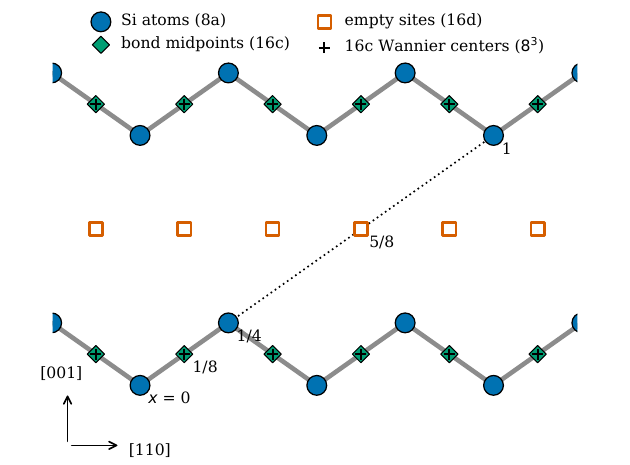}
  \caption{The sites of the three silicon targets in the $(1\bar10)$ plane,
  which contains every body diagonal $(x,x,x)$ and with it every site of
  the three Wyckoff positions.  The atoms ($8a$) and their bonds form zigzag
  chains along $[110]$; the bond midpoints are $16c$, and the empty hexagonal
  interstitial sites $16d$ lie on the diagonals between the chains.  Dotted: one body diagonal
  of the conventional cell, labeled by $x$ in the input setting.  Crosses:
  the converged $16c$ Wannier centers on the $8^3$ mesh.}
  \label{fig:si_wyckoff_sites}
\end{figure}

The PBE calculation uses the SSSP-efficiency ultrasoft pseudopotential with
30- and 240-Ry cutoffs at the experimental lattice constant $a=5.4305$~\AA,
in the primitive fcc cell $\tfrac a2(0,1,1)$, $\tfrac a2(1,0,1)$,
$\tfrac a2(1,1,0)$ with atoms at $x=0$ and $x=(\tfrac14,\tfrac14,\tfrac14)$
(the input setting of \cref{sec:bandrep_setting}), and
$\Gamma$-centered $N^3$ meshes with $N=4,\ldots,10$; the even meshes contain
$\Gamma$, X, and L, and W $=(\tfrac14,\tfrac12,\tfrac34)$ additionally when
$N$ is a multiple of 4, whereas the odd meshes contain only $\Gamma$ among the maximal
$k$ points.  The four valence bands are isolated.  Their little-group irreps at
the maximal $k$ points, in the notation of Ref.~\cite{Bradlyn2017} and the
standard setting of \cref{sec:bandrep_setting} (atoms on $8a$), are
$\Gamma_1^+\oplus\Gamma_5^+$, $X_1\oplus X_3$, $L_1^+\oplus L_2^-\oplus
L_3^-$, and $W_1\oplus W_2$, i.e.\ the elementary band representation
$A_{1g}\uparrow G$ from $16c$; \cref{fig:si_kpath_irreps} shows these
bands with their irreps along $\Gamma$--X--W--L--$\Gamma$.  Three targets are
compared, all of dimension four; \cref{fig:si_wyckoff_sites} shows their
sites.

\begin{itemize}
\item Wyckoff position $16c$ (bond midpoints, site symmetry $\bar 3m$), one
  $A_{1g}$ orbital per site.  The trial functions are $s$ orbitals with the
  hydrogenic radial part of \textsc{Wannier90}, centered at
  $x=(\tfrac18,\tfrac18,\tfrac18)$ and its three partners.  Feasibility holds at all $\ki$
  of every mesh of the series; the pass is conclusive on the $4^3$ and $8^3$
  meshes, which contain all four maximal $k$ points $\Gamma$, X, L, and W (W
  at $(\tfrac12,\tfrac14,\tfrac34)$ needs divisions by four, so the $10^3$
  mesh samples $\Gamma$, X, and L but not W).
  The converged total spread on the $4^3$, $5^3$, $6^3$, $7^3$, $8^3$, $9^3$,
  and $10^3$ meshes is $\SiOmegaSixteenCMeshFour$, $\SiOmegaSixteenCMeshFive$, $\SiOmegaSixteenCMeshSix$, $\SiOmegaSixteenCMeshSeven$, $\SiOmegaSixteenCMeshEight$, $\SiOmegaSixteenCMeshNine$, and
  $\SiOmegaSixteenCMeshTen$~\AA$^2$: the finite-difference spread converges from below with
  increments that shrink from $\SiIncrementFirst$ to $\SiIncrementLast$~\AA$^2$.  On every mesh the
  four centers lie at the bond midpoints ($x=(\tfrac18,\tfrac18,\tfrac18)$ and its partners) to
  eight digits and the four spreads coincide.
\item Wyckoff position $8a$ (atoms, site symmetry $\bar 43m$), one
  two-dimensional $E$ orbital per atom.  The trial functions are the $d_{z^2}$
  and $d_{x^2-y^2}$ orbitals on each Si atom, with axes along the cube edges,
  which span $E$.  No $8a$ target of dimension four is feasible at $\Gamma$.
  The $8a$ orbit has two sites in the primitive cell, so four bands are
  induced from a two-dimensional site representation: a sum of two of the
  one-dimensional irreps $A_1$, $A_2$ of $\bar 43m$, or its irrep $E$, which
  induce $\Gamma_1^+\oplus\Gamma_2^-$, $\Gamma_2^+\oplus\Gamma_1^-$, and
  $\Gamma_3^+\oplus\Gamma_3^-$, respectively.  None of these contains the three-dimensional
  irrep $\Gamma_5^+$ that the bands carry;
  from $8a$ it is induced only by the three-dimensional $T_2$,
  together with $\Gamma_4^-$ in six bands.  ($A_2$ is a site irrep although
  no $s$, $p$, $d$, or $f$ orbital spans it: the $l$ shells of $\bar 43m$
  first contain it at $l=6$.)  The
  implementation rejects the $E$ target at $\Gamma$, where both
  two-dimensional target irreps have $(m^f,m^w,m^b)=(0,1,0)$ while the band
  irreps $\Gamma_5^+$ and $\Gamma_1^+$ have $m^w=0$; on the $8^3$ mesh \SiEightANinfeasible{} of
  \SiNkIBZMeshEight{} irreducible $k$ points are infeasible.
\item Wyckoff position $16d$ (empty hexagonal interstitial at the center of a
  six-membered Si ring, site symmetry $\bar 3m$), one
  $A_{1g}$ orbital per site.  The trial functions are hydrogenic $s$ orbitals
  at $x=(\tfrac58,\tfrac58,\tfrac58)$ and its three partners.  The $16c$- and $16d$-induced band representations
  coincide at $\Gamma$ ($\Gamma_1^+\oplus\Gamma_5^+$), X ($X_1\oplus X_3$),
  and W ($W_1\oplus W_2$) and differ only at L ($L_1^+\oplus L_2^-\oplus L_3^-$
  versus $L_1^+\oplus L_2^-\oplus L_3^+$)~\cite{Bradlyn2017}.  On the $4^3$,
  $6^3$, and $8^3$ meshes the implementation rejects the target exactly at L,
  where the two-dimensional target irrep has $(m^f,m^w,m^b)=(0,1,0)$.  On a
  $5^3$ mesh, which samples $\Gamma$ but neither X nor L, feasibility holds at
  every sampled momentum, and the constrained localization fails: it stops at
  its \SiSixteenDIterations{} on a vanishing diagonal overlap
  (\cref{sec:guidedlog}), as on the $7^3$ and $9^3$ meshes, while the
  $16c$ target converges to $\SiOmegaSixteenCMeshFive$, $\SiOmegaSixteenCMeshSeven$, and $\SiOmegaSixteenCMeshNine$~\AA$^2$ on the same
  meshes.  The localization thus flags the false pass that the even meshes
  prove [case~(iii) of \cref{rem:local_global_wannier}]: no smooth
  covariant gauge realizes the $16d$ target, and the smallest overlap lies
  in the neighborhood of L on every odd mesh.  The hoppings of the
  symmetrized $\bR$-space Hamiltonian, which Wannier interpolation relies on,
  confirm this from one side: exponentially localized Wannier functions of a
  short-range Hamiltonian have exponentially decaying hoppings, so slowly
  decaying hoppings exclude localization, whereas fast decay alone would not
  establish it (a gauge discontinuity within a degenerate subspace leaves
  $H(\bk)$ smooth).  On the $9^3$ mesh the largest $16c$ hopping in the
  shells $10$--$15$, $15$--$20$, and $20$--$25$~\AA{} is
  $\SiHopSixteenCTen$, $\SiHopSixteenCFifteen$, and
  $\SiHopSixteenCTwenty$~meV, whereas those of the stopped $16d$ gauge are
  $\SiHopSixteenDTen$, $\SiHopSixteenDFifteen$, and
  $\SiHopSixteenDTwenty$~meV, \SiHopRatio{} times larger at the largest
  distances available in the $9^3$ Born--von K\'arm\'an cell.  This is the numerical
  counterpart of the maximal-$k$-point requirement of
  \cref{rem:local_global_wannier}.
\end{itemize}

\subsubsection{Kane--Mele model with staggered potential}
\label{sec:kanemele}

\begin{figure}[htb]
  \centering
  \includegraphics[width=\linewidth]{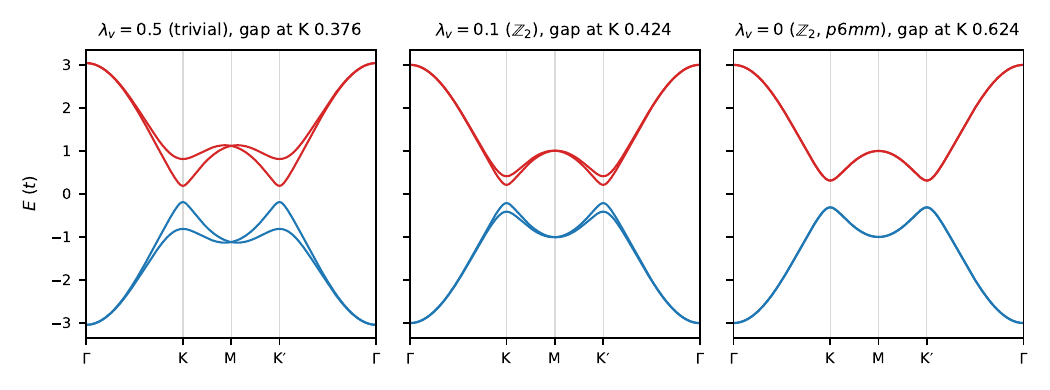}
  \caption{Kane--Mele bands along $\Gamma$--K--M--K$'$--$\Gamma$ ($t=1$,
  $\lambda_{\rm SO}=0.06$) for the trivial phase ($\lambda_v=0.5$), the
  $\mathbb Z_2$ phase ($\lambda_v=0.1$), and the $\mathbb Z_2$ phase with
  the full $p6mm$ symmetry ($\lambda_v=0$); occupied bands in blue, empty in
  red, the gap at K in the panel titles.  The two gapped phases are not
  distinguishable from their bands; under $\Theta$ alone they are not
  distinguishable from their irreps either, only from the mesh dependence of
  the constrained spread and quartic spread
  (\cref{fig:km_divergence}).}
  \label{fig:km_bands}
\end{figure}

The Kane--Mele Hamiltonian $H=t\sum_{\langle ij\rangle}c_i^\dagger c_j
+i\lambda_{\rm SO}\sum_{\langle\langle ij\rangle\rangle}\nu_{ij}c_i^\dagger
s_z c_j+\lambda_v\sum_i\xi_i c_i^\dagger c_i$ ($t=1$, $\lambda_{\rm SO}=0.06$,
$\xi=\pm1$ on the two sublattices) on the honeycomb lattice with lattice
constant $a$ (nearest-neighbor distance $a/\sqrt3$; spreads in units of
$a^2$) is topological for
$|\lambda_v|<3\sqrt3\lambda_{\rm SO}\simeq0.31$ (\cref{fig:km_bands}).  The two occupied bands are
Wannierized against a Kramers pair of $p_z$ orbitals on sublattice A or B
(Wyckoff $1a$/$1b$ of the wallpaper group $p3m1$, No.~14) or at the
hexagon center ($1a$ of $p6mm$, No.~17).
Overlaps $M^{(\bk,\bb)}$, projections, eigenvalues, and little-group matrices
$d(g,\bk)$ are generated analytically from the Bloch coefficients on
$N\times N$ meshes, in the Wannier90 Bloch-sum convention
$\chi_{\alpha\bk}=\sum_{\bR}e^{i\bk\cdot\bR}\,w_\alpha(\br-\bR-\boldsymbol\tau_\alpha)$
(the orbital position $\boldsymbol\tau_\alpha$ does not enter the Bloch
phase; it enters $M^{(\bk,\bb)}$ through $e^{-i\bb\cdot\boldsymbol\tau_\alpha}$) and with SU(2)
matrices $e^{-i\theta\sigma_z/2}$ for rotations, $-i\,\mathbf n\cdot\boldsymbol
\sigma$ for mirrors, and $-i\sigma_y K$ for time reversal.
The constraint
group can be chosen as any subgroup: $C_{6v}\times\Theta$, $C_{3v}\times\Theta$,
mirror$\times\Theta$, $\Theta$ alone, or none.

\begin{itemize}
\item $C_{3v}\times\Theta$, $\lambda_v=0.5$ (trivial): the B-sublattice
  target is feasible everywhere and converges, $\Omega=\KMOmegaTrivialCthreevNsix$, $\KMOmegaTrivialCthreevNtwelve$,
  $\KMOmegaTrivialCthreevNeighteen$, $\KMOmegaTrivialCthreevNtwentyfour$ for $N=6,12,18,24$, equal to the unconstrained MLWF; the
  A-sublattice target is rejected exactly at K.
\item $C_{3v}\times\Theta$, $\lambda_v=0.1$ ($\mathbb Z_2$): both sublattice
  targets are rejected at K, where the transition exchanged the
  double-group irreps of the occupied pair.  Meshes with $N$ not a multiple of 3 do not
  sample K and give a false pass with a growing spread, the analogue of the
  odd-mesh Si test.  The band irreps at $\Gamma$, K and M are nevertheless
  exactly those of one elementary band representation, an $s$-like Kramers
  pair at the empty hexagon center ($1c$ of $p3m1$ in the standard setting
  with the atoms on $1a$, $1b$; \cref{sec:bandrep}).  With spin--orbit
  coupling and $\Theta$ the indicator group of $p3m1$ is
  trivial~\cite{Po2017}: every set of irreps that satisfies the
  compatibility relations lies in $\{\mathrm{AI}\}$
  (\cref{sec:bandrep_decomposition}).  The symmetry eigenvalues
  therefore cannot detect the $\mathbb Z_2$ phase itself, only a mismatch
  with a chosen target: they reject both sublattice targets but accept the
  hexagon-center pair.
\item $C_{6v}\times\Theta$, $\lambda_v=0$ ($\mathbb Z_2$): the $s$-like hexagon-center pair
  is rejected at $\Gamma$ and accepted at K and M.  Here too the band irreps
  are those of an elementary band representation at the same site, but
  induced from another double-valued site corep of $6mm\times\Theta$, which
  has three Kramers pairs: $m_j=\pm1/2$, $\pm3/2$ and $\pm5/2$ under the
  sixfold axis, first appearing in the $s\otimes\tfrac12$,
  $p\otimes\tfrac12$ and $d\otimes\tfrac12$ spinor shells, respectively.  The target is
  the $\pm1/2$ pair; the bands carry the $\pm5/2$ pair,
  $\chi(C_6)=2\cos(5\pi/6)=-\sqrt3$, and the two differ at $\Gamma$ only.
  The rejection therefore excludes the chosen target, not every atomic
  limit.
\item $\Theta$ only (and mirror$\times\Theta$), $\lambda_v=0.1$ ($\mathbb Z_2$): every target
  passes \cref{eq:feasibility} at every $\ki$, since the only
  little-group structure is Kramers degeneracy.  The constrained spread grows
  as $\KMOmegaZtwoThetaNsixLong$, $\KMOmegaZtwoThetaNtwelve$, $\KMOmegaZtwoThetaNeighteen$, $\KMOmegaZtwoThetaNtwentyfour$, $\KMOmegaZtwoThetaNthirtysixLong$ for
  $N=6,12,18,24,36$ (mirror$\times\Theta$: $\KMOmegaZtwoMirrorNsix$, $\KMOmegaZtwoMirrorNtwelve$, $\KMOmegaZtwoMirrorNeighteen$,
  $\KMOmegaZtwoMirrorNtwentyfour$, $\KMOmegaZtwoMirrorNthirtysix$).  The increment per mesh doubling stays
  nearly constant, $\Omega(12)-\Omega(6)=\KMDoublingZtwoThetaFirst$,
  $\Omega(24)-\Omega(12)=\KMDoublingZtwoThetaSecond$, and
  $\Omega(36)-\Omega(18)=\KMDoublingZtwoThetaThird$, i.e.\ logarithmic growth
  $\Omega\simeq c_1\ln N+c_0$ with $c_1=\KMFitSlopeZtwoTheta$ (maximum residual
  $\KMFitResidualZtwoTheta$; \cref{fig:km_divergence}), whereas the
  doubling increments of the trivial phase shrink from
  $\KMDoublingTrivialFirst$ to $\KMDoublingTrivialThird$.  A fit over a finite
  range of meshes is consistent with divergence; it does not prove it.
  An unconstrained
  minimization started from the time-reversal-symmetric projection stays on
  the symmetric manifold and reproduces these values; started from a
  parallel-transport gauge~\cite{Gontier2019,Qiao2023b} it converges to $\KMOmegaMLWFNtwelve$,
  $\KMOmegaMLWFNeighteen$, $\KMOmegaMLWFNtwentyfour$, $\KMOmegaMLWFNthirtysixLong$ for $N=12,18,24,36$, with intertwining residual
  [\cref{eq:intertwining_residual}] $r_{\mathrm{int}}=\KMCovResidualNtwelve$, $\KMCovResidualNeighteen$, $\KMCovResidualNtwentyfour$,
  $\KMCovResidualNthirtysixLong$, approaching $\sqrt2$, the largest value a Kramers pair can attain
  ($\lVert U\rVert_F=\sqrt2$).  On the $6\times6$ mesh this start stops on a
  vanishing diagonal overlap; started instead from the $12\times12$ MLWF
  carried over through the constrained gauges of both meshes
  (\cref{sec:gauge_transfer}; the coarse mesh is a subset of the fine
  one, so the map is sampled exactly), the unconstrained minimization
  converges to
  $\KMOmegaMLWFNsixTransfer$ with residual $\KMCovResidualNsixTransfer$,
  which completes the series in \cref{fig:km_divergence}(a).  The
  quartic spread separates the two gauges more sharply than the spread
  [\cref{fig:km_divergence}(b)]: along the $\Theta$-only pair-on-A
  series the gap between the constrained and the unconstrained quartic
  minimum is $\Delta Q_4=\KMQuarticDeltaNsix$, $\KMQuarticDeltaNtwelve$,
  $\KMQuarticDeltaNeighteen$, $\KMQuarticDeltaNtwentyfour$,
  $\KMQuarticDeltaNthirtysix$ ($a^4$) for $N=6,\ldots,36$, quadrupling with
  every doubling of $N$, i.e.\ $\Delta Q_4\propto N^2$, exactly the
  $h^{d-p}=h^{-2}$ point-defect law of \cref{eq:quartic_family_rate}
  for $p=4$, $d=2$ (\cref{prop:quartic_rate} is its
  three-dimensional, $h^{-1}$, counterpart), and the same law
  holds for the pair on B and for the mirror$\times\Theta$ series
  [\cref{fig:km_divergence}(b)]; an unconstrained
  minimization started from the constrained minimizer after a random
  symmetry-breaking rotation of size $0.1$ (\texttt{perturb\_gauges} of
  \textsc{Wannier.jl}) returns to it on every mesh, evidence of a local
  minimum of the free landscape (one kick per mesh, not a Hessian test), and for
  the trivial control the gap vanishes identically, the symmetric gauge
  being the free minimum.  This residual measures the distance to the
  feasible set of the fixed target convention $\Dt(\Theta)$, not an
  intrinsic degree of time-reversal breaking.  For the group $\{1,\Theta\}$
  the average of \cref{eq:projector} is
  $\Proj_{\ki}=\tfrac12(1+\mathcal A)$, with
  $\mathcal A[X]=d(\Theta,\ki)\,\overline{X\,\Dt(\Theta^{-1},\ki)}$ the
  antiunitary action of $\Theta$ on the gauge.  $\mathcal A$ is an
  involution, $\mathcal A^2=1$: the signs of $\Theta^2=-1$ on the spinor
  bands and on the Kramers pair of $\Dt(\Theta)$ cancel.  A gauge satisfies
  the constraint when it is a fixed point, $\mathcal A[U]=U$.  Since $\mathcal A$ is antilinear, such a
  fixed point multiplied by a common phase $i$ obeys $\mathcal A[iU]=-iU$,
  so $\Proj_{\ki}[iU]=0$ and the residual of $iU$ is
  $\lVert iU-\Proj_{\ki}[iU]\rVert_F=\lVert U\rVert_F=\sqrt2$ for a pair,
  the maximal value, although the phase changes no density.  The
  unconstrained trivial-phase MLWF, whose spread equals the SAWF one, has the
  same residual.  A convention-free measure is the
  Kramers overlap $|\langle w_{1\mathbf 0}|\hat\theta\,w_{2\mathbf 0}\rangle|$
  of the prescribed partners.  For spin-$\tfrac12$ the matrix
  $\langle w_{m\mathbf 0}|\hat\theta\,w_{n\mathbf 0}\rangle$ is antisymmetric,
  so for a pair this is its only invariant; it does not depend on the phase
  of either function and equals one exactly when $\hat\theta w_2$ is $w_1$ up
  to a phase.  It is evaluated from the Bloch coefficients as
  $\langle w_{m\mathbf 0}|\hat\theta\,w_{n\mathbf 0}\rangle
  =N_k^{-1}\sum_{\bk}[\Psi(-\bk)^\dagger S_\Theta(\bk)\,
  \overline{\Psi(\bk)}]_{mn}$, with $\Psi(\bk)$ the orbital coefficients of
  the Wannier-gauge Bloch states and $S_\Theta(\bk)$ the action of
  $\hat\theta$ on the orbital Bloch sums.  It equals $\KMKramersSAWFMin$ for
  every SAWF and for the trivial-phase MLWF on every mesh, but
  $\KMKramersMLWFNtwelve$ to $\KMKramersMLWFNthirtysix$ for the $\mathbb Z_2$
  MLWF on $N=12$ to $36$.  Equivalently, minimizing the intertwining residual
  over one phase per Wannier function lowers the residual to at most
  $\KMCovPhaseTrivialMLWFMax$ for the trivial-phase MLWF (the resolution of
  the phase scan), but only to $\KMCovPhaseMLWFNthirtysix$ for the
  $\mathbb Z_2$ MLWF at $N=36$.  The $\mathbb Z_2$ MLWF thus breaks time
  reversal, and the breaking does not decrease under mesh refinement, as
  required for a gauge whose spread stays bounded~\cite{Soluyanov2011}.
  On the $6\times6$ mesh the
  minimization from the parallel transport gauge stops on a vanishing diagonal overlap
  (\cref{sec:guidedlog}); the coarse mesh has several time-reversal-broken
  minima, and from that start no converged value is quoted (the transferred
  start above converges to $\KMOmegaMLWFNsixTransfer$).  This is the
  obstruction of Ref.~\cite{Soluyanov2011}, invisible to eigenvalues and
  exposed only by the mesh-refinement test.  The B-sublattice target under
  $\Theta$ alone behaves the same way ($\KMOmegaZtwoThetaBNsix$, $\KMOmegaZtwoThetaBNtwelve$, $\KMOmegaZtwoThetaBNeighteen$,
  $\KMOmegaZtwoThetaBNtwentyfour$, $\KMOmegaZtwoThetaBNthirtysix$).  Under $\Theta$ alone the A and B
  targets prescribe the same local Kramers matrix and $\Theta$ carries no
  cell shift, so the two series are two starts on one constrained
  landscape, not two symmetry manifolds.  Both are converged stationary
  points (projected gradient norm below $10^{-5}$ in the metric of
  \cref{rem:force}, $10$--$32$ L-BFGS iterations, covariance
  residual $10^{-15}$), yet they differ by $8$--$12\%$ at every $N$
  ($0.163$ at $N=36$): the obstructed landscape has several nearby local
  minima, and the values depend on the start at the ten-percent level.
  Their growth with $N$ does not: the B series, the lower envelope of the
  two, has doubling increments $0.168$, $0.167$, $0.175$ against
  $\KMDoublingZtwoThetaFirst$, $\KMDoublingZtwoThetaSecond$,
  $\KMDoublingZtwoThetaThird$ for A, so the logarithmic law holds in both
  basins while its prefactor is basin dependent; the fitted slope above is
  that of the A series and is not shown to be the global minimum over all
  symmetry-admissible starts.
\begin{figure}[htb]
  \centering
  \includegraphics[width=\linewidth]{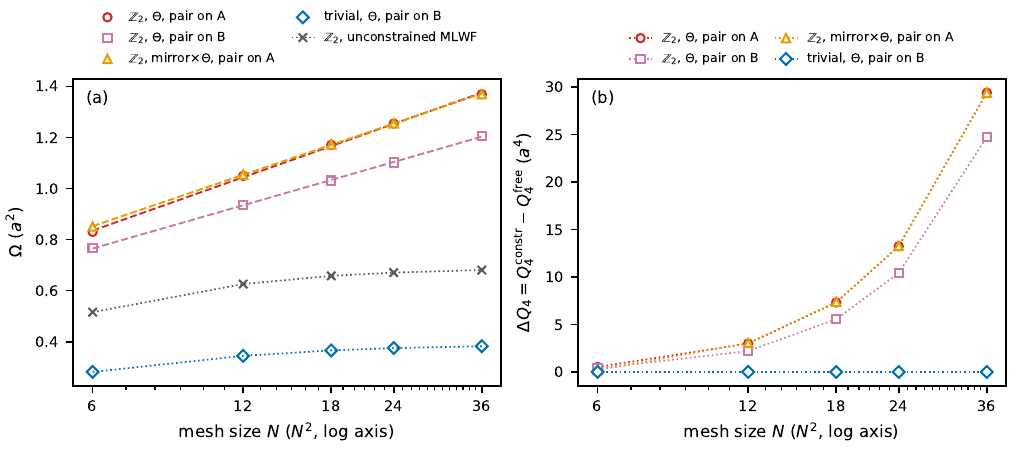}
  \caption{Kane--Mele model against the mesh size $N$ (logarithmic axis).
  (a)~Spread $\Omega$.  Open symbols: symmetry-constrained SAWF for the
  Kramers-pair targets of the $\mathbb Z_2$ phase ($\lambda_v=0.1$) under
  $\Theta$ alone (pair on A or B) and under mirror$\times\Theta$ (pair on A),
  and for the trivial phase ($\lambda_v=0.5$, $\Theta$ alone, pair on B).
  Dashed lines: fits $\Omega=c_1\ln N+c_0$ to the $\mathbb Z_2$ series; dotted
  lines: guides through the data.  Crosses: the unconstrained MLWF of the
  $\mathbb Z_2$ phase, which breaks time reversal and stays bounded (the
  $N=6$ value is the run seeded from the $N=12$ gauge, see text).  (b)~Gap
  $\Delta Q_4$ between the constrained and the unconstrained minimum of the
  quartic spread for the same four series: it grows as $N^2$ for the three
  $\mathbb Z_2$ targets and vanishes identically for the trivial control.}
  \label{fig:km_divergence}
\end{figure}

\item $\Theta$ only, $\lambda_v=0.5$ (trivial): the B-sublattice target
  converges, $\KMOmegaTrivialThetaNsix$, $\KMOmegaTrivialThetaNtwelve$, $\KMOmegaTrivialThetaNeighteen$, $\KMOmegaTrivialThetaNtwentyfour$, $\KMOmegaTrivialThetaNthirtysix$ for
  $N=6,\ldots,36$, identical to the $C_{3v}\times\Theta$ result and to the
  unconstrained MLWF: removing the spatial constraints changes nothing when
  the target is the correct atomic limit, so the divergence above is
  attributable to time reversal alone.
\end{itemize}
The divergence is expected in two dimensions, where a Kramers-paired frame
of finite spread could be smoothed into a continuous one
(\cref{sec:quartic_regularity}), which a nontrivial $\mathbb Z_2$ index
forbids; in three dimensions this argument fails, and so does the conclusion,
\cref{sec:quartic}.

\subsubsection{Lattice Dirac model: the quartic spread in three dimensions}
\label{sec:quartic_results}

The quartic spread $Q_4$ of \cref{sec:quartic} replaces the spread as the refinement test in three dimensions;
\cref{sec:bi2se3} applies it to Bi$_2$Se$_3$.
Main-text Fig.~2(b) summarizes the
calculation.  For the lattice
Dirac model under $\Theta$ alone ($\tau_z=+1$ Kramers target, feasible at
every $\ki$) the constrained $Q_4$ (in units of $a^4$) of the strong $\mathbb Z_2$ phase is
$\QHZQuarticZtwoThetaNfour$, $\QHZQuarticZtwoThetaNeight$ and
$\QHZQuarticZtwoThetaNsixteen$ for $N=4$, $8$, $16$, a
linear fit $Q_4=\QHZQuarticSlope\,N+c_0$ with maximum residual
$\QHZQuarticFitResidual$, while the unconstrained minimum started from the
time-reversal-broken MLWF saturates at $\QHZQuarticZtwoFreeNsixteen$, the
trivial phase ($m_0=-4$) converges to $\QHZQuarticTrivialThetaNsixteen$ with
constrained and unconstrained minima identical, and the Kramers-paired spread
of both phases converges.  The density of the constrained minimizer peaks at
$\Gamma$, the point where the obstruction concentrates (the singularity of
the Dirac frame of \cref{sec:quartic_regularity}), and its spread
($\QHZOmegaZtwoThetaOfQuarticNsixteen\,a^2$ at $N=16$) lies a few percent above
the Kramers-paired spread minimum, $\QHZOmegaZtwoThetaNsixteen\,a^2$.

\begin{figure}[htb]
  \centering
  \includegraphics[width=\linewidth]{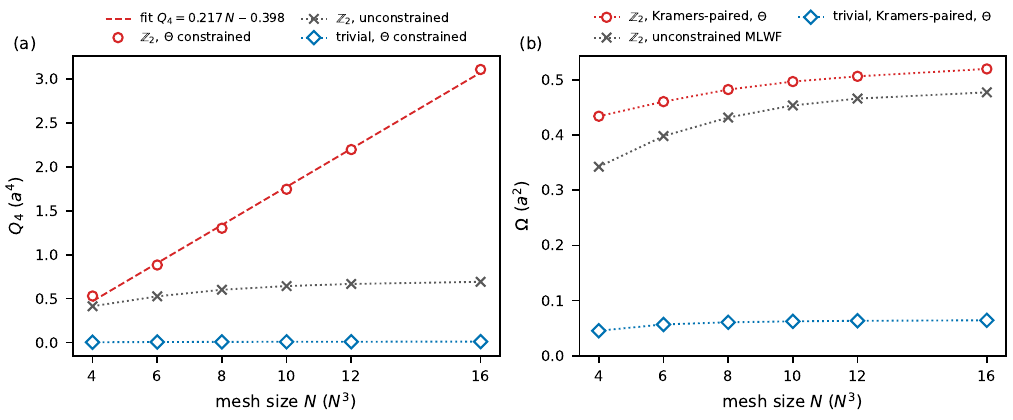}
  \caption{Lattice Dirac model under $\Theta$ alone on $N^3$ meshes.
  (a)~Quartic spread $Q_4$: the constrained minimum of the strong
  $\mathbb Z_2$ phase grows linearly in $N$ (dashed fit), the unconstrained
  minimum of the same phase and the constrained minimum of the trivial phase
  converge.  (b)~The Kramers-paired spread minimum of both phases and the
  unconstrained MLWF of the $\mathbb Z_2$ phase stay bounded: in three
  dimensions the spread does not expose the obstruction, the quartic spread
  does.  For $N=4$--$8$ the unconstrained localization stops where a
  diagonal overlap $\langle \tilde u_{n\bk}|\tilde u_{n,\bk+\bb}\rangle$ vanishes, whether
  started from parallel transport or from the converged MLWF of a finer mesh
  (the lower of the two spreads is shown).  The edge on which it stops is
  well resolved, with the subspaces aligned to
  $\sigma_{\min}=\QHZStallSigmaPairNeight$ at $N=8$: the descent of the
  discretized spread ends in its branch cut without an interior stationary
  point [case~(iv) of \cref{rem:local_global_wannier}].  These points are spreads of
  valid gauges, not converged minima.}
  \label{fig:dirac_quartic}
\end{figure}

\subsubsection{Bi$_2$Se$_3$: $\mathbb Z_2$ topological insulator}
\label{sec:bi2se3}

\begin{figure}[htb]
  \centering
  \includegraphics[width=\linewidth]{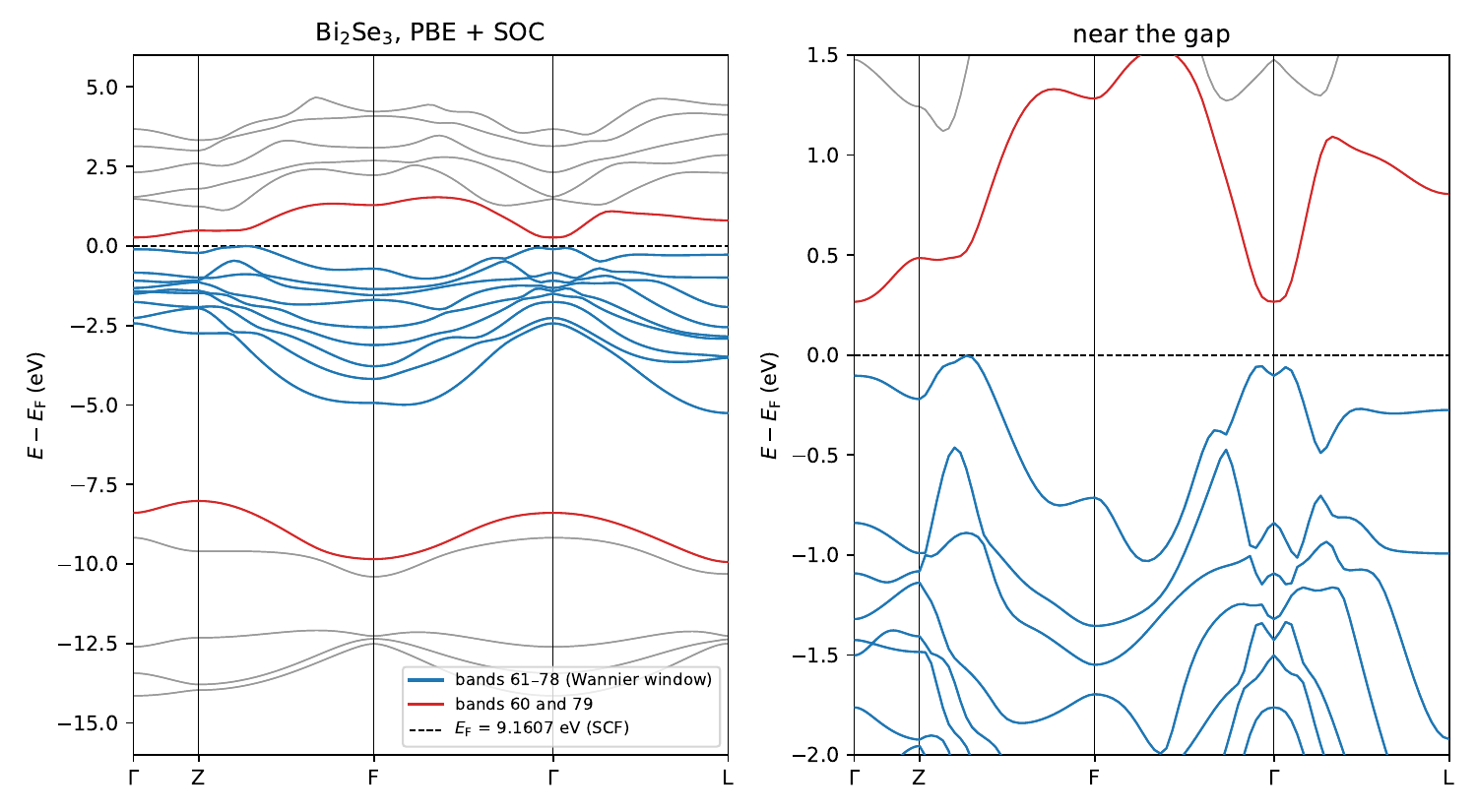}
  \caption{PBE + SOC band structure of Bi$_2$Se$_3$ along
  $\Gamma$--Z--F--$\Gamma$--L, relative to the Fermi level: all bands (left)
  and the region of the gap (right).  Blue: the isolated 18-band window, QE
  bands 61--78, Wannierized here; red: the bands that bound it (60 and 79);
  gray: all others.  The window is separated by $\BiSeGapBelow$~eV below and
  the $\BiSeGapAbove$~eV fundamental gap above.}
  \label{fig:bi2se3_bands}
\end{figure}

The calculation uses the fully relativistic pseudo-dojo potentials (80-Ry
cutoff) at the experimental structure~\cite{Nakajima1963}; with the Bi $5d$
and Se $3d$ semicore states in valence there are \BiSeNoccupied{} occupied spinor bands.
The \BiSeNbands{} occupied $p$-derived spinor bands (QE bands 61--78) are isolated by
$\BiSeGapBelow$~eV from the Bi-$s$ bands below and by the $\BiSeGapAbove$~eV fundamental gap
above (PBE values along the $\Gamma$--Z--F--$\Gamma$--L path;
\cref{fig:bi2se3_bands}).  Their natural atomic limit is the
Se-$p$ band representation: Kramers pairs of $p$ orbitals on Se ($3a$ and
$6c$; one and two sites per primitive cell), 18 states.  With the full magnetic group ($R\bar 3m1'$, i.e.\ $D_{3d}$ and time reversal)
\cref{eq:feasibility} fails at $\Gamma$ and only there, on the
$4^3$, $6^3$, and $8^3$ meshes: of the two two-dimensional double-group irreps of
$\bar 3m$ at $\Gamma$ with opposite parity, one has
$(m^f,m^w,m^b)=\BiSeMultOne$ and its partner $\BiSeMultTwo$ (every state of the
isolated bands is frozen, $m^f=m^b$): the target carries four and two copies
where the bands carry three and three, while all one-dimensional irreps match.  A single Kramers pair has thus changed parity
relative to the Se-$p$ atomic limit: this is the band inversion of
Ref.~\cite{Fu2007}, read off as an infeasible target rather than from a
parity product.  Since the parity count belongs to inversion rather than
to time reversal, retaining any subgroup containing inversion cannot restore
feasibility.  The unconstrained full-mesh MLWF of the same 18 bands, obtained
from the identical IBZ data, has total spreads of $\BiSeOmegaMLWFMeshFour$, $\BiSeOmegaMLWFMeshSix$, and
$\BiSeOmegaMLWFMeshEightLong$~\AA$^2$ on the $4^3$, $6^3$, and $8^3$ meshes (L-BFGS converged on
every mesh).  The $4^3$ mesh is far too coarse for the $9.8$-\AA{}
rhombohedral cell for its value to be meaningful; from $6^3$ on the spread is
about $5$~\AA$^2$ per Wannier function, with time-reversal-breaking Wannier
functions as in Ref.~\cite{Soluyanov2011}: the breaking is a property of
the Wannier gauge, which cannot be organized into local Kramers pairs, not
of the Hamiltonian, which is time-reversal symmetric.  The minimization does not start
from the Se-$p$ projection.  That projection is rank-deficient at $\Gamma$,
where the target is infeasible, so its L\"owdin orthonormalization there is
fixed by rounding; but whatever completion rounding picks, the gauge follows
the Se-$p$ atomic limit around $\Gamma$ and cannot do so at $\Gamma$, so a
diagonal overlap vanishes and the minimization stops on it, as for the $16d$
target of Si.  It starts instead, as for the
Kane--Mele model above, from a parallel-transport
gauge~\cite{Gontier2019,Qiao2023b}, here along a transport tree adapted to
the Berry flux of the three-dimensional mesh.
Built from the overlaps alone, this gauge
explicitly breaks the Se-$p$ gauge, and the maximal localization proceeds.

\begin{figure}[htb]
  \centering
  \includegraphics[width=\linewidth]{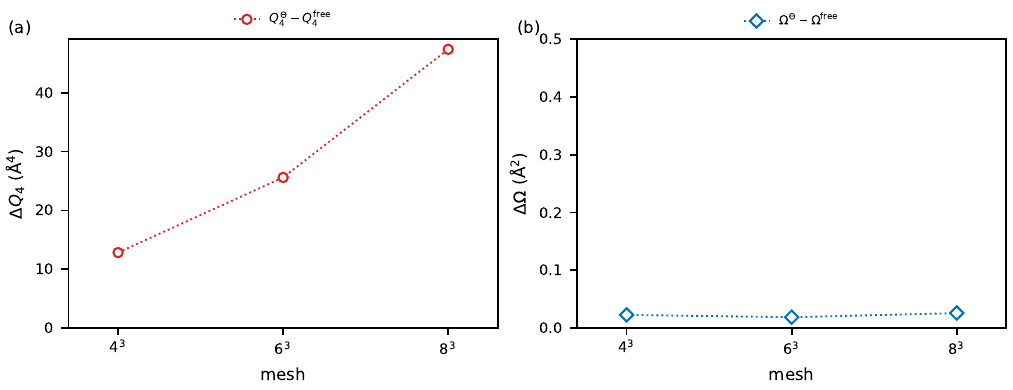}
  \caption{Bi$_2$Se$_3$ under $\Theta$ alone on the $4^3$, $6^3$, $8^3$
  meshes.  Each panel compares the $\Theta$-constrained minimum of one
  functional with its unconstrained (free) minimum.  (a)~Quartic spread,
  $Q_4^\Theta-Q_4^{\rm free}$, where $Q_4^{\rm free}$ is the unconstrained
  $Q_4$ minimum, started from the MLWF gauge but a different gauge: the gap
  grows with the mesh.  (b)~Spread, $\Omega^\Theta-\Omega^{\rm free}$, where
  $\Omega^{\rm free}$ is the spread of the MLWF gauge and $\Omega^\Theta$ that
  of the Kramers-paired spread minimum: the gap stays at the
  $0.03$~\AA$^2$ level and does not grow.  The spread stays bounded, the quartic spread exposes the
  obstruction.}
  \label{fig:bi2se3_quartic}
\end{figure}

Under time reversal alone the quartic spread of \cref{sec:quartic}
exposes the obstruction that the spread leaves invisible, as for the lattice
Dirac model (\cref{sec:quartic_results}).  The $D_{3d}\times\Theta$ data
above are restricted to $\{E,\Theta\}$
(\cref{sec:subgroup}), so no new Bloch data are needed.  The Se-$p$
Kramers target then passes \cref{eq:feasibility} at every $\ki$.
The Kramers-paired spread minimum, $\BiSeOmegaThetaFromQuarticNfour$,
$\BiSeOmegaThetaFromQuarticNsix$, $\BiSeOmegaThetaFromQuarticNeight$~\AA$^2$
on the $4^3$, $6^3$, $8^3$ meshes, is within $0.03$~\AA$^2$ of the
time-reversal-broken MLWF ($\BiSeOmegaMLWFOfQuarticNfour$,
$\BiSeOmegaMLWFOfQuarticNsix$, $\BiSeOmegaMLWFOfQuarticNeight$~\AA$^2$):
bounded, as it must be.  The constrained quartic minimum exceeds the
unconstrained one by $\Delta Q_4=\BiSeQuarticDeltaNfour$,
$\BiSeQuarticDeltaNsix$, $\BiSeQuarticDeltaNeight$~\AA$^4$
($\BiSeQuarticThetaNeight$ against $\BiSeQuarticFreeNeight$~\AA$^4$ on $8^3$).
This gap is a property of the landscape, not of the optimizer: the
constrained minimum is reproduced from two covariant starts (on the $6^3$
and $8^3$ meshes the start from the Kramers-paired spread minimizer reaches
it to $\BiSeQuarticWarmMismatchNsix$ and $\BiSeQuarticWarmMismatchNeight$~\AA$^4$
in $\BiSeQuarticWarmIterationsNsix$ and $\BiSeQuarticWarmIterationsNeight$
L-BFGS iterations, against $\BiSeQuarticThetaIterationsNsix$ and
$\BiSeQuarticThetaIterationsNeight$ from the projection start; on $4^3$,
where the spread minimization stops on a vanishing overlap,
\cref{sec:guidedlog}, only the projection start is used), and an
unconstrained minimization started from the
constrained minimizer after the same random symmetry-breaking rotation
returns to it
($\BiSeQuarticFreeFromThetaNeight$~\AA$^4$), evidence that the
Kramers-symmetric minimizer is a local minimum of the free landscape
(a return after one random kick, not a Hessian test), while the lowest
time-reversal-broken minimum found lies $\Delta Q_4$ below it: the
constraint costs globally but not locally, as for the Kane--Mele spread in
two dimensions (\cref{sec:constrained}).  $Q_4$ itself is
dominated by $\Omega^2\approx10^4$~\AA$^4$ and both minima still rise with
the mesh, because the inverted region at $\Gamma$ ($\sim0.1$~\AA$^{-1}$) is
unresolved at these spacings ($0.2$--$0.4$~\AA$^{-1}$); the gap subtracts
this background.  The gap grows over the three meshes, as the divergence
of \cref{prop:quartic_rate} predicts
(\cref{fig:bi2se3_quartic}; the constrained and unconstrained series
themselves coincide to the eye, the gap being $0.5\%$ of $Q_4$ and
$0.03\%$ of $\Omega$).  A stricter test of its
linear rate needs spacings below the width of the inverted region, on which
the unconstrained minimum converges and the gap is free of the rising
background; such meshes are beyond the present calculations.

\subsubsection{Fragile topological bands}
\label{sec:fragile}

\begin{figure}[htb]
  \centering
  \includegraphics[width=0.6\linewidth]{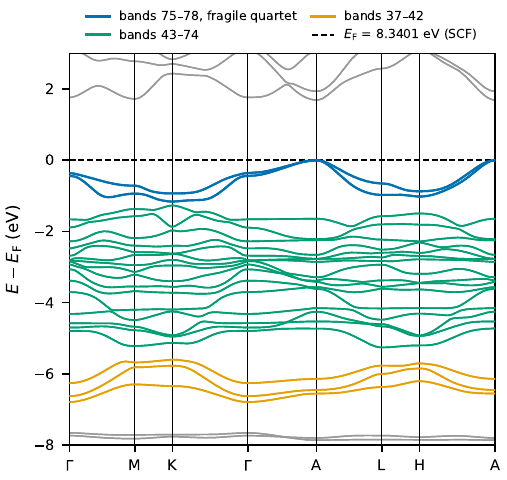}
  \caption{PBE + SOC band structure of CsAu$_3$S$_2$ along
  $\Gamma$--M--K--$\Gamma$--A--L--H--A, relative to the Fermi level.  The
  fragile quartet, QE bands 75--78 (blue), is the top of the isolated
  42-band set 37--78; its complement in the set consists of the isolated
  sets 37--42 (orange) and 43--74 (green), the 38 bands Wannierized with an
  atomic target below.  Gray: all other bands.}
  \label{fig:csau3s2_bands}
\end{figure}

CsAu$_3$S$_2$ ($P\bar 3m1$, No.~164, six atoms per cell) is computed
with the same fully relativistic setup as Bi$_2$Se$_3$ at the experimental
structure ($a=6.192$, $c=5.080$~\AA, S at $z=0.293$)~\cite{Klepp1996} on a
$6^3$ mesh, which contains $\Gamma$, M, K, A, L, and H.  With 78 occupied
spinor bands, the four highest (75--78) are the fragile bands of Table~III of
Ref.~\cite{Song2020}; here they are isolated by $\CsAuSGapBelow$~eV below and
$\CsAuSGapAbove$~eV above (Ref.~\cite{Song2020}: $0.095$ and $1.74$~eV).  The set
below them, bands 43--74, contains no isolated two-band subset.
\Cref{fig:csau3s2_bands} shows the set and its parts.

Two natural four-dimensional targets are tested: one Kramers $p_z$ pair on
each S atom ($2d$) and Kramers $s$ and $p_z$ pairs on Cs ($1a$).  Both are
rejected, at $\Gamma$, A, M, and L and along $\Gamma$--A (the Cs target also
at K and along K--H), with the two-dimensional target irrep at $\Gamma$ and A
having $(m^f,m^w,m^b)=(0,1,0)$: the quartet contains no copy of that irrep,
consistent with its irrep content being a difference rather than a sum of
elementary band representations.

The chemically natural composite is the isolated \CsAuSDPNbands-band set 37--78, i.e.\
the Au $5d$ (30 states) and S $3p$ (12 states) manifold that terminates in
the fragile quartet.  With Kramers pairs of Au $d$ and S $p$ orbitals as the
42 targets, \cref{eq:feasibility} holds at every $\ki$ and the SAWF
spread is $\CsAuSDPOmegaMeshFour$, $\CsAuSDPOmegaMeshSix$, and $\CsAuSDPOmegaMeshEightLong$~\AA$^2$ on the $4^3$, $6^3$, and
$8^3$ meshes, against $\CsAuSDPOmegaMLWFMeshFour$, $\CsAuSDPOmegaMLWFMeshSix$, and $\CsAuSDPOmegaMLWFMeshEight$~\AA$^2$ for the
unconstrained MLWF, with a largest per-orbital spread of $\CsAuSDPMaxOrbitalSpread$~\AA$^2$: the fragile quartet is Wannierizable
once embedded in the atomic limit of the bonds that generate it.  This
constructs the 42-band set as a band representation.  By itself it does
not establish that the quartet is fragile rather than stable: stable
invariants are additive, so the quartet and its 38-band complement could
in principle carry cancelling stable topology.  The fragile assignment at
the eigenvalue level rests on the symmetry data of Ref.~\cite{Song2020}
and \cref{sec:bandrep}, where the quartet's irreps are an integer but
not a nonnegative combination of elementary band representations with
vanishing indicators.  The loophole closes constructively by
Wannierizing the complement with an atomic target: if the complement is
atomic, every stable invariant of the quartet vanishes.

\begin{figure}[htb]
  \centering
  \includegraphics[width=\linewidth]{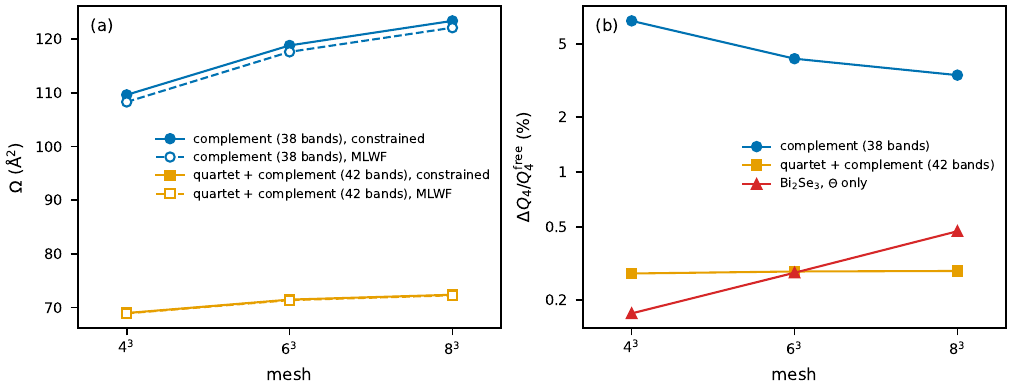}
  \caption{Mesh convergence of the 38-band complement of the CsAu$_3$S$_2$
  fragile quartet (bands 37--74) and of the 42-band set that the quartet
  forms with it (bands 37--78, the Au $5d$ and S $3p$ manifold).  The
  quartet alone has no constrained curve: none of its atomic targets is
  feasible (main-text Table~I).  (a)~Constrained (filled) and
  unconstrained (open) spread on the $4^3$, $6^3$, $8^3$ meshes: both
  constraint costs stay at about one percent.  (b)~Relative gap
  between the constrained and the free quartic minimum, logarithmic axis.
  The complement's gap shrinks with the mesh and the 42-band set's stays
  flat, whereas the gap of Bi$_2$Se$_3$ under $\Theta$ alone
  (\cref{sec:bi2se3}) grows, the signature of its
  eigenvalue-invisible obstruction.}
  \label{fig:csau3s2_complement}
\end{figure}

\emph{The complement.}  Bands 37--74, the isolated sets 37--42 and
43--74 ($0.36$ and $0.19$~eV gaps on $8^3$), are a band representation
with vanishing indicators on the $6^3$ mesh that contains every maximal
$k$ point, with several decompositions; the chemical one, and the one
realized below, is four Kramers pairs on Au ($3f$, $2a(s\tfrac12)$ in the
site-corep labels of \cref{sec:bandrep_spinful}), the
full S $p$ shell on $2d$, and one Kramers $s$ pair at the empty inversion
center $1b$ of the standard setting, the origin of the dataset (Cs sits at
$1a$).  Relative to the 42-band set, $5\times(3f|2a(s\tfrac12))$ plus
the S $p$ shell, it drops one even pair per Au and adds the $1b$ pair, so
the quartet is the difference $(3f|2a(s\tfrac12))-(1b|2a(s\tfrac12))$ of
two elementary band representations, six states minus two.  It is the only
decomposition that keeps the S $p$ shell intact; every other one breaks it
up and places pairs on Cs or on the empty site.  Every decomposition thus
needs a site outside the Au~$d$ + S~$p$ set: this is the fragile structure,
the quartet is the 42-band atomic limit minus a band representation that is
not a subset of it.  The converged pair indeed sits at the origin, with the largest spread
of the set.  The constrained spread of
this target converges, $\CsAuSCompOmegaMeshFour$,
$\CsAuSCompOmegaMeshSix$, $\CsAuSCompOmegaMeshEight$~\AA$^2$ on the
$4^3$, $6^3$, $8^3$ meshes against $\CsAuSCompOmegaMLWFMeshFour$,
$\CsAuSCompOmegaMLWFMeshSix$, $\CsAuSCompOmegaMLWFMeshEight$~\AA$^2$ for
the unconstrained MLWF of the same 38 bands, a constraint cost of about
one percent that does not grow; the $1b$ pair is the most extended function
($\CsAuSCompMaxOrbitalSpreadMeshEight$~\AA$^2$ on $8^3$), every other
function stays below $\CsAuSCompMaxOrbitalSpreadOthersMeshEight$~\AA$^2$.
The quartic spread behaves as for the 42-band set: $Q_4/\Omega^2$ at
the constrained minimum falls as $\CsAuSCompQuarticRatioMeshFour$,
$\CsAuSCompQuarticRatioMeshSix$, $\CsAuSCompQuarticRatioMeshEight$
(42-band set: $\CsAuSDPQuarticRatioMeshFour$,
$\CsAuSDPQuarticRatioMeshSix$, $\CsAuSDPQuarticRatioMeshEight$), and the
gap between the constrained and the unconstrained quartic minimum,
$\CsAuSCompQuarticDeltaMeshFour$, $\CsAuSCompQuarticDeltaMeshSix$,
$\CsAuSCompQuarticDeltaMeshEight$~\AA$^4$
($\CsAuSCompQuarticDeltaPercentMeshFour$, $\CsAuSCompQuarticDeltaPercentMeshSix$,
$\CsAuSCompQuarticDeltaPercentMeshEight\%$), shrinks with the mesh,
the opposite of the growth that marks the obstruction of Bi$_2$Se$_3$ under
$\Theta$ (\cref{sec:bi2se3}).  Unlike there and unlike the
42-band set (to which the free minimization returns to
$\CsAuSDPQuarticDeltaMeshFour$~\AA$^4$ after the kick), the complement's
constrained minimizer does not behave as a local minimum of the free quartic
landscape: after the random symmetry-breaking rotation, the free quartic
minimization leaves it and reaches, on every mesh, the basin of the
unconstrained MLWF, which realizes a different arrangement, S-centered
pairs in place of the $1b$ pair, with no symmetric counterpart in the
chosen target; the gap between the two basins shrinks with the mesh.
The complement is
therefore an atomic limit by construction at the same evidence level as
the 42-band set, and with it the quartet is fragile by the definition
rather than by its eigenvalues alone.
\Cref{fig:csau3s2_complement} shows both trends against the mesh.

\emph{Initial gauge of the complement.}  The $1b$ pair has no projection in
the dataset, and the symmetrized unconstrained MLWF, which converged on
$4^3$, stops on a vanishing overlap on the finer meshes from any
perturbation or layout.  The initial gauge on $6^3$ and $8^3$ is therefore the converged
gauge of the coarser mesh, transferred through the 42-band
constrained gauges that exist on every mesh
(\cref{sec:gauge_transfer}): the overlap
$W(\bk)=U_{42}(\bk)^\dagger U_{38}(\bk)$ of the two Wannier-gauge frames
is free of the Bloch phases of the band basis, and it is the Bloch sum of
the real-space overlaps $W(\bR)=\langle w^{42}_m(\bR)|w^{38}_n(\mathbf
0)\rangle$ of two localized Wannier sets, short ranged
($\CsAuSCompHomeCellFraction$ of its weight in the home cell).  Computed on
the coarse mesh and interpolated on the fine one, $U_{38}(\bk)=U_{42}(\bk)W(\bk)$
with the fine mesh's own 42-band gauge gives an initial gauge that the
covariant projection moves by only $\CsAuSCompTransferMoveMeshSix$ ($6^3$) and
$\CsAuSCompTransferMoveMeshEight$ ($8^3$) in relative norm
(\texttt{transfer\_gauges} of \textsc{Wannier.jl}).  The provenance of the
initial gauge does not enter the evidence: the converged gauge is validated
on the destination mesh alone by its gradient, covariance residual, and
spread.  A start that needs no transfer exists as well: with an $s$
projection at the empty $1b$ site added to the Au $d$ and S $p$ projections,
every target orbital is spanned, the covariant L\"owdin projection has a
smallest diagonal overlap of $\CsAuSCompProjStartMinDiagMeshEight$ on $8^3$,
and the constrained localization converges from it on every mesh, to
$\CsAuSCompProjOmegaMeshFour$, $\CsAuSCompProjOmegaMeshSix$, and
$\CsAuSCompProjOmegaMeshEight$~\AA$^2$, a higher basin than the transferred
start reaches, while the unconstrained MLWF from the same start reaches
$\CsAuSCompProjOmegaMLWFMeshEight$~\AA$^2$ on $8^3$, close to the value above.
Symmetrizing that MLWF and starting the constrained run from it, the recipe
that reaches the lower basin on $4^3$ ($\CsAuSCompSymOmegaMeshFour$~\AA$^2$),
converges on the finer meshes as well but into the higher basin
($\CsAuSCompSymOmegaMeshEight$~\AA$^2$ on $8^3$).  The stalls of the earlier
symmetrized-MLWF start were thus a property of that start, not of the mesh,
and the gauge transferred from the coarser mesh is the only start found that
reaches the lower of the two constrained basins there.

\FloatBarrier

\subsection{Interpolation benchmarks}
\label{sec:numerical}

Graphene provides the simplest test of an exact symmetry-protected degeneracy at the
Dirac point.  Fully relativistic ZrSiS tests quantitative off-mesh
eigenvalue interpolation in the presence of nonsymmorphic symmetry and
spin--orbit coupling.  Ferromagnetic bcc Fe finally tests the full magnetic
covariance of an occupied-manifold tensor observable, the Berry curvature.
Their sizes are listed in \cref{tab:systemsSM}.  Each SAWF is compared
with two unconstrained MLWF baselines: the \emph{direct MLWF}, optimized on
the full-mesh data of a separate full-BZ DFT calculation, and the
\emph{reconstructed MLWF}, optimized on the full-mesh data reconstructed from
the IBZ calculation (\cref{sec:reconstruction}), the same input as the
SAWF.  The reconstructed MLWF therefore differs from the SAWF only in the
gauge, the direct MLWF also in the electronic-structure input.

All interpolated quantities below use the minimum-distance scheme of
\cref{sec:symmetry_closed_fourier}, introduced in
Wannier90~\cite{Pizzi2020} and implemented in
\textsc{Wannier.jl}~\cite{WannierJL}.  Its replicas depend on the Wannier
centers of the gauge being interpolated, so each MLWF gauge has its own; the ``SAWF'' and ``SAWF + OS'' rows below
interpolate the same gauge and therefore use the same replicas and weights.  Because the
selection depends only on distances, a covariant gauge yields a covariant
realization [\cref{eq:MDRS_covariance}]; the raw SAWF interpolant [\cref{eq:raw_fourier}] is therefore symmetric to the intertwining residual of the gauge, and the OS
is a small correction that removes that
residual (quartet widths of at most $\ZrSiSMaxWidthSAWFSevenSevenFive$~meV
before and $\ZrSiSMaxWidthSAWFOSBound$~meV after, \cref{sec:zrsis_benchmark}). The
Wigner--Seitz scheme without replica selection lacks this property and is
kept below as a cautionary case (\cref{sec:graphene_benchmark,sec:zrsis_benchmark}). Rows and curves labeled ``SAWF'' evaluate
the realization directly; ``SAWF + OS'' (the symmetry-exact interpolation of the main text) applies the operator symmetrization (OS) of
\cref{eq:little_group_average} to the IBZ inputs once, before the transform.
For the covariant minimum-distance realization this equals the $\bR$-space
projection of \cref{eq:Rspace_symmetrization}, which the Wigner--Seitz
realization needs explicitly. For a
covariant gauge the minimum-distance realization is already closed under the
orbit map in \cref{eq:hopping_orbit_map}, including its orbital-dependent shifts
$\bR_b-\bR_a$ and the Hermitian partner $-\bR$ [\cref{eq:MDRS_covariance}]:
every image of a nonzero hopping lands on a stored lattice vector, so
symmetrization adds none (\GrNRvecRaw{} in graphene, \ZrSiSNRvecRawSevenSevenFive{}
and \ZrSiSNRvecRawFiveFiveThree{} in ZrSiS on its $7\times7\times5$ and
$5\times5\times3$ meshes, \FeNRvec{} in bcc Fe, before and after) and changes
the coefficients only at the intertwining residual of the gauge.  Growth of the support under
symmetrization is therefore a signature of a realization that is not
covariant: the Wigner--Seitz realization goes from \GrNRvecRawWS{} to
\GrNRvecOSWS{} lattice vectors in graphene and from
\ZrSiSNRvecRawWSSevenSevenFive{} to \ZrSiSNRvecOSWSSevenSevenFive{}
(\ZrSiSNRvecRawWSFiveFiveThree{} to \ZrSiSNRvecOSWSFiveFiveThree{}) in ZrSiS,
because there the orbit map sends stored hoppings to lattice vectors the
realization never held. The added vectors are supercell-equivalent to stored
ones, so all mesh values are unchanged in either case.

\paragraph{Two independent sources of error.}
Every realization reproduces the mesh eigenvalues exactly; between mesh points
it relies on hoppings truncated at the localization
supercell, so the off-mesh energy error is governed by mesh density and by
the replica choice, not by symmetry. Symmetry enters separately: a covariant
gauge yields exact degeneracies at any mesh, a non-covariant one splits them
at any mesh. \Cref{tab:zrsis_meshes} shows both effects side by side:
densifying the mesh from $5\times5\times3$ to $7\times7\times5$ reduces the
RMS error threefold for MLWF and SAWF alike, while the maximum quartet width
stays at $10^{2}$~meV for MLWF and at $10^{-3}$~meV or below for SAWF on both
meshes. Off-mesh energies of MLWF and SAWF therefore differ only within this
interpolation error, and the difference has no systematic sign; the Z-point
doublets of ZrSiS (\cref{sec:zrsis_benchmark}) are one example.

\paragraph{Eigenvalue interpolation error.}
All band comparisons use the same $N_p$ momenta $\bk_p$ along a
high-symmetry path for DFT and for every Wannier method; the path is mostly
off the localization mesh but may pass through mesh points. Eigenvalues are
sorted in ascending energy at each point.
If $N_{\rm sc}$ lowest DFT bands (often semicore states) are excluded during
Wannierization,
Wannier level $j$ is compared directly with DFT level $j+N_{\rm sc}$.
For a DFT-defined set of retained band indices $\mathcal J_p$, we use
\begin{equation}
  \mathrm{RMS}
  =\left[
  \frac{\displaystyle\sum_{p=1}^{N_p}
    \sum_{j\in\mathcal J_p}
    \left(\varepsilon^W_j(\bk_p)
    -\varepsilon^{\rm DFT}_{j+N_{\rm sc}}(\bk_p)\right)^2}
  {\displaystyle\sum_{p=1}^{N_p}|\mathcal J_p|}
  \right]^{1/2}.
  \label{eq:band_rms}
\end{equation}
For both ZrSiS SOC meshes, $N_{\rm sc}=\ZrSiSNsemicore$, $N_p=\ZrSiSNpath$, and
$\mathcal J_p=\{j:\varepsilon^{\rm DFT}_{j+N_{\rm sc}}(\bk_p)
\le E_F+2\,\mathrm{eV}\}$: all retained DFT states below the frozen-energy
cutoff contribute, including every selected off-mesh state, whereas states
above it do not. We verify that no selected index exceeds $N_W$.
For Fe, the same energy-cutoff definition applies with $N_{\rm sc}=\FeNsemicore$
and $N_p=\FeNpath$ on the full band path.
For graphene, $N_{\rm sc}=0$ and $\mathcal J_p=\{1,2,3,4\}$,
the four bands frozen during localization; $N_p=\GrNpathRms$ is the regular full
path, excluding the \GrNpathRefine{} refinement points around K used to resolve the
Dirac-point splitting (\cref{sec:graphene_benchmark}). Each selected state--momentum pair
has equal weight. No best-fit band matching, energy alignment, or
error-dependent rejection enters this RMS. A common energy zero is used
for DFT and every Wannier method. The frozen constraint guarantees
inclusion on the localization mesh, not at off-mesh points; their errors
are therefore retained as a test of interpolation accuracy.

\subsubsection{Graphene exact-degeneracy benchmark}
\label{sec:graphene_benchmark}

As a minimal scalar-relativistic test, graphene was computed on a
$7\times7\times1$ localization mesh that deliberately excludes K point, using PBE, a
norm-conserving ONCV pseudopotential, an 80-Ry wave-function cutoff, and an
$18\times18\times1$ SCF mesh. The outer space contains \GrNbands{}
bands, the target contains five Wannier functions, the \GrNfrozen{} occupied bands are
frozen, and the magnetic group has \GrNsymops{} operations. The direct and
reconstructed MLWFs have indistinguishable spreads.

The direct DFT and interpolated bands use identical fractional coordinates
on a \GrNpath-point path: the original \GrNpathRms{} full-path samples supplemented by \GrNpathRefineSide{}
points on each side of K, spaced by $\GrRefineSpacing$~\AA$^{-1}$ along
the path. This resolves the narrow K-centered comparison without changing
the localization mesh. Full-path RMS errors use only the original \GrNpathRms{}
samples, so the local refinement does not overweight the Dirac region.

\begin{figure}[htb]
  \centering
  \includegraphics[width=0.94\textwidth]{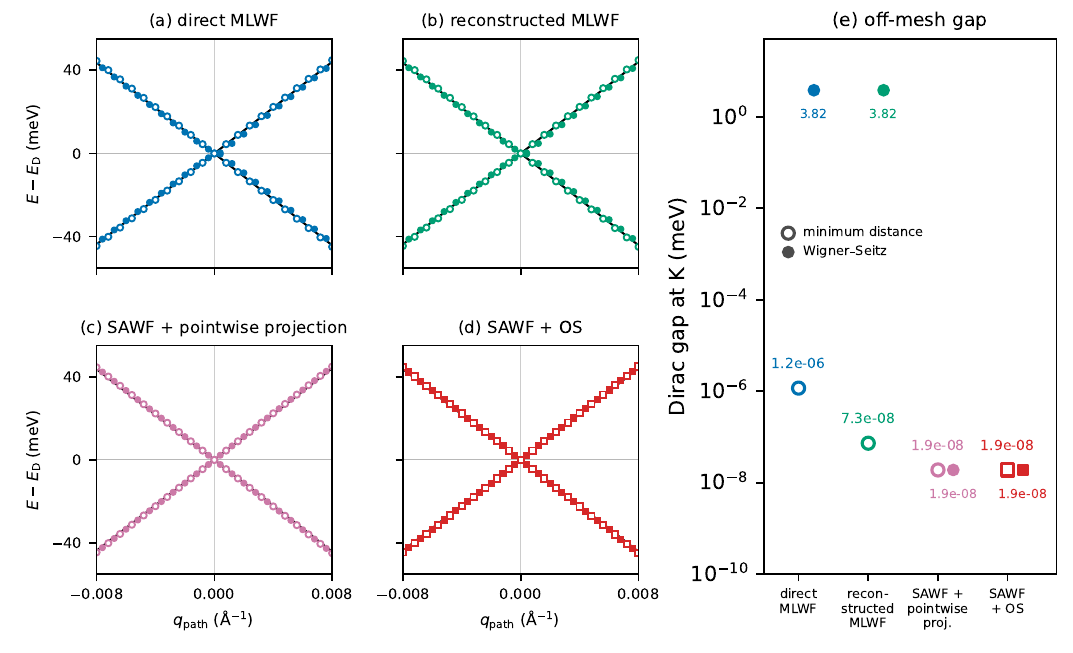}
  \caption{Graphene interpolation on a mesh excluding K. (a)--(d) Pairwise
  K-centered comparisons of direct DFT (black line) with direct MLWF
  (blue), reconstructed MLWF (green), IBZ SAWF with pointwise Reynolds
  projection (magenta), and IBZ SAWF + OS (red squares),
  respectively, with the marker convention of (e): open symbols with
  minimum-distance replicas, filled symbols with the Wigner--Seitz supercell
  scheme for the same gauge, drawn at alternating samples. Each pair is
  referred to its own Dirac midpoint to expose any
  splitting; with minimum-distance replicas all four are indistinguishable
  from DFT at this scale, whereas with Wigner--Seitz replicas the crossing in
  (a) and (b) opens by $\GrSplitMLWFWSShort$~meV and moves off K along
  K--$\Gamma$, while the symmetrized interpolants in (c) and (d) are unchanged.
  Each zoom contains \GrNzoom{} shared DFT/interpolation
  samples. Negative and positive $q_{\rm path}$ follow M--K and K--$\Gamma$,
  respectively.
  (e) K-point splittings on a logarithmic scale, reported in scientific
  notation: open symbols with minimum-distance replicas, filled symbols with
  the Wigner--Seitz supercell scheme for the same gauges.}
  \label{fig:grapheneSM}
\end{figure}

With minimum-distance replicas
every interpolant recovers the Dirac crossing at the off-mesh K point: the
direct and reconstructed MLWFs give K splittings of $\GrSplitMLWFShort$ and $\GrSplitReconMLWFShort$~meV, respectively, whereas the
raw SAWF interpolant already gives $\GrSplitSAWFShort$~meV, the floor set
by the finite precision of the interpolation $k$ point itself: the input band
path lists K coordinates with twelve decimals, $3\times10^{-13}$ off the exact point, where
the Dirac cone is already open by this amount, while at the exact K the
splitting is at roundoff level. Both pointwise Reynolds projection and the OS on the mesh (SAWF + OS) reproduce the same $\GrSplitSAWFProjected$~meV [\cref{tab:grapheneSM} and
\cref{fig:grapheneSM}]. The one-shot route requires only ordinary Fourier
interpolation after the one-time projection; the two projected spectra differ
by at most $\GrPointwiseOSDiff$~eV along the plotted path. In this five-band
problem the MLWF gauge is itself nearly symmetric, so graphene tests exactness
rather than a large symmetry breaking.
\begin{table}[htb]
  \centering
  \caption{Graphene off-mesh interpolation. RMS errors refer to the four
  frozen bands and are evaluated on the original \GrNpathRms{} full-path samples
  using \cref{eq:band_rms}.
    DFT eigenvalues are read from the full-precision QE XML output.
  Each gauge is interpolated with two realizations of the same $H(\bR)$:
  minimum-distance replicas (MD) and the Wigner--Seitz supercell without
  replica selection (WS); the spread does not depend on the realization.
  The RMS errors vanish at mesh points and are set by the off-mesh truncation
  error of the coarse $7\times7\times1$ mesh, which all gauges share, so the
  MD column is the same for every row. The final three
  rows use the same SAWF gauge, and only the $\bR$-space route avoids a symmetry
  average at every interpolation point.}
  \label{tab:grapheneSM}
  \small
  \begin{tabular}{lrrrrr}
    \toprule
    & & \multicolumn{2}{c}{RMS (meV)} & \multicolumn{2}{c}{K splitting (meV)} \\
    \cmidrule(lr){3-4}\cmidrule(lr){5-6}
    method & $\Omega$ (\AA$^2$) & MD & WS & MD & WS \\
    \midrule
    direct MLWF       & \GrOmegaMLWF{} & \GrRmsMLWF{} & \GrRmsMLWFWS{} & $\GrSplitMLWF$ & \GrSplitDirectMLWFWS{} \\
    reconstructed MLWF   & \GrOmegaReconMLWF{} & \GrRmsReconMLWF{} & \GrRmsReconMLWFWS{} & $\GrSplitReconMLWF$ & \GrSplitReconMLWFWS{} \\
    IBZ SAWF & \GrOmegaSAWF{} & \GrRmsSAWF{} & \GrRmsSAWFWS{} & $\GrSplitSAWF$ & \GrSplitSAWFRawWS{} \\
    IBZ SAWF, pointwise proj.  & \GrOmegaSAWFPointwise{} & \GrRmsSAWFPointwise{} & \GrRmsSAWFPointwiseWS{} & $\GrSplitSAWFPointwise$ & $\GrSplitSAWFPointwiseWS$ \\
    IBZ SAWF + OS & \GrOmegaSAWFOS{} & \GrRmsSAWFOS{} & \GrRmsSAWFOSWS{} & $\GrSplitSAWFOS$ & $\GrSplitSAWFOSWS$ \\
    \bottomrule
  \end{tabular}
\end{table}

\paragraph{Realization dependence.}
The realization, however, matters. With the Wigner--Seitz supercell
scheme without replica selection, the same gauges give a $\GrSplitMLWFWS$-meV
splitting at K for both MLWF workflows and $\GrSplitSAWFWS$~meV for the raw SAWF interpolant, whereas symmetrization again yields $\GrSplitSAWFOSWS$~meV; the symmetry of the symmetrized interpolant, and hence its enforced degeneracies, is independent of the realization, the raw one is not. The $\GrSplitMLWFWSShort$-meV splitting \emph{at K} does not even mark a global gap: the nearly gapless point of the Wigner--Seitz interpolant is displaced from K by about $\GrWSGapDisplacement$~\AA$^{-1}$ along K--$\Gamma$ [filled symbols in \cref{fig:grapheneSM}(a,b)], an off-mesh symmetry breaking that symmetrization removes.  Its off-mesh values still depend on the realization, because symmetrization cannot remove a difference between two realizations that is itself covariant and vanishes on the mesh.  For example, take a one-dimensional chain with lattice constant $a$ and a $\Gamma$-centered mesh of $N$ points, $q_j=2\pi j/(Na)$.  Moving hopping weight between lattice vectors that differ by $Na$, an element of the superlattice $\Lambda_N$ of \cref{eq:mesh_superlattice}, changes the interpolant by, e.g., $\Delta H(q)=t\,[1-\cos(Naq)]\,\idm{}$: an onsite term $t$ together with hoppings $-t/2$ to $\bR=\pm Na$.  Since $\cos(Naq_j)=\cos(2\pi j)=1$, $\Delta H$ vanishes at every mesh point, but it equals $2t$ midway between neighboring points, $q=\pi/(Na)$.  Being proportional to the identity in the Wannier indices and even in $q$, $\Delta H$ is invariant under every symmetry, including time reversal, so the group average leaves it unchanged.

\FloatBarrier
\subsubsection{Fully relativistic ZrSiS off-mesh interpolation benchmark}
\label{sec:zrsis_benchmark}

\begin{figure}[htb]
  \centering
  \includegraphics[width=0.94\textwidth]{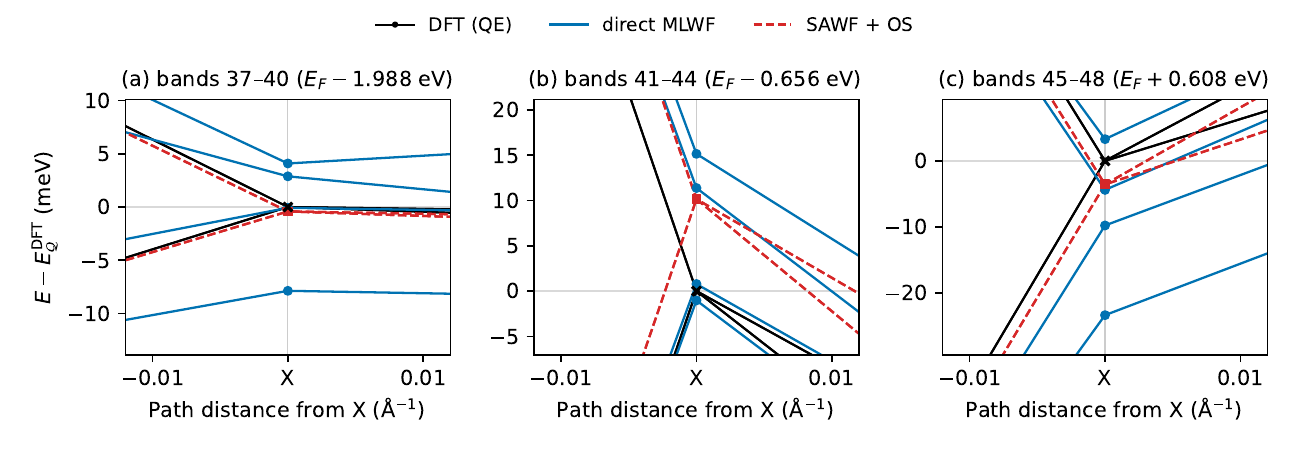}
  \caption{Fully relativistic ZrSiS near X, which the $7\times7\times5$
  localization mesh excludes: the three X-point quartets, bands (a) 37--40,
  (b) 41--44, and (c) 45--48, each referred to its DFT energy
  $E_{\mathcal Q}^{\rm DFT}$ (panel titles, relative to $E_F$). DFT
  (black), direct MLWFs (blue), and SAWF + OS (red dashed);
  markers at X. The direct MLWFs split every quartet, whereas SAWF +
  OS keeps each fourfold degenerate at an energy that can
  differ from DFT [\cref{eq:zrsis_quartet_shift}]. Widths are listed in
  \cref{tab:zrsis_quartets}.}
  \label{fig:zrsis_X_quartetsSM}
\end{figure}

\begin{figure}[htb]
  \centering
  \includegraphics[width=0.94\textwidth]{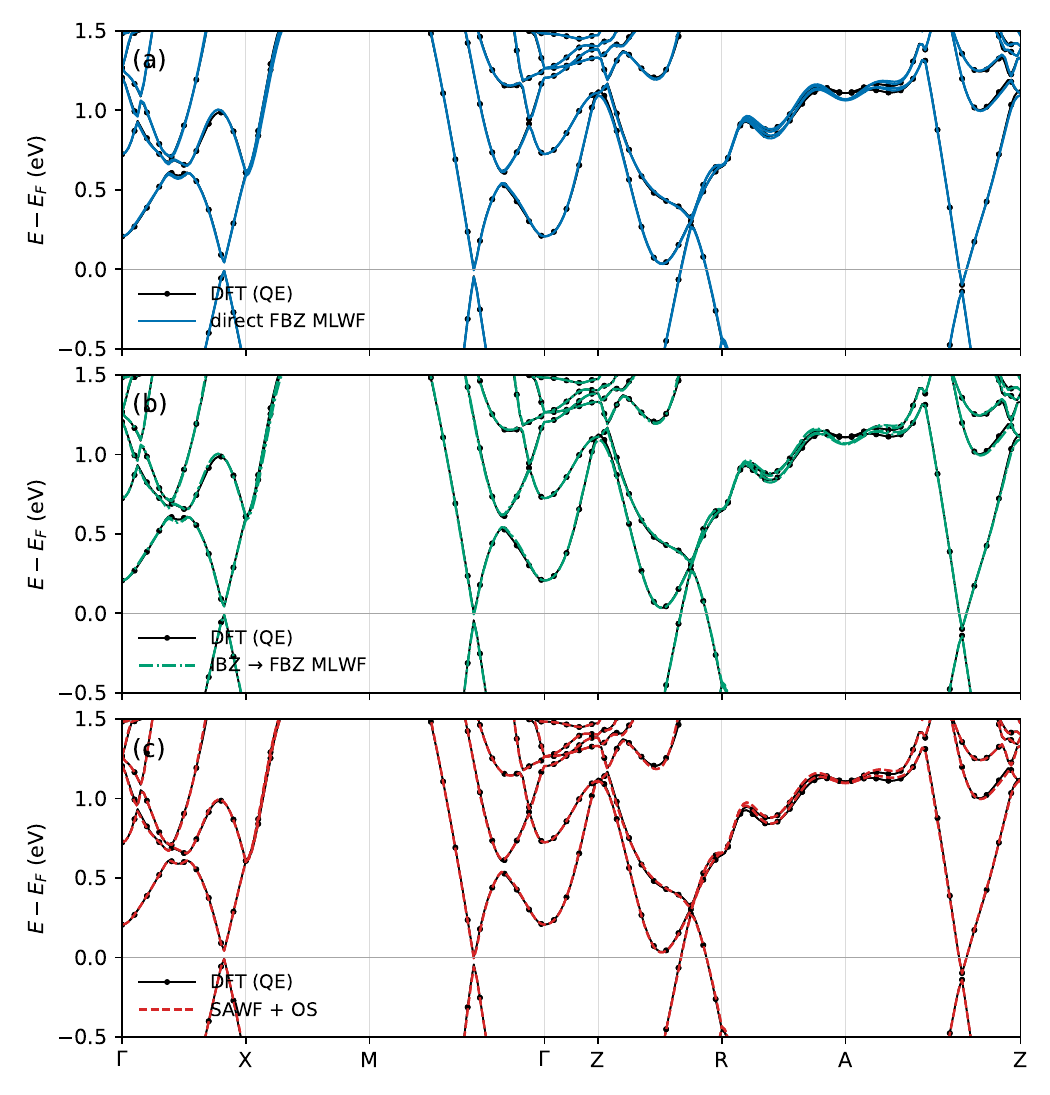}
  \caption{Separate comparisons against the same direct DFT reference
  (black) for fully relativistic ZrSiS: (a) direct MLWFs (blue),
  (b) reconstructed MLWFs (teal dash-dotted),
  and (c) IBZ SAWFs with OS (SAWF + OS)
  (red dashed). All panels use identical momentum and energy axes and
  the same Fermi-energy reference; no method-dependent energy shift is
  applied. The DFT and Wannier calculations use the same 292 path points.}
  \label{fig:zrsis_methodsSM}
\end{figure}

The fully relativistic ZrSiS calculation of main-text Fig.~3 is the
more demanding test of quantitative eigenvalue interpolation away from the
localization mesh.  It uses the experimental $P4/nmm$ structure, fully
relativistic PBE PseudoDojo ONCV pseudopotentials, an 80-Ry plane-wave cutoff,
an $8\times8\times4$ SCF mesh, and a $7\times7\times5$ localization mesh. The
latter contains \ZrSiSNkFBZSevenSevenFive{} full-BZ and \ZrSiSNkIBZSevenSevenFive{} irreducible points and excludes X, M, R, and
A. We calculate 96 Kohn--Sham states, exclude the \ZrSiSNsemicore{} spinor semicore bands,
and retain an \ZrSiSNbands-dimensional outer band space.  The target comprises \ZrSiSNwann{}
spinor Wannier functions---the spinor doubling of the Zr $s,d$ and Si/S $s,p$
valence orbitals---in complete site-symmetry orbits.  The frozen energy window
contains every retained state from the bottom of the outer space through
$E_F+2$~eV ($\ZrSiSFrozenMax$~eV), corresponding to \ZrSiSNfrozenMin--\ZrSiSNfrozenMax{} states per mesh point.
The RMS errors in \cref{tab:zrsisSM} use \cref{eq:band_rms}
on all \ZrSiSNpath{} path points, with 28--42 retained DFT states below the cutoff
at each point.
\begin{table}[htb]
  \centering
  \caption{Fully relativistic ZrSiS interpolation. ``Maximum width'' is the
  largest $\Delta_{\mathcal Q}$ over \ZrSiSNquartets{} reference quartets within 4~eV of
  the Fermi level at X, M, R, and A. All reference widths vanish at the
  0.1-meV precision of the exported QE band
  data. RMS errors use all retained DFT states below $E_F+2$~eV,
    with direct ordered subtraction [\cref{eq:band_rms}]. All rows use
  minimum-distance replicas. The two SAWF rows share one gauge: ``IBZ SAWF''
  is the ordinary finite Fourier sum of the unprojected Hamiltonian, ``IBZ SAWF
  + OS'' the same sum after OS, without a
  separate symmetry average at each interpolation point.
  $r_{\mathrm{int}}$ is the dimensionless intertwining residual of
  \cref{eq:intertwining_residual}; its nonzero SAWF value reflects the
  accuracy of the numerical symmetry matrices. Both ordinary MLWF runs
  reached the common \ZrSiSMLWFIterations-iteration cap; each is the lowest of
  \ZrSiSMLWFRestarts{} runs, from the projection start and from seeded
  perturbations of size $\ZrSiSMLWFPerturbation$ of it, and the two end in the
  same minimum. Schur SAWF stopped after \ZrSiSSAWFIterations{} iterations.}
  \label{tab:zrsisSM}
  \small
  \begin{tabular}{lrrrr}
    \toprule
    method & $\Omega$ (\AA$^2$) & RMS (meV) & max. width (meV) & $r_{\mathrm{int}}$ \\
    \midrule
        direct MLWF       & \ZrSiSOmegaMLWF{} & \ZrSiSRmsMLWFSevenSevenFiveLong{} & \ZrSiSMaxWidthMLWFSevenSevenFive{} & --- \\
    reconstructed MLWF   & \ZrSiSOmegaReconMLWF{} & \ZrSiSRmsReconMLWFSevenSevenFive{} & \ZrSiSMaxWidthReconMLWFSevenSevenFive{} & $\ZrSiSCovResidualReconMLWF$ \\
    IBZ SAWF & \ZrSiSOmegaSAWF{} & \ZrSiSRmsSAWFRawSevenSevenFive{} & $\ZrSiSMaxWidthSAWFSevenSevenFiveLong$ & $\ZrSiSCovResidualSAWF$ \\
    IBZ SAWF + OS & \ZrSiSOmegaSAWF{} & \ZrSiSRmsSAWFSevenSevenFiveLong{} & $<\ZrSiSMaxWidthSAWFOSBound$ & $\ZrSiSCovResidualSAWF$ \\
    \bottomrule
  \end{tabular}
\end{table}
Separately, physical bands 37--48 (bands 21--32 after the
exclusion) define the reference multiplets for the degeneracy diagnostics.
For these diagnostics only, the 12 reference states are assigned jointly to distinct Wannier
eigenvalues by an order-preserving minimum-squared-error matching. At X, M,
R, and A they form three fourfold-degenerate multiplets. Each quartet
$\mathcal Q$ is counted once, with splitting
\begin{equation}
  \Delta_{\mathcal Q}=\max_{n\in\mathcal Q}E_n-
    \min_{n\in\mathcal Q}E_n.
  \label{eq:quartet_width}
\end{equation}
Matching an entire quartet prevents its identical DFT pair energies from
reusing the same interpolated pair. The statistic measures the loss of
degeneracy separately from an error in the quartet's common energy.
\Cref{tab:zrsis_quartets} lists all \ZrSiSNquartets{} selected multiplets.
\begin{table}[htb]
  \centering
  \caption{Selected nonsymmorphic quartets on the $7\times7\times5$ ZrSiS
  mesh, interpolated with minimum-distance replicas. $E_{\mathcal Q}$ is the
  DFT energy relative to $E_F$; the next columns give the full quartet widths
  of Eq.~\eqref{eq:quartet_width}, in meV. All DFT widths vanish at the
  exported precision. The two SAWF columns use the same symmetry-adapted
  gauge: ``SAWF'' is ordinary Fourier interpolation of the unprojected
  Hamiltonian, ``SAWF + OS'' the same after one-shot $\bR$-space
  symmetrization.  The ``SAWF + OS'' widths are double-precision roundoff:
  each is a small integer multiple of the floating-point spacing of the
  eigenvalues, so the individual values carry no information and a common
  bound is given.}
  \label{tab:zrsis_quartets}
  \small
  \begin{tabular}{llrrrrr}
    \toprule
    point & QE bands & $E_{\mathcal Q}$ (eV) & direct MLWF & reconstructed MLWF & SAWF & SAWF + OS \\
    \midrule
    X & 37--40 & \ZrSiSEnergyXQuartetOne{} & \ZrSiSWidthMLWFXQuartetOne{} & \ZrSiSWidthReconMLWFXQuartetOne{} & $\ZrSiSWidthSAWFXQuartetOne$ & $<\ZrSiSMaxWidthSAWFOSBound$ \\
    X & 41--44 & \ZrSiSEnergyXQuartetTwo{} & \ZrSiSWidthMLWFXQuartetTwo{} & \ZrSiSWidthReconMLWFXQuartetTwo{} & $\ZrSiSWidthSAWFXQuartetTwo$ & $<\ZrSiSMaxWidthSAWFOSBound$ \\
    X & 45--48 & \ZrSiSEnergyXQuartetThree{} & \ZrSiSWidthMLWFXQuartetThree{} & \ZrSiSWidthReconMLWFXQuartetThree{} & $\ZrSiSWidthSAWFXQuartetThree$ & $<\ZrSiSMaxWidthSAWFOSBound$ \\
    M & 37--40 & \ZrSiSEnergyMQuartetOne{} & \ZrSiSWidthMLWFMQuartetOne{} & \ZrSiSWidthReconMLWFMQuartetOne{} & $\ZrSiSWidthSAWFMQuartetOne$ & $<\ZrSiSMaxWidthSAWFOSBound$ \\
    M & 41--44 & \ZrSiSEnergyMQuartetTwo{} & \ZrSiSWidthMLWFMQuartetTwo{} & \ZrSiSWidthReconMLWFMQuartetTwo{} & $\ZrSiSWidthSAWFMQuartetTwo$ & $<\ZrSiSMaxWidthSAWFOSBound$ \\
    M & 45--48 & \ZrSiSEnergyMQuartetThree{} & \ZrSiSWidthMLWFMQuartetThree{} & \ZrSiSWidthReconMLWFMQuartetThree{} & $\ZrSiSWidthSAWFMQuartetThree$ & $<\ZrSiSMaxWidthSAWFOSBound$ \\
    R & 37--40 & \ZrSiSEnergyRQuartetOne{} & \ZrSiSWidthMLWFRQuartetOne{} & \ZrSiSWidthReconMLWFRQuartetOne{} & $\ZrSiSWidthSAWFRQuartetOne$ & $<\ZrSiSMaxWidthSAWFOSBound$ \\
    R & 41--44 & \ZrSiSEnergyRQuartetTwo{} & \ZrSiSWidthMLWFRQuartetTwo{} & \ZrSiSWidthReconMLWFRQuartetTwo{} & $\ZrSiSWidthSAWFRQuartetTwo$ & $<\ZrSiSMaxWidthSAWFOSBound$ \\
    R & 45--48 & \ZrSiSEnergyRQuartetThree{} & \ZrSiSWidthMLWFRQuartetThree{} & \ZrSiSWidthReconMLWFRQuartetThree{} & $\ZrSiSWidthSAWFRQuartetThree$ & $<\ZrSiSMaxWidthSAWFOSBound$ \\
    A & 37--40 & \ZrSiSEnergyAQuartetOne{} & \ZrSiSWidthMLWFAQuartetOne{} & \ZrSiSWidthReconMLWFAQuartetOne{} & $\ZrSiSWidthSAWFAQuartetOne$ & $<\ZrSiSMaxWidthSAWFOSBound$ \\
    A & 41--44 & \ZrSiSEnergyAQuartetTwo{} & \ZrSiSWidthMLWFAQuartetTwo{} & \ZrSiSWidthReconMLWFAQuartetTwo{} & $\ZrSiSWidthSAWFAQuartetTwo$ & $<\ZrSiSMaxWidthSAWFOSBound$ \\
    A & 45--48 & \ZrSiSEnergyAQuartetThree{} & \ZrSiSWidthMLWFAQuartetThree{} & \ZrSiSWidthReconMLWFAQuartetThree{} & $\ZrSiSWidthSAWFAQuartetThree$ & $<\ZrSiSMaxWidthSAWFOSBound$ \\
    \bottomrule
  \end{tabular}
\end{table}
 At X their energies are $\ZrSiSEnergyXQuartetOne$, $\ZrSiSEnergyXQuartetTwo$, and $\ZrSiSEnergyXQuartetThree$~eV
relative to $E_F$; \cref{fig:zrsis_X_quartetsSM} shows the bands of
all three near X. The independently
calculated full-BZ and IBZ-reconstructed input eigenvalues agree within
$\ZrSiSInputEigDiff$~eV. The Schur gauge has maximum Frobenius-norm
semiunitarity and frozen-subspace inclusion residuals of
$\ZrSiSOrthoResidual$ and $\ZrSiSFrozenResidual$, respectively. Frozen eigenvalues
of the projected Hamiltonian agree with the input values within
$\ZrSiSProjectedFrozenErr$~eV, and the Fourier interpolants reproduce them on the
localization mesh within $\ZrSiSFourierFrozenErr$~eV. With minimum-distance
replicas the raw and symmetrized SAWF interpolants differ by at most
$\ZrSiSRawOSDiff$~eV along the path: the covariant gauge already yields a
covariant realization, with quartet widths of at most $\ZrSiSMaxWidthSAWFSevenSevenFiveLong$~meV
before symmetrization (\cref{tab:zrsis_quartets}), and symmetrization removes this
optimizer-tolerance residual.  On the localization mesh the symmetrization
changes the SAWF eigenvalues by at most $\ZrSiSOSOnMeshShift$~eV, as along
the path, so the input data are still reproduced.  Applied to the
reconstructed MLWF gauge, which does not transform under the SAWF orbital
representations, it shifts the on-mesh eigenvalues by up to
$\ZrSiSMLWFOSShift$~eV and destroys that reproduction.  $\bR$-space
symmetrization therefore requires a covariant gauge: it removes the
residual of an interpolant, but cannot repair a gauge that breaks the
symmetry.
\Cref{fig:zrsis_methodsSM} separates the three workflows to make their
individual differences from DFT visible.

\paragraph{Realization dependence.}
The same gauges interpolated with the Wigner--Seitz supercell scheme
without replica selection tell a different story, because the realization
it produces is not covariant for a multi-site cell. The MLWF widths become $\ZrSiSMaxWidthMLWFWS$ and
$\ZrSiSMaxWidthReconMLWFWS$~meV, and the raw SAWF interpolant leaves every quartet open, from
$\ZrSiSMinWidthSAWFWS$ to $\ZrSiSMaxWidthSAWFWS$~meV, with raw and symmetrized interpolants differing by up to
$\ZrSiSRawOSDiffWS$~meV along the path; symmetrization restores all widths below
$\ZrSiSMaxWidthSAWFOSWS$~meV. The enforced degeneracies of the symmetrized interpolant are thus independent of the realization, those of the raw one are not; its off-mesh energies still depend on the realization.
Symmetrization enlarges the Wigner--Seitz
support from \ZrSiSNRvecRawWSSevenSevenFive{} to \ZrSiSNRvecOSWSSevenSevenFive{} lattice vectors on this mesh, whereas it leaves the \ZrSiSNRvecRawSevenSevenFive{} vectors of the minimum-distance realization unchanged.

The energy position and splitting of a quartet are distinct diagnostics.
For the visible X-point quartet, define its mean energy error by
\begin{equation}
  \delta E_X=\frac14\sum_{n\in\mathcal Q_X}E_n(X)
     -E_{\mathcal Q_X}^{\rm DFT},
  \qquad \mathcal Q_X=\{45,46,47,48\},
  \label{eq:zrsis_quartet_shift}
\end{equation}
where the interpolated states are matched to the indicated physical QE
bands. \Cref{tab:zrsis_meshes} compares the primary mesh with a
$5\times5\times3$ mesh (\ZrSiSNkFBZFiveFiveThree{} full-BZ and \ZrSiSNkIBZFiveFiveThree{} irreducible points), with all other
input settings unchanged. Increasing the mesh density reduces the SAWF
shift from $\ZrSiSShiftSAWFFiveFiveThree$ to $\ZrSiSShiftSAWFSevenSevenFive$~meV and its below-cutoff RMS error from
$\ZrSiSRmsSAWFFiveFiveThreeLong$ to $\ZrSiSRmsSAWFSevenSevenFiveLong$~meV, while the MLWF shift changes from $\ZrSiSShiftMLWFFiveFiveThree$ to
$\ZrSiSShiftMLWFSevenSevenFive$~meV. The quartet degeneracy is preserved on either mesh,
independently of this change in energy position.
\begin{table}[htb]
  \centering
  \caption{ZrSiS localization-mesh comparison at a fixed outer band space
  (\ZrSiSNbands{} bands), projections,
  frozen-energy cutoff, and DFT reference path. RMS errors use all retained
  DFT states below $E_F+2$~eV [Eq.~\eqref{eq:band_rms}].
  $\delta E_X$ is the mean energy error of quartet 45--48 at X;
  the last column is the maximum full width over all \ZrSiSNquartets{} selected quartets.
  RMS and $\delta E_X$ measure energy accuracy, the last column symmetry; the
  first two converge with the mesh, the last does not depend on it.
  The ``SAWF + OS'' widths are double-precision roundoff and are given as
  bounds (Table~\ref{tab:zrsis_quartets}).
  All errors are in meV. All rows use minimum-distance replicas; both SAWF rows
  per mesh share one gauge, evaluated without and with OS.}
  \label{tab:zrsis_meshes}
  \small
  \begin{tabular}{llrrr}
    \toprule
    mesh & method & RMS & $\delta E_X$ & max. width \\
    \midrule
        $5\times5\times3$ & direct MLWF & \ZrSiSRmsMLWFFiveFiveThreeLong{} & $\ZrSiSShiftMLWFFiveFiveThree$ & \ZrSiSMaxWidthMLWFFiveFiveThree{} \\
                     & reconstructed MLWF & \ZrSiSRmsReconMLWFFiveFiveThree{} & $\ZrSiSShiftReconMLWFFiveFiveThree$ & \ZrSiSMaxWidthReconMLWFFiveFiveThree{} \\
                     & SAWF & \ZrSiSRmsSAWFRawFiveFiveThree{} & $\ZrSiSShiftSAWFRawFiveFiveThree$ & $\ZrSiSMaxWidthSAWFRawFiveFiveThree$ \\
                     & SAWF + OS & \ZrSiSRmsSAWFOSFiveFiveThree{} & $\ZrSiSShiftSAWFOSFiveFiveThree$ & $<\ZrSiSMaxWidthSAWFOSFiveFiveThree$ \\
    $7\times7\times5$ & direct MLWF & \ZrSiSRmsMLWFSevenSevenFiveLong{} & $\ZrSiSShiftMLWFSevenSevenFive$ & \ZrSiSMaxWidthMLWFSevenSevenFive{} \\
                     & reconstructed MLWF & \ZrSiSRmsReconMLWFSevenSevenFive{} & $\ZrSiSShiftReconMLWFSevenSevenFive$ & \ZrSiSMaxWidthReconMLWFSevenSevenFive{} \\
                     & SAWF & \ZrSiSRmsSAWFRawSevenSevenFive{} & $\ZrSiSShiftSAWFRawSevenSevenFive$ & $\ZrSiSMaxWidthSAWFRawSevenSevenFive$ \\
                     & SAWF + OS & \ZrSiSRmsSAWFOSSevenSevenFive{} & $\ZrSiSShiftSAWFOSSevenSevenFive$ & $<\ZrSiSMaxWidthSAWFOSSevenSevenFive$ \\
    \bottomrule
  \end{tabular}
\end{table}
 \FloatBarrier
\paragraph{Z-point doublets: symmetry versus energy accuracy.}
The two nearby levels around $E_F+1.1$~eV at Z in
\cref{fig:zrsis_methodsSM} are distinct doublets, not a fourfold
degeneracy. The DFT doublets 45--46 and 47--48 lie at $E_F+\ZrSiSZDoubletLowDFT$ and
$E_F+\ZrSiSZDoubletHighDFT$~eV, respectively. For each matched doublet $j=1,2$, let
$E_{j,1}$ and $E_{j,2}$ denote its two interpolated eigenvalues at Z. Define
\begin{equation}
  \bar E_j=\frac{E_{j,1}+E_{j,2}}{2},\qquad
  \Delta_j=|E_{j,2}-E_{j,1}|,\qquad
  s_Z=\bar E_2-\bar E_1.
  \label{eq:z_doublet_diagnostics}
\end{equation}
Here $\Delta_j$ measures the loss of the within-doublet degeneracy, whereas
$s_Z$ is the separation of two distinct doublet means and need not vanish.

\begin{figure}[htb]
  \centering
  \includegraphics[width=0.98\textwidth]{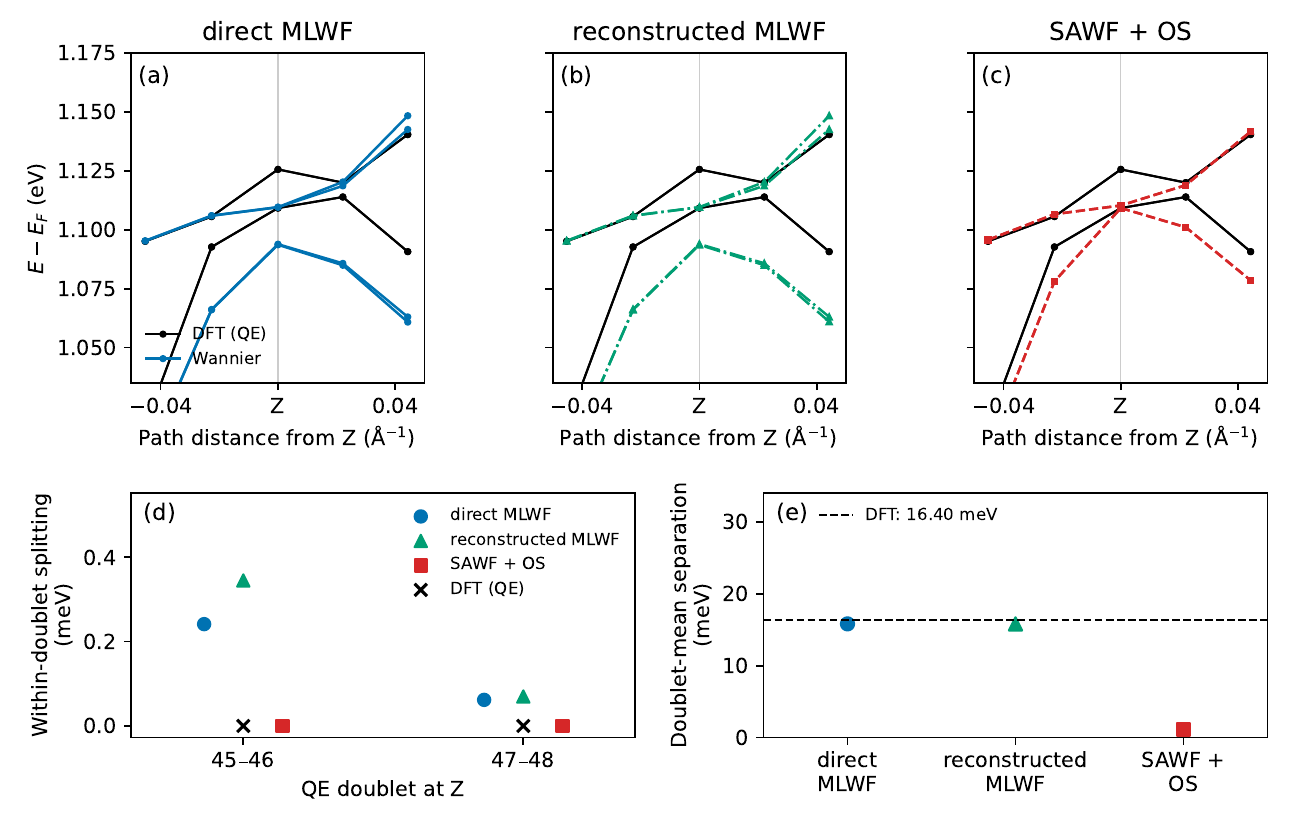}
  \caption{Z-point doublets on the $7\times7\times5$ localization mesh.
  (a)--(c) Zooms of the $\Gamma$--Z--R path comparing DFT (black) with direct
  MLWF (blue), reconstructed MLWF (teal dash-dotted), and SAWF + OS
  (red dashed), respectively. Markers show the calculated samples and lines
  connect them; all panels share the same axes and Fermi-energy reference,
  without method-dependent shifts. (d) Within-doublet splittings $\Delta_j$;
  DFT and SAWF + OS values coincide at zero on this scale.
  (e) Separation $s_Z$ of the doublet means, with the DFT value shown by the
  black dashed line. Both diagnostics are defined in
  \cref{eq:z_doublet_diagnostics}.}
  \label{fig:zrsis_Z_doubletsSM}
\end{figure}

\Cref{fig:zrsis_Z_doubletsSM} separates these diagnostics. The direct
MLWF splittings are $\ZrSiSZSplitMLWFLow$ and $\ZrSiSZSplitMLWFHigh$~meV; reconstructed MLWF gives
$\ZrSiSZSplitReconMLWFLow$ and $\ZrSiSZSplitReconMLWFHigh$~meV. SAWF + OS preserves both doublets within
$\ZrSiSZSplitSAWFOS$~meV and places the lower doublet on the DFT value
($\ZrSiSZErrSAWFLow$~meV), but the upper one $\ZrSiSZErrSAWFHigh$~meV too low, so its separation
$s_Z=\ZrSiSZSepSAWF$~meV nearly collapses the DFT value of $\ZrSiSZSepDFT$~meV. The MLWF
workflows instead shift both doublets by $\ZrSiSZErrMLWFLow$ and $\ZrSiSZErrMLWFHigh$~meV and
reproduce the separation, $\ZrSiSZSepMLWF$ and $\ZrSiSZSepReconMLWF$~meV. Thus exact degeneracies
and accurate doublet energies are distinct properties; symmetrization
guarantees the former and does not by itself improve the latter.

\FloatBarrier
\subsubsection{Berry-curvature covariance in ferromagnetic bcc Fe}
\label{sec:fe_berry}

To test a tensor observable rather than only Hamiltonian eigenvalues, we use
ferromagnetic bcc Fe with spin--orbit coupling and magnetization along the
Cartesian $z$ axis.  The PBE calculation uses a fully relativistic
norm-conserving pseudopotential, 90- and 1080-Ry wave-function and charge-density
cutoffs, an $8^3$ SCF mesh, and an $8^3$ localization mesh containing \FeNkFBZ{}
full-BZ and \FeNkIBZ{} irreducible momenta.  Of the 48 computed bands, eight deep
semicore bands are excluded, leaving a \FeNbands-dimensional band space.
Eighteen spinor Fe $s+p+d$ orbitals form the target Wannier space.
All retained states through $E_F+2$~eV are frozen, with
$E_F=\FeFermiEnergy$~eV; this selects \FeNfrozenRange{} states per localization-mesh point.
The magnetic group contains \FeNsymops{} operations, eight antiunitary.
The independently generated full-BZ and IBZ input eigenvalues agree within
$\FeInputEigDiff$~eV.

\begin{figure}[htb]
  \centering
  \includegraphics[width=0.98\textwidth]{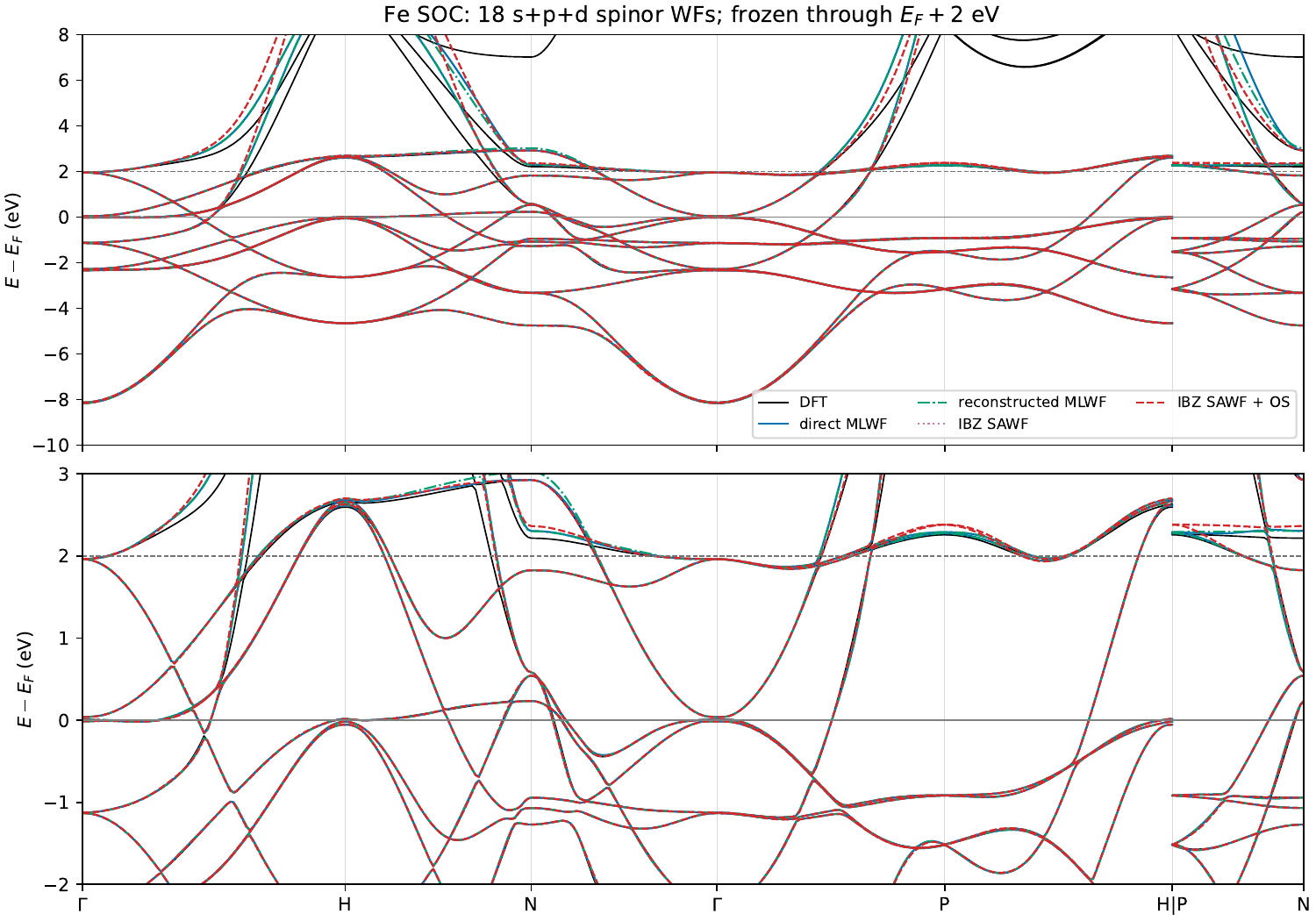}
  \caption{Full-path band interpolation for bcc Fe with SOC using 18 spinor
  $s+p+d$ WFs on the $8^3$ mesh.  The upper panel provides a wide energy
  range; the lower panel resolves the region near $E_F$.
  DFT is black, direct MLWF blue, reconstructed MLWF green dash-dotted,
  SAWF magenta dotted, and SAWF + OS red dashed.
  The latter two curves nearly coincide. The horizontal dashed line marks
  the frozen cutoff $E_F+2$~eV. All methods use identical path points and
  the same energy zero; the vertical separator labelled H$|$P denotes
  disconnected path segments.}
  \label{fig:fe_bandsSM}
\end{figure}

\Cref{fig:fe_bandsSM} compares the full band path on \FeNpath{} identical DFT
and Wannier momenta, using a common Fermi-energy reference.
The RMS errors of \cref{eq:band_rms} through $E_F+2$~eV are
$\FeRmsMLWF$, $\FeRmsReconMLWF$, and $\FeRmsSAWFOS$~meV for direct MLWF,
reconstructed MLWF, and SAWF + OS, respectively.
Restricting the DFT cutoff to $E_F$ gives $\FeRmsMLWFFermi$, $\FeRmsReconMLWFFermi$, and $\FeRmsSAWFOSFermi$~meV.
SAWF with and without OS have the same RMS values at this precision.
Thus the covariance test below uses a Wannier space that also reproduces
the low-energy band structure; quantitative convergence of the Berry
curvature itself is not established by these eigenvalue errors.
In particular, N belongs to this even localization mesh, so agreement of
its frozen eigenvalues tests input-mesh reproduction, not off-mesh accuracy.
The graphene and ZrSiS examples separately test off-mesh degeneracies.

\begin{table}[htb]
  \centering
  \caption{Off-mesh Berry-curvature covariance in ferromagnetic bcc Fe.
  The maximum absolute residual is over the same \FeNpairsBerry{} point--operation pairs
  entering the global relative residual $\delta_\Omega$ of
  \cref{eq:berry_global_residual}.}
  \label{tab:fe_berry}
  \begin{tabular}{lrr}
    \toprule
    method & $\max\Delta_g$ (\AA$^2$) & $\delta_\Omega$ \\
    \midrule
    direct MLWF & $\FeMaxResidualMLWF$ & $\FeResidualMLWF$ \\
    reconstructed MLWF & $\FeMaxResidualMLWFSameInput$ & $\FeResidualMLWFSameInput$ \\
    IBZ SAWF & $\FeMaxResidualSAWF$ & $\FeResidualSAWF$ \\
    IBZ SAWF + OS & $\FeMaxResidualSAWFOS$ & $\FeResidualSAWFOS$ \\
    \bottomrule
  \end{tabular}
\end{table}

Let $\Omega(\bk)$ denote the occupied-manifold Berry curvature as a real
antisymmetric Cartesian tensor, with axial component
$\Omega_z=\Omega_{xy}$, evaluated with the formulation of
Ref.~\cite{Lopez2012}.  If $S_g$ is the Cartesian orthogonal matrix of a
magnetic operation and $\theta_g$ is zero for a unitary operation and one for
an antiunitary operation, covariance requires
\begin{equation}
  \Omega(g\bk)=(-1)^{\theta_g}S_g\Omega(\bk)S_g^T.
  \label{eq:berry_covariance}
\end{equation}
The minus sign is the time-reversal oddness of Berry curvature.  We measure
the absolute violation by
\begin{equation}
  \Delta_g(\bk)=\left\|\Omega(g\bk)
    -(-1)^{\theta_g}S_g\Omega(\bk)S_g^T\right\|_F
  \label{eq:berry_covariance_residual}
\end{equation}
and summarize all tested points and operations with
\begin{equation}
  \delta_\Omega=\left[
    \frac{\sum_{\bk,g}\Delta_g(\bk)^2}
    {\sum_{\bk,g}\max\!\left\{
      \|\Omega(\bk)\|_F,\|\Omega(g\bk)\|_F\right\}^2}
    \right]^{1/2}.
  \label{eq:berry_global_residual}
\end{equation}
The sums in \cref{tab:fe_berry} contain \FeNkBerry{} momenta drawn uniformly at
random in fractional coordinates (fixed seed), which avoid all symmetry
elements, and all \FeNsymops{} operations.  The reconstructed MLWF shares the
SAWF input, so its difference from the SAWF rows is due to the gauge alone.
``IBZ SAWF'' uses the
constrained gauge with the ordinary finite Fourier construction, whereas
``IBZ SAWF + OS'' additionally applies the OS to the IBZ inputs of the
Hamiltonian and Berry connection before the transform, and hence before Berry
curvature is evaluated.

For both MLWF controls, one of the \FeNkBerry{} sampled momenta contributes more than
$\FeOutlierPercent\%$ of the numerator in \cref{eq:berry_global_residual}.
That momentum lies within \FeOutlierBandWithin~meV of the Fermi surface.  The
MLWF symmetry breaking moves the band nearest $E_F$ across it at
\FeOutlierFlippedMLWF{} (direct) and \FeOutlierFlippedReconMLWF{} (reconstructed)
of its \FeNsymops{} symmetry images; there the gap between the highest occupied
and the lowest unoccupied band collapses from at least \FeOutlierGapOpen~eV to
\FeOutlierGapFlippedMin--\FeOutlierGapFlippedMax~meV, and $\|\Omega\|_F$ rises
from at most \FeOutlierOmegaOpenMax{} to
\FeOutlierOmegaFlippedMin--\FeOutlierOmegaFlippedMax~\AA$^2$.  The SAWF keeps
that band \FeOutlierBandSAWF~meV below $E_F$ at every image, with a gap of
\FeOutlierGapSAWF~eV.  The order-unity aggregate therefore reflects one
occupation change at the Fermi surface, not an order-unity relative error at
every sampled momentum.

\begin{figure}[htb]
  \centering
  \includegraphics[width=0.98\textwidth]{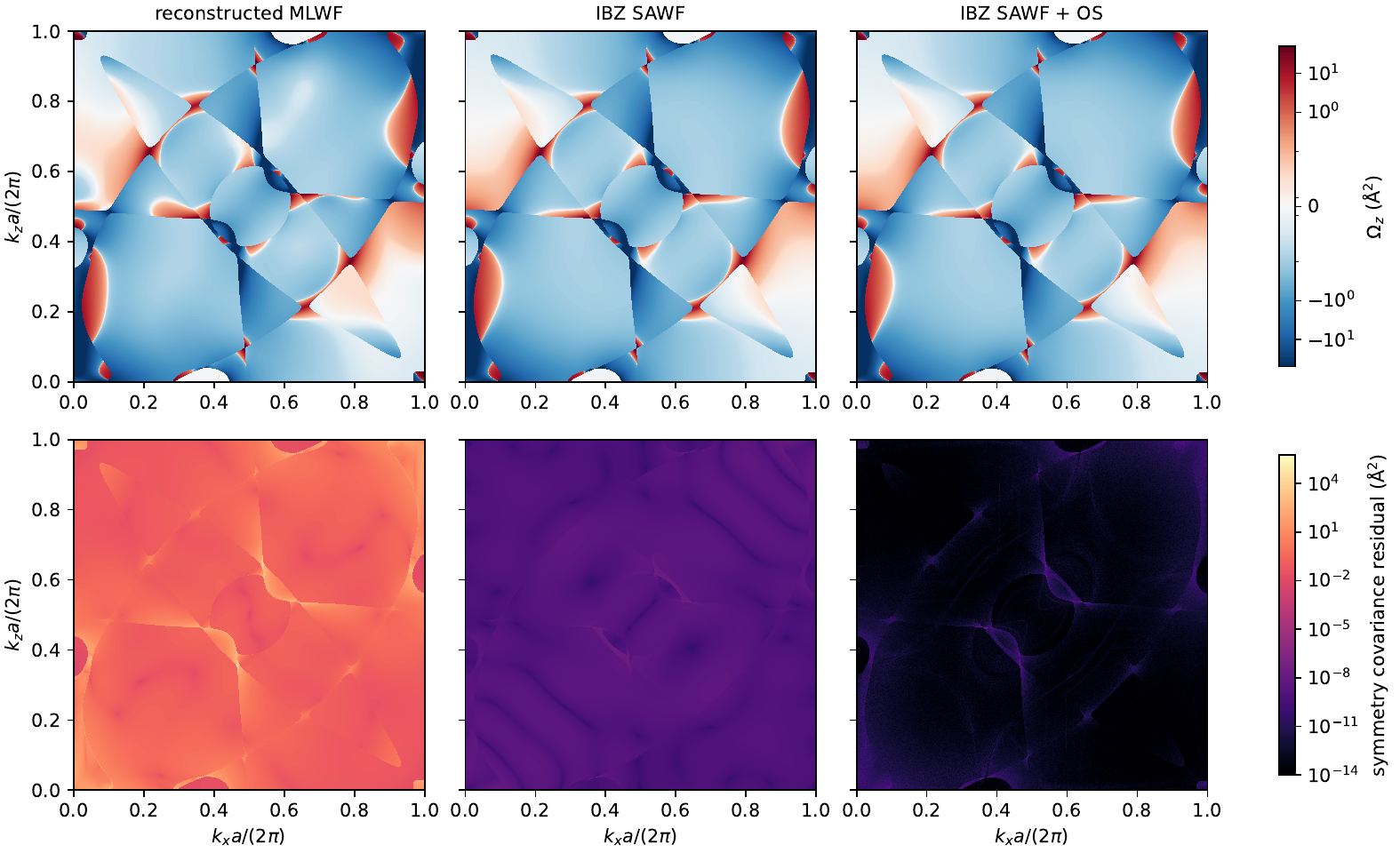}
  \caption{Occupied-manifold Berry curvature on the $\FeSliceSize\times\FeSliceSize$ Fe slice
  in the Cartesian $k_y=0$ plane, using the \FeNwann-WF $s+p+d$ basis and $8^3$
  localization mesh.
  The upper row shows $\Omega_z$ for the unconstrained reconstructed MLWF, raw
  IBZ SAWF, and IBZ SAWF + OS models.  The lower row shows the
  corresponding covariance residuals $\Delta_g$ of
  \cref{eq:berry_covariance_residual} for the operation $g=\FeSliceOperation$ with the
  largest reconstructed-MLWF residual, on a
  logarithmic scale common to all three columns.  The
  symmetric-logarithmic $\Omega_z$ range is clipped at the 98th percentile of
  $|\Omega_z|$.  Sharp hot spots are retained while symmetrization lowers the
  relative off-mesh residual to the numerical noise floor.}
  \label{fig:fe_berrySM}
\end{figure}

\Cref{fig:fe_berrySM} resolves a two-dimensional slice as
$\bk(u,v)=u(\tfrac12,-\tfrac12,-\tfrac12)
+v(\tfrac12,\tfrac12,\tfrac12)$ in reciprocal-lattice coordinates.
For the computational cell this is $\bk_{\mathrm{cart}}=(2\pi/a)(u,0,v)$,
where $a$ is the conventional cubic lattice constant and $0\le u,v\le1$.
The horizontal and vertical axes therefore denote $k_xa/(2\pi)$ and
$k_za/(2\pi)$, respectively; this is the same square shown in Fig.~6 of
Ref.~\cite{Wang2006}.  Only the curvature field is plotted, without superposed
Fermi contours.  All
$\FeSliceSize^2$ half-grid-shifted points, $u=(i+\tfrac12)/\FeSliceSize$ and
$v=(j+\tfrac12)/\FeSliceSize$ for $i,j=0,\ldots,\FeSliceSize-1$, are evaluated explicitly.
The half-grid shift keeps every point off the $8^3$ input mesh, so the
slice probes only the interpolation between mesh points. The covariance residuals in the lower
row of \cref{fig:fe_berrySM} are shown for one operation, $g=\FeSliceOperation$,
which gives the largest
RMS residual for the reconstructed MLWF among the tested operations; the
same operation and color scale are used for both SAWF variants.
The intertwining residual of the SAWF gauge is $\FeCovResidualSAWF$,
while semiunitarity and frozen-subspace residuals remain below
$\FeOrthoResidualBound$. These finite-precision diagnostics are distinct from
the covariance of the interpolated observable: the raw
Fourier interpolant has a global Berry-curvature covariance residual of
$\FeResidualSAWFShort$. OS enforces the off-mesh identity,
with a measured global residual of $\FeResidualSAWFOSShort$.
On the input mesh, symmetrization changes the SAWF band energies by at most
$\FeOSOnMeshShift$~eV, so the DFT eigenvalues are still reproduced.
The SAWF Berry-curvature fields with and without OS on the plotted dense slice
differ by $\FeSliceDiff$ in relative vector $L^2$ norm, leaving the
resolved hot-spot pattern essentially unchanged.

\paragraph{Color scales of the main-text slice.}
\label{sec:fe_slice_scales}
Main-text Fig.~3(b) clips the SAWF + OS $\Omega_z$
at the 98th percentile of $|\Omega_z|$ on the slice,
$\FeSliceOmegaClip$~\AA$^2$, so that its smooth structure stays visible,
whereas panels (c) and (d) show the covariance residual $\Delta_g$ of the
full curvature vector $\boldsymbol\Omega=(\Omega_x,\Omega_y,\Omega_z)$ on a
logarithmic scale up to its maximum. The curvature itself is not bounded by
that clip: near the Fermi surface, where two bands nearly touch,
$|\boldsymbol\Omega|$ reaches $\FeSliceOmegaMaxOS$~\AA$^2$ for SAWF + OS and
$\FeSliceOmegaMaxMLWF$~\AA$^2$ for the reconstructed MLWF. The largest MLWF
residuals sit at these hot spots: the maximum, $\FeSliceResidualMaxMLWF$~\AA$^2$,
occurs where $|\boldsymbol\Omega|=\FeSliceOmegaAtResidualMaxMLWF$~\AA$^2$, and the
$2\%$ of slice points with the largest $|\boldsymbol\Omega|$ carry
$\FeSliceResidualShareMLWF\%$ of $\sum\Delta_g^2$. A residual of order
$10^4$--$10^5$~\AA$^2$ is therefore the difference of two curvatures of that
size, not a residual larger than the curvature. Away from the hot spots the
MLWF residual is still comparable to the curvature, a median of
$\FeSliceResidualMedianMLWF$~\AA$^2$ against a median $|\boldsymbol\Omega|$ of
$\FeSliceOmegaMedianMLWF$~\AA$^2$: the order-unity symmetry breaking of the
MLWF. The SAWF + OS residual stays below $\FeSliceResidualMaxOS$~\AA$^2$ on the
whole slice.

The SAWF optimization stops at the \FeSAWFIterations-iteration cap with a gradient norm
below $10^{-7}$, short of the $10^{-8}$ gradient tolerance, the only stopping rule used.
Both unconstrained MLWF optimizations
reach the \FeMLWFIterations-iteration cap without convergence. All three methods retain
the lowest-spread evaluated gauge, including line-search trials.
This distinction does not weaken the covariance test: the SAWF
parametrization enforces the gauge intertwining constraint at every
iterate in exact arithmetic, with the numerical residual reported above,
whereas no such identity constrains the MLWF controls.
The reported band errors characterize these saved gauges; they should not
be interpreted as a comparison of fully converged localization minima.

\paragraph{Dense meshes through the irreducible momenta.}
\Cref{sec:ibz_mesh_reconstruction} evaluates an interpolant only at
the irreducible momenta of a dense mesh and obtains every other momentum by
the symmetry expansion of \cref{eq:observable_expansion}.
\Cref{fig:symmetry_chain} shows that this last step is faithful only
if both the gauge and the interpolant are covariant; here we test it on
bcc Fe.  On a $\FeReconstructMesh^3$ mesh of \FeReconstructNk{} momenta,
\FeReconstructNkIBZ{} are irreducible under the \FeNsymops{} magnetic
operations, a reduction by \FeReconstructReduction.  For each interpolant we
compute the band energies and the occupied-manifold Berry curvature $\Omega$
on the full mesh in two ways: \emph{directly}, by interpolating at every
mesh momentum, and by \emph{reconstruction}, by interpolating at the
irreducible momenta only and expanding the results to the rest of each
orbit with \cref{eq:observable_expansion}.  We quote the mismatch
between the two as the largest band-energy difference
$\max_{n\bk}|\varepsilon^{\rm rec}_{n\bk}-\varepsilon^{\rm dir}_{n\bk}|$
in eV and, for the Berry curvature, as the relative mismatch
$\|\Omega^{\rm rec}-\Omega^{\rm dir}\|/\|\Omega^{\rm dir}\|$, a
dimensionless number in which the Frobenius norm runs over all tensor
components and all mesh momenta.

For the symmetrized SAWF interpolant (SAWF + OS), reconstruction takes
\FeReconstructIrreducibleSeconds~s against \FeReconstructDirectSeconds~s for
the direct interpolation (minima over repeated runs), a speedup of \FeReconstructSpeedupSAWFOS{} close
to the mesh reduction.  The two meshes agree to
$\FeReconstructEnergyMismatchSAWFOS$~eV in the band energies and to
$\FeReconstructOmegaMismatchSAWFOS$ in relative Berry-curvature norm, that
is, to roundoff, as \cref{prop:offmesh_covariance} predicts.  For
the raw SAWF interpolant, which is covariant only up to the intertwining
residual of its gauge, the mismatches are
$\FeReconstructEnergyMismatchSAWF$~eV and $\FeReconstructOmegaMismatchSAWF$:
still negligible, but now set by that residual rather than by roundoff.  For
the direct MLWF, whose gauge is not constrained by symmetry, they are
$\FeReconstructEnergyMismatchMLWF$~eV and $\FeReconstructOmegaMismatchMLWF$,
so the Berry-curvature mismatch is of order one.  The largest band-energy mismatch
comes from the disentangled bands far above the frozen cutoff
$E_F+2$~eV, which no constraint ties to the DFT states; below the cutoff the
mismatch is $\FeReconstructEnergyMismatchFrozenMLWF$~meV, still far above
roundoff.  The reconstructed mesh is
then a symmetrized version of the interpolant rather than its interpolation,
and nothing in the output signals the difference.  The irreducible-momentum
shortcut is therefore exact for the symmetrized interpolant, exact up to the
intertwining residual for a symmetry-adapted gauge, and a silent
symmetrization for an unconstrained one.

\FloatBarrier
\section{Complex matrix derivatives and gradient pullbacks}
\label{sec:complex_calculus}

This appendix fixes the complex-derivative convention used in
\cref{sec:reference_eval,sec:gradient}.  There is one general
rule: regard a complex vector space as a real vector space, take the ordinary
Fr\'echet derivative, and split that real-linear derivative into its
complex-linear and conjugate-linear parts.  Wirtinger calculus is this split;
it applies to complex- as well as real-valued maps and to scalar, vector, or
matrix variables.

Let $X=P+iQ\in\mathbb C^{m\times n}$ and let $f(X,\overline X)$ be scalar
valued.  The entrywise Wirtinger derivatives are
\begin{equation}
  \frac{\partial f}{\partial X}
  =\frac12\left(\frac{\partial f}{\partial P}
                 -i\frac{\partial f}{\partial Q}\right),
  \qquad
  \frac{\partial f}{\partial\overline X}
  =\frac12\left(\frac{\partial f}{\partial P}
                 +i\frac{\partial f}{\partial Q}\right).
  \label{eq:wirtinger_def}
\end{equation}
Treating $X$ and $\overline X$ as independent during differentiation gives
\begin{equation}
  \delta f
  =\Tr\!\left[\left(\frac{\partial f}{\partial X}\right)^T\delta X\right]
  +\Tr\!\left[\left(\frac{\partial f}{\partial\overline X}\right)^T
                    \delta\overline X\right].
  \label{eq:wirtinger_differential}
\end{equation}
The transpose in this general scalar formula is not a Hermitian adjoint.  If
$f$ is real valued, however,
$\partial f/\partial X=\overline{\partial f/\partial\overline X}$.  Defining
$G_X\equiv\partial f/\partial\overline X$ and the Frobenius inner product
$\langle A,B\rangle_F\equiv\Tr(A^\dagger B)$ then reduces
\cref{eq:wirtinger_differential} to
\begin{equation}
  \boxed{\quad
  \delta f=2\,\mathrm{Re}\,\langle G_X,\delta X\rangle_F
  =2\,\mathrm{Re}\Tr(G_X^\dagger\delta X).
  \quad}
  \label{eq:real_wirtinger_gradient}
\end{equation}
Thus one Wirtinger derivative contains the full derivative of a real
objective.  Some conventions call $2G_X$, rather than $G_X$, the complex
gradient; \cref{eq:real_wirtinger_gradient} removes that possible
factor-of-two ambiguity.

In practice, these derivatives use the standard rules of real multivariable
calculus.  For $Y=P+iQ$ and a real scalar $F(Y)$, one may compute
\begin{equation}
  K\equiv\frac{\partial F}{\partial\overline Y}
  =\frac12\left(\frac{\partial F}{\partial P}
                 +i\frac{\partial F}{\partial Q}\right)
  \label{eq:compute_K_real}
\end{equation}
entrywise.  More conveniently for matrix expressions, compute $\delta F$ by
the ordinary sum, product, and chain rules, use cyclicity of the trace, and
rewrite the result as
$\delta F=2\,\mathrm{Re}\Tr(K^\dagger\delta Y)$; the coefficient then
identifies $K$.  For example,
\begin{equation}
  F(Y)=\Tr(Y^\dagger Y)
  \quad\Longrightarrow\quad
  \delta F=2\,\mathrm{Re}\Tr(Y^\dagger\delta Y),
  \qquad K=Y.
  \label{eq:K_example}
\end{equation}
Applying the same procedure to the spread functional gives the explicit
overlap-space gradient in \cref{eq:overlap_gradient}.

For a matrix-valued map $Y=\Phi(X,\overline X)$, its differential at a fixed
$X$ has the unique form
\begin{equation}
  \delta Y
  =\mathcal A[\delta X]+\mathcal B[\delta\overline X],
  \label{eq:real_linear_matrix_derivative}
\end{equation}
where $\mathcal A$ and $\mathcal B$ are complex-linear operators between
matrix spaces.  They are precisely the partial Fr\'echet derivatives of
$\Phi$, for which we use the operator notation
\begin{equation*}
  \mathcal A\equiv D_X\Phi\equiv\frac{\partial Y}{\partial X},
  \qquad
  \mathcal B\equiv D_{\overline X}\Phi
  \equiv\frac{\partial Y}{\partial\overline X}.
\end{equation*}
These equalities are understood in the operator sense: a derivative acts on a
matrix perturbation, as in \cref{eq:real_linear_matrix_derivative}, and is
not generally a matrix of the same size as $X$ or $Y$.  After vectorization,
their matrix representations are the two Jacobians
$\partial\operatorname{vec}Y/\partial\operatorname{vec}X$ and
$\partial\operatorname{vec}Y/\partial\operatorname{vec}\overline X$; without
vectorization the same derivatives are four-index tensors.  Componentwise,
\begin{equation}
  \bigl(\mathcal A[Z]\bigr)_{ij}
  =\sum_{ab}\frac{\partial Y_{ij}}{\partial X_{ab}}Z_{ab},
  \qquad
  \bigl(\mathcal B[Z]\bigr)_{ij}
  =\sum_{ab}\frac{\partial Y_{ij}}{\partial\overline X_{ab}}Z_{ab}.
  \label{eq:AB_components}
\end{equation}
To compute them, use the standard differential identities
\begin{equation}
  \delta(PQ)=(\delta P)Q+P\,\delta Q,
  \qquad
  \delta\overline X=\overline{\delta X},
  \qquad
  \delta X^\dagger=(\delta\overline X)^T,
  \label{eq:matrix_differential_rules}
\end{equation}
expand $\delta\Phi$, and collect separately the terms multiplying $\delta X$
and $\delta\overline X$.  Formally,
$\partial X/\partial X=\partial\overline X/\partial\overline X=\mathcal I$
and the two crossed derivatives vanish, where $\mathcal I[Z]=Z$.  For
example,
\begin{equation}
  Y=X^\dagger X
  \quad\Longrightarrow\quad
  \delta Y=(\delta\overline X)^T X+X^\dagger\delta X,
  \qquad
  \mathcal A[Z]=X^\dagger Z,
  \quad
  \mathcal B[Z]=Z^T X.
  \label{eq:AB_example}
\end{equation}
If
$Z=\Psi(Y,\overline Y)$ has differential
$\delta Z=\mathcal C[\delta Y]+\mathcal D[\delta\overline Y]$, substitution of
\cref{eq:real_linear_matrix_derivative} gives the general chain rule
\begin{equation}
  \boxed{\begin{aligned}
  \delta Z
  ={}&\bigl(\mathcal C\mathcal A
       +\mathcal D\overline{\mathcal B}\bigr)[\delta X]\\
     &+\bigl(\mathcal C\mathcal B
       +\mathcal D\overline{\mathcal A}\bigr)[\delta\overline X].
  \end{aligned}}
  \label{eq:general_wirtinger_chain}
\end{equation}
Here $\overline{\mathcal A}[Z]\equiv
\overline{\mathcal A[\overline Z]}$, and operator products denote
composition.  A map is complex differentiable (holomorphic) exactly when its
conjugate-linear part $\mathcal B$ vanishes.  For a general complex-valued
map both parts are needed; the single-gradient simplification in
\cref{eq:real_wirtinger_gradient} uses the reality of the scalar
objective.

The form needed for optimization follows directly.  Let $F(Y)$ be real,
$K=\partial F/\partial\overline Y$, and let $\mathcal A^*$ and
$\mathcal B^*$ denote adjoints with respect to the Frobenius inner product;
that is, for every matrix $Z$,
\begin{equation}
  \langle K,\mathcal A[Z]\rangle_F
  =\langle\mathcal A^*[K],Z\rangle_F,
  \qquad
  \langle K,\mathcal B[Z]\rangle_F
  =\langle\mathcal B^*[K],Z\rangle_F.
  \label{eq:operator_adjoint}
\end{equation}
Combining \cref{eq:real_wirtinger_gradient,eq:real_linear_matrix_derivative},
\begin{align*}
  \delta F
  &=2\,\mathrm{Re}\left(
       \langle K,\mathcal A[\delta X]\rangle_F
      +\langle K,\mathcal B[\delta\overline X]\rangle_F\right)\\
  &=2\,\mathrm{Re}\left\langle
       \mathcal A^*[K]+\overline{\mathcal B^*[K]},\delta X
     \right\rangle_F.
\end{align*}
Hence the general matrix-gradient pullback is
\begin{equation}
  \boxed{\quad
  \frac{\partial(F\circ\Phi)}{\partial\overline X}
  =\mathcal A^*[K]+\overline{\mathcal B^*[K]}.
  \quad}
  \label{eq:matrix_gradient_pullback}
\end{equation}

The two cases used in \cref{prop:pullback} are immediate
specializations.  For a unitary reconstruction
\begin{equation}
  Y=cL^\dagger XR,\qquad
  \mathcal A[Z]=cL^\dagger ZR,\qquad \mathcal B=0,
\end{equation}
For any left--right multiplication operator
$\mathcal T[Z]=PZQ$, cyclicity of the trace gives
\begin{equation}
  \langle K,\mathcal T[Z]\rangle_F
  =\Tr(K^\dagger PZQ)
  =\Tr\!\left[(P^\dagger KQ^\dagger)^\dagger Z\right],
  \qquad
  \mathcal T^*[K]=P^\dagger KQ^\dagger.
  \label{eq:left_right_adjoint}
\end{equation}
Taking $P=cL^\dagger$ and $Q=R$ in
\cref{eq:left_right_adjoint},
\cref{eq:matrix_gradient_pullback} gives
\begin{equation}
  \frac{\partial F}{\partial\overline X}
  =\mathcal A^*[K]=\overline c\,LKR^\dagger.
  \label{eq:unitary_matrix_pullback}
\end{equation}
For an antiunitary reconstruction
\begin{equation}
  Y=c\,\overline{L^\dagger XR},\qquad
  \mathcal A=0,\qquad
  \mathcal B[Z]=c\,\overline{L^\dagger}\,Z\,\overline R,
\end{equation}
the same rule gives
\begin{equation}
  \mathcal B^*[K]=\overline c\,\overline L K R^T,
  \qquad
  \frac{\partial F}{\partial\overline X}
  =\overline{\mathcal B^*[K]}
  =c\,L\overline K R^\dagger.
  \label{eq:antiunitary_matrix_pullback}
\end{equation}
\Cref{eq:unitary_matrix_pullback,eq:antiunitary_matrix_pullback} are precisely the two terms unified by
the conjugation flags in \cref{eq:Kcal}.

\bibliographystyle{apsrev4-2}
\clearpage
\phantomsection
\addcontentsline{toc}{section}{References}
\bibliography{supplementNotes,references}